\pdfoutput=1
\documentclass[11pt]{article}
\AtBeginDocument{\emergencystretch=1.5em\relax}
\usepackage[margin=1.1in]{geometry}
\usepackage{amsmath,amssymb,amsthm}
\usepackage[natbibapa]{apacite}
\usepackage{xcolor,booktabs,graphicx,array,rotating,longtable}
\usepackage[colorlinks=true,citecolor=blue,linkcolor=blue]{hyperref}
\usepackage[capitalise,noabbrev,nosort]{cleveref}
\usepackage{mathrsfs}
\usepackage{needspace}
\usepackage{threeparttable}
\newtheorem{theorem}{Theorem}
\newtheorem{proposition}{Proposition}
\newtheorem{lemma}{Lemma}
\newtheorem{corollary}{Corollary}
\newtheorem{definition}{Definition}%
\theoremstyle{definition}
\newtheorem{assumptionx}{Assumption}
\newenvironment{assumption}[2][]{\renewcommand{\theassumptionx}{#2}%
  \ifx\relax#1\relax\begin{assumptionx}\else\begin{assumptionx}[#1]\fi}{\end{assumptionx}}
\crefname{assumptionx}{Assumption}{Assumptions}
\Crefname{assumptionx}{Assumption}{Assumptions}
\newcounter{asstag}
\newcommand{\asstag}[2]{\renewcommand{\theasstag}{#1}\refstepcounter{asstag}\label{#2}\textup{\textbf{(#1)}}}
\crefname{asstag}{Assumption}{Assumptions}
\Crefname{asstag}{Assumption}{Assumptions}
\newtheorem{example}{Example}
\theoremstyle{remark}
\newtheorem{remark}{Remark}
\numberwithin{equation}{section}
\newif\ifdraft
\draftfalse %

\newcommand{\E}{\mathbb{E}}
\newcommand{\Var}{\operatorname{Var}}
\newcommand{\Cov}{\operatorname{Cov}}
\newcommand{\R}{\mathbb{R}}

\newcommand{\Z}{\mathbb{Z}}
\newcommand{\bZ}{\mathbf{Z}}
\newcommand{\Lik}{\mathcal{L}}
\newcommand{\Hsp}{\mathcal{H}}
\newcommand{\todo}[1]{\textcolor{red}{[#1]}}

\ifdraft\else
  \renewcommand{\todo}[1]{}%
  \definecolor{red}{rgb}{0,0,0}%
\fi

\title{Gaussian Quasi-Maximum Likelihood When the Mean and the Autocovariances Share Parameters}
\author{Anders Norlyk\thanks{Department of Economics and Business
Economics and CoRE, Aarhus University. E-mail: \texttt{amn@econ.au.dk}.\ifdraft{} [Acknowledgements.]\fi}
}
\date{This version: \today\ifdraft\\ \medskip \textit{Preliminary and incomplete.}\fi}

\begin{document}
\maketitle
\thispagestyle{plain}

\begin{abstract}
\noindent Many models with a latent structure, such as models on a random clock and pulse models of rainfall, have
intractable likelihoods and complicated higher-order moments, while their means and autocovariances are explicit and
share parameters.
The Gaussian quasi-maximum likelihood estimator uses only these two moments, and we extend its theory in two
directions. First, we show that it is consistent and asymptotically normal for strongly mixing processes, without
the linear or ARMA structure that earlier theory requires for asymptotic normality. Second, we let
the mean share parameters with the autocovariances, whereas earlier theory mostly takes the mean as a nuisance
parameter or as zero. A shared mean can identify parameters that the autocovariances alone cannot, but it also
changes the asymptotic variance through third-order cumulants. We show that a HAC estimator of this variance is
consistent and needs only the two moments. The proofs rest on a new uniform Baxter inequality. In an application to
hourly rainfall in Copenhagen, Gaussian standard errors of the parameters that only the autocovariances identify,
such as the duration of a rain cell, are several times too small, whereas HAC standard errors are accurate.


\end{abstract}

\section{Introduction}\label{sec:intro}
Parametric estimation is one of the most studied topics in statistics. Maximum likelihood is often viewed as its
gold standard. Under correct specification and regularity conditions, the maximum likelihood estimator is
consistent and asymptotically normal, and its asymptotic variance attains the Cram\'er--Rao bound. The price is
that we must know the joint law of the data. When this law is unavailable or too costly to evaluate, we trade
efficiency for tractability, and the alternatives differ in what they ask of the model. Let $Z_1,\dots,Z_T$ be
observations from a stationary time series whose model is indexed by a parameter $\theta\in\Theta\subset\R^p$,
with true value $\theta_0$. As said, maximum likelihood asks for the joint density $p_\theta(z_1,\dots,z_T)$ of
all $T$ observations. Composite likelihood asks for the density of a few observations at a time, for instance the
pairwise densities $p_\theta(z_s,z_t)$. It needs less information, and the cost is a loss of efficiency
\citep[Sect.~4.2]{VarinReidFirth2011}. The generalized method of moments (GMM) asks for a function $g$ such that
$\E\,g(Z_t,\dots,Z_{t+k};\theta_0)=0$ \citep{Hansen1982}. Many more methods exist, each useful for different data
and under different assumptions. Whittle estimation \citep{Whittle1953} works in the frequency domain and is fast.
Estimating functions \citep{GodambeThompson1989} weight such moment conditions optimally. The focus of this paper is the
Gaussian quasi-likelihood \citep{White1982}. It asks only for the mean $\mu(\theta)$ and the autocovariances
$\gamma_\theta(h)$ of the model, and it treats the sample as if it were Gaussian with these two moments. It is
close in spirit to GMM on the sample mean and the sample autocovariances, but it differs in the weighting, which
is the one that is optimal for Gaussian data. The gain is that the weights need no moments beyond the first two.
The cost is efficiency, since this weighting is no longer optimal when the data are not Gaussian. More precisely, we study the exact Gaussian quasi-maximum likelihood (QML)
estimator. With the vector of observations $\bZ_T=(Z_1,\ldots,Z_T)^\top$, the mean vector
$\mu_T(\theta)=\mu(\theta)\mathbf 1_T$ and the covariance matrix
$\Sigma_T(\theta)=[\gamma_\theta(i-j)]_{i,j=1}^T$, the criterion is
\begin{equation}\label{eq:loglik}
 \Lik_T(\theta)=-\frac12\log\det\Sigma_T(\theta)
 -\frac12\bigl(\bZ_T-\mu_T(\theta)\bigr)^\top
 \Sigma_T(\theta)^{-1}\bigl(\bZ_T-\mu_T(\theta)\bigr).
\end{equation}
We call its maximizer the QMLE. 

This is by no means a new research topic. It dates back to \citet{Whittle1953} and \citet{Hannan1973}, and it has
been used as recently as \citet{BracherNemcova2025}. As we shall argue, however, the established theory needs
further development. Our motivation comes from finance, but our theory is general and applies to any model that
satisfies our assumptions, in finance or elsewhere.
Within finance, volatility clustering, arguably the best-established feature of financial returns, is built into the price
through a stochastic volatility or a random clock \citep{Clark1973}. Models on a random clock are also used much
more generally in finance.
\citet{CarrWu2004} show that
time-changed L\'evy processes cover nearly every model in the option pricing literature, among them the affine
jump-diffusions and the stochastic volatility models that are standard in financial econometrics. Behind this
breadth of applications are two results. First, if a frictionless market admits no free lunch with vanishing risk, then a locally bounded price
process is a semimartingale \citep[Thm.~7.2]{DelbaenSchachermayer1994}. When prices stay positive, their logarithm
is a semimartingale too. Second, every semimartingale can be written as a Brownian motion on a random clock
\citep{Monroe1978}. Arguably, random clocks thus cover all suitable models of an arbitrage-free economy. It is in
these models, we shall argue, that
the first two moments are what is natural to know. Methods that use more than these two moments require information
that is hard to find. Indeed, let $X_t=Y_{\mathcal T(t)}$, where $Y$ is a L\'evy process with finite variance, and the
clock $\mathcal T$ is independent of $Y$ with stationary increments
$\tau_t:=\mathcal T(t)-\mathcal T(t-1)$. Given the clock, the returns $r_t:=X_t-X_{t-1}$ are independent with means
$\tau_t\E Y_1$ and variances $\tau_t\Var Y_1$. By the tower property and the law of total covariance,
\begin{equation}\label{eq:tc-moments}
\begin{gathered}
  \E r_t=\E Y_1\,\E\tau_t,\qquad
  \Var r_t=\Var Y_1\,\E\tau_t+(\E Y_1)^2\Var\tau_t,\\
  \Cov(r_t,r_{t+h})=(\E Y_1)^2\Cov(\tau_t,\tau_{t+h}),\quad h\ne0 .
\end{gathered}
\end{equation}
With an independent clock, the Gaussian quasi-likelihood of the returns thus requires only the first two moments
of the clock increments.
For \eqref{eq:tc-moments}, it is enough that $Y$ has stationary and uncorrelated increments with a finite variance. Other methods need more. A moment of order $k$ of the returns involves
joint moments of order $k$ of the clock increments. For instance,
$\E[r_t^2r_{t+h}]=\E Y_1\Var Y_1\,\E[\tau_t\tau_{t+h}]+(\E Y_1)^3\E[\tau_t^2\tau_{t+h}]$ for $h\ne0$. A pairwise likelihood
needs the density of $(r_t,r_{t+h})$, which is a mixture over the joint law of $(\tau_t,\tau_{t+h})$. The higher joint moments and the
joint law require the finite-dimensional laws of the clock, which are rarely available in closed form.

So far, estimation of time-changed models has often been model specific and has required detailed knowledge of the
model. Simulation-based methods need a model that can be simulated \citep{GallantTauchen1996},
filtering methods a Markov state \citep{Bates2006}, methods based on the characteristic function a closed form for
it \citep{Singleton2001}, and Bayesian methods a complete specification of the model \citep{LiWellsYu2008}.
The Gaussian quasi-likelihood needs none of this, only the mean and the autocovariances.

Despite the vast literature on Gaussian estimation, we see at least two needed contributions and intend to provide
them in this paper.
First, most frameworks in this literature assume that the conditional expectation of $Z_t$ is linear in
its past observations. This holds for the central limit theorems of \citet{Hannan1973}, of \citet{DunsmuirHannan1976}
for vector series and of \citet{QuTkachenko2012}. The assumption is satisfied by ARMA models with martingale-difference shocks and, for
squared returns, by GARCH models. It fails in general when the volatility or the clock is an unobserved process with
shocks of its own, as in the stochastic volatility models of \citet{Heston1993}, \citet{HarveyRuizShephard1994} and
\citet{BNS2001}. Predicting a latent state from the observations is then a filtering
problem, and its solution is linear only in special cases such as the linear Gaussian state space model. Without
that assumption, the most general results in the time domain require a finite ARMA representation of the process
\citep{FrancqZakoian1998}. That is, beyond some lag the autocovariances obey a linear recursion of finite order,
so that they are a finite sum of geometrically decaying terms. This rules out nonrational spectra. The spectrum is
nonrational as soon as the autocovariances mix infinitely many decay rates, even when each rate is geometric. This
happens under a time change by a clock whose rate is itself persistent, such as an integrated Gamma-OU clock, in
continuous superpositions of Ornstein--Uhlenbeck processes \citep{BarndorffNielsen2001supOU} and in trawl
processes with nonexponential trawls \citep{BarndorffNielsen2014}. In the frequency domain, \citet{BardetDoukhanLeon2008} prove asymptotic
normality of the Whittle estimator without linearity and without a rational spectrum, but for series with mean
zero. As our first contribution, we remove the linearity assumption for the exact Gaussian quasi-likelihood and instead require $\{Z_t\}$ to be strongly mixing in the sense
of \citet{Rosenblatt1956}, with a summability condition on its mixing coefficients. Such a condition makes the
autocovariances absolutely summable. This enforces the memory of the process to be short, and we do not cover long memory.

Second, the literature on Gaussian estimation as it stands often takes the mean as a nuisance
parameter or assumes it to be zero. In \eqref{eq:tc-moments}, however, the mean and the autocovariances share $\E Y_1$ and
the parameters of the clock. This leads to our second contribution. We say that the mean is \emph{tied} to the
autocovariances when the two share parameters. We call the QMLE with this model mean the tied QMLE. We argue
that ignoring this matters for two reasons. First, the mean can identify parameters that the autocovariances
leave undetermined, and these can decide how we read the data. As
\citet{JesusChandler2017} note for their rainfall model, the autocovariances cannot tell many light rain cells from few heavy ones. Only the
mean separates how often it rains from how hard it rains. The distinction matters in practice. Drainage systems are
designed for the intensity of short showers, and whether a warming climate brings heavier or more frequent rain is a
question about this split. Answering it requires a test of whether these parameters have changed, and such a test is
only as reliable as its standard errors. Second, the mean changes the asymptotic variance through the third-order
cumulants of the data. If, on the other hand, the mean has parameters of its own, the estimators of the mean and
of the remaining parameters have their classical limits, although a parameter that depends on both still has a
third-order term in its variance.

Our focus is on the exact Gaussian
quasi-likelihood. Whittle estimation is closely related, and for linear processes with mean zero the two are
asymptotically equivalent \citep{Hannan1973}. With a model mean, \citet{QuTkachenko2012} add a term for it to the
Whittle likelihood and prove asymptotic normality for processes that are linear in martingale-difference shocks.
\citet{JesusChandler2017} use such a likelihood for rainfall models, which are not linear in such shocks. They
derive the variance of its score, with a third-order term from the mean, but assume that the score is
asymptotically normal. They estimate the variance from independent replicates or by simulation at the
estimate. We prove the normality for the exact Gaussian quasi-likelihood, without linearity. The Gaussian quasi-likelihood with a model mean is already in use. \citet{BNS2002} fit realized variance by it and
invoke weak ARMA theory for its limit. For count series, \citet{Jia2023} and \citet{Livsey2018} maximize exact
Gaussian likelihoods with the model mean, and \citet[Sect.~5.3]{BracherNemcova2025} use the conditional Gaussian
likelihood of an autoregression that matches the mean and the first autocovariances of their models. The three count-series papers take standard errors from the
inverse Hessian or the quasi-Fisher information, but without a limit theorem. \citet[Sect.~3.1]{Jia2023} mention a sandwich correction for misspecification. For strongly mixing processes with
$4+\delta$ moments, we show that the QMLE is consistent and asymptotically normal. In particular, we find that the
asymptotic variance is in general not the inverse Hessian. It is a sandwich whose middle matrix,
the long-run variance of the score, adds two blocks to the Gaussian information. The third-order block is the
long-run covariance of the mean and autocovariance parts of the score. The fourth-order block collects fourth
cumulants at all lags. As an important additional step, we show that feasible inference also requires only the first two moments of the model.

The technical novelty on which the paper relies is a uniform Baxter inequality. The criterion \eqref{eq:loglik}
is a sum of $T$ terms, one for each observation, and the term for $Z_t$ is built from the error of its best linear
prediction from $Z_1,\dots,Z_{t-1}$. These terms are not stationary, since the number of observations behind the
prediction grows with $t$. We therefore compare each term with its counterpart that predicts from the infinite
past. The counterparts form a stationary sequence, whose limit theory is standard, and what remains is to bound the
difference. The inequality of \citet{Baxter1962} bounds the
difference between the coefficients of the two predictors at a single parameter value. We bound it and its first
two derivatives uniformly over the parameter space. The supremum over the parameter space must be taken coefficient
by coefficient, inside the sum, which a Baxter inequality with constants free of the parameter does not give. Our
proof builds on the representation of the predictor coefficients in \citet{InoueKasahara2006}. The comparison then
holds uniformly for the criterion, its score and its Hessian.

The remainder of the paper is organized as follows. \Cref{sec:models} presents the running examples and
\Cref{sec:estimator} the estimator and the assumptions. \Cref{sec:theory} gives the limit theory and
\Cref{sec:inference} the inference. \Cref{sec:simulations} reports the
Monte Carlo evidence and \Cref{sec:application} the application. Finally, \Cref{sec:discussion} concludes. \Cref{app:proofs} proves the main
results, and the supplement holds the lemmas behind the proofs, the verification of the assumptions for the
examples and further numerical results.

\section{Motivation}\label{sec:models}\label{sec:models-setup}
So far, we have argued that many models need our estimator and that the existing theory does not cover it.
We now give two motivating examples. One comes from financial econometrics and one from hydrology, to underline that our
framework applies beyond finance. With this in mind, we first complete the notation.

As in the introduction, a model is a family of pairs $\{(\mu(\theta),\gamma_\theta):\theta\in\Theta\}$ of a mean
and an autocovariance function of a real-valued weakly stationary process $\{Z_t\}_{t\in\Z}$. Each
$\gamma_\theta$ is an even, positive definite function on $\Z$. The data are generated at $\theta_0$, that is,
\begin{equation}\label{eq:model}
  \E_{\theta_0}Z_t=\mu(\theta_0),\qquad
  \Cov_{\theta_0}(Z_t,Z_{t-h})=\gamma_{\theta_0}(h),\qquad t,h\in\Z .
\end{equation}
Here and below, the subscript $\theta_0$ marks expectations, covariances and probabilities under the law of the
data. Beyond \eqref{eq:model}, we leave this law unspecified. Our assumptions restrict it only through
stationarity, ergodicity, moments and mixing.

\begin{definition}\label{def:essential}
Let $\Theta_\gamma(\theta_0):=\{\theta\in\Theta:\gamma_\theta=\gamma_{\theta_0}\}$ be the \emph{fiber} of
$\theta_0$, the set of parameters with the autocovariance function of $\theta_0$. The mean is \emph{essential} for
identification at $\theta_0$ if $\Theta_\gamma(\theta_0)\ne\{\theta_0\}$, and \emph{redundant} if
$\Theta_\gamma(\theta_0)=\{\theta_0\}$.
\end{definition}

Suppose that the mean and the autocovariances together identify $\theta_0$, as \Cref{ass:I} below requires. Any
other parameter with the autocovariances of $\theta_0$ then has a different mean. An essential mean is therefore one that is necessary for parametric identification. For instance, Poisson shocks of size $0.1$ at rate $100$ per day and Poisson shocks
of size $10$ at rate $0.01$ per day have the same daily variance, and only their daily means, $10$ and $0.1$, tell
them apart. The mean is thus most valuable when different mechanisms produce the same autocovariances.

\subsection{Two running examples}\label{sec:models-examples}

Our first example comes from the class of integer-valued trawl processes. These are stationary processes in
continuous time whose marginal law and autocorrelation function can be specified separately, and they have been
applied mainly to financial data, for instance to the bid--ask spread \citep{Bennedsen2023}. Our theory is not
specific to one member of this class, but we focus on the time-changed trawl processes of
\citet{BennedsenChristensenNorlyk2026}, which add volatility clustering and for which likelihood-based methods are impractical.
Our second example, from outside finance, is the rectangular-pulse model of rainfall that
\citet{JesusChandler2017} fit with a Whittle likelihood. The time-changed trawl needs both of our contributions,
since its conditional mean is nonlinear, its spectrum is nonrational and its mean is essential. The rainfall model
has a rational spectrum, but its conditional mean is nonlinear and its mean is essential.

\begin{example}\label{ex:tc-trawl}\label{ex:nb-tie}
We consider the time-changed integer-valued trawl process of \citet{BennedsenChristensenNorlyk2026} with an
exponential trawl function, a negative binomial L\'evy basis and an integrated Gamma-OU clock. Let
$Z^\ast=\{Z^\ast_u\}_{u\in\R}$ be an integer-valued trawl process \citep{BarndorffNielsen2014} in business time $u$.
Its jumps arrive at a constant rate and live for independent exponential times with rate $\eta$, so its
autocorrelation function is $e^{-\eta v}$, $v\ge0$. The jump sizes are logarithmic, and so the L\'evy seed, the law
of the count in a set of unit measure, and the marginal law are negative binomial, the latter with mean $m$,
dispersion $q$ and variance $m+m^2/q$. The clock $\mathcal T(t)=\int_0^t\sigma_v\,dv$ adds volatility clustering.
Here $\sigma$ is a stationary Ornstein--Uhlenbeck process with mean-reversion rate $\eta_{\mathcal T}$ and a Gamma
marginal law of mean one and shape $\nu_{\mathcal T}$ \citep{BNS2001}, independent of $Z^\ast$. The observed
process is $Z_t:=Z^\ast_{\mathcal T(t\Delta)}$, $t\in\Z$, at sampling interval $\Delta$, and
$\theta=(m,q,\eta,\nu_{\mathcal T},\eta_{\mathcal T})$. Conditioning on the clock as in \Cref{sec:intro}, we have
that $\E Z_t=m$ and, for $h\ge0$,
\begin{equation}\label{eq:tc-trawl-acf}
 \gamma_\theta(h)=\E\bigl[\Cov(Z_t,Z_{t+h}\mid\mathcal T)\bigr]
 =\Bigl(m+\frac{m^2}{q}\Bigr)\E e^{-\eta\mathcal T(h\Delta)},
\end{equation}
where the Laplace transform of the clock is explicit \citep{BennedsenChristensenNorlyk2026},
\[
 \E e^{-\eta\mathcal T(t)}=\exp\Bigl\{-\frac{\nu_{\mathcal T}\eta}{\eta_{\mathcal T}\nu_{\mathcal T}+\eta}
 \Bigl[\eta_{\mathcal T}t+\log\Bigl(1+\frac{\eta\,(1-e^{-\eta_{\mathcal T}t})}{\nu_{\mathcal T}\eta_{\mathcal T}}\Bigr)\Bigr]\Bigr\},
 \qquad t\ge0 .
\]
Without the clock, \eqref{eq:tc-trawl-acf} is the autocovariance $(m+m^2/q)e^{-\eta\Delta|h|}$ of the trawl
process itself. For a general trawl function $d$, nonincreasing and integrable, the autocorrelation function of
$Z^\ast$ is $\rho^\ast(v)=\int_v^\infty d(s)\,ds\big/\int_0^\infty d(s)\,ds$, and \eqref{eq:tc-trawl-acf} holds with
$\E\rho^\ast(\mathcal T(h\Delta))$ in place of $\E e^{-\eta\mathcal T(h\Delta)}$
\citep{BennedsenChristensenNorlyk2026}.

The autocovariances identify $\eta$, the clock and the variance $m+m^2/q$, but they depend on $m$ and $q$ only
through this variance. The fiber therefore contains a curve along which the mean varies, and the mean is essential.
The mean $m$ and the variance $m+m^2/q$ are the first two moments of the jump size, each times the arrival rate of
jumps and their mean lifetime. The mean therefore separates how often jumps arrive from how large they are. For a bid--ask spread, this is the difference between a spread that is
often a little above its minimum and a spread that is mostly at its minimum and at times very wide. The mean spread,
which is the average cost of an immediate round-trip trade, tells the two apart. Expanding the Laplace transform in powers of $e^{-\eta_{\mathcal T}t}$
writes the autocovariances as a sum of geometric terms with infinitely many rates and positive weights. They are
therefore not a finite sum of such terms, and the spectrum is nonrational.

Existing methods for integer-valued trawl processes do not cover this model. The likelihood is not available,
since the trawl process is
non-Markovian in general \citep{Bennedsen2023} and the clock is a latent path. With the clock, the pairwise
likelihood of \citet{Bennedsen2023} needs a series in the Laplace transform of the clock increment for each pair of
values and lag, whereas an autocovariance needs one value of it. The two moments are thus easy to compute, but the
existing limit theory for the Gaussian quasi-likelihood does not apply. The theory developed in this paper will, however, apply.
\citet{BennedsenChristensenNorlyk2026} fit this model to bid--ask spreads with our estimator.
\end{example}

\begin{figure}[!t]
\centering
\caption{Two versions of the rainfall model with the same autocovariances.}
\label{fig:fibre-moments}
\includegraphics[width=\textwidth]{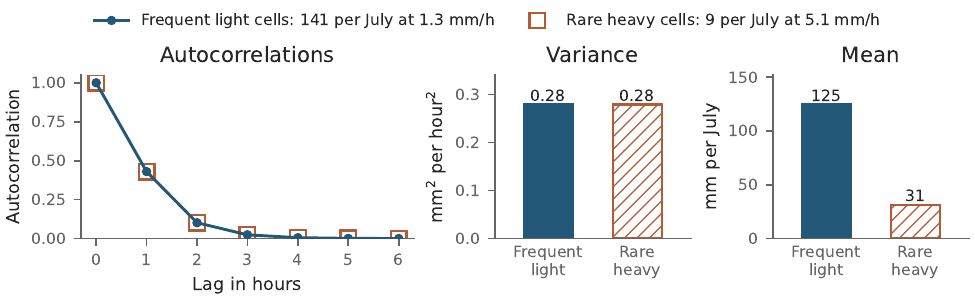}
\begin{scriptsize}
\parbox{\textwidth}{\emph{Note.} The two versions arise from our fit of the model of \Cref{ex:rain} to July rainfall
in Copenhagen by taking four times as many cells at half the intensity and a quarter of the cells at twice the
intensity. They share the duration of a cell and the product $\lambda\mu_X^2$. The autocorrelations and the variance
coincide, and only the mean differs.}
\end{scriptsize}
\end{figure}

\begin{example}\label{ex:rain}
Our second example is the rectangular-pulse model of rainfall in \citet[Sect.~2]{JesusChandler2017}. Rain cells arrive at the
times of a Poisson process with rate $\lambda$ per hour. A cell is a short shower that rains at a constant
intensity $X$ for a duration $L$, where $X$ and $L$ are independent and exponential with means $\mu_X$ and
$\mu_L$. When several cells are active at the same time, their intensities add up. The observed $Z_t$ is the
total rain in hour $t$, and $\theta=(\lambda,\mu_X,\mu_L)$.
Its first two moments are explicit. With
$a=1/\mu_L$ and $A=2\lambda\mu_X^2\mu_L$, we have that $\mu(\theta)=\lambda\mu_X\mu_L$ and
\begin{equation}\label{eq:rain-acf}
 \gamma_\theta(0)=\frac{2A}{a^2}\bigl(a-1+e^{-a}\bigr),\qquad
 \gamma_\theta(h)=\frac{A}{a^2}\bigl(1-e^{-a}\bigr)^2e^{-a(h-1)},\qquad h\ge1 .
\end{equation}
The autocovariances identify the duration $\mu_L$ through their rate of decay, but they depend on $\lambda$ and
$\mu_X$ only through $\lambda\mu_X^2$. Many light cells and few heavy cells therefore give the same autocovariances.
Only the mean, $\lambda\mu_X\mu_L$, tells them apart, and so the mean is essential. The difference can be large. At
our fit of this model to July rainfall in Copenhagen, with 35.2 cells per July at 2.55 mm per hour, the autocovariances are the same with 141 cells per July at 1.3 mm per hour
as with 9 cells at 5.1 mm per hour. \Cref{fig:fibre-moments} shows both versions. The first version implies 125 mm of rain per July and
the second 31 mm. Rain cells often come in storms, episodes of a few hours in which several cells pass over the
same place. The model of \citet{RodriguezIturbeCoxIsham1987} allows for this, and it differs from the one above only in
how the cells arrive. Instead of single cells, storms arrive at the times of a Poisson process with rate $\lambda$.
Each storm brings a Poisson number of cells with mean $\nu$, which start after independent exponential delays with
rate $\beta$ from the start of the storm. The cells themselves are as before, with exponential durations, now with
mean $1/\eta$, and exponential intensities with mean $\mu_X$. The model above is the limit $\nu\to0$ with $\lambda\nu$ fixed, in which almost every
storm with rain brings a single cell. With storms, the autocovariances decay at two rates, $\eta$ from the cells and $\beta$
from the storms, and again only the mean, now $\lambda\nu\mu_X/\eta$, separates $\lambda$ from $\mu_X$
(\Cref{rem:nsrp}). Whether rain comes in many light cells or
in few heavy ones matters for drainage, since sewers are sized for short peaks of intensity. For neither version is
the likelihood of the hourly totals available, and models of this kind are usually fitted by a generalized method of
moments.
\end{example}

In both examples, the mean and the autocovariances are explicit functions of the parameter. Our estimator uses
these two moments and nothing else of the model. Many more models have explicit first two moments. Among them are
L\'evy semistationary processes \citep[Sect.~1.5]{BarndorffNielsenBenthVeraart2018}, superpositions of
Ornstein--Uhlenbeck processes \citep{BarndorffNielsen2001supOU}, compound-Poisson INGARCH models of infectious
diseases \citep{BracherNemcova2025}, log-normal stochastic volatility \citep{HarveyRuizShephard1994} and latent
Gaussian counts \citep{Jia2023}. Our theory covers each of them whenever the assumptions of
\Cref{sec:assumptions} hold.

\section{The estimator and the assumptions}\label{sec:estimator}

\subsection{The exact Gaussian quasi-likelihood}\label{sec:QML}
We observe $Z_1,\dots,Z_T$ from the process $\{Z_t\}_{t\in\Z}$ of \Cref{sec:models-setup}.
For every $t\ge1$, we extend the notation of the introduction and write $\bZ_t:=(Z_1,\dots,Z_t)^{\top}$, $\mu_t(\theta):=\mu(\theta)\mathbf 1_t$,
$\gamma_{1:t}(\theta):=(\gamma_\theta(1),\dots,\gamma_\theta(t))^{\top}$ and
$\Sigma_t(\theta):=[\gamma_\theta(i-j)]_{i,j=1}^{t}$. Under \Cref{ass:A2}, the autocovariances are absolutely
summable, and the model has the spectral density
$f_\theta(\lambda)=(2\pi)^{-1}\sum_{h\in\Z}\gamma_\theta(h)e^{-ih\lambda}$, $\lambda\in[-\pi,\pi]$. The matrix
$\Sigma_t(\theta)$ is of Toeplitz form, and its entries $\gamma_\theta(i-j)$ are the Fourier coefficients of
$2\pi f_\theta$. We write $\partial_i:=\partial/\partial\theta_i$, $\nabla:=(\partial_1,\dots,\partial_p)^{\top}$ for the gradient
and $\nabla^2$ for the Hessian in $\theta$, and $\|\cdot\|$ for the
Euclidean norm of a vector and the spectral norm of a matrix. We call
$(\mu(\theta),\gamma_\theta)$ the model $\theta$. The tied QMLE $\hat\theta_T$ maximizes the exact Gaussian quasi-log-likelihood $\Lik_T(\theta)$
of \eqref{eq:loglik} over $\Theta$. The classical innovations decomposition of $\Sigma_T(\theta)$ gives
\begin{equation}\label{eq:ell-t}
  \Lik_T(\theta)=\sum_{t=1}^{T}\ell_t(\theta),
  \qquad
  \ell_t(\theta):=-\frac12\Bigl[\log\Omega_t(\theta)
   +\frac{e_t(\theta)^2}{\Omega_t(\theta)}\Bigr],
  \qquad e_t(\theta):=Z_t-M_t(\theta),
\end{equation}
where, for $t\ge2$,
\begin{align}
  M_t(\theta)&:=\mu(\theta)
   +\Sigma_{t,1:t-1}(\theta)\,\Sigma_{t-1}(\theta)^{-1}
    \bigl(\bZ_{t-1}-\mu_{t-1}(\theta)\bigr)
   =\mu(\theta)+\sum_{j=1}^{t-1}\phi_{t-1,j}(\theta)\bigl(Z_{t-j}-\mu(\theta)\bigr),
   \label{eq:Mt}\\
  \Omega_t(\theta)&:=\gamma_\theta(0)
   -\Sigma_{t,1:t-1}(\theta)\,\Sigma_{t-1}(\theta)^{-1}\,\Sigma_{1:t-1,t}(\theta)
   =\gamma_\theta(0)-\sum_{j=1}^{t-1}\phi_{t-1,j}(\theta)\gamma_\theta(j),
   \label{eq:Omegat}
\end{align}
with $\Sigma_{t,1:t-1}(\theta)=(\gamma_\theta(t-1),\dots,\gamma_\theta(1))
=\Sigma_{1:t-1,t}(\theta)^{\top}$, and $M_1(\theta):=\mu(\theta)$,
$\Omega_1(\theta):=\gamma_\theta(0)$. Here
\begin{equation}\label{eq:YW-finite}
  \phi_{n,\cdot}(\theta):=\bigl(\phi_{n,1}(\theta),\dots,\phi_{n,n}(\theta)\bigr)^{\top}
  =\Sigma_n(\theta)^{-1}\gamma_{1:n}(\theta),
  \qquad n\ge1,
\end{equation}
solves the prediction equations of order $n$ \citep[Sect.~5.1]{Brockwell1991}. Hence, $\phi_{n,j}(\theta)$ is
the coefficient on $X_{-j}$ in the best linear predictor of $X_0$ from $X_{-1},\dots,X_{-n}$, for any zero-mean
stationary process $X$ with autocovariance $\gamma_\theta$.
In turn, if the data had the mean $\mu(\theta)$ and the autocovariances $\gamma_\theta$, then $M_t(\theta)$ would be
the linear function of $Z_1,\dots,Z_{t-1}$ that predicts $Z_t$ with the smallest mean squared error, and
$\Omega_t(\theta)$ would be this error. We say for short that they are the best linear predictor and its mean squared
error under the model $\theta$. They need not be the conditional mean and variance of $Z_t$, even at $\theta_0$.
Since the conditioning set grows with $t$, the contributions $\ell_t(\theta)$ are not stationary. In the
proofs, we compare them with the stationary but infeasible \emph{infinite-past contributions}
\begin{equation}\label{eq:ell-inf}
  \ell_t^{\infty}(\theta):=-\frac12\Bigl[\log\Omega^{\infty}(\theta)
   +\frac{U_t^{\infty}(\theta)^2}{\Omega^{\infty}(\theta)}\Bigr],
  \qquad U_t^{\infty}(\theta):=Z_t-M_t^{\infty}(\theta),
\end{equation}
\begin{equation}\label{eq:Minf}
  M_t^{\infty}(\theta):=\mu(\theta)+\sum_{j=1}^{\infty}\phi_j(\theta)
   \bigl(Z_{t-j}-\mu(\theta)\bigr),
  \qquad
  \Omega^{\infty}(\theta):=\gamma_\theta(0)-\sum_{j=1}^{\infty}\phi_j(\theta)\gamma_\theta(j).
\end{equation}
Here, with $X$ as in \eqref{eq:YW-finite}, $\sum_{j\ge1}\phi_j(\theta)X_{-j}$ is the best linear predictor of $X_0$
from its infinite past $X_{-1},X_{-2},\dots$, and its coefficients are absolutely summable under \Cref{ass:A}.
Further, $\Omega^\infty(\theta)$ is the mean squared error of this predictor, that is, the variance of the
prediction error $X_0-\sum_{j\ge1}\phi_j(\theta)X_{-j}$.

\subsection{Assumptions}\label{sec:assumptions}
\begin{assumption}{A}\label{ass:A}
The model $\{(\mu(\theta),\gamma_\theta):\theta\in\Theta\}$ satisfies the following
conditions.
\par\smallskip\noindent
\asstag{A1}{ass:A1}~$\Theta\subset\R^p$ is compact, $\theta_0\in\Theta$, and for every
$h\in\Z$ the maps $\theta\mapsto\mu(\theta)$ and
$\theta\mapsto\gamma_\theta(h)$ are continuous on $\Theta$.
\par\smallskip\noindent
\asstag{A2}{ass:A2}~The autocovariances are summable against $h^2$, uniformly in $\theta$. That is, the envelope
$\bar\gamma(h):=\sup_{\theta\in\Theta}|\gamma_\theta(h)|$ satisfies
$\displaystyle G_2:=\sum_{h\ge0}(1+h^2)\,\bar\gamma(h)<\infty .$
\par\smallskip\noindent
\asstag{A3}{ass:A3}~There is $c>0$ such that
$\lambda_{\min}\bigl(\Sigma_T(\theta)\bigr)\ge c$ for all $T\ge1$ and
$\theta\in\Theta$. Equivalently, $\|\Sigma_T(\theta)^{-1}\|\le c^{-1}$
uniformly in $T$ and $\theta$.
\par\smallskip\noindent
\asstag{A1$'$}{ass:A1p}~For every $h\in\Z$, the maps $\theta\mapsto\mu(\theta)$ and
$\theta\mapsto\gamma_\theta(h)$ are continuously differentiable on
$\operatorname{int}\Theta$, and
\asstag{A2$'$}{ass:A2p}~$G_2':=\sum_{h\ge0}(1+h^2)\,\bar\gamma'(h)<\infty$ and $\bar\mu'<\infty$, where
$\bar\gamma'(h):=\max_{1\le i\le p}\sup_{\theta\in\operatorname{int}\Theta}|\partial_i\gamma_\theta(h)|$ and
$\bar\mu':=\max_{1\le i\le p}\sup_{\theta\in\operatorname{int}\Theta}|\partial_i\mu(\theta)|$.
\asstag{A1$''$}{ass:A1pp}~These maps are twice continuously differentiable on
$\operatorname{int}\Theta$, and
\asstag{A2$''$}{ass:A2pp}~$G_2'':=\sum_{h\ge0}(1+h^2)\,\bar\gamma''(h)<\infty$ and $\bar\mu''<\infty$, where
$\bar\gamma''(h):=\max_{i,l}\sup_{\theta\in\operatorname{int}\Theta}|\partial_i\partial_l\gamma_\theta(h)|$ and
$\bar\mu'':=\max_{i,l}\sup_{\theta\in\operatorname{int}\Theta}|\partial_i\partial_l\mu(\theta)|$.
\end{assumption}
We impose the following assumption on the law of the data.

\begin{assumption}{E}\label{ass:E}
Under $P_{\theta_0}$, $\{Z_t\}_{t\in\Z}$ is strictly stationary and ergodic
with $\E_{\theta_0}Z_0^2<\infty$.
\end{assumption}

Further, we impose the following identification assumption.

\begin{assumption}{I}\label{ass:I}
If $\theta\in\Theta$ satisfies $\mu(\theta)=\mu(\theta_0)$ and $\gamma_\theta(h)=\gamma_{\theta_0}(h)$ for all
$h\in\Z$, then $\theta=\theta_0$.
\end{assumption}

\begin{remark}\label{rem:assumptions}
(i) \Cref{ass:A3} is equivalent to $2\pi f_\theta(\lambda)\ge c$ for all $\lambda$ and $\theta$
(\Cref{app:toolkit}). With \Cref{ass:A2}, it also ensures that the infinite-past predictor in \eqref{eq:Minf}
exists and that $\Omega^\infty(\theta)\ge c$. (ii) We take derivatives in $\theta$ on $\operatorname{int}\Theta$ only.
\Cref{ass:A2p,ass:A2pp} ask of the first two derivatives of $\gamma_\theta$ what \Cref{ass:A2} asks of
$\gamma_\theta$, and they bound the derivatives of $\mu$. \Cref{thm:consistency} needs no derivatives, which enter
only through the score and the Hessian in \Cref{thm:normality} and \Cref{prop:hac}. (iii) Since
\eqref{eq:model} restricts only the first two moments of the data, it does not imply \Cref{ass:E}. (iv) In both examples of \Cref{sec:models}, \Cref{ass:A2,ass:A2p,ass:A2pp} hold, since the autocovariances and
their first two parameter derivatives decay exponentially, uniformly in $\theta$, and $\mu$ is twice continuously
differentiable.
\end{remark}

\section{Limit theory}\label{sec:theory}

\subsection{The limit criterion and consistency}\label{sec:consistency}\label{sec:limit}

We start with the criterion to which $T^{-1}\Lik_T$ converges. It is the expected infinite-past contribution
\begin{equation}\label{eq:Ldef}
  L(\theta):=\E_{\theta_0}\bigl[\ell_0^{\infty}(\theta)\bigr],\qquad\theta\in\Theta .
\end{equation}
Under \eqref{eq:model} and Assumptions A1--A3 and E, $L(\theta)$ is finite for every
$\theta\in\Theta$, and it holds that
\begin{equation}\label{eq:L-explicit}
  -2L(\theta)
  =\frac{1}{2\pi}\int_{-\pi}^{\pi}\Bigl[\log\bigl(2\pi f_\theta(\lambda)\bigr)
    +\frac{f_{\theta_0}(\lambda)}{f_\theta(\lambda)}\Bigr]d\lambda
   +\frac{\bigl(\mu(\theta)-\mu(\theta_0)\bigr)^2}{2\pi f_\theta(0)}
\end{equation}
as we show in \Cref{lem:limit} of the supplement. Under the same assumptions, the map $\theta\mapsto L(\theta)$ is
continuous on $\Theta$, and
$L(\theta)\le L(\theta_0)$, with equality if and only if
$f_\theta=f_{\theta_0}$ Lebesgue-a.e.\ and $\mu(\theta)=\mu(\theta_0)$.
The first term of \eqref{eq:L-explicit} is the Kullback--Leibler functional of Whittle estimation, and it is
smallest exactly on the fiber $\Theta_\gamma(\theta_0)$ of \Cref{def:essential} \citep[compare][Lemma~2]{Hannan1973}.
The second term penalizes a
wrong mean, scaled by the long-run variance $2\pi f_\theta(0)$ of the model. This is what removes the remaining
ambiguity on the fiber when the mean is essential. Under \Cref{ass:I}, $\theta_0$ is therefore the unique
maximizer of $L$ on $\Theta$, and since $\Theta$ is compact, we have for every $\epsilon>0$ that
\begin{equation}\label{eq:ident-unique}
  \sup_{\theta\in\Theta:\ \|\theta-\theta_0\|\ge\epsilon}L(\theta)<L(\theta_0).
\end{equation}

To compare $\ell_t$ with $\ell_t^\infty$, and their first two derivatives, we need to control two sums of
prediction coefficients. These are the deviations $\sum_{j<t}|\phi_{t-1,j}(\theta)-\phi_j(\theta)|$ and
the tails $\sum_{j\ge t}|\phi_j(\theta)|$, which multiply the pre-sample values that the exact likelihood never
sees. For a fixed process with a positive continuous spectral density and absolutely
summable autocovariances, the classical Baxter inequality \citep[Thm.~2.2 with his $\lambda=0$]{Baxter1962}
bounds the error of the finite-past approximation by the tail of the infinite-past coefficients, with a constant
$C(\theta)$ and a threshold $n_0(\theta)$ that depend on the process,
\begin{equation}\label{eq:baxter-classical}
 \sum_{j=1}^{n}|\phi_{n,j}(\theta)-\phi_j(\theta)|
 \le C(\theta)\sum_{j>n}|\phi_j(\theta)|,\qquad n\ge n_0(\theta).
\end{equation}
This is not enough for us. We bound random sums such as
$\sum_{j<t}\{\phi_{t-1,j}(\theta)-\phi_j(\theta)\}Z_{t-j}$ uniformly in $\theta$, and we do so with the supremum
inside the sum, through $\sum_{j<t}\sup_\theta|\phi_{t-1,j}(\theta)-\phi_j(\theta)|$. Unfortunately, a pointwise
Baxter inequality, even with constants free of $\theta$, controls only
$\sup_\theta\sum_j|\phi_{t-1,j}(\theta)-\phi_j(\theta)|$, which can be much smaller.

\begin{lemma}\label{lem:baxter-main}
Suppose that \Cref{ass:A1,ass:A2,ass:A3} hold, and let $s\in[0,1)$. Then there is a
constant $C_s<\infty$, independent of $\theta$, such that, for all $n\ge1$,
\begin{align}
  \sum_{j=1}^{n}\sup_{\theta \in \Theta}\bigl|\phi_{n,j}(\theta)-\phi_j(\theta)\bigr|
  &\le C_s\,n^{-s} ,\label{eq:baxter-uniform}\\
  \sum_{j=1}^{n}\max_{i}\sup_{\theta \in \operatorname{int}\Theta}\bigl|\partial_{i}\phi_{n,j}(\theta)-\partial_{i}\phi_j(\theta)\bigr|
  &\le C_s\,n^{-s} ,\label{eq:baxter-uniform-grad}\\
  \sum_{j=1}^{n}\max_{i,l}\sup_{\theta \in \operatorname{int}\Theta}\bigl|\partial_{i}\partial_{l}\phi_{n,j}(\theta)-\partial_{i}\partial_{l}\phi_j(\theta)\bigr|
  &\le C_s\,n^{-s} ,\label{eq:baxter-uniform-hess}
\end{align}
where \eqref{eq:baxter-uniform-grad} holds if, in addition, A1$'$ and A2$'$ hold, and
\eqref{eq:baxter-uniform-hess} if A2$'$, A1$''$ and A2$''$ do.
\end{lemma}

With $n=t-1$, the lemma controls the deviations above. The tails are controlled as well. Indeed, we show in
\Cref{cor:rho} that $\sum_{j\ge t}\sup_\theta|\phi_j(\theta)|$ and its derivative versions are $O(t^{-s})$ for
every $s<1$. These rates are what the proofs need. For consistency, the bounds must vanish on average over
$t$, which they do for every $s>0$. For the score, the sums over $t\le T$ of the level and first-derivative bounds
must be $o(\sqrt T)$, and with $s>1/2$ they are $O(T^{1-s})$. Our proof of \Cref{lem:baxter-main} in
\Cref{sec:uniform-baxter} builds on the representation of the predictor coefficients in \citet{InoueKasahara2006},
and the constant $C_s$ depends on the model only through its envelopes.

With the limit criterion and the uniform Baxter inequality in place, we can state the consistency of the QMLE. We prove the following result in \Cref{app:proof-consistency}, using
\citet[Thm.~3.4]{White1996}. 

\begin{theorem}\label{thm:consistency}
Suppose that \Cref{ass:A1,ass:A2,ass:A3,ass:E,ass:I} hold. Then, for every $T$, a
measurable maximizer $\hat\theta_T$ of $\Lik_T$ over $\Theta$ exists, and every such maximizer satisfies
$\hat\theta_T\to\theta_0$ in $P_{\theta_0}$-probability as $T\to\infty$.
\end{theorem}

\subsection{Asymptotic normality}\label{sec:clt}

Unless indicated otherwise, derivatives are evaluated at $\theta_0$, and we write
\begin{equation}\label{eq:score-objects}
\begin{gathered}
  Y_t:=Z_t-\mu(\theta_0),\qquad
  U_t:=U_t^\infty(\theta_0)=Y_t-\sum_{j\ge1}\phi_j(\theta_0)Y_{t-j},\qquad
  V_t:=\sum_{j\ge1}\nabla_\theta\phi_j(\theta_0)\,Y_{t-j},\\
  \kappa:=1-\sum_{j\ge1}\phi_j(\theta_0)>0,\qquad
  \Omega:=\Omega^\infty(\theta_0),\qquad
  \nabla\chi_m:=\nabla_\theta\chi_m(\theta_0),
\end{gathered}
\end{equation}
where
$\chi_m(\theta):=(2\pi)^{-1}\int_{-\pi}^{\pi}\log\{2\pi f_\theta(\lambda)\}e^{im\lambda}\,d\lambda$ are the
cepstral coefficients of the model, and so $\Omega^\infty(\theta)=\exp\chi_0(\theta)$ by Kolmogorov's
formula \citep[Thm.~3]{Bingham2012}. The representations below build on the classical prediction theory that is
surveyed there and presented in \citet{Pourahmadi2001}. The score of $\ell_t^\infty$ at $\theta_0$ is
\begin{equation}\label{eq:s-def}
  s_t:=\nabla_\theta\ell_t^\infty(\theta_0)
  =\frac{U_t}{\Omega}\bigl(\kappa\nabla\mu+V_t\bigr)+\frac{\nabla\chi_0}{2\Omega}\bigl(U_t^2-\Omega\bigr).
\end{equation}
Under \eqref{eq:model} and \Cref{ass:E}, $U_t$ is the linear innovation of the data. The predictor $\sum_{j\ge1}\phi_j(\theta_0)Y_{t-j}$
is the projection of $Y_t$ onto the closed linear span of its past, and so $U_t$ is uncorrelated with the past of the
data. It is a martingale difference only if the conditional mean of $Z_t$ is linear in the past, which fails in
both of our examples. By \Cref{lem:identities}, $V_t=\sum_{m\ge1}\nabla\chi_mU_{t-m}$, and so
\[
  s_t=\frac{1}{\Omega}\Bigl\{\kappa\nabla\mu\,U_t+\sum_{m\ge1}\nabla\chi_m\,U_tU_{t-m}
   +\frac{\nabla\chi_0}{2}\bigl(U_t^2-\Omega\bigr)\Bigr\} .
\]
We define the \emph{Gaussian information} as
\begin{equation}\label{eq:Adef}
\begin{aligned}
  \mathcal A
  &:=\frac12\nabla\chi_0\nabla\chi_0^{\top}+\sum_{m\ge1}\nabla\chi_m\nabla\chi_m^{\top}
   +\frac{\nabla\mu(\theta_0)\nabla\mu(\theta_0)^{\top}}{2\pi f_{\theta_0}(0)}\\
  &\phantom{:}=\frac{1}{4\pi}\int_{-\pi}^{\pi}\nabla_\theta\log f_{\theta_0}(\lambda)\,\nabla_\theta\log f_{\theta_0}(\lambda)^{\top}d\lambda
   +\frac{\nabla\mu(\theta_0)\nabla\mu(\theta_0)^{\top}}{2\pi f_{\theta_0}(0)},
\end{aligned}
\end{equation}
where the two expressions agree by Parseval's identity. We note that $\mathcal A$ is the negative Hessian of
$L$ at $\theta_0$. We call it Gaussian since, for Gaussian data, the asymptotic variance of the estimator is
$\mathcal A^{-1}$. We call the integral the covariance part $\mathcal A^{\mathrm{cov}}$ of $\mathcal A$ and
the last term its mean part, since they measure the information that the autocovariances and the mean carry about
$\theta$. Since $2\pi f_{\theta_0}(0)=\Omega/\kappa^2$, the autoregressive form of the spectral density at frequency zero, the mean
part is the variance of the term $\kappa\nabla\mu\,U_t/\Omega$ of $s_t$. The long-run variance of the
score is
\begin{equation}\label{eq:Bdef}
  \mathcal B:=\sum_{k\in\Z}\Cov_{\theta_0}\bigl(s_0,s_k\bigr),
\end{equation}
which converges absolutely under the assumptions of \Cref{thm:normality} and is the limit of the variance of
$T^{-1/2}\sum_{t\le T}s_t$. For asymptotic normality,
we impose two further conditions. The first is on the dependence and the moments of the data, and the second is on
the model at $\theta_0$.
\begin{assumption}{M}\label{ass:M}
Under $P_{\theta_0}$, $\{Z_t\}_{t\in\Z}$ is strong mixing with coefficients
$\alpha_Z(h)$, and for some $\delta>0$
\[
  \E_{\theta_0}|Z_0|^{4+\delta}<\infty
  \qquad\text{and}\qquad
  \sum_{h\ge0}(1+h)^2\,\alpha_Z(h)^{\delta/(4+\delta)}<\infty .
\]
\end{assumption}
Here
$\alpha_Z(h):=\sup\{|P_{\theta_0}(A\cap B)-P_{\theta_0}(A)P_{\theta_0}(B)|:A\in\sigma(Z_s,s\le0),\ B\in\sigma(Z_s,s\ge h)\}$
are the strong mixing coefficients \citep[Chap.~14]{Davidson1994}.
\Cref{ass:M} gives a central limit theorem for the score, and it makes the sums of third- and fourth-order cumulants
in $\mathcal B$ converge. It imposes two things on the data. First, $Z_t$ has more than four moments. Second, the
dependence between the past and the future dies out at a polynomial rate, and the fewer moments there are, the
faster it must do so. With $\alpha_Z(h)=O(h^{-a})$, the condition holds if $a>3(4+\delta)/\delta$. When $Z_t$
has moments of every order, $\delta$ can be taken as large as needed, and then any $a>3$ suffices. The assumption restricts only how fast the dependence dies out, not its form. In
particular, $Z_t$ need not be a linear process, unlike in \citet{Hannan1973} and \citet{Brockwell1991}. Like \Cref{ass:A2}, it rules
out long memory.
\begin{assumption}{N}\label{ass:N}
$\theta_0\in\operatorname{int}\Theta$ and $\mathcal A$ is nonsingular.
\end{assumption}

\Cref{ass:N} is the usual condition for asymptotic normality and the first-order local counterpart of
\Cref{ass:I}. Since $\mathcal A$ is the negative Hessian of $L$ at $\theta_0$, it asks that $L$ curves down at
$\theta_0$ in every direction. In a direction in which $L$ is flat, the data say little about $\theta$ near
$\theta_0$, and the estimator in general converges more slowly than at the rate $T^{-1/2}$. Besides an interior
$\theta_0$, the assumption therefore asks that no direction leaves both the mean and the autocovariances unchanged
to first order. Indeed, by \eqref{eq:Adef}, $x^{\top}\mathcal A x=0$ exactly when $x^{\top}\nabla\mu(\theta_0)=0$
and $x^{\top}\nabla_\theta\log f_{\theta_0}(\lambda)=0$ for all $\lambda$. The mean is a single number, so it can
supply at most one direction, and the autocovariances must identify all the others. In the rainfall model, they
miss exactly one direction, along the fiber, and the mean supplies it. Next, we
group the terms of \eqref{eq:s-def} by their degree in the data and split the score as $s_t=L_t+Q_t$, with the
\emph{linear} and the \emph{quadratic} parts
\begin{equation}\label{eq:LQ}
  L_t:=\frac{\kappa}{\Omega}\nabla\mu\,U_t,
  \qquad
  Q_t:=\frac{1}{\Omega}U_tV_t+\frac{\nabla\chi_0}{2\Omega}\bigl(U_t^2-\Omega\bigr),
\end{equation}
and we denote joint cumulants by $\operatorname{cum}(\cdot)$, applied entrywise to vector arguments.

\begin{theorem}\label{thm:normality}\label{prop:blocks}
Suppose that \Cref{ass:A1,ass:A1pp,ass:A2,ass:A2p,ass:A2pp,ass:A3,ass:E,ass:I,ass:M,ass:N}
hold. Then
\[
  \sqrt T\bigl(\hat\theta_T-\theta_0\bigr)
  =\mathcal A^{-1}\frac{1}{\sqrt T}\sum_{t=1}^{T}s_t+o_{P_{\theta_0}}(1)
  \xrightarrow{\ d\ }N\bigl(0,\ \mathcal A^{-1}\mathcal B\mathcal A^{-1}\bigr),
\]
where $\mathcal B$ may be singular. Further, all series below converge
absolutely, and
\begin{equation}\label{eq:three-blocks}
  \mathcal B=\mathcal A+\mathcal B^{(3)}+\mathcal B^{(4)},
\end{equation}
where
\begin{align}
  \mathcal B^{(3)}&:=\frac{\kappa}{\Omega^2}\sum_{k\in\Z}\bigl(\nabla\mu\,c_k^{\top}+c_k\nabla\mu^{\top}\bigr),
  \qquad
  c_k:=\operatorname{cum}(U_0,U_k,V_k)+\tfrac12\operatorname{cum}(U_0,U_k,U_k)\nabla\chi_0 ,
  \label{eq:B3}\\
  \mathcal B^{(4)}&:=\frac{1}{\Omega^2}\sum_{k\in\Z}\Bigl[\operatorname{cum}(U_0,V_0,U_k,V_k^{\top})
   +\tfrac12\operatorname{cum}(U_0,V_0,U_k,U_k)\nabla\chi_0^{\top}\notag\\
  &\qquad\qquad\quad+\tfrac12\nabla\chi_0\operatorname{cum}(U_0,U_0,U_k,V_k^{\top})
   +\tfrac14\operatorname{cum}(U_0,U_0,U_k,U_k)\nabla\chi_0\nabla\chi_0^{\top}\Bigr].
  \label{eq:B4}
\end{align}
If $\{Z_t\}$ is Gaussian, then $\mathcal B=\mathcal A$.
\end{theorem}

The limiting covariance in \Cref{thm:normality} has the sandwich form of \citet{White1982}. Here, the criterion is
the exact Gaussian quasi-likelihood, the mean is tied to the parameters of the autocovariances, and $\mathcal B$ is a
long-run variance.
Gaussian standard errors use $\mathcal A^{-1}$ alone and thereby leave out two blocks.
Both blocks are built from the cumulants of order three and four of the data, and they vanish for Gaussian data. To
see why, recall the split of the score into its linear part $L_t$ and its quadratic part $Q_t$ in \eqref{eq:LQ}.
The variance of the linear part involves second moments only. The covariance
between the two parts involves third moments, and the variance of the quadratic part involves fourth moments. For
Gaussian data, third moments about the mean are zero, and fourth moments are sums of products of covariances. The
score then has variance $\mathcal A$, as for any correctly specified likelihood. The third-order block is what the
third cumulants add to the covariance between the two parts.
It vanishes when the third-order cumulants of $\{Y_t\}$ vanish or when $\nabla\mu(\theta_0)=0$. The latter holds
when the mean does not depend on the parameter near $\theta_0$, as when the mean is known or zero, the setting of the
classical theory \citep{FrancqZakoian1998}. The score then has no linear part, and the estimator uses the
autocovariances alone.

With a tied mean, the third-order block adds
$2\kappa\Omega^{-2}(a^{\top}\mathcal A^{-1}\nabla\mu)(a^{\top}\mathcal A^{-1}\sum_kc_k)$ to the asymptotic
variance of $\sqrt T\,a^{\top}\hat\theta_T$, and the sign of this term can depend on $a$. To see what this means, suppose that
the joint third cumulants are nonnegative, as in trawl and cluster models. A large sample mean then comes with
large sample autocovariances, and this tends to deflate the variance of a ratio of a mean-identified and a
covariance-identified quantity, such as the split of rainfall into frequency and intensity in \Cref{ex:rain}. The fourth-order block
adds fourth cumulants to the variance of the quadratic part. When the joint fourth cumulants are positive, as in
intermittent or heavy-tailed data, this tends to inflate the variance of a parameter that only the autocovariances
identify, such as the duration of a rain cell. Gaussian standard errors can err in both directions, too
large for a mean-identified ratio and too small for a parameter that the autocovariances alone determine. These
signs are not guaranteed, since the blocks weight the cumulants with prediction coefficients of both signs, but
both errors occur in the rainfall model with storms (\Cref{sec:simulations}).

We prove \Cref{thm:normality} in \Cref{app:proof-normality}, following the mean value argument of
\citet[Thm.~6.4]{White1996}.

For linear models whose shocks are martingale differences with constant conditional moments, the blocks
$\mathcal B^{(3)}$ and $\mathcal B^{(4)}$ reduce to the structure of \citet[Thm.~3(ii)]{QuTkachenko2012}, as we show in
\Cref{rem:linear-mds}.

\begin{remark}\label{rem:verification}
For the rainfall model of \Cref{ex:rain}, we prove our assumptions in \Cref{prop:rain-verification}. For the version
with storms, we verify \Cref{ass:A,ass:E,ass:M} and, under one further condition, \Cref{ass:I} in \Cref{rem:nsrp}, and we check
\Cref{ass:N} numerically at our fits. For the time-changed trawl of \Cref{ex:tc-trawl},
\citet{BennedsenChristensenNorlyk2026} verify our assumptions apart from \Cref{ass:N}.
\end{remark}

\section{Inference}\label{sec:inference}\label{sec:variance}

To make inference feasible, we need to estimate the sandwich $\mathcal A^{-1}\mathcal B\mathcal A^{-1}$ of
\Cref{thm:normality}. There are two natural estimators of $\mathcal A$. The first is the sample Hessian
$-T^{-1}\nabla^2\Lik_T(\hat\theta_T)$, which is consistent by \Cref{lem:hessian-ULLN,lem:info}. The second is the
Gaussian information \eqref{eq:Adef} with $\hat\theta_T$ in place of $\theta_0$. It is consistent since
$\hat\theta_T$ is consistent and \eqref{eq:Adef} is continuous in $\theta_0\in\operatorname{int}\Theta$ by
dominated convergence and \Cref{lem:logspec,lem:cep-poly}. It requires only first derivatives of $\mu$ and
$\log f_\theta$, like the first-derivative form of the expected Hessian in \citet{Bollerslev1992}. We write
$\hat{\mathcal A}_T$ for either of them. For $\mathcal B$, we use the HAC estimator of
\citet{NeweyWest1987} and \citet{Andrews1991} on the feasible scores $\hat s_t:=\nabla_\theta\ell_t(\hat\theta_T)$,
set to zero when $\hat\theta_T\notin\operatorname{int}\Theta$,
\begin{equation}\label{eq:hac}
  \hat{\mathcal B}_T:=\sum_{|k|<T}\mathsf k\Bigl(\frac{k}{b_T}\Bigr)\hat\Gamma_T(k),
  \qquad
  \hat\Gamma_T(k):=\frac1T\sum_{t=|k|+1}^{T}\hat s_t\hat s_{t-|k|}^{\top}\ (k\ge0),\quad\hat\Gamma_T(-k):=\hat\Gamma_T(k)^{\top},
\end{equation}
with a kernel $\mathsf k$ and a bandwidth $b_T$. The outer-product
estimator is the case $\mathsf k(x)=\mathbf 1\{x=0\}$.

\begin{proposition}\label{prop:hac}
Suppose that the assumptions of \Cref{thm:normality} hold, that $\mathsf k$ is the Bartlett kernel
$\mathsf k(x)=(1-|x|)_+$, and that $b_T\to\infty$ with $b_T=o(T^{1/2})$. Then, $\hat{\mathcal B}_T\to_p\mathcal B$.
\end{proposition}

We prove \Cref{prop:hac} in \Cref{app:proof-hac}. Unless stated otherwise, our simulations and application use
$b_T=\lfloor T^{0.45}\rfloor$, which \Cref{prop:hac} covers.

In our examples, $\mathcal B$ needs a HAC estimator. If the conditional mean is linear and the conditional
variance constant, the infinite-past contributions use the correct conditional mean and variance. The tied QMLE is
then the QMLE of \citet{Bollerslev1992} for these two conditional moments. The score is a martingale difference,
and so $\mathcal B=\E_{\theta_0}s_0s_0^{\top}$, which gives their sandwich. The outer product of the scores estimates it consistently, by the proof
of \Cref{prop:hac} at lag zero. In our examples, however, the conditional mean is nonlinear and the conditional
variance moves with the past. The quadratic part of the score is then in general autocorrelated, and the outer
product is inconsistent.

\section{Monte Carlo evidence}\label{sec:simulations}\label{sec:simdesign}\label{sec:sim-tcivt}
We check our results in finite samples with the version of the rainfall model of \Cref{ex:rain} in which cells
come in storms.

We simulate the model at our estimates for July in Copenhagen (\Cref{tab:app-rain}), with 24 independent Julys of
744 hours per replication, as in the data. We also simulate 12 and 48 Julys, and 24 Julys at our fit to \O dum, a second station in Jutland
(\Cref{sec:app-bavaria-supp}). We fit each replication by summing the criteria of its Julys and compare two standard
errors of the log estimates with their Monte Carlo standard deviation. The Gaussian one comes from
$\hat{\mathcal A}_T^{-1}$, and the HAC one from $\hat{\mathcal A}_T^{-1}\hat{\mathcal B}_T\hat{\mathcal A}_T^{-1}$,
with the Bartlett kernel applied within each July and $b_T=\lfloor744^{0.45}\rfloor=19$.

\begin{table}[!htbp]
\centering
\caption{Monte Carlo evidence for the rainfall model with storms.}
\label{tab:sim-rain}
\begin{threeparttable}
\small
\begin{tabular}{lccccc}
\toprule
 & storms $\lambda$ & cells $\nu$ & spread $1/\beta$ & duration $1/\eta$ & intensity $\mu_X$\\
\midrule
\multicolumn{6}{l}{\emph{A. Standard error over MC standard deviation, Copenhagen, 24 Julys}}\\
Gaussian & 1.37 & 0.36 & 0.48 & 0.23 & 0.97\\
HAC & 0.99 & 0.90 & 0.88 & 0.79 & 0.96\\
\midrule
\multicolumn{6}{l}{\emph{B. Coverage (\%) of Gaussian and HAC intervals}}\\
Copenhagen, 12 Julys & 100/96 & 60/95 & 69/90 & 46/93 & 94/94\\
Copenhagen, 24 Julys & 99/96 & 55/96 & 65/92 & 43/95 & 94/95\\
Copenhagen, 48 Julys & 99/96 & 52/96 & 65/94 & 40/95 & 96/96\\
\O dum, 24 Julys & 100/96 & 64/96 & 76/95 & 51/96 & 80/95\\
\bottomrule
\end{tabular}
\begin{tablenotes}[flushleft]
\footnotesize
\item \textit{Notes:} The table reports simulations of the rainfall model with storms of \Cref{ex:rain} at our July
fits, with 1{,}000 replications per design, for the logarithm of each parameter. Panel A gives the median standard error
over the Monte Carlo (MC) standard deviation with 24 Julys at Copenhagen, leaving out the 3 replications whose
fit drifts toward cells of vanishing duration. Panel B gives the coverage (\%) of nominal 95\% intervals with
Gaussian and with HAC standard errors, in this order. Each simulated July starts in the stationary state of the
model. The Monte Carlo standard error of a coverage near 95\% is about 0.7 percentage points.
\end{tablenotes}
\end{threeparttable}
\end{table}

The estimates are close to the true values. Leaving out the 3 fits that drift toward cells of vanishing duration, the largest absolute mean bias of a log
estimate is 0.04, for the duration of a cell, or 0.18 Monte Carlo standard deviations. For the three parameters that
only the autocovariances identify, the number of cells per storm, the spread of their starts and the duration of a
cell, Gaussian standard errors are 0.23 to 0.48 times the Monte Carlo standard deviation, and Gaussian intervals
cover only 43--65\%. For the rate of storms, they are 1.37 times the Monte Carlo standard deviation. Both errors that we described after
\Cref{thm:normality} thus appear in one model, and more data do not remove them. With 48 Julys, Gaussian intervals for
the three parameters still cover only 40--65\%. HAC intervals cover 90--96\% for every parameter in every design.

\section{Application to hourly rainfall in Copenhagen}\label{sec:application}\label{sec:app-bavaria}
We fit the rainfall model to the hourly precipitation at Copenhagen Airport, an open record of the Danish
Meteorological Institute that starts in 2003. Models of this kind are fitted to each calendar month separately, so
that the model is stationary within a month, and the same month in different years serves as independent
replicates. We focus on July, when short and intense showers dominate and matter most for drainage. Our sample
consists of the 24 Julys from 2003 to 2026. On average, a July brings 62 mm of rain, and 91\% of its hours are dry.

\begin{figure}[!t]
\centering
\caption{Autocorrelations of hourly July rain at Copenhagen Airport.}
\label{fig:acf-rain}
\includegraphics[width=0.7\textwidth]{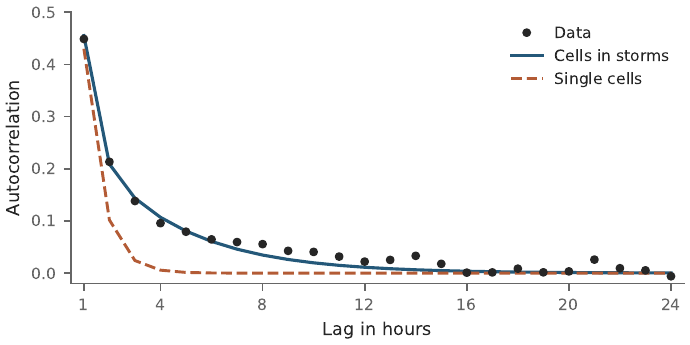}
\begin{scriptsize}
\parbox{\textwidth}{\emph{Note.} The dots show the sample autocorrelations of the 24 Julys from 2003 to 2026. The
dashed line shows the model of \Cref{ex:rain}, in which cells arrive independently, and the solid line shows the
version in which cells come in storms, each at its tied QMLE.}
\end{scriptsize}
\end{figure}

We fit both versions of \Cref{ex:rain} by the tied QMLE, and \Cref{fig:acf-rain} compares their autocorrelations
with those of the data. The version with single cells matches the variance and the first autocorrelation, but its
autocorrelations decay too fast. At lag 3, it gives 0.02 against 0.14 in the data. With storms, the fitted
autocorrelations follow those of the data at all lags, and at lag 3 they give 0.14. We therefore use the version with
storms.

The 24 Julys are independent, and so the Gaussian quasi-likelihood of all of them is the sum of the criteria of the
single Julys. A single criterion for the Julys placed end to end would instead treat the last hour of one July and
the first hour of the next as neighbors. The HAC estimator applies the Bartlett kernel within each July with
$b_T=19$. Our results carry over as the length of each July grows, since the
criterion, its score and the HAC estimator are sums over independent Julys. The fitted mean is 0.084 mm per hour, against a
sample mean of 0.083. The share of dry hours, which the estimator does not use, is 93\% in the
fitted model and 91\% in the data, so the model puts the rain into somewhat too few hours.

\begin{table}[!htb]
\centering
\caption{Rainfall model with storms, July rain at Copenhagen Airport.}
\label{tab:app-rain}
\begin{threeparttable}
\small
\begin{tabular}{lccc}
\toprule
Parameter & Estimate & Gaussian 95\% interval & HAC 95\% interval\\
\midrule
Storms per month & 8.1 & [5.6, 11.9] & [5.0, 13.4]\\
Cells per storm & 7.6 & [6.2, 9.4] & [3.3, 17.7]\\
Spread of cell starts (h) & 3.6 & [2.6, 4.8] & [1.2, 10.2]\\
Cell duration (min) & 27 & [24, 30] & [16, 44]\\
Intensity (mm/h) & 2.27 & [1.90, 2.71] & [1.88, 2.74]\\
\bottomrule
\end{tabular}
\begin{tablenotes}[flushleft]
\footnotesize
\item \textit{Notes:} The table reports the tied QMLE of the rainfall model with storms of \Cref{ex:rain}, fitted
jointly to the 24 Julys from 2003 to 2026. The 95\% intervals come from the delta method on the log scale. Gaussian
intervals use $\hat{\mathcal A}_T^{-1}$, and HAC intervals use the sandwich with the Bartlett kernel, $b_T=19$, applied
within each July.
\end{tablenotes}
\end{threeparttable}
\end{table}

\Cref{tab:app-rain} shows the estimates. A typical July has eight storms, each with about eight cells whose starts
spread over three to four hours. A cell lasts about half an hour and rains 2.3 mm per hour. The number of cells per
storm, the
spread of their starts and the duration of a cell are identified by the autocovariances alone. For these three
parameters, HAC standard errors are 3.5 to 4 times the Gaussian ones. For the rate of storms and the intensity,
which the mean separates, the two are within a factor of 1.3. By the simulations of \Cref{sec:simulations} at this
fit, HAC intervals have close to nominal coverage, whereas Gaussian intervals for the three parameters that only the
autocovariances identify cover
only 43--65\%. Gaussian standard errors would thus suggest that the data pin down the duration of a cell to within
24 to 30 minutes. The HAC interval, from 16 to 44 minutes, is more than four times as wide. The same pattern holds for these three parameters in every
calendar month and at a second station, \O dum in Jutland, where their ratios are 2.1 to 2.6
(\Cref{sec:app-bavaria-supp}).

The difference matters when we ask whether rainfall has changed. We fit the model separately to the Julys of 2003
to 2014 and of 2015 to 2026. July rain fell from 68 to 56 mm on average, and the fitted number of cells per storm
fell from 10.9 to 4.8. The $t$ statistic divides the difference of the two log estimates by the square root of the
sum of their squared standard errors. Since we treat the Julys as independent, so are the two estimates, and by
\Cref{thm:normality} and \Cref{prop:hac} the statistic with HAC standard errors is approximately standard normal when the parameter has not changed. Panel B of
\Cref{tab:sim-rain} shows that HAC intervals keep close to nominal coverage with 12 Julys. With Gaussian standard errors, this fall has a $t$ statistic of $-3.4$ on the log scale, and
we would conclude that the structure of storms has changed. With HAC standard errors, the $t$ statistic is
$-0.95$. No parameter changes significantly, and the largest $t$ statistic in absolute value is 1.6, for the rate
of storms. Twelve Julys per period are thus too few to tell how the storms have changed, and Gaussian standard
errors would hide this. These are the standard errors that software for Gaussian likelihoods reports by default.

\section{Conclusion}\label{sec:discussion}
In this paper, we extend the theory of the Gaussian QMLE in two directions. First, it is consistent and
asymptotically normal for strongly mixing processes without a linear or ARMA structure, and its HAC standard errors,
like the estimator itself, need only the two moments of the model. Second, the mean may share parameters with the
autocovariances. It can then identify parameters that the autocovariances leave undetermined, which Gaussian criteria of the
demeaned data cannot. The shared mean also adds a third-order block to the asymptotic variance. In our
application to rainfall, Gaussian standard errors, which leave out this block and the fourth-order one, are several
times too small for the parameters that only the autocovariances identify. Tests based on them reject a true
value far too often, and they would make the fall in the number of cells per storm look significant.

We see two natural extensions. The first is to vector observations. The mean part of the Gaussian information then
has the rank of $\nabla\mu(\theta_0)$, which can exceed one, so that the mean can identify that many directions that
the autocovariances miss \citep[Thm.~2]{QuTkachenko2012}. Our proofs would then need a vector version of
\Cref{lem:baxter-main}. The second is efficiency. The Gaussian quasi-likelihood weights the linear and the quadratic
part of the score as if the data were Gaussian, and for non-Gaussian data other weights can reduce the asymptotic
variance, as in \citet{Crowder1987} and \citet{WangWooldridgeXu2025}.

\setcounter{section}{0}
\renewcommand{\thesection}{\Alph{section}}
\renewcommand{\theHsection}{appendix.\Alph{section}}
\section{Proofs of the main results}\label[appendix]{app:proofs}

In this appendix, we prove \Cref{thm:consistency,thm:normality} and \Cref{prop:hac}. Our proofs are based on lemmas
that we state and prove in the supplement. Their numbers have the prefix S, and we recall their notation where we
need it. We give the proof of \Cref{lem:baxter-main} in \Cref{sec:uniform-baxter}.

\subsection{\texorpdfstring{Proof of \Cref{thm:consistency}}{Proof of Theorem 1}}\label[subappendix]{app:proof-consistency}

\begin{proof}[Proof of \Cref{thm:consistency}]
\leavevmode
By \Cref{lem:smooth}, $\ell_t(\theta)$ is measurable in $\bZ_t$ and continuous in $\theta$ on the compact set
$\Theta$, and a measurable maximizer $\hat\theta_T$ of $\Lik_T$ over $\Theta$ exists for every $T$ \citep[Thm.~2.12]{White1996}. By \Cref{lem:ULLN}, we have that
\[
  \sup_{\theta\in\Theta}\Bigl|\frac1T\Lik_T(\theta)-L(\theta)\Bigr|\longrightarrow0
  \qquad\text{in $P_{\theta_0}$-probability.}
\]
Since the contributions $\ell_t(\theta)$ are not stationary, we prove this in the supplement by comparing them with
the infinite-past contributions $\ell_t^\infty(\theta)$ of \eqref{eq:ell-inf}. These obey the uniform ergodic theorem
of \citet{RangaRao1962}, which we state as \Cref{lem:ULLN-erg}, and the bridge bound of \Cref{lem:bridge-level}(i)
controls their distance from $\ell_t(\theta)$ uniformly in $\theta$. This is where we need the uniform Baxter
inequality of \Cref{lem:baxter-main}. Further, $L$ is continuous by \Cref{lem:limit}, and \eqref{eq:ident-unique}
states that its maximizer $\theta_0$ is identifiably unique. Hence, the conditions of
\citet[Thm.~3.4]{White1996} hold with $Q_T=T^{-1}\Lik_T$ and $\bar Q_T=L$ for every $T$, on the completion of
the underlying probability space. By this theorem, every measurable maximizer of $\Lik_T$ over $\Theta$ converges to
$\theta_0$ in $P_{\theta_0}$-probability, as desired.
\end{proof}

\subsection{\texorpdfstring{Proof of \Cref{thm:normality}}{Proof of Theorem 2}}\label[subappendix]{app:proof-normality}\label[subappendix]{sec:white-64}\label[subappendix]{sec:blocks-proof}

\begin{proof}[Proof of \Cref{thm:normality}]
\leavevmode
We slightly adapt the proof of Theorem~6.4 of \citet{White1996}. Throughout the proof, we let $E_T:=\{\hat\theta_T\in\Theta_0\}$, where
$\Theta_0\subset\operatorname{int}\Theta$ is the closed ball \eqref{eq:Theta0} around $\theta_0$. Since
$\hat\theta_T$ is consistent by \Cref{thm:consistency} and $\Theta_0$ is a neighborhood of $\theta_0$, we have that
$P_{\theta_0}(E_T)\to1$.

On $E_T$, the maximizer $\hat\theta_T$ is an interior point of $\Theta$. From \Cref{lem:smooth-2}(i), we have that
the contributions $\ell_t$ are twice continuously differentiable on $\operatorname{int}\Theta$, and in particular on
the convex set $\Theta_0$. It follows that $\nabla_\theta\Lik_T(\hat\theta_T)=0$ on $E_T$. Using the integral form
of the mean value theorem, we get that
\[
  0=\frac{1}{\sqrt T}\nabla_\theta\Lik_T(\theta_0)+\hat H_T\,\sqrt T(\hat\theta_T-\theta_0),
  \qquad
  \hat H_T:=\int_0^1\frac1T\nabla^2_\theta\Lik_T\bigl(\theta_0+u(\hat\theta_T-\theta_0)\bigr)\,du .
\]
Off $E_T$, we set $\hat H_T:=-\mathcal A$. Since $P_{\theta_0}(E_T)\to1$, this choice does not affect the limits
below.

We first show that $\hat H_T$ tends to $-\mathcal A$ in probability. We write
$A(\theta):=\E_{\theta_0}\nabla^2_\theta\ell_0^\infty(\theta)$ for the expected Hessian of the infinite-past
contribution at $\theta\in\operatorname{int}\Theta$. On $E_T$, we have that
\[
  \Bigl\|\hat H_T-\int_0^1A\bigl(\theta_0+u(\hat\theta_T-\theta_0)\bigr)\,du\Bigr\|
  \le\sup_{\theta\in\Theta_0}\Bigl\|\frac1T\nabla^2_\theta\Lik_T(\theta)-A(\theta)\Bigr\|\xrightarrow{\ P_{\theta_0}\ }0 ,
\]
where we used that the segment from $\theta_0$ to $\hat\theta_T$ lies in $\Theta_0$ for the inequality and the
uniform law for the Hessian in \Cref{lem:hessian-ULLN} for the convergence. In the proof of this uniform law, we use
the bound on second derivatives in the uniform Baxter inequality of \Cref{lem:baxter-main}. Since $A$ is continuous on
$\Theta_0$ by \Cref{lem:hessian-ULLN} and $\hat\theta_T$ is consistent, the integral on the left-hand side tends to
$A(\theta_0)$ in probability. Following \Cref{lem:info}, this limit equals $-\mathcal A$, and we conclude that
\[
  \hat H_T\to_p-\mathcal A
  \qquad\text{and}\qquad
  \hat H_T^{-1}\to_p-\mathcal A^{-1},
\]
where the second limit holds since $\mathcal A$ is nonsingular by \Cref{ass:N}, so that $\hat H_T$ is invertible
with probability tending to one.

Next, we consider the score. In \Cref{lem:score-clt}, we treat the score $s_t$ of the infinite-past contribution in
\eqref{eq:s-def} as a near-epoch dependent function of the mixing data and prove that
\[
  \frac{1}{\sqrt T}\sum_{t=1}^{T}s_t\xrightarrow{\ d\ }N(0,\mathcal B)
  \qquad\text{and}\qquad
  \frac{1}{\sqrt T}\nabla_\theta\Lik_T(\theta_0)\xrightarrow{\ d\ }N(0,\mathcal B),
\]
where $\mathcal B$ may be singular. In particular, the scaled score $T^{-1/2}\nabla_\theta\Lik_T(\theta_0)$ is
$O_p(1)$. Following \Cref{lem:lrv}(iii), we also have that
\[
  \frac{1}{\sqrt T}\nabla_\theta\Lik_T(\theta_0)-\frac{1}{\sqrt T}\sum_{t=1}^{T}s_t
  =\frac{1}{\sqrt T}\sum_{t=1}^{T}\bigl(\nabla_\theta\ell_t(\theta_0)-s_t\bigr)\to0
  \qquad\text{in }L^2(P_{\theta_0}),
\]
and hence in probability. We now solve the mean value identity for $\sqrt T(\hat\theta_T-\theta_0)$. Using the
limit of $\hat H_T^{-1}$, the approximation above and the fact that the scaled score is $O_p(1)$, we get
\[
  \sqrt T(\hat\theta_T-\theta_0)
  =-\hat H_T^{-1}\frac{1}{\sqrt T}\nabla_\theta\Lik_T(\theta_0)+o_p(1)
  =\mathcal A^{-1}\frac{1}{\sqrt T}\sum_{t=1}^{T}s_t+o_p(1)\xrightarrow{\ d\ }N\bigl(0,\mathcal A^{-1}\mathcal B\mathcal A^{-1}\bigr),
\]
where the first $o_p(1)$ term is zero on $E_T$ whenever $\hat H_T$ is invertible, which happens with probability
tending to one. The convergence in distribution follows from the central limit theorem above. This in turn proves
the first part of the theorem.
\end{proof}

\begin{proof}[Proof of the decomposition \eqref{eq:three-blocks}]
\leavevmode
We first show that all series in \eqref{eq:B3} and \eqref{eq:B4} converge absolutely. We recall from
\eqref{eq:score-objects} that $Y_t=Z_t-\mu(\theta_0)$ and that
\[
  U_t=Y_t-\sum_{j\ge1}\phi_j(\theta_0)Y_{t-j}=-\sum_{j\ge0}\phi_j(\theta_0)Y_{t-j},
  \qquad
  V_t=\sum_{j\ge1}\nabla\phi_j(\theta_0)Y_{t-j},
\]
where $\phi_0=-1$ by the convention of \eqref{eq:psi-phi-def}. For the coefficients, we have that
\begin{align*}
  \sum_{j\ge0}|\phi_j(\theta_0)|&\le1+\sum_{j\ge1}\sup_{\theta\in\Theta}|\phi_j(\theta)|=:1+\Pi,\\
  \sum_{j\ge1}\|\nabla\phi_j(\theta_0)\|&\le\sqrt p\,\sum_{j\ge1}\max_{1\le i\le p}\sup_{\theta\in\operatorname{int}\Theta}|\partial_i\phi_j(\theta)|=:\sqrt p\,\Pi',
\end{align*}
where we used that $\theta_0\in\operatorname{int}\Theta$ for the second bound. Both $\Pi$ and $\Pi'$ are finite by
the bounds on the autoregressive coefficients and their derivatives in \Cref{lem:MAsummable}. Since
$\E_{\theta_0}|Z_0|^{4+\delta}$ is finite by \Cref{ass:M}, both series converge in $L^{4+\delta}$ by Minkowski's
inequality.

Using that cumulants are multilinear and continuous under convergence in $L^{4+\delta}$, we can write every
cumulant of $U$'s and $V$'s below as an absolutely convergent linear combination of cumulants of the $Y$'s. For
example, we have that
\[
  \operatorname{cum}(U_0,U_k,V_k)
  =\sum_{j_1,j_2\ge0}\sum_{j_3\ge1}\phi_{j_1}(\theta_0)\phi_{j_2}(\theta_0)\nabla\phi_{j_3}(\theta_0)\,
   \operatorname{cum}(Y_{-j_1},Y_{k-j_2},Y_{k-j_3}) .
\]
By the summability of cumulants in \Cref{lem:cumulants}, we have that
\[
  C_3:=\sum_{u,v\in\Z}\bigl|\operatorname{cum}(Y_0,Y_u,Y_v)\bigr|<\infty,
  \qquad
  C_4:=\sum_{u,v,w\in\Z}\bigl|\operatorname{cum}(Y_0,Y_u,Y_v,Y_w)\bigr|<\infty .
\]
By stationarity, the cumulant on the right-hand side of the expansion depends on its time indices only through the
lags $k-j_2+j_1$ and $k-j_3+j_1$. For fixed $j_1$, $j_2$ and $j_3$, different $k$ give different pairs of lags,
and so the sum over $k$ of its absolute value is bounded by $C_3$. Using this, we find that
\begin{gather*}
  \sum_{k\in\Z}\bigl\|\operatorname{cum}(U_0,U_k,V_k)\bigr\|
  \le\sum_{j_1,j_2\ge0}\sum_{j_3\ge1}|\phi_{j_1}(\theta_0)|\,|\phi_{j_2}(\theta_0)|\,\|\nabla\phi_{j_3}(\theta_0)\|\,C_3
  \le(1+\Pi)^2\sqrt p\,\Pi'\,C_3 ,\\
  \sum_{k\in\Z}\bigl\|\operatorname{cum}(U_0,V_0,U_k,V_k^{\top})\bigr\|\le(1+\Pi)^2p\,(\Pi')^2\,C_4 .
\end{gather*}
The second bound follows in the same way from the three lags of a fourth-order cumulant. The other four cumulant
series can be bounded in a similar manner. Hence, all series in \eqref{eq:B3} and \eqref{eq:B4} converge
absolutely.

Next, we compute the covariances of $L_0$ and $Q_0$ with $L_k$ and $Q_k$. In \eqref{eq:LQ}, we split the score as
$s_t=L_t+Q_t$, where the linear and the quadratic parts are given by
\[
  L_t=\frac{\kappa}{\Omega}\nabla\mu\,U_t,
  \qquad
  Q_t=\frac{1}{\Omega}U_tV_t+\frac{\nabla\chi_0}{2\Omega}\bigl(U_t^2-\Omega\bigr).
\]
We note that $U_t$ is the linear innovation of the data. It has variance $\Omega$ and is uncorrelated with the
closed linear span of $\{Y_s:s\le t-1\}$. This span contains $U_s$ for $s<t$ and $V_s$ for $s\le t$. Consequently,
we have that
\[
  \E[U_0U_k]=\Omega\mathbf 1\{k=0\},
  \qquad
  \E[V_0U_k]=0\ \text{ for }k\ge0,
  \qquad
  \E[U_0V_k]=0\ \text{ for }k\le0 ,
\]
where the last relation follows from the second by stationarity. Both $U_t$ and $V_t$ are centered, and for
centered variables $a,b,c,d$, it holds that
\[
  \Cov(a,cd)=\operatorname{cum}(a,c,d),
  \qquad
  \Cov(ab,cd)=\operatorname{cum}(a,b,c,d)+\E[ac]\E[bd]+\E[ad]\E[bc] .
\]

We first consider the covariances that involve the linear part $L_t$. Using the first identity and
$\E[U_0U_k]=\Omega\mathbf 1\{k=0\}$, together with $\kappa^2/\Omega=1/(2\pi f_{\theta_0}(0))$ from
\Cref{lem:identities}(i), we get
\begin{align*}
  \sum_{k\in\Z}\Cov(L_0,L_k)&=\frac{\kappa^2}{\Omega^2}\nabla\mu\nabla\mu^{\top}\sum_{k\in\Z}\E[U_0U_k]
   =\frac{\kappa^2}{\Omega}\nabla\mu\nabla\mu^{\top}=\frac{\nabla\mu\nabla\mu^{\top}}{2\pi f_{\theta_0}(0)},\\
  \Cov(L_0,Q_k)&=\frac{\kappa}{\Omega^2}\nabla\mu\Bigl[\operatorname{cum}(U_0,U_k,V_k^{\top})+\tfrac12\operatorname{cum}(U_0,U_k,U_k)\nabla\chi_0^{\top}\Bigr]
   =\frac{\kappa}{\Omega^2}\nabla\mu\,c_k^{\top},\\
  \Cov(Q_0,L_k)&=\Cov(L_0,Q_{-k})^{\top}=\frac{\kappa}{\Omega^2}\,c_{-k}\nabla\mu^{\top},
\end{align*}
where $c_k$ is the vector of third-order cumulants in \eqref{eq:B3}. For the last line, we used that
$\Cov(Q_0,L_k)=\Cov(Q_{-k},L_0)$ by stationarity. We now consider the quadratic part on its own. Applying the
second identity to each pair of terms, we find that
\begin{align*}
  \Cov(Q_0,Q_k)&=\frac{1}{\Omega^2}\Bigl[\operatorname{cum}(U_0,V_0,U_k,V_k^{\top})+\E[U_0U_k]\E[V_0V_k^{\top}]+\E[V_0U_k]\,\E[U_0V_k^{\top}]\Bigr]\\
  &\quad+\frac{1}{2\Omega^2}\Bigl[\operatorname{cum}(U_0,V_0,U_k,U_k)+2\E[U_0U_k]\E[V_0U_k]\Bigr]\nabla\chi_0^{\top}\\
  &\quad+\frac{1}{2\Omega^2}\nabla\chi_0\Bigl[\operatorname{cum}(U_0,U_0,U_k,V_k^{\top})+2\E[U_0U_k]\E[U_0V_k^{\top}]\Bigr]\\
  &\quad+\frac{1}{4\Omega^2}\nabla\chi_0\nabla\chi_0^{\top}\Bigl[\operatorname{cum}(U_0,U_0,U_k,U_k)+2\E[U_0U_k]^2\Bigr],
\end{align*}
where $\E[V_0U_k]\,\E[U_0V_k^{\top}]$ is the outer product with $(i,l)$ entry $\E[V_{0,i}U_k]\E[U_0V_{k,l}]$.

Summing over $k\in\Z$, we obtain that the long-run variance \eqref{eq:Bdef} splits as
\[
  \mathcal B=\sum_{k\in\Z}\Cov(L_0,L_k)+\sum_{k\in\Z}\bigl[\Cov(L_0,Q_k)+\Cov(Q_0,L_k)\bigr]+\sum_{k\in\Z}\Cov(Q_0,Q_k).
\]
We have already computed the first series. For the second series, we find that
\[
  \sum_{k\in\Z}\bigl[\Cov(L_0,Q_k)+\Cov(Q_0,L_k)\bigr]
  =\frac{\kappa}{\Omega^2}\sum_{k\in\Z}\bigl(\nabla\mu\,c_k^{\top}+c_{-k}\nabla\mu^{\top}\bigr)
  =\mathcal B^{(3)},
\]
where we replaced $k$ by $-k$ in the terms with $c_{-k}$ in the last equality. This shows that
$\mathcal B^{(3)}$ is the long-run covariance between $L_t$ and $Q_t$ plus its transpose.

As for the third series, we note that the four cumulant terms of $\Cov(Q_0,Q_k)$ sum over $k$ to
$\mathcal B^{(4)}$ of \eqref{eq:B4}. We are left with the products of second moments. From the relations between
second moments above, we have that
\[
  \E[V_0U_k]\,\E[U_0V_k^{\top}]=0,
  \qquad
  \E[U_0U_k]\E[V_0U_k]=0,
  \qquad
  \E[U_0U_k]\E[U_0V_k^{\top}]=0
  \qquad\text{for all }k\in\Z,
\]
where the first product vanishes since $\E[V_0U_k]=0$ for $k\ge0$ and $\E[U_0V_k^{\top}]=0$ for $k\le0$, and the
other two vanish since $\E[U_0U_k]=0$ for $k\ne0$ and since $\E[V_0U_0]$ and its transpose $\E[U_0V_0^{\top}]$ are
zero. The two remaining products, $\E[U_0U_k]\E[V_0V_k^{\top}]$ and $2\E[U_0U_k]^2$, vanish unless $k=0$, and we
thus get
\[
  \sum_{k\in\Z}\Cov(Q_0,Q_k)
  =\frac{\Omega\,\E[V_0V_0^{\top}]}{\Omega^2}+\frac{2\Omega^2}{4\Omega^2}\nabla\chi_0\nabla\chi_0^{\top}+\mathcal B^{(4)}
  =\sum_{m\ge1}\nabla\chi_m\nabla\chi_m^{\top}+\frac12\nabla\chi_0\nabla\chi_0^{\top}+\mathcal B^{(4)},
\]
where we used the identity $\E[V_0V_0^{\top}]=\Omega\sum_{m\ge1}\nabla\chi_m\nabla\chi_m^{\top}$ of
\Cref{lem:identities}(ii) in the last equality. As the left-hand side is the long-run variance of $Q_t$, we see
that $\mathcal B^{(4)}$ is what the fourth-order cumulants add to it. Collecting the series and using the
definition \eqref{eq:Adef} of $\mathcal A$, we conclude that
\[
  \mathcal B=\frac{\nabla\mu\nabla\mu^{\top}}{2\pi f_{\theta_0}(0)}+\sum_{m\ge1}\nabla\chi_m\nabla\chi_m^{\top}
   +\frac12\nabla\chi_0\nabla\chi_0^{\top}+\mathcal B^{(3)}+\mathcal B^{(4)}
  =\mathcal A+\mathcal B^{(3)}+\mathcal B^{(4)},
\]
which shows \eqref{eq:three-blocks}.

Finally, we show the last statement of \Cref{thm:normality} and two further claims of the main text, on when $\mathcal B^{(3)}$ vanishes and on a mean with parameters of its own. We thus
have three cases to consider. First, if $\{Z_t\}$ is Gaussian, all joint cumulants of order three and four of the
$Y$'s vanish, and so do those of the $U$'s and $V$'s, which we wrote above as linear combinations of the former. Hence,
$\mathcal B^{(3)}=\mathcal B^{(4)}=0$ and $\mathcal B=\mathcal A$. Secondly, if the third-order cumulants of the
$Y$'s vanish, so does every $c_k$, since the cumulants in $c_k$ are again linear combinations of them. If instead
$\nabla\mu(\theta_0)=0$, every term of \eqref{eq:B3} vanishes, since it contains $\nabla\mu(\theta_0)$ as a factor.
In either case, it follows that $\mathcal B^{(3)}=0$.

Thirdly, we consider the case where the mean is a separate free parameter. That is, we let $\theta=(\mu,\psi)$,
$\theta_0=(\mu_0,\psi_0)$ and $\hat\theta_T=(\hat\mu_T,\hat\psi_T)$, where the mean is the first coordinate and the
autocovariances depend on $\psi$ only. Then $\nabla\mu=e_1$, the first unit vector. Since the functions $\chi_m$
and $\phi_j$ are determined by the autocovariances, their gradients have a vanishing first component. So do $V_t$
and $\nabla\chi_0$. Consequently, $\mathcal B^{(4)}$ has a zero first row and column, since in each of its terms
the row index comes from $V_0$ or $\nabla\chi_0$ and the column index from $V_k$ or $\nabla\chi_0$. Inserting $\nabla\mu=e_1$ into \eqref{eq:B3}, we get that
\[
  \mathcal B^{(3)}=\frac{\kappa}{\Omega^2}\sum_{k\in\Z}\bigl(e_1c_k^{\top}+c_ke_1^{\top}\bigr),
\]
which is zero on the diagonal and outside its first row and column. Indeed, as for $\mathcal B^{(4)}$, the index of
$c_k$ comes from $V_k$ or $\nabla\chi_0$, whose first components vanish. Using these facts in \eqref{eq:Adef} and
\eqref{eq:three-blocks}, we may write $\mathcal A$ and $\mathcal B$ in block form as
\[
  \mathcal A=\begin{pmatrix}1/(2\pi f_{\theta_0}(0))&0\\0&\mathcal A_{\psi\psi}\end{pmatrix}
  \qquad\text{and}\qquad
  \mathcal B=\begin{pmatrix}1/(2\pi f_{\theta_0}(0))&\ast\\\ast&\mathcal A_{\psi\psi}+\mathcal B^{(4)}_{\psi\psi}\end{pmatrix},
\]
where the subscript $\psi\psi$ marks the block of the last $p-1$ rows and columns and $\ast$ marks the entries of
$\mathcal B^{(3)}$. The block-diagonal matrix $\mathcal A$ is nonsingular by \Cref{ass:N}, and so is its block
$\mathcal A_{\psi\psi}$. By block multiplication of $\mathcal A^{-1}\mathcal B\mathcal A^{-1}$, we then obtain that
\begin{align*}
  \sqrt T(\hat\mu_T-\mu_0)&\xrightarrow{\ d\ }N\bigl(0,2\pi f_{\theta_0}(0)\bigr),\\
  \sqrt T(\hat\psi_T-\psi_0)&\xrightarrow{\ d\ }N\bigl(0,\mathcal A_{\psi\psi}^{-1}(\mathcal A_{\psi\psi}+\mathcal B^{(4)}_{\psi\psi})\mathcal A_{\psi\psi}^{-1}\bigr),
\end{align*}
and that $\mathcal B^{(3)}$ enters only the off-diagonal blocks of $\mathcal A^{-1}\mathcal B\mathcal A^{-1}$, that
is, the asymptotic covariance between $\hat\mu_T$ and $\hat\psi_T$, as desired.
\end{proof}

\subsection{\texorpdfstring{Proof of \Cref{prop:hac}}{Proof of Proposition 1}}\label[subappendix]{app:proof-hac}\label[subappendix]{sec:proof-hac}

\begin{proof}[Proof of \Cref{prop:hac}]
\leavevmode
We write $s_t(\theta):=\nabla_\theta\ell_t^\infty(\theta)$ for the score of the infinite-past contribution at
$\theta\in\operatorname{int}\Theta$, so that $s_t=s_t(\theta_0)$. We first consider the estimator
$\tilde{\mathcal B}_T$, which is \eqref{eq:hac} computed from $s_t$ in place of $\hat s_t=\nabla_\theta\ell_t(\hat\theta_T)$,
and show that $\tilde{\mathcal B}_T\to_p\mathcal B$. To see this, we use Theorem~2.1 of
\citet{deJongDavidson2000}, which is stated for kernel estimators of the long-run variance at a known parameter. The
theorem states that if the array $T^{-1/2}s_t$, $t\le T$, has mean zero and the conditions on its moments, its
dependence, the kernel and the bandwidth hold, then its kernel estimator $\tilde{\mathcal B}_T$ satisfies
\[
  \tilde{\mathcal B}_T-\Var_{\theta_0}\Bigl(\frac1{\sqrt T}\sum_{t\le T}s_t\Bigr)\to_p0 .
\]
We note that the theorem requires neither that this variance converges nor that it is nonsingular. We need this,
since $\mathcal B$ may be singular. The conditions on the moments and the dependence require that, for some $r>2$,
there are constants $c_{Tt}>0$ such that
\[
  \sup_{T\ge1}\sup_{t\le T}\frac{\|T^{-1/2}s_t\|_{L^r}+d_{Tt}}{c_{Tt}}<\infty
  \qquad\text{and}\qquad
  \sup_{T\ge1}\sum_{t\le T}c_{Tt}^2<\infty,
\]
where $d_{Tt}$ are the near-epoch dependence constants of the array, so that the $L^2$ distance between
$T^{-1/2}s_t$ and its conditional mean given $Z_{t-m},\dots,Z_{t+m}$ is bounded by $d_{Tt}\nu_m$ for a sequence
$\nu_m\to0$.

We now show that the conditions of the theorem are satisfied. First of all, we note that the array has mean zero, as
$\E_{\theta_0}s_t=0$ by \Cref{lem:unbiased}(iii). Following \Cref{ass:M}, we have that $\E_{\theta_0}|Z_0|^{2r}<\infty$
for $r:=2+\delta/2$. Since the score is at most quadratic in the data, we obtain from the moment bound of
\Cref{lem:NED} that
$\sup_t\|s_t\|_{L^r}<\infty$. Further, from the same lemma, we have that
\[
  \nu_m:=\sup_t\bigl\|s_t-\E_{\theta_0}\bigl[s_t\bigm|Z_{t-m},\dots,Z_{t+m}\bigr]\bigr\|_{L^2}=o\bigl(m^{-2}\bigr).
\]
We recall that a sequence such as $\nu_m$ is of size $-a$ when it is $O(m^{-\varrho})$ for some $\varrho>a$. Hence,
$\{s_t\}$ is $L^2$-near-epoch dependent on $\{Z_t\}$ of every size $-a$ with $a<2$, and in particular of the size
$-\tfrac12$ that the theorem requires. Since each element of the array is $T^{-1/2}$ times $s_t$, the conditions on the
moments and the dependence hold with $d_{Tt}=c_{Tt}=T^{-1/2}$, whose squares sum to one. For this $r$, we also need
that $\{Z_t\}$ is strong mixing of size $-r/(r-2)=-(4+\delta)/\delta$. Following the arguments in the proof
of \Cref{lem:score-clt}, we know that
\[
  (h/2)^3\alpha_Z(h)^{\delta/(4+\delta)}\le\sum_{h/2<g\le h}(1+g)^2\alpha_Z(g)^{\delta/(4+\delta)}\to0,
\]
since the mixing coefficients are nonincreasing and the series in \Cref{ass:M} converges. This in particular means
that $\alpha_Z(h)=o(h^{-3(4+\delta)/\delta})$, which is of the required size. The condition on the kernel is satisfied,
since the theorem allows the Bartlett kernel. Lastly, the bandwidth condition of the theorem requires that
\[
  b_T^{-1}+b_T\max_{t\le T}c_{Tt}^2=b_T^{-1}+b_T/T\to0,
\]
which is satisfied, since $b_T\to\infty$ with $b_T=o(T^{1/2})$. As the variance above tends to $\mathcal B$ by
\Cref{lem:lrv}(ii), we conclude that $\tilde{\mathcal B}_T\to_p\mathcal B$.

Next, we replace $\theta_0$ by $\hat\theta_T$. Theorem~2.2 of \citet{deJongDavidson2000} gives a step of this kind under
their Assumption~4. We give the direct argument, since it needs only the moment bounds that we have
already shown. We let $\hat{\mathcal B}^\infty_T$ be \eqref{eq:hac} computed from
$s_t(\hat\theta_T)$. We set $s_t(\hat\theta_T)$ to zero when $\hat\theta_T\notin\operatorname{int}\Theta$, as we do
for $\hat s_t$. We write $\tilde\Gamma_T(k)$ and $\hat\Gamma^\infty_T(k)$ for the lag terms of $\tilde{\mathcal B}_T$
and $\hat{\mathcal B}^\infty_T$, and we show that $\hat{\mathcal B}^\infty_T-\tilde{\mathcal B}_T\to_p0$. As in the
proof of \Cref{thm:normality}, we work on the event $E_T=\{\hat\theta_T\in\Theta_0\}$, where
$\Theta_0\subset\operatorname{int}\Theta$ is the closed ball \eqref{eq:Theta0} around $\theta_0$. As argued there,
$P_{\theta_0}(E_T)\to1$. We set
\[
  \bar H_t:=\sup_{\theta\in\Theta_0}\bigl\|\nabla^2_\theta\ell_t^\infty(\theta)\bigr\|,\qquad
  \tilde c_t:=\sup_{\theta\in\Theta_0}\bigl\|s_t(\theta)\bigr\|.
\]
Both are stationary, since each is the same function of $Z_t,Z_{t-1},\dots$ for every $t$. We also need that they are
square integrable. In the proof of \Cref{lem:smooth-2}(iii), we bound the supremum of the norm of the Hessian over the
larger set $\operatorname{int}\Theta$ by a sum of constants and of products of two factors. We bound the supremum of
the norm of the score in a similar manner in the proof of \Cref{lem:surrogate}(iii). Following \Cref{lem:factors}(c), these factors
are bounded in $L^4$, as $\E_{\theta_0}Z_0^4<\infty$, and hence each product is square integrable by the
Cauchy--Schwarz inequality. We now fix $k\ge0$. On $E_T$, the norms of $s_t$ and $s_t(\hat\theta_T)$ are bounded by
$\tilde c_t$, since both $\theta_0$ and $\hat\theta_T$ lie in $\Theta_0$. Using this, the identity
$ab^{\top}-a_0b_0^{\top}=(a-a_0)b^{\top}+a_0(b-b_0)^{\top}$ and the mean value inequality on the convex ball
$\Theta_0$, we find that
\begin{align*}
  \bigl\|\hat\Gamma^\infty_T(k)-\tilde\Gamma_T(k)\bigr\|
  &\le\frac1T\sum_{t=k+1}^{T}\Bigl(\bigl\|s_t(\hat\theta_T)-s_t\bigr\|\,\tilde c_{t-k}
   +\tilde c_t\,\bigl\|s_{t-k}(\hat\theta_T)-s_{t-k}\bigr\|\Bigr)\\
  &\le\|\hat\theta_T-\theta_0\|\,\frac1T\sum_{t=k+1}^{T}\bigl(\bar H_t\,\tilde c_{t-k}+\tilde c_t\,\bar H_{t-k}\bigr)\\
  &\le2\|\hat\theta_T-\theta_0\|\Bigl(\frac1T\sum_{t\le T}\bar H_t^2\Bigr)^{1/2}
   \Bigl(\frac1T\sum_{t\le T}\tilde c_t^2\Bigr)^{1/2}=:R_T ,
\end{align*}
where we enlarged each sum to $t\le T$ and used the Cauchy--Schwarz inequality in the last inequality. The bound
$R_T$ does not depend on $k$. It also holds at the lag $-k$, since the lag terms there are the transposes of those at
$k$. By stationarity and Markov's inequality, the averages in $R_T$ are $O_p(1)$. By \Cref{thm:normality}, we also
have that $\|\hat\theta_T-\theta_0\|=O_p(T^{-1/2})$, and so $R_T=O_p(T^{-1/2})$. Since the
Bartlett weights lie in $[0,1]$ and vanish unless $|k|<b_T$, it now follows from the triangle inequality that
\[
  \bigl\|\hat{\mathcal B}^\infty_T-\tilde{\mathcal B}_T\bigr\|\,\mathbf 1_{E_T}
  \le\sum_{|k|<T}\mathsf k(k/b_T)\,R_T
  \le(2b_T+1)R_T=O_p\bigl(b_TT^{-1/2}\bigr)=o_p(1),
\]
where we used that $b_T=o(T^{1/2})$ in the last equality. As $P_{\theta_0}(E_T)\to1$, we may drop the indicator,
and we conclude that $\hat{\mathcal B}^\infty_T-\tilde{\mathcal B}_T\to_p0$. Together with
$\tilde{\mathcal B}_T\to_p\mathcal B$, this shows that $\hat{\mathcal B}^\infty_T\to_p\mathcal B$.

Finally, we pass to the feasible scores $\hat s_t$, which use the finite-past predictor, and show that
$\hat{\mathcal B}_T-\hat{\mathcal B}^\infty_T\to_p0$. We set
\[
  c_t:=\sup_{\theta\in\operatorname{int}\Theta}\bigl\|\nabla_\theta\ell_t(\theta)\bigr\|,\qquad
  c_t^\infty:=\sup_{\theta\in\operatorname{int}\Theta}\bigl\|s_t(\theta)\bigr\|,\qquad
  \beta_t:=\sup_{\theta\in\operatorname{int}\Theta}\bigl\|\nabla_\theta\ell_t(\theta)-s_t(\theta)\bigr\|.
\]
Both $c_t$ and $c_t^\infty$ are bounded in $L^2$, uniformly in $t$. For $c_t^\infty$, this follows from the bound in
the proof of \Cref{lem:surrogate}(iii) that we used for $\tilde c_t$. For $c_t$, we use the bound in the proof of
\Cref{lem:unbiased}(i) in a similar manner. The sequence $c_t$ is not stationary, but the bounds of
\Cref{lem:factors}(c) on the factors of this bound hold uniformly in $t$. From the bridge bound in $L^2$ of
\Cref{cor:bridge-L2}, we have that
\[
  \|\beta_t\|_{L^2}\le K_4\rho_t,
\]
where $K_4$ does not depend on $t$. Here, $\rho_t=\delta_t+\delta'_t+\pi_t+\pi'_t$, where $\delta_t$ and $\pi_t$ are
the deviations and the tails \eqref{eq:deltas} of the prediction coefficients, with the supremum over $\theta$
inside the sums, and $\delta'_t$ and $\pi'_t$ are the same quantities for the first derivatives of the coefficients. By
the polynomial bound \eqref{eq:rho-poly} with the exponent $s=\frac34$, we have that $\rho_t=O(t^{-3/4})$, and in
particular $\sum_{t\le T}\rho_t=O(T^{1/4})$. On $E_T$, we find for each $k\ge0$ that
\begin{equation}\label{eq:hac-feasible}
  \bigl\|\hat\Gamma_T(k)-\hat\Gamma^\infty_T(k)\bigr\|
  \le\frac1T\sum_{t=k+1}^{T}\bigl(\beta_t\,c_{t-k}+c_t^\infty\,\beta_{t-k}\bigr),
\end{equation}
where we split each product as above and bounded the factors by their suprema over $\operatorname{int}\Theta$,
which contains $\hat\theta_T$. Taking expectations, we obtain from the Cauchy--Schwarz inequality and the $L^2$ bounds
above that
\begin{align*}
  \E_{\theta_0}\bigl[\|\hat\Gamma_T(k)-\hat\Gamma^\infty_T(k)\|\,\mathbf 1_{E_T}\bigr]
  &\le\frac{2K_4}{T}\sup_{t\ge1}\bigl(\|c_t\|_{L^2}\vee\|c_t^\infty\|_{L^2}\bigr)\sum_{t\le T}\rho_t
   =O\bigl(T^{-3/4}\bigr),\\
  \E_{\theta_0}\bigl[\|\hat{\mathcal B}_T-\hat{\mathcal B}^\infty_T\|\,\mathbf 1_{E_T}\bigr]
  &\le(2b_T+1)\,O\bigl(T^{-3/4}\bigr)=O\bigl(b_TT^{-3/4}\bigr)\to0,
\end{align*}
where the first bound holds uniformly in $k$, and also at negative lags. We obtain the second bound by summing the first
over the at most $2b_T+1$ lags with nonzero weight, as above. It tends to zero, as $b_T=o(T^{1/2})$. Since $P_{\theta_0}(E_T)\to1$, we
conclude by Markov's inequality that $\hat{\mathcal B}_T-\hat{\mathcal B}^\infty_T\to_p0$, which combined with
$\hat{\mathcal B}^\infty_T\to_p\mathcal B$ shows that $\hat{\mathcal B}_T\to_p\mathcal B$, as desired.
\end{proof}
\par\medskip
\noindent\textbf{Competing interests.} The author declares none.\par
\smallskip
\noindent\textbf{Funding statement.} The author acknowledges support from CoRE, the Center for Research in Energy
Economics and Markets at Aarhus University, which is funded by a donation from InCommodities.\par
\smallskip
\noindent\textbf{Use of AI tools.} The research questions, the main results and the structure of their proofs, including the
uniform Baxter inequality and the comparison with the infinite-past contributions, are the author's. The author used
the language models Claude Opus 5.5 and Claude Fable 5.2 (Anthropic, available at \texttt{claude.ai}) from September
to December 2026. They wrote and ran the code for the simulations and the application, drafted and revised parts of
the text, including proofs, and checked proofs, numbers and references. The author reviewed and edited all of the text. The materials provided were
the author's drafts and code, the open data of the Danish Meteorological Institute, published articles to which the
author has access, and an unpublished working paper of the author with Mikkel Bennedsen and Kim Christensen, used
with their permission. Anthropic does not use these materials to train its models. The author takes full
responsibility for the paper.\par
\smallskip
\noindent\textbf{Data and code availability.} The hourly precipitation series are open data of the Danish
Meteorological Institute (DMI), available from its open data service at \url{https://opendataapi.dmi.dk/v2/metObs}.
We downloaded them on 17 December 2026. A replication package accompanies the paper. It contains the code, the saved estimates and simulation results
behind every table and figure, and instructions for obtaining the data.\par
\bibliographystyle{apacite}
\bibliography{refs_v5}

\begin{thebibliography}{}

\bibitem [\protect \citeauthoryear {%
Andrews%
}{%
Andrews%
}{%
{\protect \APACyear {1991}}%
}]{%
Andrews1991}
\APACinsertmetastar {%
Andrews1991}%
\begin{APACrefauthors}%
Andrews, D\BPBI W\BPBI K.%
\end{APACrefauthors}%
\unskip\
\newblock
\APACrefYearMonthDay{1991}{}{}.
\newblock
{\BBOQ}\APACrefatitle {Heteroskedasticity and Autocorrelation Consistent
  Covariance Matrix Estimation} {Heteroskedasticity and autocorrelation
  consistent covariance matrix estimation}.{\BBCQ}
\newblock
\APACjournalVolNumPages{Econometrica}{59}{3}{817--858}.
\PrintBackRefs{\CurrentBib}

\bibitem [\protect \citeauthoryear {%
Bardet%
, Doukhan%
\BCBL {}\ \BBA {} Le{\'o}n%
}{%
Bardet%
\ \protect \BOthers {.}}{%
{\protect \APACyear {2008}}%
}]{%
BardetDoukhanLeon2008}
\APACinsertmetastar {%
BardetDoukhanLeon2008}%
\begin{APACrefauthors}%
Bardet, J\BHBI M.%
, Doukhan, P.%
\BCBL {}\ \BBA {} Le{\'o}n, J\BPBI R.%
\end{APACrefauthors}%
\unskip\
\newblock
\APACrefYearMonthDay{2008}{}{}.
\newblock
{\BBOQ}\APACrefatitle {Uniform Limit Theorems for the Integrated Periodogram of
  Weakly Dependent Time Series and Their Applications to {W}hittle's Estimate}
  {Uniform limit theorems for the integrated periodogram of weakly dependent
  time series and their applications to {W}hittle's estimate}.{\BBCQ}
\newblock
\APACjournalVolNumPages{Journal of Time Series Analysis}{29}{5}{906--945}.
\newblock
\begin{APACrefDOI} \doi{10.1111/j.1467-9892.2008.00588.x} \end{APACrefDOI}
\PrintBackRefs{\CurrentBib}

\bibitem [\protect \citeauthoryear {%
Barndorff-Nielsen%
}{%
Barndorff-Nielsen%
}{%
{\protect \APACyear {2001}}%
}]{%
BarndorffNielsen2001supOU}
\APACinsertmetastar {%
BarndorffNielsen2001supOU}%
\begin{APACrefauthors}%
Barndorff-Nielsen, O\BPBI E.%
\end{APACrefauthors}%
\unskip\
\newblock
\APACrefYearMonthDay{2001}{}{}.
\newblock
{\BBOQ}\APACrefatitle {Superposition of {O}rnstein--{U}hlenbeck Type Processes}
  {Superposition of {O}rnstein--{U}hlenbeck type processes}.{\BBCQ}
\newblock
\APACjournalVolNumPages{Theory of Probability and Its
  Applications}{45}{2}{175--194}.
\newblock
\begin{APACrefDOI} \doi{10.1137/S0040585X97978166} \end{APACrefDOI}
\PrintBackRefs{\CurrentBib}

\bibitem [\protect \citeauthoryear {%
Barndorff-Nielsen%
, Benth%
\BCBL {}\ \BBA {} Veraart%
}{%
Barndorff-Nielsen%
\ \protect \BOthers {.}}{%
{\protect \APACyear {2018}}%
}]{%
BarndorffNielsenBenthVeraart2018}
\APACinsertmetastar {%
BarndorffNielsenBenthVeraart2018}%
\begin{APACrefauthors}%
Barndorff-Nielsen, O\BPBI E.%
, Benth, F\BPBI E.%
\BCBL {}\ \BBA {} Veraart, A\BPBI E\BPBI D.%
\end{APACrefauthors}%
\unskip\
\newblock
\APACrefYear{2018}.
\newblock
\APACrefbtitle {Ambit Stochastics} {Ambit stochastics}\ (\BVOL~88).
\newblock
\APACaddressPublisher{Cham}{Springer}.
\PrintBackRefs{\CurrentBib}

\bibitem [\protect \citeauthoryear {%
Barndorff-Nielsen%
, Lunde%
, Shephard%
\BCBL {}\ \BBA {} Veraart%
}{%
Barndorff-Nielsen%
\ \protect \BOthers {.}}{%
{\protect \APACyear {2014}}%
}]{%
BarndorffNielsen2014}
\APACinsertmetastar {%
BarndorffNielsen2014}%
\begin{APACrefauthors}%
Barndorff-Nielsen, O\BPBI E.%
, Lunde, A.%
, Shephard, N.%
\BCBL {}\ \BBA {} Veraart, A\BPBI E\BPBI D.%
\end{APACrefauthors}%
\unskip\
\newblock
\APACrefYearMonthDay{2014}{}{}.
\newblock
{\BBOQ}\APACrefatitle {Integer-Valued Trawl Processes: A Class of Stationary
  Infinitely Divisible Processes} {Integer-valued trawl processes: A class of
  stationary infinitely divisible processes}.{\BBCQ}
\newblock
\APACjournalVolNumPages{Scandinavian Journal of Statistics}{41}{3}{693--724}.
\PrintBackRefs{\CurrentBib}

\bibitem [\protect \citeauthoryear {%
Barndorff-Nielsen%
\ \BBA {} Shephard%
}{%
Barndorff-Nielsen%
\ \BBA {} Shephard%
}{%
{\protect \APACyear {2001}}%
}]{%
BNS2001}
\APACinsertmetastar {%
BNS2001}%
\begin{APACrefauthors}%
Barndorff-Nielsen, O\BPBI E.%
\BCBT {}\ \BBA {} Shephard, N.%
\end{APACrefauthors}%
\unskip\
\newblock
\APACrefYearMonthDay{2001}{}{}.
\newblock
{\BBOQ}\APACrefatitle {Non-{G}aussian {O}rnstein--{U}hlenbeck-Based Models and
  Some of Their Uses in Financial Economics} {Non-{G}aussian
  {O}rnstein--{U}hlenbeck-based models and some of their uses in financial
  economics}.{\BBCQ}
\newblock
\APACjournalVolNumPages{Journal of the Royal Statistical Society: Series
  B}{63}{2}{167--241}.
\PrintBackRefs{\CurrentBib}

\bibitem [\protect \citeauthoryear {%
Barndorff-Nielsen%
\ \BBA {} Shephard%
}{%
Barndorff-Nielsen%
\ \BBA {} Shephard%
}{%
{\protect \APACyear {2002}}%
}]{%
BNS2002}
\APACinsertmetastar {%
BNS2002}%
\begin{APACrefauthors}%
Barndorff-Nielsen, O\BPBI E.%
\BCBT {}\ \BBA {} Shephard, N.%
\end{APACrefauthors}%
\unskip\
\newblock
\APACrefYearMonthDay{2002}{}{}.
\newblock
{\BBOQ}\APACrefatitle {Econometric Analysis of Realized Volatility and Its Use
  in Estimating Stochastic Volatility Models} {Econometric analysis of realized
  volatility and its use in estimating stochastic volatility models}.{\BBCQ}
\newblock
\APACjournalVolNumPages{Journal of the Royal Statistical Society: Series
  B}{64}{2}{253--280}.
\PrintBackRefs{\CurrentBib}

\bibitem [\protect \citeauthoryear {%
Bates%
}{%
Bates%
}{%
{\protect \APACyear {2006}}%
}]{%
Bates2006}
\APACinsertmetastar {%
Bates2006}%
\begin{APACrefauthors}%
Bates, D\BPBI S.%
\end{APACrefauthors}%
\unskip\
\newblock
\APACrefYearMonthDay{2006}{}{}.
\newblock
{\BBOQ}\APACrefatitle {Maximum Likelihood Estimation of Latent Affine
  Processes} {Maximum likelihood estimation of latent affine processes}.{\BBCQ}
\newblock
\APACjournalVolNumPages{Review of Financial Studies}{19}{3}{909--965}.
\PrintBackRefs{\CurrentBib}

\bibitem [\protect \citeauthoryear {%
Baxter%
}{%
Baxter%
}{%
{\protect \APACyear {1962}}%
}]{%
Baxter1962}
\APACinsertmetastar {%
Baxter1962}%
\begin{APACrefauthors}%
Baxter, G.%
\end{APACrefauthors}%
\unskip\
\newblock
\APACrefYearMonthDay{1962}{}{}.
\newblock
{\BBOQ}\APACrefatitle {An Asymptotic Result for the Finite Predictor} {An
  asymptotic result for the finite predictor}.{\BBCQ}
\newblock
\APACjournalVolNumPages{Mathematica Scandinavica}{10}{}{137--144}.
\PrintBackRefs{\CurrentBib}

\bibitem [\protect \citeauthoryear {%
Bennedsen%
, Christensen%
\BCBL {}\ \BBA {} Norlyk%
}{%
Bennedsen%
\ \protect \BOthers {.}}{%
{\protect \APACyear {2026}}%
}]{%
BennedsenChristensenNorlyk2026}
\APACinsertmetastar {%
BennedsenChristensenNorlyk2026}%
\begin{APACrefauthors}%
Bennedsen, M.%
, Christensen, K.%
\BCBL {}\ \BBA {} Norlyk, A.%
\end{APACrefauthors}%
\unskip\
\newblock
\APACrefYearMonthDay{2026}{}{}.
\newblock
\APACrefbtitle {Time-Changed Integer-Valued Trawl Processes.} {Time-changed
  integer-valued trawl processes.}
\newblock
\APACrefnote{Working paper, Aarhus University}
\PrintBackRefs{\CurrentBib}

\bibitem [\protect \citeauthoryear {%
Bennedsen%
, Lunde%
, Shephard%
\BCBL {}\ \BBA {} Veraart%
}{%
Bennedsen%
\ \protect \BOthers {.}}{%
{\protect \APACyear {2023}}%
}]{%
Bennedsen2023}
\APACinsertmetastar {%
Bennedsen2023}%
\begin{APACrefauthors}%
Bennedsen, M.%
, Lunde, A.%
, Shephard, N.%
\BCBL {}\ \BBA {} Veraart, A\BPBI E\BPBI D.%
\end{APACrefauthors}%
\unskip\
\newblock
\APACrefYearMonthDay{2023}{}{}.
\newblock
{\BBOQ}\APACrefatitle {Inference and Forecasting for Continuous-Time
  Integer-Valued Trawl Processes} {Inference and forecasting for
  continuous-time integer-valued trawl processes}.{\BBCQ}
\newblock
\APACjournalVolNumPages{Journal of Econometrics}{236}{2}{105476}.
\newblock
\begin{APACrefDOI} \doi{10.1016/j.jeconom.2023.105476} \end{APACrefDOI}
\PrintBackRefs{\CurrentBib}

\bibitem [\protect \citeauthoryear {%
Billingsley%
}{%
Billingsley%
}{%
{\protect \APACyear {1995}}%
}]{%
Billingsley1995}
\APACinsertmetastar {%
Billingsley1995}%
\begin{APACrefauthors}%
Billingsley, P.%
\end{APACrefauthors}%
\unskip\
\newblock
\APACrefYear{1995}.
\newblock
\APACrefbtitle {Probability and Measure} {Probability and measure}\
  (\PrintOrdinal{3rd}\ \BEd).
\newblock
\APACaddressPublisher{New York}{John Wiley \& Sons}.
\PrintBackRefs{\CurrentBib}

\bibitem [\protect \citeauthoryear {%
Bingham%
}{%
Bingham%
}{%
{\protect \APACyear {2012}}%
}]{%
Bingham2012}
\APACinsertmetastar {%
Bingham2012}%
\begin{APACrefauthors}%
Bingham, N\BPBI H.%
\end{APACrefauthors}%
\unskip\
\newblock
\APACrefYearMonthDay{2012}{}{}.
\newblock
{\BBOQ}\APACrefatitle {Szeg{\"o}'s theorem and its probabilistic descendants}
  {Szeg{\"o}'s theorem and its probabilistic descendants}.{\BBCQ}
\newblock
\APACjournalVolNumPages{Probability Surveys}{9}{}{287--324}.
\newblock
\begin{APACrefDOI} \doi{10.1214/11-PS178} \end{APACrefDOI}
\PrintBackRefs{\CurrentBib}

\bibitem [\protect \citeauthoryear {%
Bloomfield%
}{%
Bloomfield%
}{%
{\protect \APACyear {1973}}%
}]{%
Bloomfield1973}
\APACinsertmetastar {%
Bloomfield1973}%
\begin{APACrefauthors}%
Bloomfield, P.%
\end{APACrefauthors}%
\unskip\
\newblock
\APACrefYearMonthDay{1973}{}{}.
\newblock
{\BBOQ}\APACrefatitle {An Exponential Model for the Spectrum of a Scalar Time
  Series} {An exponential model for the spectrum of a scalar time
  series}.{\BBCQ}
\newblock
\APACjournalVolNumPages{Biometrika}{60}{2}{217--226}.
\PrintBackRefs{\CurrentBib}

\bibitem [\protect \citeauthoryear {%
Bogert%
, Healy%
\BCBL {}\ \BBA {} Tukey%
}{%
Bogert%
\ \protect \BOthers {.}}{%
{\protect \APACyear {1963}}%
}]{%
BogertHealyTukey1963}
\APACinsertmetastar {%
BogertHealyTukey1963}%
\begin{APACrefauthors}%
Bogert, B\BPBI P.%
, Healy, M\BPBI J\BPBI R.%
\BCBL {}\ \BBA {} Tukey, J\BPBI W.%
\end{APACrefauthors}%
\unskip\
\newblock
\APACrefYearMonthDay{1963}{}{}.
\newblock
{\BBOQ}\APACrefatitle {The Quefrency Alanysis of Time Series for Echoes:
  Cepstrum, Pseudo-Autocovariance, Cross-Cepstrum and Saphe Cracking} {The
  quefrency alanysis of time series for echoes: Cepstrum,
  pseudo-autocovariance, cross-cepstrum and saphe cracking}.{\BBCQ}
\newblock
\BIn{} M.~Rosenblatt\ (\BED), \APACrefbtitle {Proceedings of the Symposium on
  Time Series Analysis} {Proceedings of the symposium on time series analysis}\
  (\BPGS\ 209--243).
\newblock
\APACaddressPublisher{New York}{Wiley}.
\PrintBackRefs{\CurrentBib}

\bibitem [\protect \citeauthoryear {%
Bollerslev%
\ \BBA {} Wooldridge%
}{%
Bollerslev%
\ \BBA {} Wooldridge%
}{%
{\protect \APACyear {1992}}%
}]{%
Bollerslev1992}
\APACinsertmetastar {%
Bollerslev1992}%
\begin{APACrefauthors}%
Bollerslev, T.%
\BCBT {}\ \BBA {} Wooldridge, J\BPBI M.%
\end{APACrefauthors}%
\unskip\
\newblock
\APACrefYearMonthDay{1992}{}{}.
\newblock
{\BBOQ}\APACrefatitle {Quasi-Maximum Likelihood Estimation and Inference in
  Dynamic Models with Time-Varying Covariances} {Quasi-maximum likelihood
  estimation and inference in dynamic models with time-varying
  covariances}.{\BBCQ}
\newblock
\APACjournalVolNumPages{Econometric Reviews}{11}{2}{143--172}.
\PrintBackRefs{\CurrentBib}

\bibitem [\protect \citeauthoryear {%
Bracher%
\ \BBA {} N{\v{e}}mcov{\'a}%
}{%
Bracher%
\ \BBA {} N{\v{e}}mcov{\'a}%
}{%
{\protect \APACyear {2025}}%
}]{%
BracherNemcova2025}
\APACinsertmetastar {%
BracherNemcova2025}%
\begin{APACrefauthors}%
Bracher, J.%
\BCBT {}\ \BBA {} N{\v{e}}mcov{\'a}, B.%
\end{APACrefauthors}%
\unskip\
\newblock
\APACrefYearMonthDay{2025}{}{}.
\newblock
{\BBOQ}\APACrefatitle {A unifying class of compound {P}oisson integer-valued
  {ARMA} and {GARCH} models} {A unifying class of compound {P}oisson
  integer-valued {ARMA} and {GARCH} models}.{\BBCQ}
\newblock
\APACjournalVolNumPages{Scandinavian Journal of Statistics}{52}{3}{1176--1205}.
\newblock
\begin{APACrefDOI} \doi{10.1111/sjos.12784} \end{APACrefDOI}
\PrintBackRefs{\CurrentBib}

\bibitem [\protect \citeauthoryear {%
Brockwell%
\ \BBA {} Davis%
}{%
Brockwell%
\ \BBA {} Davis%
}{%
{\protect \APACyear {1991}}%
}]{%
Brockwell1991}
\APACinsertmetastar {%
Brockwell1991}%
\begin{APACrefauthors}%
Brockwell, P\BPBI J.%
\BCBT {}\ \BBA {} Davis, R\BPBI A.%
\end{APACrefauthors}%
\unskip\
\newblock
\APACrefYear{1991}.
\newblock
\APACrefbtitle {Time Series: Theory and Methods} {Time series: Theory and
  methods}\ (\PrintOrdinal{2nd}\ \BEd).
\newblock
\APACaddressPublisher{New York}{Springer}.
\PrintBackRefs{\CurrentBib}

\bibitem [\protect \citeauthoryear {%
Carr%
\ \BBA {} Wu%
}{%
Carr%
\ \BBA {} Wu%
}{%
{\protect \APACyear {2004}}%
}]{%
CarrWu2004}
\APACinsertmetastar {%
CarrWu2004}%
\begin{APACrefauthors}%
Carr, P.%
\BCBT {}\ \BBA {} Wu, L.%
\end{APACrefauthors}%
\unskip\
\newblock
\APACrefYearMonthDay{2004}{}{}.
\newblock
{\BBOQ}\APACrefatitle {Time-Changed {L}\'evy Processes and Option Pricing}
  {Time-changed {L}\'evy processes and option pricing}.{\BBCQ}
\newblock
\APACjournalVolNumPages{Journal of Financial Economics}{71}{}{113--141}.
\PrintBackRefs{\CurrentBib}

\bibitem [\protect \citeauthoryear {%
Cheng%
\ \BBA {} Pourahmadi%
}{%
Cheng%
\ \BBA {} Pourahmadi%
}{%
{\protect \APACyear {1993}}%
}]{%
Cheng1993}
\APACinsertmetastar {%
Cheng1993}%
\begin{APACrefauthors}%
Cheng, R.%
\BCBT {}\ \BBA {} Pourahmadi, M.%
\end{APACrefauthors}%
\unskip\
\newblock
\APACrefYearMonthDay{1993}{}{}.
\newblock
{\BBOQ}\APACrefatitle {Baxter's Inequality and Convergence of Finite Predictors
  of Multivariate Stochastic Processes} {Baxter's inequality and convergence of
  finite predictors of multivariate stochastic processes}.{\BBCQ}
\newblock
\APACjournalVolNumPages{Probability Theory and Related
  Fields}{95}{1}{115--124}.
\PrintBackRefs{\CurrentBib}

\bibitem [\protect \citeauthoryear {%
Clark%
}{%
Clark%
}{%
{\protect \APACyear {1973}}%
}]{%
Clark1973}
\APACinsertmetastar {%
Clark1973}%
\begin{APACrefauthors}%
Clark, P\BPBI K.%
\end{APACrefauthors}%
\unskip\
\newblock
\APACrefYearMonthDay{1973}{}{}.
\newblock
{\BBOQ}\APACrefatitle {A Subordinated Stochastic Process Model with Finite
  Variance for Speculative Prices} {A subordinated stochastic process model
  with finite variance for speculative prices}.{\BBCQ}
\newblock
\APACjournalVolNumPages{Econometrica}{41}{1}{135--155}.
\PrintBackRefs{\CurrentBib}

\bibitem [\protect \citeauthoryear {%
Crowder%
}{%
Crowder%
}{%
{\protect \APACyear {1987}}%
}]{%
Crowder1987}
\APACinsertmetastar {%
Crowder1987}%
\begin{APACrefauthors}%
Crowder, M.%
\end{APACrefauthors}%
\unskip\
\newblock
\APACrefYearMonthDay{1987}{}{}.
\newblock
{\BBOQ}\APACrefatitle {On Linear and Quadratic Estimating Functions} {On linear
  and quadratic estimating functions}.{\BBCQ}
\newblock
\APACjournalVolNumPages{Biometrika}{74}{3}{591--597}.
\PrintBackRefs{\CurrentBib}

\bibitem [\protect \citeauthoryear {%
Davidson%
}{%
Davidson%
}{%
{\protect \APACyear {1994}}%
}]{%
Davidson1994}
\APACinsertmetastar {%
Davidson1994}%
\begin{APACrefauthors}%
Davidson, J.%
\end{APACrefauthors}%
\unskip\
\newblock
\APACrefYear{1994}.
\newblock
\APACrefbtitle {Stochastic Limit Theory: An Introduction for Econometricians}
  {Stochastic limit theory: An introduction for econometricians}.
\newblock
\APACaddressPublisher{Oxford}{Oxford University Press}.
\PrintBackRefs{\CurrentBib}

\bibitem [\protect \citeauthoryear {%
de Jong%
\ \BBA {} Davidson%
}{%
de Jong%
\ \BBA {} Davidson%
}{%
{\protect \APACyear {2000}}%
}]{%
deJongDavidson2000}
\APACinsertmetastar {%
deJongDavidson2000}%
\begin{APACrefauthors}%
de Jong, R\BPBI M.%
\BCBT {}\ \BBA {} Davidson, J.%
\end{APACrefauthors}%
\unskip\
\newblock
\APACrefYearMonthDay{2000}{}{}.
\newblock
{\BBOQ}\APACrefatitle {Consistency of Kernel Estimators of Heteroscedastic and
  Autocorrelated Covariance Matrices} {Consistency of kernel estimators of
  heteroscedastic and autocorrelated covariance matrices}.{\BBCQ}
\newblock
\APACjournalVolNumPages{Econometrica}{68}{2}{407--423}.
\newblock
\begin{APACrefDOI} \doi{10.1111/1468-0262.00115} \end{APACrefDOI}
\PrintBackRefs{\CurrentBib}

\bibitem [\protect \citeauthoryear {%
Delbaen%
\ \BBA {} Schachermayer%
}{%
Delbaen%
\ \BBA {} Schachermayer%
}{%
{\protect \APACyear {1994}}%
}]{%
DelbaenSchachermayer1994}
\APACinsertmetastar {%
DelbaenSchachermayer1994}%
\begin{APACrefauthors}%
Delbaen, F.%
\BCBT {}\ \BBA {} Schachermayer, W.%
\end{APACrefauthors}%
\unskip\
\newblock
\APACrefYearMonthDay{1994}{}{}.
\newblock
{\BBOQ}\APACrefatitle {A General Version of the Fundamental Theorem of Asset
  Pricing} {A general version of the fundamental theorem of asset
  pricing}.{\BBCQ}
\newblock
\APACjournalVolNumPages{Mathematische Annalen}{300}{}{463--520}.
\newblock
\begin{APACrefDOI} \doi{10.1007/BF01450498} \end{APACrefDOI}
\PrintBackRefs{\CurrentBib}

\bibitem [\protect \citeauthoryear {%
Dunsmuir%
\ \BBA {} Hannan%
}{%
Dunsmuir%
\ \BBA {} Hannan%
}{%
{\protect \APACyear {1976}}%
}]{%
DunsmuirHannan1976}
\APACinsertmetastar {%
DunsmuirHannan1976}%
\begin{APACrefauthors}%
Dunsmuir, W.%
\BCBT {}\ \BBA {} Hannan, E\BPBI J.%
\end{APACrefauthors}%
\unskip\
\newblock
\APACrefYearMonthDay{1976}{}{}.
\newblock
{\BBOQ}\APACrefatitle {Vector Linear Time Series Models} {Vector linear time
  series models}.{\BBCQ}
\newblock
\APACjournalVolNumPages{Advances in Applied Probability}{8}{2}{339--364}.
\PrintBackRefs{\CurrentBib}

\bibitem [\protect \citeauthoryear {%
Folland%
}{%
Folland%
}{%
{\protect \APACyear {1999}}%
}]{%
Folland1999}
\APACinsertmetastar {%
Folland1999}%
\begin{APACrefauthors}%
Folland, G\BPBI B.%
\end{APACrefauthors}%
\unskip\
\newblock
\APACrefYear{1999}.
\newblock
\APACrefbtitle {Real Analysis: Modern Techniques and Their Applications} {Real
  analysis: Modern techniques and their applications}\ (\PrintOrdinal{2nd}\
  \BEd).
\newblock
\APACaddressPublisher{New York}{Wiley}.
\PrintBackRefs{\CurrentBib}

\bibitem [\protect \citeauthoryear {%
Francq%
\ \BBA {} Zako{\"i}an%
}{%
Francq%
\ \BBA {} Zako{\"i}an%
}{%
{\protect \APACyear {1998}}%
}]{%
FrancqZakoian1998}
\APACinsertmetastar {%
FrancqZakoian1998}%
\begin{APACrefauthors}%
Francq, C.%
\BCBT {}\ \BBA {} Zako{\"i}an, J\BHBI M.%
\end{APACrefauthors}%
\unskip\
\newblock
\APACrefYearMonthDay{1998}{}{}.
\newblock
{\BBOQ}\APACrefatitle {Estimating Linear Representations of Nonlinear
  Processes} {Estimating linear representations of nonlinear processes}.{\BBCQ}
\newblock
\APACjournalVolNumPages{Journal of Statistical Planning and
  Inference}{68}{1}{145--165}.
\PrintBackRefs{\CurrentBib}

\bibitem [\protect \citeauthoryear {%
Gallant%
\ \BBA {} Tauchen%
}{%
Gallant%
\ \BBA {} Tauchen%
}{%
{\protect \APACyear {1996}}%
}]{%
GallantTauchen1996}
\APACinsertmetastar {%
GallantTauchen1996}%
\begin{APACrefauthors}%
Gallant, A\BPBI R.%
\BCBT {}\ \BBA {} Tauchen, G.%
\end{APACrefauthors}%
\unskip\
\newblock
\APACrefYearMonthDay{1996}{}{}.
\newblock
{\BBOQ}\APACrefatitle {Which Moments to Match?} {Which moments to
  match?}{\BBCQ}
\newblock
\APACjournalVolNumPages{Econometric Theory}{12}{4}{657--681}.
\PrintBackRefs{\CurrentBib}

\bibitem [\protect \citeauthoryear {%
Godambe%
\ \BBA {} Thompson%
}{%
Godambe%
\ \BBA {} Thompson%
}{%
{\protect \APACyear {1989}}%
}]{%
GodambeThompson1989}
\APACinsertmetastar {%
GodambeThompson1989}%
\begin{APACrefauthors}%
Godambe, V\BPBI P.%
\BCBT {}\ \BBA {} Thompson, M\BPBI E.%
\end{APACrefauthors}%
\unskip\
\newblock
\APACrefYearMonthDay{1989}{}{}.
\newblock
{\BBOQ}\APACrefatitle {An Extension of Quasi-Likelihood Estimation} {An
  extension of quasi-likelihood estimation}.{\BBCQ}
\newblock
\APACjournalVolNumPages{Journal of Statistical Planning and
  Inference}{22}{}{137--152}.
\newblock
\begin{APACrefDOI} \doi{10.1016/0378-3758(89)90106-7} \end{APACrefDOI}
\PrintBackRefs{\CurrentBib}

\bibitem [\protect \citeauthoryear {%
Gray%
}{%
Gray%
}{%
{\protect \APACyear {2006}}%
}]{%
Gray2006}
\APACinsertmetastar {%
Gray2006}%
\begin{APACrefauthors}%
Gray, R\BPBI M.%
\end{APACrefauthors}%
\unskip\
\newblock
\APACrefYearMonthDay{2006}{}{}.
\newblock
{\BBOQ}\APACrefatitle {Toeplitz and Circulant Matrices: A Review} {Toeplitz and
  circulant matrices: A review}.{\BBCQ}
\newblock
\APACjournalVolNumPages{Foundations and Trends in Communications and
  Information Theory}{2}{3}{155--239}.
\newblock
\begin{APACrefDOI} \doi{10.1561/0100000006} \end{APACrefDOI}
\PrintBackRefs{\CurrentBib}

\bibitem [\protect \citeauthoryear {%
Hall%
\ \BBA {} Heyde%
}{%
Hall%
\ \BBA {} Heyde%
}{%
{\protect \APACyear {1980}}%
}]{%
HallHeyde1980}
\APACinsertmetastar {%
HallHeyde1980}%
\begin{APACrefauthors}%
Hall, P.%
\BCBT {}\ \BBA {} Heyde, C\BPBI C.%
\end{APACrefauthors}%
\unskip\
\newblock
\APACrefYear{1980}.
\newblock
\APACrefbtitle {Martingale Limit Theory and Its Application} {Martingale limit
  theory and its application}.
\newblock
\APACaddressPublisher{New York}{Academic Press}.
\PrintBackRefs{\CurrentBib}

\bibitem [\protect \citeauthoryear {%
Hannan%
}{%
Hannan%
}{%
{\protect \APACyear {1973}}%
}]{%
Hannan1973}
\APACinsertmetastar {%
Hannan1973}%
\begin{APACrefauthors}%
Hannan, E\BPBI J.%
\end{APACrefauthors}%
\unskip\
\newblock
\APACrefYearMonthDay{1973}{}{}.
\newblock
{\BBOQ}\APACrefatitle {The Asymptotic Theory of Linear Time-Series Models} {The
  asymptotic theory of linear time-series models}.{\BBCQ}
\newblock
\APACjournalVolNumPages{Journal of Applied Probability}{10}{1}{130--145}.
\newblock
\APACrefnote{Correction: vol.~10, no.~4, p.~913}
\newblock
\begin{APACrefDOI} \doi{10.2307/3212501} \end{APACrefDOI}
\PrintBackRefs{\CurrentBib}

\bibitem [\protect \citeauthoryear {%
Hansen%
}{%
Hansen%
}{%
{\protect \APACyear {1982}}%
}]{%
Hansen1982}
\APACinsertmetastar {%
Hansen1982}%
\begin{APACrefauthors}%
Hansen, L\BPBI P.%
\end{APACrefauthors}%
\unskip\
\newblock
\APACrefYearMonthDay{1982}{}{}.
\newblock
{\BBOQ}\APACrefatitle {Large Sample Properties of Generalized Method of Moments
  Estimators} {Large sample properties of generalized method of moments
  estimators}.{\BBCQ}
\newblock
\APACjournalVolNumPages{Econometrica}{50}{4}{1029--1054}.
\PrintBackRefs{\CurrentBib}

\bibitem [\protect \citeauthoryear {%
Hansen%
\ \BBA {} Sargent%
}{%
Hansen%
\ \BBA {} Sargent%
}{%
{\protect \APACyear {2019}}%
}]{%
Hansen2019}
\APACinsertmetastar {%
Hansen2019}%
\begin{APACrefauthors}%
Hansen, L\BPBI P.%
\BCBT {}\ \BBA {} Sargent, T\BPBI J.%
\end{APACrefauthors}%
\unskip\
\newblock
\APACrefYearMonthDay{2019}{}{}.
\newblock
{\BBOQ}\APACrefatitle {Lecture notes on least squares prediction theory}
  {Lecture notes on least squares prediction theory}.{\BBCQ}
\newblock
\BIn{} \APACrefbtitle {Rational Expectations Econometrics} {Rational
  expectations econometrics}\ (\BPGS\ 13--44).
\newblock
\APACaddressPublisher{}{CRC Press}.
\PrintBackRefs{\CurrentBib}

\bibitem [\protect \citeauthoryear {%
Harvey%
, Ruiz%
\BCBL {}\ \BBA {} Shephard%
}{%
Harvey%
\ \protect \BOthers {.}}{%
{\protect \APACyear {1994}}%
}]{%
HarveyRuizShephard1994}
\APACinsertmetastar {%
HarveyRuizShephard1994}%
\begin{APACrefauthors}%
Harvey, A.%
, Ruiz, E.%
\BCBL {}\ \BBA {} Shephard, N.%
\end{APACrefauthors}%
\unskip\
\newblock
\APACrefYearMonthDay{1994}{}{}.
\newblock
{\BBOQ}\APACrefatitle {Multivariate Stochastic Variance Models} {Multivariate
  stochastic variance models}.{\BBCQ}
\newblock
\APACjournalVolNumPages{The Review of Economic Studies}{61}{2}{247--264}.
\PrintBackRefs{\CurrentBib}

\bibitem [\protect \citeauthoryear {%
Heston%
}{%
Heston%
}{%
{\protect \APACyear {1993}}%
}]{%
Heston1993}
\APACinsertmetastar {%
Heston1993}%
\begin{APACrefauthors}%
Heston, S\BPBI L.%
\end{APACrefauthors}%
\unskip\
\newblock
\APACrefYearMonthDay{1993}{}{}.
\newblock
{\BBOQ}\APACrefatitle {A Closed-Form Solution for Options with Stochastic
  Volatility with Applications to Bond and Currency Options} {A closed-form
  solution for options with stochastic volatility with applications to bond and
  currency options}.{\BBCQ}
\newblock
\APACjournalVolNumPages{Review of Financial Studies}{6}{2}{327--343}.
\PrintBackRefs{\CurrentBib}

\bibitem [\protect \citeauthoryear {%
Hosoya%
\ \BBA {} Taniguchi%
}{%
Hosoya%
\ \BBA {} Taniguchi%
}{%
{\protect \APACyear {1982}}%
}]{%
HosoyaTaniguchi1982}
\APACinsertmetastar {%
HosoyaTaniguchi1982}%
\begin{APACrefauthors}%
Hosoya, Y.%
\BCBT {}\ \BBA {} Taniguchi, M.%
\end{APACrefauthors}%
\unskip\
\newblock
\APACrefYearMonthDay{1982}{}{}.
\newblock
{\BBOQ}\APACrefatitle {A Central Limit Theorem for Stationary Processes and the
  Parameter Estimation of Linear Processes} {A central limit theorem for
  stationary processes and the parameter estimation of linear
  processes}.{\BBCQ}
\newblock
\APACjournalVolNumPages{The Annals of Statistics}{10}{1}{132--153}.
\PrintBackRefs{\CurrentBib}

\bibitem [\protect \citeauthoryear {%
Inoue%
}{%
Inoue%
}{%
{\protect \APACyear {2008}}%
}]{%
Inoue2008}
\APACinsertmetastar {%
Inoue2008}%
\begin{APACrefauthors}%
Inoue, A.%
\end{APACrefauthors}%
\unskip\
\newblock
\APACrefYearMonthDay{2008}{}{}.
\newblock
{\BBOQ}\APACrefatitle {{AR} and {MA} Representation of Partial Autocorrelation
  Functions, with Applications} {{AR} and {MA} representation of partial
  autocorrelation functions, with applications}.{\BBCQ}
\newblock
\APACjournalVolNumPages{Probability Theory and Related
  Fields}{140}{3--4}{523--551}.
\newblock
\begin{APACrefDOI} \doi{10.1007/s00440-007-0074-1} \end{APACrefDOI}
\PrintBackRefs{\CurrentBib}

\bibitem [\protect \citeauthoryear {%
Inoue%
\ \BBA {} Kasahara%
}{%
Inoue%
\ \BBA {} Kasahara%
}{%
{\protect \APACyear {2006}}%
}]{%
InoueKasahara2006}
\APACinsertmetastar {%
InoueKasahara2006}%
\begin{APACrefauthors}%
Inoue, A.%
\BCBT {}\ \BBA {} Kasahara, Y.%
\end{APACrefauthors}%
\unskip\
\newblock
\APACrefYearMonthDay{2006}{}{}.
\newblock
{\BBOQ}\APACrefatitle {Explicit Representation of Finite Predictor Coefficients
  and its Applications} {Explicit representation of finite predictor
  coefficients and its applications}.{\BBCQ}
\newblock
\APACjournalVolNumPages{The Annals of Statistics}{34}{2}{973--993}.
\PrintBackRefs{\CurrentBib}

\bibitem [\protect \citeauthoryear {%
Jesus%
\ \BBA {} Chandler%
}{%
Jesus%
\ \BBA {} Chandler%
}{%
{\protect \APACyear {2017}}%
}]{%
JesusChandler2017}
\APACinsertmetastar {%
JesusChandler2017}%
\begin{APACrefauthors}%
Jesus, J.%
\BCBT {}\ \BBA {} Chandler, R\BPBI E.%
\end{APACrefauthors}%
\unskip\
\newblock
\APACrefYearMonthDay{2017}{}{}.
\newblock
{\BBOQ}\APACrefatitle {Inference with the {W}hittle Likelihood: A Tractable
  Approach Using Estimating Functions} {Inference with the {W}hittle
  likelihood: A tractable approach using estimating functions}.{\BBCQ}
\newblock
\APACjournalVolNumPages{Journal of Time Series Analysis}{38}{2}{204--224}.
\PrintBackRefs{\CurrentBib}

\bibitem [\protect \citeauthoryear {%
Jia%
, Kechagias%
, Livsey%
, Lund%
\BCBL {}\ \BBA {} Pipiras%
}{%
Jia%
\ \protect \BOthers {.}}{%
{\protect \APACyear {2023}}%
}]{%
Jia2023}
\APACinsertmetastar {%
Jia2023}%
\begin{APACrefauthors}%
Jia, Y.%
, Kechagias, S.%
, Livsey, J.%
, Lund, R.%
\BCBL {}\ \BBA {} Pipiras, V.%
\end{APACrefauthors}%
\unskip\
\newblock
\APACrefYearMonthDay{2023}{}{}.
\newblock
{\BBOQ}\APACrefatitle {Latent {G}aussian Count Time Series} {Latent {G}aussian
  count time series}.{\BBCQ}
\newblock
\APACjournalVolNumPages{Journal of the American Statistical
  Association}{118}{541}{596--606}.
\PrintBackRefs{\CurrentBib}

\bibitem [\protect \citeauthoryear {%
Kreiss%
, Paparoditis%
\BCBL {}\ \BBA {} Politis%
}{%
Kreiss%
\ \protect \BOthers {.}}{%
{\protect \APACyear {2011}}%
}]{%
KPP2011}
\APACinsertmetastar {%
KPP2011}%
\begin{APACrefauthors}%
Kreiss, J\BHBI P.%
, Paparoditis, E.%
\BCBL {}\ \BBA {} Politis, D\BPBI N.%
\end{APACrefauthors}%
\unskip\
\newblock
\APACrefYearMonthDay{2011}{}{}.
\newblock
{\BBOQ}\APACrefatitle {On the Range of Validity of the Autoregressive Sieve
  Bootstrap} {On the range of validity of the autoregressive sieve
  bootstrap}.{\BBCQ}
\newblock
\APACjournalVolNumPages{Annals of Statistics}{39}{4}{2103--2130}.
\PrintBackRefs{\CurrentBib}

\bibitem [\protect \citeauthoryear {%
Li%
, Wells%
\BCBL {}\ \BBA {} Yu%
}{%
Li%
\ \protect \BOthers {.}}{%
{\protect \APACyear {2008}}%
}]{%
LiWellsYu2008}
\APACinsertmetastar {%
LiWellsYu2008}%
\begin{APACrefauthors}%
Li, H.%
, Wells, M\BPBI T.%
\BCBL {}\ \BBA {} Yu, C\BPBI L.%
\end{APACrefauthors}%
\unskip\
\newblock
\APACrefYearMonthDay{2008}{}{}.
\newblock
{\BBOQ}\APACrefatitle {A {B}ayesian Analysis of Return Dynamics with {L}\'evy
  Jumps} {A {B}ayesian analysis of return dynamics with {L}\'evy jumps}.{\BBCQ}
\newblock
\APACjournalVolNumPages{Review of Financial Studies}{21}{5}{2345--2378}.
\PrintBackRefs{\CurrentBib}

\bibitem [\protect \citeauthoryear {%
Livsey%
, Lund%
, Kechagias%
\BCBL {}\ \BBA {} Pipiras%
}{%
Livsey%
\ \protect \BOthers {.}}{%
{\protect \APACyear {2018}}%
}]{%
Livsey2018}
\APACinsertmetastar {%
Livsey2018}%
\begin{APACrefauthors}%
Livsey, J.%
, Lund, R.%
, Kechagias, S.%
\BCBL {}\ \BBA {} Pipiras, V.%
\end{APACrefauthors}%
\unskip\
\newblock
\APACrefYearMonthDay{2018}{}{}.
\newblock
{\BBOQ}\APACrefatitle {Multivariate integer-valued time series with flexible
  autocovariances and their application to major hurricane counts}
  {Multivariate integer-valued time series with flexible autocovariances and
  their application to major hurricane counts}.{\BBCQ}
\newblock
\APACjournalVolNumPages{The Annals of Applied Statistics}{12}{1}{408--431}.
\newblock
\begin{APACrefDOI} \doi{10.1214/17-AOAS1098} \end{APACrefDOI}
\PrintBackRefs{\CurrentBib}

\bibitem [\protect \citeauthoryear {%
Meyer%
\ \BBA {} Kreiss%
}{%
Meyer%
\ \BBA {} Kreiss%
}{%
{\protect \APACyear {2015}}%
}]{%
MeyerKreiss2015}
\APACinsertmetastar {%
MeyerKreiss2015}%
\begin{APACrefauthors}%
Meyer, M.%
\BCBT {}\ \BBA {} Kreiss, J\BHBI P.%
\end{APACrefauthors}%
\unskip\
\newblock
\APACrefYearMonthDay{2015}{}{}.
\newblock
{\BBOQ}\APACrefatitle {On the Vector Autoregressive Sieve Bootstrap} {On the
  vector autoregressive sieve bootstrap}.{\BBCQ}
\newblock
\APACjournalVolNumPages{Journal of Time Series Analysis}{36}{3}{377--397}.
\PrintBackRefs{\CurrentBib}

\bibitem [\protect \citeauthoryear {%
Monroe%
}{%
Monroe%
}{%
{\protect \APACyear {1978}}%
}]{%
Monroe1978}
\APACinsertmetastar {%
Monroe1978}%
\begin{APACrefauthors}%
Monroe, I.%
\end{APACrefauthors}%
\unskip\
\newblock
\APACrefYearMonthDay{1978}{}{}.
\newblock
{\BBOQ}\APACrefatitle {Processes that can be Embedded in {B}rownian Motion}
  {Processes that can be embedded in {B}rownian motion}.{\BBCQ}
\newblock
\APACjournalVolNumPages{The Annals of Probability}{6}{1}{42--56}.
\PrintBackRefs{\CurrentBib}

\bibitem [\protect \citeauthoryear {%
Newey%
\ \BBA {} West%
}{%
Newey%
\ \BBA {} West%
}{%
{\protect \APACyear {1987}}%
}]{%
NeweyWest1987}
\APACinsertmetastar {%
NeweyWest1987}%
\begin{APACrefauthors}%
Newey, W\BPBI K.%
\BCBT {}\ \BBA {} West, K\BPBI D.%
\end{APACrefauthors}%
\unskip\
\newblock
\APACrefYearMonthDay{1987}{}{}.
\newblock
{\BBOQ}\APACrefatitle {A Simple, Positive Semi-Definite, Heteroskedasticity and
  Autocorrelation Consistent Covariance Matrix} {A simple, positive
  semi-definite, heteroskedasticity and autocorrelation consistent covariance
  matrix}.{\BBCQ}
\newblock
\APACjournalVolNumPages{Econometrica}{55}{3}{703--708}.
\PrintBackRefs{\CurrentBib}

\bibitem [\protect \citeauthoryear {%
Pourahmadi%
}{%
Pourahmadi%
}{%
{\protect \APACyear {2001}}%
}]{%
Pourahmadi2001}
\APACinsertmetastar {%
Pourahmadi2001}%
\begin{APACrefauthors}%
Pourahmadi, M.%
\end{APACrefauthors}%
\unskip\
\newblock
\APACrefYear{2001}.
\newblock
\APACrefbtitle {Foundations of Time Series Analysis and Prediction Theory}
  {Foundations of time series analysis and prediction theory}.
\newblock
\APACaddressPublisher{New York}{Wiley}.
\PrintBackRefs{\CurrentBib}

\bibitem [\protect \citeauthoryear {%
Qu%
\ \BBA {} Tkachenko%
}{%
Qu%
\ \BBA {} Tkachenko%
}{%
{\protect \APACyear {2012}}%
}]{%
QuTkachenko2012}
\APACinsertmetastar {%
QuTkachenko2012}%
\begin{APACrefauthors}%
Qu, Z.%
\BCBT {}\ \BBA {} Tkachenko, D.%
\end{APACrefauthors}%
\unskip\
\newblock
\APACrefYearMonthDay{2012}{}{}.
\newblock
{\BBOQ}\APACrefatitle {Identification and frequency domain quasi-maximum
  likelihood estimation of linearized dynamic stochastic general equilibrium
  models} {Identification and frequency domain quasi-maximum likelihood
  estimation of linearized dynamic stochastic general equilibrium
  models}.{\BBCQ}
\newblock
\APACjournalVolNumPages{Quantitative Economics}{3}{1}{95--132}.
\PrintBackRefs{\CurrentBib}

\bibitem [\protect \citeauthoryear {%
Ranga~Rao%
}{%
Ranga~Rao%
}{%
{\protect \APACyear {1962}}%
}]{%
RangaRao1962}
\APACinsertmetastar {%
RangaRao1962}%
\begin{APACrefauthors}%
Ranga~Rao, R.%
\end{APACrefauthors}%
\unskip\
\newblock
\APACrefYearMonthDay{1962}{}{}.
\newblock
{\BBOQ}\APACrefatitle {Relations between Weak and Uniform Convergence of
  Measures with Applications} {Relations between weak and uniform convergence
  of measures with applications}.{\BBCQ}
\newblock
\APACjournalVolNumPages{The Annals of Mathematical
  Statistics}{33}{2}{659--680}.
\PrintBackRefs{\CurrentBib}

\bibitem [\protect \citeauthoryear {%
Rodriguez-Iturbe%
, Cox%
\BCBL {}\ \BBA {} Isham%
}{%
Rodriguez-Iturbe%
\ \protect \BOthers {.}}{%
{\protect \APACyear {1987}}%
}]{%
RodriguezIturbeCoxIsham1987}
\APACinsertmetastar {%
RodriguezIturbeCoxIsham1987}%
\begin{APACrefauthors}%
Rodriguez-Iturbe, I.%
, Cox, D\BPBI R.%
\BCBL {}\ \BBA {} Isham, V.%
\end{APACrefauthors}%
\unskip\
\newblock
\APACrefYearMonthDay{1987}{}{}.
\newblock
{\BBOQ}\APACrefatitle {Some Models for Rainfall Based on Stochastic Point
  Processes} {Some models for rainfall based on stochastic point
  processes}.{\BBCQ}
\newblock
\APACjournalVolNumPages{Proceedings of the Royal Society of London. Series
  A}{410}{1839}{269--288}.
\PrintBackRefs{\CurrentBib}

\bibitem [\protect \citeauthoryear {%
Rosenblatt%
}{%
Rosenblatt%
}{%
{\protect \APACyear {1956}}%
}]{%
Rosenblatt1956}
\APACinsertmetastar {%
Rosenblatt1956}%
\begin{APACrefauthors}%
Rosenblatt, M.%
\end{APACrefauthors}%
\unskip\
\newblock
\APACrefYearMonthDay{1956}{}{}.
\newblock
{\BBOQ}\APACrefatitle {A Central Limit Theorem and a Strong Mixing Condition}
  {A central limit theorem and a strong mixing condition}.{\BBCQ}
\newblock
\APACjournalVolNumPages{Proceedings of the National Academy of Sciences of the
  United States of America}{42}{1}{43--47}.
\newblock
\begin{APACrefDOI} \doi{10.1073/pnas.42.1.43} \end{APACrefDOI}
\PrintBackRefs{\CurrentBib}

\bibitem [\protect \citeauthoryear {%
Rudin%
}{%
Rudin%
}{%
{\protect \APACyear {1976}}%
}]{%
Rudin1976}
\APACinsertmetastar {%
Rudin1976}%
\begin{APACrefauthors}%
Rudin, W.%
\end{APACrefauthors}%
\unskip\
\newblock
\APACrefYear{1976}.
\newblock
\APACrefbtitle {Principles of Mathematical Analysis} {Principles of
  mathematical analysis}\ (\PrintOrdinal{3rd}\ \BEd).
\newblock
\APACaddressPublisher{New York}{McGraw-Hill}.
\PrintBackRefs{\CurrentBib}

\bibitem [\protect \citeauthoryear {%
Schlemm%
\ \BBA {} Stelzer%
}{%
Schlemm%
\ \BBA {} Stelzer%
}{%
{\protect \APACyear {2012}}%
}]{%
SchlemmStelzer2012}
\APACinsertmetastar {%
SchlemmStelzer2012}%
\begin{APACrefauthors}%
Schlemm, E.%
\BCBT {}\ \BBA {} Stelzer, R.%
\end{APACrefauthors}%
\unskip\
\newblock
\APACrefYearMonthDay{2012}{}{}.
\newblock
{\BBOQ}\APACrefatitle {Quasi Maximum Likelihood Estimation for Strongly Mixing
  State Space Models and Multivariate {L}{\'e}vy-Driven {CARMA} Processes}
  {Quasi maximum likelihood estimation for strongly mixing state space models
  and multivariate {L}{\'e}vy-driven {CARMA} processes}.{\BBCQ}
\newblock
\APACjournalVolNumPages{Electronic Journal of Statistics}{6}{}{2185--2234}.
\newblock
\begin{APACrefDOI} \doi{10.1214/12-EJS743} \end{APACrefDOI}
\PrintBackRefs{\CurrentBib}

\bibitem [\protect \citeauthoryear {%
Singleton%
}{%
Singleton%
}{%
{\protect \APACyear {2001}}%
}]{%
Singleton2001}
\APACinsertmetastar {%
Singleton2001}%
\begin{APACrefauthors}%
Singleton, K\BPBI J.%
\end{APACrefauthors}%
\unskip\
\newblock
\APACrefYearMonthDay{2001}{}{}.
\newblock
{\BBOQ}\APACrefatitle {Estimation of Affine Asset Pricing Models Using the
  Empirical Characteristic Function} {Estimation of affine asset pricing models
  using the empirical characteristic function}.{\BBCQ}
\newblock
\APACjournalVolNumPages{Journal of Econometrics}{102}{1}{111--141}.
\PrintBackRefs{\CurrentBib}

\bibitem [\protect \citeauthoryear {%
Subba~Rao%
\ \BBA {} Yang%
}{%
Subba~Rao%
\ \BBA {} Yang%
}{%
{\protect \APACyear {2021}}%
}]{%
SubbaRaoYang2021}
\APACinsertmetastar {%
SubbaRaoYang2021}%
\begin{APACrefauthors}%
Subba~Rao, S.%
\BCBT {}\ \BBA {} Yang, J.%
\end{APACrefauthors}%
\unskip\
\newblock
\APACrefYearMonthDay{2021}{}{}.
\newblock
{\BBOQ}\APACrefatitle {Reconciling the {G}aussian and {W}hittle Likelihood with
  an Application to Estimation in the Frequency Domain} {Reconciling the
  {G}aussian and {W}hittle likelihood with an application to estimation in the
  frequency domain}.{\BBCQ}
\newblock
\APACjournalVolNumPages{The Annals of Statistics}{49}{5}{2774--2802}.
\newblock
\APACrefnote{Theorem and equation numbers cited refer to arXiv:2001.06966v3}
\newblock
\begin{APACrefDOI} \doi{10.1214/21-AOS2055} \end{APACrefDOI}
\PrintBackRefs{\CurrentBib}

\bibitem [\protect \citeauthoryear {%
Varin%
, Reid%
\BCBL {}\ \BBA {} Firth%
}{%
Varin%
\ \protect \BOthers {.}}{%
{\protect \APACyear {2011}}%
}]{%
VarinReidFirth2011}
\APACinsertmetastar {%
VarinReidFirth2011}%
\begin{APACrefauthors}%
Varin, C.%
, Reid, N.%
\BCBL {}\ \BBA {} Firth, D.%
\end{APACrefauthors}%
\unskip\
\newblock
\APACrefYearMonthDay{2011}{}{}.
\newblock
{\BBOQ}\APACrefatitle {An Overview of Composite Likelihood Methods} {An
  overview of composite likelihood methods}.{\BBCQ}
\newblock
\APACjournalVolNumPages{Statistica Sinica}{21}{1}{5--42}.
\PrintBackRefs{\CurrentBib}

\bibitem [\protect \citeauthoryear {%
Wang%
, Wooldridge%
\BCBL {}\ \BBA {} Xu%
}{%
Wang%
\ \protect \BOthers {.}}{%
{\protect \APACyear {2025}}%
}]{%
WangWooldridgeXu2025}
\APACinsertmetastar {%
WangWooldridgeXu2025}%
\begin{APACrefauthors}%
Wang, W.%
, Wooldridge, J\BPBI M.%
\BCBL {}\ \BBA {} Xu, M.%
\end{APACrefauthors}%
\unskip\
\newblock
\APACrefYearMonthDay{2025}{}{}.
\newblock
{\BBOQ}\APACrefatitle {Improved Estimation of Dynamic Models of Conditional
  Means and Variances} {Improved estimation of dynamic models of conditional
  means and variances}.{\BBCQ}
\newblock
\APACjournalVolNumPages{Journal of Time Series Analysis}{46}{3}{458--490}.
\PrintBackRefs{\CurrentBib}

\bibitem [\protect \citeauthoryear {%
White%
}{%
White%
}{%
{\protect \APACyear {1982}}%
}]{%
White1982}
\APACinsertmetastar {%
White1982}%
\begin{APACrefauthors}%
White, H.%
\end{APACrefauthors}%
\unskip\
\newblock
\APACrefYearMonthDay{1982}{}{}.
\newblock
{\BBOQ}\APACrefatitle {Maximum Likelihood Estimation of Misspecified Models}
  {Maximum likelihood estimation of misspecified models}.{\BBCQ}
\newblock
\APACjournalVolNumPages{Econometrica}{50}{1}{1--25}.
\PrintBackRefs{\CurrentBib}

\bibitem [\protect \citeauthoryear {%
White%
}{%
White%
}{%
{\protect \APACyear {1994}}%
}]{%
White1996}
\APACinsertmetastar {%
White1996}%
\begin{APACrefauthors}%
White, H.%
\end{APACrefauthors}%
\unskip\
\newblock
\APACrefYear{1994}.
\newblock
\APACrefbtitle {Estimation, Inference and Specification Analysis} {Estimation,
  inference and specification analysis}\ (\BNUM~22).
\newblock
\APACaddressPublisher{Cambridge}{Cambridge University Press}.
\newblock
\APACrefnote{Paperback edition 1996}
\PrintBackRefs{\CurrentBib}

\bibitem [\protect \citeauthoryear {%
Whittle%
}{%
Whittle%
}{%
{\protect \APACyear {1953}}%
}]{%
Whittle1953}
\APACinsertmetastar {%
Whittle1953}%
\begin{APACrefauthors}%
Whittle, P.%
\end{APACrefauthors}%
\unskip\
\newblock
\APACrefYearMonthDay{1953}{}{}.
\newblock
{\BBOQ}\APACrefatitle {Estimation and Information in Stationary Time Series}
  {Estimation and information in stationary time series}.{\BBCQ}
\newblock
\APACjournalVolNumPages{Arkiv f{\"o}r Matematik}{2}{5}{423--434}.
\PrintBackRefs{\CurrentBib}

\end{thebibliography}

\clearpage
\setcounter{section}{0}
\setcounter{equation}{0}
\renewcommand{\thesection}{S\arabic{section}}
\renewcommand{\theHsection}{S\arabic{section}}
\makeatletter
\@ifundefined{c@suppthm}{\newcounter{suppthm}}{\setcounter{suppthm}{0}}
\@addtoreset{suppthm}{section}
\renewcommand{\thesuppthm}{\thesection.\arabic{suppthm}}
\expandafter\def\csname theHsuppthm\endcsname{S\arabic{section}.\arabic{suppthm}}
\def\supp@share#1{%
  \@ifundefined{c@#1}{}{\expandafter\global\expandafter\let\csname c@#1\endcsname\c@suppthm}%
  \expandafter\gdef\csname the#1\endcsname{\thesection.\arabic{suppthm}}%
  \expandafter\gdef\csname theH#1\endcsname{S\arabic{section}.\arabic{suppthm}}}
\supp@share{theorem}\supp@share{proposition}\supp@share{lemma}\supp@share{corollary}
\supp@share{definition}\supp@share{example}\supp@share{remark}
\@addtoreset{table}{section}
\renewcommand{\thetable}{\thesection.\arabic{table}}
\expandafter\def\csname theHtable\endcsname{S\arabic{section}.\arabic{table}}
\expandafter\def\csname theHequation\endcsname{S\arabic{section}.\arabic{equation}}
\makeatother

\begin{center}
{\Large\bfseries Supplementary Material on\\[2pt]
``Gaussian Quasi-Maximum Likelihood When the Mean and the Autocovariances Share Parameters''}\\[6pt]
Anders Norlyk\\[2pt]
\textit{Department of Economics and Business Economics and CoRE, Aarhus University}
\end{center}
\medskip

\noindent
In this supplement, we prove the lemmas behind the proofs of \Cref{app:proofs} of the main text and give the
material referred to there. In \Cref{app:toolkit}, we collect deterministic facts about the prediction coefficients
of the model, uniform in $\theta$, which lead to the uniform Baxter inequality (\Cref{lem:baxter-main} of the main
text). In \Cref{app:likelihood}, we compare the feasible likelihood contributions with their stationary
infinite-past versions. \Cref{app:consistency} proves the uniform convergence and the identification behind
\Cref{thm:consistency}, and \Cref{app:normality} gives the lemmas for the mean value argument behind
\Cref{thm:normality}. In
\Cref{sec:supp-examples}, we verify the assumptions for the examples (\Cref{prop:rain-verification}). Lastly, \Cref{app:empirical}
complements the application and the simulations. Numbers of the form S$k.n$ refer to this supplement, and all other numbers to the main
text. We state the standing assumptions at the start of \Cref{app:toolkit}.

\section{Prediction theory and the uniform Baxter inequality}\label{app:toolkit}

Since our proofs work with the prediction coefficients of the model, we first recall classical prediction theory in
the form we need, following \citet{Bingham2012} and \citet{Pourahmadi2001}. Throughout the supplement, we work under
\Cref{ass:A1,ass:A2,ass:A3}. Where a statement involves derivatives with respect to $\theta$ (of $\gamma_\theta$,
$\mu$, $\chi_m$, $\psi_j$, $\phi_j$, $\phi_{n,j}$, $\Omega_t$, $\ell_t$, \dots), we assume \Cref{ass:A1p,ass:A2p} in
addition, and where it involves second derivatives, we also assume \Cref{ass:A1pp,ass:A2pp}.

For each $\theta\in\Theta$, let $X=\{X_t\}_{t\in\Z}$ be a zero-mean stationary process under a probability measure
$\mathbb Q_\theta$, with the autocovariance function $\gamma_\theta$ of \Cref{sec:QML}. In this section, we write $L^2$
for $L^2(\mathbb Q_\theta)$, with norm $\|\cdot\|_{L^2}$. We underline that $X$ is a model process and not the
centered data, since away from $\theta_0$ the data centered at $\mu(\theta)$ need not have the autocovariances $\gamma_\theta$. For instance, $X$ can
be a Gaussian process or, for $\theta=\theta_0$, the centered data $Z_t-\mu(\theta_0)$ under $P_{\theta_0}$. By
spectral factorization, $X$ is purely nondeterministic and has the Wold representation
\begin{equation}\label{eq:wold}
 X_t=\sum_{k=0}^{\infty}\psi_k(\theta)\varepsilon_{t-k},
 \qquad \psi_0(\theta)=1,\qquad
 \sum_{k=0}^{\infty}\psi_k(\theta)^2<\infty,
\end{equation}
and the inverse representation
\begin{equation}\label{eq:AR-inf}
 \varepsilon_t=X_t-\sum_{j=1}^{\infty}\phi_j(\theta)X_{t-j}.
\end{equation}
The sums converge in $L^2$, and the coefficients $\phi_j(\theta)$ are absolutely summable, as we verify below. The
innovations $\varepsilon_t$ are the errors of linear projection onto the infinite past, with the variance
$\Omega^\infty(\theta)$ of \eqref{eq:Minf}, but they need not be independent.

Besides the envelopes $\bar\gamma$, $\bar\gamma'$, $\bar\mu'$, $\bar\gamma''$ and $\bar\mu''$ of
\Cref{ass:A2,ass:A2p,ass:A2pp}, we use the envelope of the mean and three suprema over the lags,
\begin{equation}\label{eq:envelopes}
  \bar\mu:=\sup_{\theta\in\Theta}|\mu(\theta)|,\qquad
  \bar\gamma_\infty:=\sup_h\bar\gamma(h),\qquad
  \bar\gamma'_\infty:=\sup_h\bar\gamma'(h),\qquad
  \bar\gamma''_\infty:=\sup_h\bar\gamma''(h).
\end{equation}

We write $\partial_\lambda$ for derivatives with respect to the frequency $\lambda$. Further, we write
$\Hsp_{[a,b]}:=\overline{\operatorname{sp}}\{X_t:a\le t\le b\}\subset L^2$ and $P_{[a,b]}$ for the orthogonal
projection onto it, where $a=-\infty$ is allowed. The choice of $X$ does not matter. Indeed, the Kolmogorov
isomorphism \citep[Thm.~1(iv)]{Bingham2012} exists for every zero-mean stationary process. It carries $X_t$ to
$e^{it\lambda}$ in $L^2(F_\theta)$, where the spectral measure $F_\theta$ of $X$ depends only on $\gamma_\theta$.
Consequently, projection coefficients and prediction-error variances are
functionals of $\gamma_\theta$ alone, and any identity that we establish for $X$ applies to the coefficients in
\eqref{eq:Mt}--\eqref{eq:Minf}.

Next, we relate \Cref{ass:A3} to the spectral density. Since $\gamma_\theta$ is absolutely summable under
\Cref{ass:A2}, the spectral density $f_\theta$ of \Cref{sec:QML} satisfies
$\gamma_\theta(h)=\int_{-\pi}^{\pi}e^{ih\lambda}f_\theta(\lambda)\,d\lambda$. As $t\to\infty$, the smallest eigenvalue
of the Toeplitz matrix $\Sigma_t(\theta)$ tends to the minimum of $2\pi f_\theta$ \citep[Cor.~4.2]{Gray2006}.
Since this eigenvalue is at least the constant $c$ of \Cref{ass:A3} for every $t$, we have that
\begin{equation}\label{eq:floor}
  2\pi f_\theta(\lambda)\ge c,\qquad\lambda\in[-\pi,\pi],\ \theta\in\Theta.
\end{equation}
Conversely, if $f_\theta(\lambda)\ge c_f>0$ for all $\lambda$ and all $\theta\in\Theta$, then
$\lambda_{\min}(\Sigma_t(\theta))\ge2\pi c_f$ for all $\theta$ and $t$ \citep[Lemma~4.1]{Gray2006}.
Taking $c_f=c/(2\pi)$ in this converse and combining it with \eqref{eq:floor}, we obtain the equivalence in
\Cref{rem:assumptions}(i).

By \eqref{eq:floor}, it holds that
\begin{equation}\label{eq:SZ}
    \int_{-\pi}^{\pi}\log f_\theta(\lambda)\,d\lambda>-\infty,\qquad \theta\in\Theta .
\end{equation}
The density $f_\theta$ is also bounded, and thus $\log f_\theta\in L^1$ and the outer function
\begin{equation*}
    h_\theta(z)=\exp\Bigl\{\frac{1}{2\pi}\int_{-\pi}^{\pi}\frac{e^{i\lambda}+z}{e^{i\lambda}-z}\,\log\sqrt{2\pi f_\theta(\lambda)}\,d\lambda\Bigr\},\qquad |z|<1 ,
\end{equation*}
is well defined \citep[eqn.~(10.32), Thm.~10.8(b)]{Pourahmadi2001}. Under \eqref{eq:SZ}, its radial limit
$h_\theta(e^{i\lambda}):=\lim_{r\uparrow1}h_\theta(re^{i\lambda})$ exists for almost every $\lambda$, and
$|h_\theta(e^{i\lambda})|^2=2\pi f_\theta(\lambda)$ there \citep[Sect.~2.2]{InoueKasahara2006}.

We write $c_k(\theta)$ and $a_k(\theta)$, $k\ge0$, for the coefficients of the Maclaurin series of $h_\theta$ and of
$-1/h_\theta$ on $|z|<1$. Then $c_k(\theta)=h_\theta(0)\,\psi_k(\theta)$ with $\psi_k(\theta)$ of \eqref{eq:wold}, and
$h_\theta(0)=\Omega^\infty(\theta)^{1/2}$ \citep[\S4]{Bingham2012}.

Next, we check Baxter's condition. Since $\gamma_\theta$ is absolutely summable under \Cref{ass:A2} and \eqref{eq:floor}
holds, $X$ satisfies Baxter's condition, which is condition (BC) of \citet{Inoue2008},
\[
  \sum_{k\in\Z}|\gamma_\theta(k)|<\infty\qquad\text{and}\qquad\min_{\lambda\in[-\pi,\pi]}f_\theta(\lambda)>0 .
\]
Following Theorem~4.1 of \citet{Inoue2008}, we then have that $(a_k(\theta))$ and $(c_k(\theta))$ are in $\ell^1$.
By eqs.~(1.4) and~(3.1) of \citet{InoueKasahara2006},
the AR($\infty$) representation \eqref{eq:AR-inf} of $X$ is valid, with the absolutely summable coefficients
$\phi_j(\theta)=c_0(\theta)a_j(\theta)$, $j\ge1$. Since $(c_k(\theta))\in\ell^1$, the function $h_\theta$
extends continuously to the closed disc. As $f_\theta$ is continuous and even, the proof of Theorem~5 of
\citet{Bingham2012}, with his $w$ equal to $2\pi f_\theta$, gives
\begin{equation}\label{eq:boundary}
  \bigl|h_\theta(e^{-i\lambda})\bigr|^2=2\pi f_\theta(\lambda)\qquad\text{for every }\lambda\in[-\pi,\pi].
\end{equation}
By Note~1 after that theorem, $h_\theta$ has no zeros on the closed disc.

We write $g_\theta:=2\pi f_\theta$, so that $g_\theta(\lambda)=|h_\theta(e^{-i\lambda})|^2$ by \eqref{eq:boundary}.
The cepstral coefficients \citep{BogertHealyTukey1963} are the Fourier coefficients of $\log g_\theta$,
\begin{equation}\label{eq:chi}
  \chi_m(\theta):=\frac{1}{2\pi}\int_{-\pi}^{\pi}\log g_\theta(\lambda)\,e^{-im\lambda}\,d\lambda,
  \qquad m\in\Z .
\end{equation}
They are well defined, since $\log g_\theta\in L^1$. They are real and symmetric in $m$, since $\log g_\theta$ is real
and even. Hence, they agree with the coefficients of \Cref{sec:clt}, although the exponent there has the opposite
sign.
Next, we express $h_\theta$ through the cepstral coefficients. For $|z|<1$, the kernel in the definition of $h_\theta$
has the geometric-series expansion
\[
  \frac{e^{i\lambda}+z}{e^{i\lambda}-z}=\frac{1+ze^{-i\lambda}}{1-ze^{-i\lambda}}=1+2\sum_{k\ge1}z^ke^{-ik\lambda},
\]
where the series converges uniformly in $\lambda$. Inserting it into the definition of $h_\theta$ and integrating term
by term against $\tfrac12\log g_\theta\in L^1$, we obtain by \eqref{eq:chi} that
\[
  h_\theta(z)=\exp\Bigl\{\tfrac12\chi_0(\theta)+\sum_{k=1}^{\infty}\chi_k(\theta)z^k\Bigr\},\qquad|z|<1 .
\]
Hence, $h_\theta(0)=e^{\chi_0(\theta)/2}$. By the relations of $\psi_k$ and $\phi_j$ to $c_k$ and $a_j$ above, the
Wold and autoregressive transfer functions are, on $|z|<1$,
\[
\begin{gathered}
  \sum_{k\ge0}\psi_k(\theta)z^k=\frac{h_\theta(z)}{h_\theta(0)}=\exp\Bigl\{\sum_{m\ge1}\chi_m(\theta)z^m\Bigr\},\\
  1-\sum_{j\ge1}\phi_j(\theta)z^j=\frac{h_\theta(0)}{h_\theta(z)}=\exp\Bigl\{-\sum_{m\ge1}\chi_m(\theta)z^m\Bigr\}.
\end{gathered}
\]
This is the cepstral parametrization of the Wold and autoregressive representations
\citep{Bloomfield1973}. \citet[Chap.~6--7]{Pourahmadi2001} also presents it. Differentiating the first exponential in
$z$, we find that
\[
  \sum_{k\ge1}k\psi_k(\theta)z^{k-1}=\Bigl(\sum_{m\ge1}m\chi_m(\theta)z^{m-1}\Bigr)\sum_{j\ge0}\psi_j(\theta)z^j,
  \qquad|z|<1 .
\]
Matching the coefficients of $z^{k-1}$, we obtain the recursion
\begin{equation}\label{eq:MArec}
k\,\psi_k(\theta)=\sum_{m=1}^{k}m\,\chi_m(\theta)\,\psi_{k-m}(\theta),
\qquad k\ge1,
\end{equation}
where $\psi_0(\theta)=1$. With $\phi_0(\theta):=-1$, our coefficients are related to the coefficients $c_k(\theta)$
and $a_k(\theta)$ of \citet{InoueKasahara2006} by
\begin{equation}\label{eq:h-def}
\begin{gathered}
  h_\theta(z)=c_0(\theta)\sum_{k\ge0}\psi_k(\theta)z^k,\qquad
  c_0(\theta)=h_\theta(0)=e^{\chi_0(\theta)/2},\\
  c_k(\theta)=c_0(\theta)\psi_k(\theta),\qquad
  a_k(\theta)=\frac{\phi_k(\theta)}{c_0(\theta)},\qquad k\ge0,
\end{gathered}
\end{equation}
and so, in particular, $a_0(\theta)=-1/c_0(\theta)$.

We now record the prediction-theoretic facts that we use later, for each $\theta\in\Theta$. By \Cref{ass:A2}, the
spectral measure of $X$ has the continuous density $f_\theta$, and \eqref{eq:SZ} holds. Hence, following
\S\S5.7--5.8 of \citet{Brockwell1991}, $X$ is purely nondeterministic, with Wold representation \eqref{eq:wold}. By
condition (BC) and the Yule--Walker identity below, we have that
\begin{equation}\label{eq:proj}
  P_{(-\infty,-1]}X_0=\sum_{j\ge1}\phi_j(\theta)X_{-j}
  \qquad\text{and}\qquad
  \bigl\|X_0-P_{(-\infty,-1]}X_0\bigr\|_{L^2}^2=h_\theta(0)^2=\Omega^\infty(\theta).
\end{equation}
Inserting $h_\theta(0)=e^{\chi_0(\theta)/2}$ into \eqref{eq:proj}, we obtain Kolmogorov's formula
\citep[Thm.~3]{Bingham2012} for the innovation variance,
\begin{equation}\label{eq:szego}
  \Omega^{\infty}(\theta)=e^{\chi_0(\theta)}
  =\exp\Bigl\{\frac{1}{2\pi}\int_{-\pi}^{\pi}\log\bigl(2\pi f_\theta(\lambda)\bigr)\,d\lambda\Bigr\}.
\end{equation}
Further, the residual $X_0-\sum_j\phi_j(\theta)X_{-j}$ is orthogonal to $X_{-1},X_{-2},\dots$, and so its squared
norm equals its inner product with $X_0$, which is $\gamma_\theta(0)-\sum_{j\ge1}\phi_j(\theta)\gamma_\theta(j)$. By
this Yule--Walker identity, $\Omega^\infty(\theta)$ of \eqref{eq:Minf} is the residual variance in \eqref{eq:proj}.
Finally, $\Omega_t(\theta)$ of \eqref{eq:Omegat} is the residual variance of the projection of $X_0$ onto
$\Hsp_{[-(t-1),-1]}$. This space grows with $t$, and thus $\Omega_t(\theta)$ is nonincreasing in $t$. Following
Lemma~4.1 of \citet{Hansen2019}, its limit is $\Omega^\infty(\theta)$, and we have that
\begin{equation}\label{eq:monotone}
  \Omega_t(\theta)\ \downarrow\ \Omega^{\infty}(\theta),\qquad
  c\le\Omega^{\infty}(\theta)\le\Omega_t(\theta)\le\gamma_\theta(0),\qquad t\ge1,
\end{equation}
where the lower bound follows from \eqref{eq:szego} and \eqref{eq:floor}, and the upper bound holds since a residual
variance cannot exceed the total variance.

All of the above is classical. Beyond it, our proofs need bounds that are free of $\theta$ and stay summable with the
supremum inside the sum, such as $\sum_{m\ge1}\sup_{\theta\in\Theta}|\chi_m(\theta)|<\infty$. We derive them for the
cepstral coefficients in \Cref{sec:cepstral} and for the moving-average and autoregressive coefficients in
\Cref{sec:MAAR}. In \Cref{sec:finite,sec:uniform-baxter}, we turn to the finite sections and the uniform Baxter
inequality.
\subsection{Cepstral coefficients}\label{sec:cepstral}

As in \Cref{sec:QML}, $g_\theta(\lambda)=2\pi f_\theta(\lambda)=\sum_{h\in\Z}\gamma_\theta(h)e^{-ih\lambda}$. To bound the
cepstral coefficients $\chi_m(\theta)$ of \eqref{eq:chi} and their derivatives, we need the following lemma.

\begin{lemma}\label{lem:logspec}
Suppose that \Cref{ass:A1,ass:A2,ass:A3} hold.
\begin{enumerate}
\item[(i)] The function $g_\theta(\lambda)$ is continuous on $[-\pi,\pi]\times\Theta$, real, even and
$2\pi$-periodic in $\lambda$. Further, $c\le g_\theta(\lambda)\le2G_2$ uniformly on $[-\pi,\pi]\times\Theta$, where
$c>0$ is the constant of \Cref{ass:A3}. Lastly, $g_\theta$ is $C^2$ in $\lambda$, the derivatives
$\partial_\lambda^qg_\theta(\lambda)$ are continuous on $[-\pi,\pi]\times\Theta$, and
$\sup_{\theta,\lambda}|\partial_\lambda^qg_\theta(\lambda)|\le2G_2$ for $q\in\{0,1,2\}$.
\item[(ii)] If, in addition, \Cref{ass:A1p,ass:A2p} hold, then $g_\theta(\lambda)$ is $C^1$ on
$[-\pi,\pi]\times\operatorname{int}\Theta$, the mixed derivatives $\partial_\lambda^q\partial_kg_\theta(\lambda)$
exist and are continuous on $[-\pi,\pi]\times\operatorname{int}\Theta$, and
\[
  \sup_{\theta,\lambda}\bigl|\partial_\lambda^q\partial_kg_\theta(\lambda)\bigr|\le2G_2',
  \qquad q\in\{0,1,2\},\ k\le p.
\]
\item[(iii)] If, in addition, \Cref{ass:A1pp,ass:A2p,ass:A2pp} hold, then $g_\theta(\lambda)$ is $C^2$ on
$[-\pi,\pi]\times\operatorname{int}\Theta$, the mixed derivatives $\partial_\lambda^q\partial_k\partial_lg_\theta(\lambda)$
exist and are continuous on $[-\pi,\pi]\times\operatorname{int}\Theta$, and
\[
  \sup_{\theta,\lambda}\bigl|\partial_\lambda^q\partial_k\partial_lg_\theta(\lambda)\bigr|\le2G_2'',
  \qquad q\in\{0,1,2\},\ k,l\le p.
\]
\end{enumerate}
\end{lemma}

\begin{proof}
\leavevmode
We first prove (i). Since $|h|^q\le1+h^2$ for $q\le2$, we have that
\[
  \sum_{h\in\Z}\bigl|\gamma_\theta(h)(-ih)^qe^{-ih\lambda}\bigr|
  \le\sum_{h\in\Z}(1+h^2)\bar\gamma(|h|)\le2G_2,
  \qquad q\in\{0,1,2\},\ \theta\in\Theta,\ \lambda\in[-\pi,\pi],
\]
where we used that $\gamma_\theta$ is even, so that $|\gamma_\theta(h)|\le\bar\gamma(|h|)$ for the envelope
$\bar\gamma$ of \Cref{ass:A2}, and that $G_2$ sums over $h\ge0$ only. Hence, by the Weierstrass
M-test, the series defining $g_\theta$ converges absolutely and uniformly in $(\theta,\lambda)$, and so do the series that we obtain by
differentiating it once and twice in $\lambda$, term by term. Since their terms are continuous in $(\lambda,\theta)$ by
\Cref{ass:A1} and $2\pi$-periodic in $\lambda$, so are their sums, $g_\theta$
included. Following Theorem~7.17 of \citet{Rudin1976}, we may differentiate it twice in
$\lambda$, and thus $g_\theta$ is $C^2$ in $\lambda$ and $\partial_\lambda^qg_\theta$ is continuous on
$[-\pi,\pi]\times\Theta$. From the display,
we also find that $|\partial_\lambda^qg_\theta(\lambda)|\le2G_2$ for $q\in\{0,1,2\}$, which for $q=0$ is the upper
bound in (i). Integrating
term by term, we find that the Fourier coefficients of $g_\theta$ are the $\gamma_\theta(h)$. Since $\gamma_\theta$ is
real and even, we have that $g_\theta(\lambda)=\gamma_\theta(0)+2\sum_{h\ge1}\gamma_\theta(h)\cos(h\lambda)$, which is
real and even. The lower bound is \eqref{eq:floor}.

Next, we turn to (ii). Under \Cref{ass:A1p,ass:A2p}, the display holds with $\partial_k\gamma_\theta(h)$,
$\bar\gamma'$ and $G_2'$ in place of $\gamma_\theta(h)$, $\bar\gamma$ and $G_2$, for $k\le p$ and
$\theta\in\operatorname{int}\Theta$. By $2\pi$-periodicity, we may work on the open set
$\R\times\operatorname{int}\Theta$. There, we apply Theorem~7.17 of \citet{Rudin1976} in each coordinate of $\theta$
and in $\lambda$, and we find that $\partial_kg_\theta$ and $\partial_\lambda^q\partial_kg_\theta$ exist and are the
sums of the corresponding series. As uniform limits of functions that are continuous by \Cref{ass:A1p}, they are
continuous. Together with (i), we conclude that all first-order partial derivatives of $g$ are continuous,
and so $g$ is $C^1$ \citep[Thm.~9.21]{Rudin1976}, which gives (ii). Differentiating the series of
$\partial_\lambda g_\theta$ term by term in $\theta_k$, we also see that $\partial_k\partial_\lambda g_\theta$ exists
and equals $\partial_\lambda\partial_kg_\theta$.

Lastly, under \Cref{ass:A1pp,ass:A2p,ass:A2pp}, we apply the same argument to the series of $\partial_lg_\theta$, with
$\bar\gamma''$ and $G_2''$ in place of $\bar\gamma'$ and $G_2'$. Together with the $\lambda\lambda$-, $\lambda\theta$-
and $\theta\lambda$-partial derivatives from (i) and (ii), we conclude that all second-order partial derivatives of $g$ are
continuous, and thus (iii) follows from Theorem~9.21 of \citet{Rudin1976} again.
\end{proof}

\begin{remark}\label{rem:logspec}
By \Cref{lem:logspec}(i), $g_\theta$ is continuous, real and even with $c\le g_\theta(\lambda)\le2G_2$, and so
$\log g_\theta(\lambda)$ is continuous on $[-\pi,\pi]\times\Theta$, real and even, and
$\sup_{\theta\in\Theta,\,\lambda\in[-\pi,\pi]}|\log g_\theta(\lambda)|\le\max\{|\log c|,\log(2G_2)\}$. Hence, the
$\chi_m(\theta)$ are bounded by the same constant, and each map $\theta\mapsto\chi_m(\theta)$ is continuous on
$\Theta$ by dominated convergence. Since $\log$ is smooth on $(0,\infty)$ and $g_\theta\ge c$, we get from the chain
rule and \Cref{lem:logspec}(ii) that $\partial_k\log g_\theta=\partial_kg_\theta/g_\theta$, and that the mixed derivatives
$\partial_\lambda^q\partial_k\log g_\theta$, $q\in\{0,1,2\}$, exist and are continuous on
$[-\pi,\pi]\times\operatorname{int}\Theta$. In the same way, we get this from \Cref{lem:logspec}(iii) for the
$\partial_\lambda^q\partial_k\partial_l\log g_\theta$, $q\in\{0,1,2\}$.
\end{remark}

\begin{lemma}\label{lem:cep-poly}\label{lem:cep-2}
Let
\[
\begin{gathered}
  \bar\chi_m:=\sup_{\theta\in\Theta}|\chi_m(\theta)|,
  \qquad
  \bar\chi'_m:=\max_i\sup_{\theta\in\operatorname{int}\Theta}|\partial_i\chi_m(\theta)|,
  \qquad
  \bar\chi''_m:=\max_{i,l}\sup_{\theta\in\operatorname{int}\Theta}|\partial_i\partial_l\chi_m(\theta)|,\\
  K:=\frac{2G_2}{c}\Bigl(1+\frac{2G_2}{c}\Bigr),
  \qquad
  K':=\frac{2G_2'}{c}\Bigl(1+\frac{2G_2}{c}\Bigr)\Bigl(1+\frac{4G_2}{c}\Bigr),\\
  K'':=\frac{2G_2''}{c}\Bigl(1+\frac{2G_2}{c}\Bigr)\Bigl(1+\frac{4G_2}{c}\Bigr)
  +\frac{16(G_2')^2}{c^2}\Bigl(1+\frac{2G_2}{c}\Bigr)\Bigl(1+\frac{3G_2}{c}\Bigr).
\end{gathered}
\]
\begin{enumerate}
\item[(i)] Under \Cref{ass:A1,ass:A2,ass:A3}, it holds that
\begin{equation}\label{eq:chi-bounds}
  \bar\chi_m\le\frac{K}{m^2},\qquad m\ge1.
\end{equation}
In particular, $\sum_{m\ge0}\bar\chi_m<\infty$, since $\bar\chi_0$ is bounded by \Cref{rem:logspec}. Further,
\[
  \log g_\theta(\lambda)=\sum_{m\in\Z}\chi_m(\theta)e^{-im\lambda},
  \qquad(\lambda,\theta)\in[-\pi,\pi]\times\Theta,
\]
where the series converges absolutely and uniformly.
\item[(ii)] If, in addition, \Cref{ass:A1p,ass:A2p} hold, then $\theta\mapsto\chi_m(\theta)$ is $C^1$ on
$\operatorname{int}\Theta$ with
\begin{equation}\label{eq:gradchi}
  \partial_i\chi_m(\theta)
  =\frac{1}{2\pi}\int_{-\pi}^{\pi}\frac{\partial_i g_\theta(\lambda)}{g_\theta(\lambda)}
   e^{-im\lambda}\,d\lambda ,
\end{equation}
and
\begin{equation}\label{eq:chi-bounds-grad}
  \bar\chi'_m\le\frac{K'}{m^2},\qquad m\ge1,
  \qquad
  \bar\chi'_0\le\frac{2G_2'}{c}.
\end{equation}
In particular, $\sum_{m\ge0}\bar\chi'_m<\infty$. Further,
\[
  \partial_i\log g_\theta(\lambda)=\sum_{m\in\Z}\partial_i\chi_m(\theta)e^{-im\lambda},
  \qquad(\lambda,\theta)\in[-\pi,\pi]\times\operatorname{int}\Theta,
\]
where the series converges absolutely and uniformly.
\item[(iii)] If, in addition, \Cref{ass:A1pp,ass:A2p,ass:A2pp} hold, then $\theta\mapsto\chi_m(\theta)$ is $C^2$ on
$\operatorname{int}\Theta$ with
\begin{equation}\label{eq:hesschi}
  \partial_i\partial_l\chi_m(\theta)
  =\frac{1}{2\pi}\int_{-\pi}^{\pi}\Bigl[\frac{\partial_i\partial_lg_\theta}{g_\theta}
   -\frac{\partial_ig_\theta\,\partial_lg_\theta}{g_\theta^2}\Bigr](\lambda)\,
   e^{-im\lambda}\,d\lambda ,
\end{equation}
and
\begin{equation}\label{eq:chi-bounds-hess}
  \bar\chi''_m\le\frac{K''}{m^2},\qquad m\ge1,
  \qquad
  \bar\chi''_0\le\frac{2G_2''}{c}+\frac{4(G_2')^2}{c^2}.
\end{equation}
In particular, $\sum_{m\ge0}\bar\chi''_m<\infty$.
\end{enumerate}
\end{lemma}

\begin{proof}
\leavevmode
We first derive the gradient formula in (ii), and then we obtain the bounds for $m\ge1$ by two integrations by parts
in $\lambda$. By \Cref{lem:logspec}(ii) and $g_\theta\ge c$, we have that
$|\partial_i\log g_\theta(\lambda)|=|\partial_ig_\theta(\lambda)/g_\theta(\lambda)|\le2G_2'/c$ for each $i$,
$\theta\in\operatorname{int}\Theta$ and $\lambda\in[-\pi,\pi]$. This bound dominates the $\theta_i$-derivative of the
integrand in \eqref{eq:chi}. Hence, differentiating under the integral sign \citep[Thm.~2.27]{Folland1999}, we
obtain \eqref{eq:gradchi}, the continuity of $\partial_i\chi_m$ and, taking absolute values, the bound for $m=0$ in
\eqref{eq:chi-bounds-grad}.

Next, we bound the second $\lambda$-derivatives that the integrations by parts produce. By the quotient rule,
\Cref{lem:logspec}(i) and $g_\theta\ge c$, we have that
\[
  \partial_\lambda^2\log g_\theta=\frac{\partial_\lambda^2g_\theta}{g_\theta}
   -\Bigl(\frac{\partial_\lambda g_\theta}{g_\theta}\Bigr)^2,
  \qquad
  \sup_{\theta\in\Theta,\,\lambda\in[-\pi,\pi]}\bigl|\partial_\lambda^2\log g_\theta(\lambda)\bigr|
  \le\frac{2G_2}{c}+\frac{4G_2^2}{c^2}=K .
\]
Similarly, for each $i$, the function $u:=\partial_ig_\theta$ is $C^2$ in $\lambda$ by \Cref{lem:logspec}(ii), and
its $\lambda$-derivatives of order $q\le2$ are bounded by $2G_2'$ on $[-\pi,\pi]\times\operatorname{int}\Theta$.
Using the quotient rule and $g_\theta\ge c$, we find that
\[
\begin{gathered}
  \partial_\lambda^2\partial_i\log g_\theta=\partial_\lambda^2\Bigl(\frac{u}{g_\theta}\Bigr)
  =\frac{\partial_\lambda^2u}{g_\theta}-\frac{2\,\partial_\lambda u\,\partial_\lambda g_\theta+u\,\partial_\lambda^2g_\theta}{g_\theta^2}
   +\frac{2u\,(\partial_\lambda g_\theta)^2}{g_\theta^3},\\
  \sup_{\theta\in\operatorname{int}\Theta,\,\lambda\in[-\pi,\pi]}\bigl|\partial_\lambda^2\partial_i\log g_\theta(\lambda)\bigr|
  \le\frac{2G_2'}{c}\Bigl(1+\frac{6G_2}{c}+\frac{8G_2^2}{c^2}\Bigr)=K' .
\end{gathered}
\]

We now integrate by parts twice in \eqref{eq:chi} and \eqref{eq:gradchi}. By \Cref{lem:logspec}(i), $g_\theta\ge c$
and the chain rule, $\log g_\theta$ is $C^2$ in $\lambda$, and so is $\partial_i\log g_\theta$ by \Cref{rem:logspec}.
As both are $2\pi$-periodic, the boundary terms vanish, and we find that, for $m\ge1$,
\[
\begin{gathered}
  \chi_m(\theta)=-\frac{1}{m^2}\,\frac{1}{2\pi}\int_{-\pi}^{\pi}\partial_\lambda^2\log g_\theta(\lambda)e^{-im\lambda}\,d\lambda,\\
  \partial_i\chi_m(\theta)=-\frac{1}{m^2}\,\frac{1}{2\pi}\int_{-\pi}^{\pi}\partial_\lambda^2\partial_i\log g_\theta(\lambda)e^{-im\lambda}\,d\lambda .
\end{gathered}
\]
Taking absolute values and suprema over $\theta$ in $\Theta$ and in $\operatorname{int}\Theta$, respectively, we
obtain \eqref{eq:chi-bounds} and the bound for $m\ge1$ in \eqref{eq:chi-bounds-grad}. Summability follows from
$\sum_{m\ge1}m^{-2}=\pi^2/6$. It remains to identify the sums of the series in (i) and (ii). Since $\log g_\theta$ is
even, we have that $\chi_{-m}=\chi_m$. Hence, the series in (i) is the Fourier series of the continuous function
$\log g_\theta$, and it converges absolutely and uniformly on $[-\pi,\pi]\times\Theta$, as
$\sum_{m\ge0}\bar\chi_m<\infty$. By Fej\'er's theorem, its Ces\`aro means converge uniformly to
$\log g_\theta$, and so its sum is $\log g_\theta$. Under (ii), we apply the same argument to
$\partial_i\log g_\theta$, whose Fourier coefficients are the $\partial_i\chi_m(\theta)$.

Lastly, we prove (iii). We let $v:=\partial_i\partial_lg_\theta$ and $w:=\partial_ig_\theta\,\partial_lg_\theta$.
Then $\partial_i\partial_l\log g_\theta=v/g_\theta-w/g_\theta^2$, and by \Cref{lem:logspec}(ii)--(iii) and
$g_\theta\ge c$, it follows that
$|\partial_i\partial_l\log g_\theta(\lambda)|\le2G_2''/c+4(G_2')^2/c^2$ for $\theta\in\operatorname{int}\Theta$ and
$\lambda\in[-\pi,\pi]$. Exactly as
for the gradient, we may then differentiate \eqref{eq:gradchi} under the integral sign, and we obtain
\eqref{eq:hesschi}, the continuity of $\partial_i\partial_l\chi_m$ and the bound for $m=0$ in
\eqref{eq:chi-bounds-hess}.

For $m\ge1$, we need to bound the second $\lambda$-derivative of $\partial_i\partial_l\log g_\theta$, and we do so term by term. By \Cref{lem:logspec}(ii)--(iii) and the product rule,
the $\lambda$-derivatives of order $q\le2$ of $v$ and $w$ are bounded on $[-\pi,\pi]\times\operatorname{int}\Theta$
by $2G_2''$ and $2^{q+2}(G_2')^2$, respectively. We bound $\partial_\lambda^2(v/g_\theta)$ as
$\partial_\lambda^2(u/g_\theta)$ above, with $2G_2''$ in place of $2G_2'$, and we obtain the first term of $K''$. For
the second term, using the quotient rule, we get that
\[
\begin{gathered}
  \partial_\lambda^2\Bigl(\frac{w}{g_\theta^2}\Bigr)
  =\frac{\partial_\lambda^2w}{g_\theta^2}-\frac{4\,\partial_\lambda w\,\partial_\lambda g_\theta}{g_\theta^3}
   +w\,\Bigl(\frac{6(\partial_\lambda g_\theta)^2}{g_\theta^4}-\frac{2\,\partial_\lambda^2g_\theta}{g_\theta^3}\Bigr),\\
  \sup_{\theta\in\operatorname{int}\Theta,\,\lambda\in[-\pi,\pi]}\Bigl|\partial_\lambda^2\Bigl(\frac{w}{g_\theta^2}\Bigr)(\lambda)\Bigr|
  \le\frac{16(G_2')^2}{c^2}\Bigl(1+\frac{2G_2}{c}\Bigr)\Bigl(1+\frac{3G_2}{c}\Bigr),
\end{gathered}
\]
where we used the bounds on $w$, \Cref{lem:logspec}(i) and $g_\theta\ge c$ for the inequality. Adding the
first term, we conclude that $|\partial_\lambda^2\partial_i\partial_l\log g_\theta(\lambda)|\le K''$ on
$[-\pi,\pi]\times\operatorname{int}\Theta$. Since $\partial_i\partial_l\log g_\theta$ is $2\pi$-periodic, and $C^2$ in
$\lambda$ by \Cref{rem:logspec}, we may integrate by parts twice in \eqref{eq:hesschi} as above, and we
obtain the bound for $m\ge1$ in \eqref{eq:chi-bounds-hess}. Summability follows as before.
\end{proof}
\subsection{Moving-average and autoregressive coefficients}\label{sec:MAAR}

As shown at the beginning of this section, the Wold coefficients $\psi_k(\theta)$ and the infinite-past
prediction coefficients $\phi_j(\theta)$, $j\ge1$, are the Taylor coefficients of two exponentials. For
$\theta\in\Theta$, the generating function $\mathcal K_\theta(z):=\sum_{m\ge1}\chi_m(\theta)z^m$ of the cepstral
coefficients converges absolutely on $|z|\le1$ by \Cref{lem:cep-poly}(i). In this notation, it holds on $|z|<1$ that
\begin{equation}\label{eq:psi-phi-def}
  \psi_\theta(z):=\exp\{\mathcal K_\theta(z)\}=\sum_{k\ge0}\psi_k(\theta)z^k,
  \qquad
  -\frac{1}{\psi_\theta(z)}=-\exp\{-\mathcal K_\theta(z)\}=\sum_{k\ge0}\phi_k(\theta)z^k,
\end{equation}
so that $\psi_0(\theta)=1$ and $\phi_0(\theta)=-1$. We define the envelopes
\begin{equation}\label{eq:phi-env}
\begin{gathered}
  \bar\phi_j:=\sup_{\theta\in\Theta}|\phi_j(\theta)|,\qquad
  \bar\phi'_j:=\max_{1\le i\le p}\sup_{\theta\in\operatorname{int}\Theta}|\partial_i\phi_j(\theta)|,\qquad
  \bar\phi''_j:=\max_{i,l\le p}\sup_{\theta\in\operatorname{int}\Theta}|\partial_i\partial_l\phi_j(\theta)|,\\
  \Pi:=\sum_{j\ge1}\bar\phi_j,\qquad \Pi':=\sum_{j\ge1}\bar\phi'_j,\qquad \Pi'':=\sum_{j\ge1}\bar\phi''_j .
\end{gathered}
\end{equation}
We bound these envelopes, and those of the $\psi_k$, by sequences built from the cepstral envelopes
$\bar\chi_m=\sup_{\theta\in\Theta}|\chi_m(\theta)|$, $\bar\chi'_m$ and $\bar\chi''_m$ of \Cref{lem:cep-poly}. To
this end, we define the \emph{majorant sequence} $(M_k)_{k\ge0}$ and the derived sequences $N'_k$, $N''_k$ and $M'_k$
by
\begin{equation}\label{eq:majorant}
\begin{gathered}
  M_0:=1,\qquad (k+1)M_{k+1}:=\sum_{m=1}^{k+1}m\,\bar\chi_m\,M_{k+1-m}\quad(k\ge0),\\
  N'_k:=\sum_{m=1}^{k}M_{k-m}\bar\chi'_m,\qquad
  N''_k:=\sum_{m=1}^{k}\bigl(N'_{k-m}\bar\chi'_m+M_{k-m}\bar\chi''_m\bigr),\qquad
  M'_k:=\tfrac12\bar\chi'_0M_k+N'_k ,
\end{gathered}
\end{equation}
where the empty sums give $N'_0=N''_0=0$. The majorant has an explicit generating function. We let
$\overline{M}(z):=\sum_{k\ge0}M_kz^k$ and $\overline{\mathcal K}(z):=\sum_{m\ge1}\bar\chi_mz^m$, and we write $D:=d/dz$.
Coefficient by coefficient, the recursion for $M_k$ in \eqref{eq:majorant} is the identity
$D\overline{M}=(D\overline{\mathcal K})\overline{M}$ of formal power series. Since $\overline{M}(0)=1$, its unique
formal solution is
\begin{equation}\label{eq:GeneratingFunction}
\overline{M}(z)
=
\exp\bigl(\overline{\mathcal K}(z)\bigr).
\end{equation}
Since $\sum_{m\ge1}\bar\chi_m<\infty$ by \Cref{lem:cep-poly}(i), the series $\overline{\mathcal K}$ converges
absolutely on $|z|\le1$. The formal series $\exp(\overline{\mathcal K})$ is then the Taylor series of the function
$\exp\{\overline{\mathcal K}(z)\}$, and so \eqref{eq:GeneratingFunction} holds on $|z|<1$. As all coefficients are
nonnegative, we let $z\uparrow1$ and obtain by monotone convergence that
$\sum_{k\ge0}M_k=\exp(\sum_{m\ge1}\bar\chi_m)<\infty$.

For \Cref{lem:MAsummable}(iv) and \Cref{lem:pointwise}, we work in the weighted space
\begin{equation}\label{eq:weighted-l1}
  \ell^1_s:=\Bigl\{x=(x_k)_{k\ge0}:\ \|x\|_s:=\sum_{k\ge0}(1+k)^s|x_k|<\infty\Bigr\},\qquad s\ge0,
\end{equation}
with the Cauchy product $(x*y)_k=\sum_{j=0}^{k}x_jy_{k-j}$. Since $1+j+k\le(1+j)(1+k)$, it holds that
$(1+j+k)^s\le(1+j)^s(1+k)^s$, and thus $\|x*y\|_s\le\|x\|_s\|y\|_s$. Hence, $\ell^1_s$ is a commutative Banach
algebra with unit $(1,0,0,\dots)$. It is the one-sided version of the weighted algebras in
\citet[Remark~C.1]{SubbaRaoYang2021}. As in any Banach algebra, for every $x\in\ell^1_s$ the series
$\exp(x):=\sum_{n\ge0}x^{*n}/n!$, with $x^{*0}$ the unit, converges in $\ell^1_s$, and $\|\exp(x)\|_s\le
e^{\|x\|_s}$. Its generating function is $\exp\{\sum_kx_kz^k\}$ on $|z|\le1$. For nonnegative $x\in\ell^1_s$, it
holds that
\begin{equation}\label{eq:weighted-tail}
  \sum_{k>n}x_k\le(1+n)^{-s}\sum_{k>n}(1+k)^sx_k\le(1+n)^{-s}\|x\|_s,\qquad n\ge0 .
\end{equation}

\begin{lemma}\label{lem:MAsummable}\label{lem:BoundArCoefficients}
Let $\psi_k(\theta)$ and $\phi_k(\theta)$ be the coefficients in \eqref{eq:psi-phi-def}, with $\psi_0=1$ and
$\phi_0=-1$, and let $\Phi_\theta(z):=\sum_{j\ge1}\phi_j(\theta)z^j$.
\begin{enumerate}
\item[(i)] Suppose \Cref{ass:A1,ass:A2,ass:A3} hold. Then each $\psi_k$ and $\phi_k$ is continuous on $\Theta$, and
\[
\sup_{\theta\in\Theta}\bigl|\psi_k(\theta)\bigr|\le M_k,
\qquad
\sup_{\theta\in\Theta}\bigl|\phi_k(\theta)\bigr|\le M_k
\qquad(k\ge0).
\]
Hence, it holds that
\[
\sum_{k\ge0}\sup_{\theta\in\Theta}\bigl|\psi_k(\theta)\bigr|
\;\le\;\sum_{k\ge0}M_k=\exp\Bigl(\sum_{m\ge1}\bar\chi_m\Bigr)=:\mathcal M<\infty
\qquad\text{and}\qquad \Pi\le\mathcal M .
\]
In particular, $\psi_\theta(z)$ and $\Phi_\theta(z)$ converge absolutely and uniformly on $\{|z|\le1\}\times\Theta$. They are continuous on $\{|z|\le1\}\times\Theta$, and $1-\Phi_\theta(z)=\exp\{-\mathcal K_\theta(z)\}$ there.
\item[(ii)] If, in addition, \Cref{ass:A1p,ass:A2p} hold, then $\psi_k$ and $\phi_k$ are $C^1$ on
$\operatorname{int}\Theta$, with
$\partial_l\psi_k(\theta)=\sum_{m=1}^k\psi_{k-m}(\theta)\partial_l\chi_m(\theta)$ and
$\partial_l\phi_k(\theta)=-\sum_{m=1}^k\phi_{k-m}(\theta)\partial_l\chi_m(\theta)$ for $l\le p$. The second
identity is \eqref{eq:InductionPhi} below. Further, with the suprema over $\operatorname{int}\Theta$, it holds that
\[
\max_l\sup_{\theta}\bigl|\partial_l\psi_k(\theta)\bigr|\ \vee\
\max_l\sup_{\theta}\bigl|\partial_l\phi_k(\theta)\bigr|\le N'_k,
\qquad
\Pi'\le\sum_{k\ge1}N'_k=\mathcal M\sum_{i\ge1}\bar\chi'_i<\infty .
\]
Moreover, on $|z|\le1$, we have that
\[
  \partial_l\Phi_\theta(z)=\sum_{j\ge1}\partial_l\phi_j(\theta)z^j,
  \qquad
  \partial_l \mathcal K_\theta(z)=\sum_{m\ge1}\partial_l\chi_m(\theta)z^m,
\]
where both series converge absolutely and uniformly on $\{|z|\le1\}\times\operatorname{int}\Theta$.
\item[(iii)] If, in addition, \Cref{ass:A1pp,ass:A2p,ass:A2pp} hold, then $\psi_k$ and $\phi_k$ are $C^2$ on
$\operatorname{int}\Theta$, with $\max_{i,l}\sup_{\theta}|\partial_i\partial_l\psi_k(\theta)|\vee\bar\phi''_k\le
N''_k$. Hence, it holds that
\[
  \Pi''\le\sum_{k\ge1}N''_k=\mathcal M\Bigl[\Bigl(\sum_{m\ge1}\bar\chi'_m\Bigr)^2+\sum_{m\ge1}\bar\chi''_m\Bigr]<\infty .
\]
\item[(iv)] For every $s\in[0,1)$, in the notation of \eqref{eq:weighted-l1}, it holds that
$\|M\|_s=\sum_{k\ge0}(1+k)^sM_k\le\exp\{\sum_{m\ge1}(1+m)^s\bar\chi_m\}<\infty$. Further,
$\|N'\|_s\le\|M\|_s\sum_{m\ge1}(1+m)^s\bar\chi'_m<\infty$ under \Cref{ass:A1p,ass:A2p}, and
$\|N''\|_s<\infty$ under \Cref{ass:A1pp,ass:A2p,ass:A2pp}. These three norms depend only on $s$ and the envelopes.
\end{enumerate}
\end{lemma}

\begin{proof}
\leavevmode
We first show (i), and we start with the bound on $\psi_k$, which we prove by strong induction on $k$. It holds
for $k=0$, since $\psi_0=1=M_0$. Suppose that it holds for all indices below $k$. Using the recursion
\eqref{eq:MArec}, we then have for every $\theta\in\Theta$ that
\[
k\,\bigl|\psi_k(\theta)\bigr|
=\Bigl|\sum_{m=1}^{k}m\,\chi_m(\theta)\,\psi_{k-m}(\theta)\Bigr|
\le\sum_{m=1}^{k}m\,\bar\chi_m\,M_{k-m}
=k\,M_k ,
\]
where we used the triangle inequality and the induction hypothesis in the inequality, and \eqref{eq:majorant} in
the last equality. As for $\phi_k$, we differentiate $\sum_{k\ge0}\phi_k(\theta)z^k=-\exp\{-\mathcal K_\theta(z)\}$
of \eqref{eq:psi-phi-def} in $z$ and match coefficients. Hence, the $\phi_k(\theta)$ satisfy
\eqref{eq:MArec} with $-\chi_m$ in place of $\chi_m$ and $\phi_0=-1$ in place of $\psi_0=1$. The majorant
recursion uses only the envelopes $\bar\chi_m$, which are the same for $-\chi_m$. With $|\phi_0|=1=M_0$, we
conclude by the same induction that $\sup_{\theta\in\Theta}|\phi_k(\theta)|\le M_k$. Summing over $k$ and using the
value of $\sum_kM_k$ found after \eqref{eq:GeneratingFunction}, we obtain the bound on
$\sum_{k\ge0}\sup_{\theta\in\Theta}|\psi_k(\theta)|$ in (i), and $\Pi\le\mathcal M$ follows as $\bar\phi_j\le M_j$.

Next, we show continuity. Following the two recursions, each $\psi_k$ and $\phi_k$ is a polynomial in
$\chi_1(\theta),\dots,\chi_k(\theta)$. Each $\chi_m$ is continuous on $\Theta$ by \Cref{rem:logspec}, and hence so are
$\psi_k$ and $\phi_k$. Since $\sum_kM_k<\infty$, we conclude from the Weierstrass M-test that the series $\psi_\theta(z)$ and
$\Phi_\theta(z)$ converge absolutely and uniformly on $\{|z|\le1\}\times\Theta$. As their terms are continuous in
$(z,\theta)$, so are the series. Lastly, both sides of
$-1+\Phi_\theta(z)=\sum_{k\ge0}\phi_k(\theta)z^k=-\exp\{-\mathcal K_\theta(z)\}$ are continuous on $|z|\le1$, and
they agree on $|z|<1$ by \eqref{eq:psi-phi-def}. Hence, the identity holds on $|z|\le1$, and by the same argument
we get that $\sum_{k\ge0}\psi_k(\theta)z^k=\exp\{\mathcal K_\theta(z)\}$ there.

We now turn to (ii) and (iii). By \Cref{lem:cep-poly}(ii) and (iii), each $\chi_m$ is $C^1$ on
$\operatorname{int}\Theta$, and $C^2$ there under \Cref{ass:A1pp,ass:A2p,ass:A2pp}. Hence, so are the polynomials
$\psi_k$ and $\phi_k$. To find their derivatives, we apply $\partial_l$ coefficient by coefficient to formal
power series in $z$ with $C^1$ coefficients. This operation satisfies the product rule, since each coefficient of a product is a finite sum of products. The coefficient of $z^k$ in $\exp\{\pm\mathcal K_\theta\}$ is the finite sum
$\sum_{n=0}^{k}[z^k](\pm\mathcal K_\theta)^n/n!$, since $\mathcal K_\theta$ has no constant term.
With $\partial_l\mathcal K_\theta:=\sum_{m\ge1}\partial_l\chi_m(\theta)z^m$, we thus have that
$\partial_l(\mathcal K_\theta^n)=n\mathcal K_\theta^{n-1}\partial_l\mathcal K_\theta$ and
$\partial_l\exp\{\pm\mathcal K_\theta\}=\pm\exp\{\pm\mathcal K_\theta\}\,\partial_l\mathcal K_\theta$. Inserting the two
series of \eqref{eq:psi-phi-def} and comparing the coefficients of $z^k$, we get that
$\partial_l\psi_k=\sum_{m=1}^k\psi_{k-m}\partial_l\chi_m$ and
\begin{equation}\label{eq:InductionPhi}
\partial_l\phi_k(\theta)
=
-\sum_{m=1}^k
\phi_{k-m}(\theta)
\partial_l\chi_m(\theta),
\qquad k=1,2,\ldots.
\end{equation}
Using the bounds $|\psi_{k-m}(\theta)|\vee|\phi_{k-m}(\theta)|\le M_{k-m}$ of (i) and
$|\partial_l\chi_m(\theta)|\le\bar\chi'_m$, we see that both first derivatives are bounded
by $\sum_{m=1}^kM_{k-m}\bar\chi'_m=N'_k$ on $\operatorname{int}\Theta$, and hence $\Pi'\le\sum_{k\ge1}N'_k$. By Tonelli's
theorem and $\sum_{j\ge0}M_j=\mathcal M$ from (i), we get that
$\sum_{k\ge1}N'_k=\sum_{j\ge0}M_j\sum_{m\ge1}\bar\chi'_m=\mathcal M\sum_{m\ge1}\bar\chi'_m$, which is finite by
\Cref{lem:cep-poly}(ii). Under \Cref{ass:A1pp,ass:A2p,ass:A2pp}, we differentiate these finite sums once more and get
\[
\partial_i\partial_l\phi_k=-\sum_{m=1}^k\bigl(\partial_i\phi_{k-m}\,\partial_l\chi_m+\phi_{k-m}\,\partial_i\partial_l\chi_m\bigr),
\]
and the same with $+\psi$ in place of $-\phi$. Hence, both second derivatives are bounded by
$\sum_{m=1}^k(N'_{k-m}\bar\chi'_m+M_{k-m}\bar\chi''_m)=N''_k$ on $\operatorname{int}\Theta$, and so
$\Pi''\le\sum_{k\ge1}N''_k$. As $N'_0=0$, we get
\[
\sum_{k\ge1}N''_k=\Bigl(\sum_{m\ge1}\bar\chi'_m\Bigr)\sum_{j\ge1}N'_j+\Bigl(\sum_{m\ge1}\bar\chi''_m\Bigr)\sum_{j\ge0}M_j
=\mathcal M\Bigl[\Bigl(\sum_{m\ge1}\bar\chi'_m\Bigr)^2+\sum_{m\ge1}\bar\chi''_m\Bigr],
\]
which is finite by \Cref{lem:cep-poly}(iii).

It remains to show the two series identities in (ii). Since $\sum_kN'_k<\infty$, we get again from the
Weierstrass M-test that the series $\sum_j\partial_l\phi_j(\theta)z^j$ converges absolutely and uniformly on
$\{|z|\le1\}\times\operatorname{int}\Theta$. Hence, we may differentiate $\Phi_\theta(z)$ term by term in $\theta_l$,
with $z$ and the other coordinates of $\theta$ fixed \citep[Thm.~7.17]{Rudin1976}. As
$\sum_{m\ge1}\bar\chi'_m<\infty$ by \Cref{lem:cep-poly}(ii), the same argument applies to $\mathcal K_\theta(z)$.

Finally, we show (iv) in the Banach algebra $\ell^1_s$ of \eqref{eq:weighted-l1}. Since
$\bar\chi_m\le K/m^2$ by \Cref{lem:cep-poly}(i), the sequence $\bar x:=(0,\bar\chi_1,\bar\chi_2,\dots)$ satisfies
$\|\bar x\|_s\le K\sum_{m\ge1}(1+m)^sm^{-2}$, which is finite for $s<1$. The generating function of $\exp(\bar x)$
is $\exp\{\overline{\mathcal K}(z)\}$. Following \eqref{eq:GeneratingFunction} and the uniqueness of power-series
coefficients, we have that $(M_k)_k=\exp(\bar x)\in\ell^1_s$, with $\|M\|_s\le e^{\|\bar x\|_s}$. Next, we let
$\bar x':=(0,\bar\chi'_1,\bar\chi'_2,\dots)$ and $\bar x'':=(0,\bar\chi''_1,\dots)$, which lie in $\ell^1_s$ by
\Cref{lem:cep-poly}(ii) and (iii). Since $N'_0=N''_0=0$, we can write \eqref{eq:majorant} as
$(N'_k)_k=M*\bar x'$ and $(N''_k)_k=N'*\bar x'+M*\bar x''$. By submultiplicativity, both lie in
$\ell^1_s$, with $\|N'\|_s\le\|M\|_s\|\bar x'\|_s$. The norms depend only on $s$ and the envelopes, as $\bar x$,
$\bar x'$ and $\bar x''$ do.
\end{proof}

\begin{lemma}\label{lem:pointwise}
Suppose that \Cref{ass:A1,ass:A2,ass:A3} hold, and let $\theta\in\Theta$. Then
$\sum_{k\ge0}(1+k)^2|\phi_k(\theta)|<\infty$ and $\sum_{k>m}|\phi_k(\theta)|=o(m^{-2})$. If, in addition,
\Cref{ass:A1p,ass:A2p} hold and $\theta\in\operatorname{int}\Theta$, then the same holds with
$\|\nabla\phi_k(\theta)\|$ in place of $|\phi_k(\theta)|$.
\end{lemma}

\begin{proof}
\leavevmode
We fix $\theta$ and write $g=g_\theta=2\pi f_\theta$. We first consider the $\chi_m$. By \Cref{lem:logspec}(i), $g$ is
continuous with $g\ge c$, and its Fourier coefficients $\gamma_\theta(h)$ satisfy
$\sum_h(1+h^2)|\gamma_\theta(h)|\le2G_2<\infty$ by \Cref{ass:A2}. Hence, by the Wiener--L\'evy theorem as stated by
\citet[p.~139]{Baxter1962}, with his $\lambda=2$ and his $f$ equal to $g$, the Fourier coefficients
$\chi_m(\theta)$ of $\log g$ satisfy $\sum_{m\ge1}m^2|\chi_m(\theta)|<\infty$.

Next, we consider the gradient, under \Cref{ass:A1p,ass:A2p} and for $\theta\in\operatorname{int}\Theta$. We let
$\mathcal W$ be the Wiener algebra of $2\pi$-periodic functions with absolutely summable Fourier coefficients,
normed by the sum of their moduli. It is a Banach algebra under pointwise multiplication. Differentiating the series
of $g$ and $\partial_ig$ term by term, as in the proof of \Cref{lem:logspec}, we find that the Fourier coefficients
of $\partial_\lambda^qg$ and $\partial_\lambda^q\partial_ig$, $q\le2$, have moduli $|h|^q|\gamma_\theta(h)|$ and
$|h|^q|\partial_i\gamma_\theta(h)|$. These are summable by \Cref{ass:A2,ass:A2p}, and so all six functions belong to
$\mathcal W$. As $g\ge c$, we also have that $1/g\in\mathcal W$ by Wiener's lemma \citep[p.~303]{Bingham2012}. Using
the quotient rule as in the proof of \Cref{lem:cep-poly}, we can write $\partial_\lambda^2(\partial_i\log g)=
\partial_\lambda^2(\partial_ig/g)$ as a sum of products of powers of $1/g$ and of $\partial_\lambda^q\partial_ig$ and
$\partial_\lambda^qg$, $q\le2$. All these factors lie in $\mathcal W$, and so does
the sum. Since $\partial_i\log g$ is $C^2$ in $\lambda$ by \Cref{rem:logspec}, we may
integrate by parts twice in the formula \eqref{eq:gradchi} for $\partial_i\chi_m(\theta)$. Hence, the Fourier
coefficients of $\partial_\lambda^2(\partial_i\log g)$ are $-m^2\partial_i\chi_m(\theta)$, and so
$\sum_{m\in\Z}m^2\|\nabla\chi_m(\theta)\|<\infty$.

We now turn to the coefficients $\phi_k(\theta)$. By the first part,
the sequence $x:=(0,\chi_1(\theta),\chi_2(\theta),\dots)$ lies in $\ell^1_2$. The generating
function of $\exp(-x)$ is $\exp\{-\mathcal K_\theta(z)\}$. Following \eqref{eq:psi-phi-def} and the
uniqueness of power-series coefficients, we have that $(-\phi_k(\theta))_k=\exp(-x)$, which lies in $\ell^1_2$.
Under \Cref{ass:A1p,ass:A2p}, also $\partial_ix:=(0,\partial_i\chi_1(\theta),\dots)\in\ell^1_2$. Recalling that
$\phi_0=-1$, we can write the recursion of \Cref{lem:MAsummable}(ii) as
$(\partial_i\phi_k(\theta))_k=\exp(-x)*\partial_ix$. This is a product of elements of $\ell^1_2$, and hence it lies
in $\ell^1_2$. Lastly, the sequences $y_k=|\phi_k(\theta)|$ and $y_k=\|\nabla\phi_k(\theta)\|$ are nonnegative and
lie in $\ell^1_2$. Using the first inequality in \eqref{eq:weighted-tail} with $s=2$ for both, we conclude that
$\sum_{k>m}y_k\le(1+m)^{-2}\sum_{k>m}(1+k)^2y_k=o(m^{-2})$, as the last sum is the tail of a convergent
series.
\end{proof}
\subsection{Finite sections and innovation variances}\label{sec:finite}

The uniform Baxter inequality of \Cref{sec:uniform-baxter} covers only large $t$. For the remaining $t$, we bound the
derivatives of the finite-past prediction coefficients. We also show the regularity in $\theta$ for fixed $t$ that
\Cref{app:likelihood} needs.

\begin{lemma}\label{lem:unifbounds}
Let $c$ be the constant of \Cref{ass:A3}. Then, for all $t\ge1$ and $\theta\in\Theta$, we have that
$\Omega_t(\theta)\ge c$.
\end{lemma}
\begin{proof}
\leavevmode
This is part of \eqref{eq:monotone}, which gives $c\le\Omega^\infty(\theta)\le\Omega_t(\theta)$ for all $t\ge1$.
\end{proof}

\begin{lemma}\label{lem:finite-regularity}
Suppose that \Cref{ass:A1,ass:A3} hold, and fix $t\ge1$.
\begin{enumerate}
\item[(i)] The maps $\theta\mapsto\Sigma_t(\theta)^{-1}$, $\log\det\Sigma_t(\theta)$, $\phi_{t,\cdot}(\theta)$ of
\eqref{eq:YW-finite}, $M_t(\theta)$, $\Omega_t(\theta)$ and, for every value of $\bZ_t$, $\ell_t(\theta)$ are
continuous on $\Theta$. Under \Cref{ass:A1p}, they are $C^1$ on $\operatorname{int}\Theta$, with
$\partial_i\Sigma_t(\theta)^{-1}=-\Sigma_t(\theta)^{-1}\,\partial_i\Sigma_t(\theta)\,\Sigma_t(\theta)^{-1}$, and under
\Cref{ass:A1pp} they are $C^2$ there.
\item[(ii)] Under \Cref{ass:A1p,ass:A2,ass:A2p}, it holds for all $\theta\in\operatorname{int}\Theta$ and $i\le p$
that $\|\partial_i\phi_{t,\cdot}(\theta)\|\le K_1:=G_2'/c+2G_2'G_2/c^{2}$. If, in addition,
\Cref{ass:A1pp,ass:A2pp} hold, then $\|\partial_i\partial_l\phi_{t,\cdot}(\theta)\|\le K_2$ for all $i,l\le p$, where
$K_2:=G_2(8(G_2')^2/c^{3}+2G_2''/c^{2})+4(G_2')^2/c^{2}+G_2''/c$. In particular, since each coordinate of a
vector is bounded by its Euclidean norm,
\[
  \sum_{j\le t}\max_i\sup_{\theta\in\operatorname{int}\Theta}|\partial_i\phi_{t,j}(\theta)|\le tK_1,
  \qquad
  \sum_{j\le t}\max_{i,l}\sup_{\theta\in\operatorname{int}\Theta}|\partial_i\partial_l\phi_{t,j}(\theta)|\le tK_2.
\]
\end{enumerate}
\end{lemma}

\begin{proof}
\leavevmode
We first show (i). By \Cref{ass:A1}, $\mu(\theta)$ and the finitely many $\gamma_\theta(h)$, $|h|\le t$, are
continuous on $\Theta$. They are $C^1$ on the open set $\operatorname{int}\Theta$ under \Cref{ass:A1p}, and $C^2$
there under \Cref{ass:A1pp}. As the determinant is the product of the eigenvalues, and these are at least $c$ by
\Cref{ass:A3}, we have that $\det\Sigma_s(\theta)\ge c^{s}>0$ for all $\theta\in\Theta$ and $s\le t$. The
determinant is a polynomial in the entries of a matrix $A$, and by Cramer's rule, the entries of $A^{-1}$ are
rational functions of them with denominator $\det A$. Hence, inversion and $A\mapsto\log\det A$ are infinitely
differentiable on the open set where $\det A>0$. Using the chain rule, we obtain the claims for $\Sigma_t^{-1}$,
$\log\det\Sigma_t$ and, by \eqref{eq:YW-finite}, for $\phi_{t,\cdot}=\Sigma_t^{-1}\gamma_{1:t}$. Differentiating
$\Sigma_t(\theta)\Sigma_t(\theta)^{-1}=I_t$, we get the formula for $\partial_i\Sigma_t^{-1}$. Following
\eqref{eq:Mt} and \eqref{eq:Omegat}, $\Omega_t$ and, for every value of $\bZ_{t-1}$, $M_t$ are polynomials in
$\mu(\theta)$, finitely many $\gamma_\theta(j)$ and, for $t\ge2$, the coordinates of $\phi_{t-1,\cdot}(\theta)$.
Applying the claim for the coefficients with $t-1$ in place of $t$, we see that the claims hold for
$M_t$ and $\Omega_t$. Lastly, the claims for $\ell_t$ follow, since $\ell_t$ of \eqref{eq:ell-t} is a smooth function
of $(M_t,\Omega_t)$ wherever $\Omega_t>0$, and $\Omega_t\ge c$ on $\Theta$. Indeed, $1/\Omega_t$ is the last diagonal entry of $\Sigma_t^{-1}$, since $\Omega_1=\Sigma_1$ and, for $t\ge2$, $\Omega_t$ is the Schur complement of $\Sigma_{t-1}$ in $\Sigma_t$ by \eqref{eq:Omegat}. This entry is at most $\|\Sigma_t^{-1}\|\le c^{-1}$ by \Cref{ass:A3}.

Next, we show (ii). For an even sequence $(x_h)_{h\in\Z}$ with $\sum_h|x_h|<\infty$, the eigenvalues of the symmetric Toeplitz
matrix $[x_{i-j}]_{i,j=1}^{t}$ lie between the infimum and the supremum of the real function $\sum_hx_he^{ih\lambda}$
\citep[Lemma~4.1]{Gray2006}. Hence, the matrix has spectral norm at most $\sum_h|x_h|$. We apply this bound to the
even sequences $x_h=\partial_i\gamma_\theta(h)$ and $x_h=\partial_i\partial_l\gamma_\theta(h)$ for a fixed
$\theta\in\operatorname{int}\Theta$, which we drop from the notation below.
By the definitions of $\bar\gamma'$, $\bar\gamma''$, $G_2'$ and $G_2''$, their $\ell^1$-norms are at most
$\bar\gamma'(0)+2\sum_{h\ge1}\bar\gamma'(h)\le2G_2'$ and $2G_2''$, and thus $\|\partial_i\Sigma_t\|\le2G_2'$ and
$\|\partial_i\partial_l\Sigma_t\|\le2G_2''$. Using the formula in (i) and $\|\Sigma_t^{-1}\|\le c^{-1}$, which is
\Cref{ass:A3}, we get that $\|\partial_i\Sigma_t^{-1}\|\le2G_2'/c^2$. Differentiating that formula once more, we find that
\[
  \partial_i\partial_l\Sigma_t^{-1}
  =-(\partial_l\Sigma_t^{-1})\,\partial_i\Sigma_t\,\Sigma_t^{-1}
  -\Sigma_t^{-1}\,\partial_i\partial_l\Sigma_t\,\Sigma_t^{-1}
  -\Sigma_t^{-1}\,\partial_i\Sigma_t\,\partial_l\Sigma_t^{-1},
\]
whose norm is at most $2\cdot(2G_2'/c^2)(2G_2')/c+2G_2''/c^2=8(G_2')^2/c^3+2G_2''/c^2$.

As for the coefficients, we differentiate $\phi_{t,\cdot}=\Sigma_t^{-1}\gamma_{1:t}$ once and twice, and we get that
$\partial_i\phi_{t,\cdot}=\Sigma_t^{-1}\partial_i\gamma_{1:t}+(\partial_i\Sigma_t^{-1})\gamma_{1:t}$ and
\[
  \partial_i\partial_l\phi_{t,\cdot}
  =(\partial_i\partial_l\Sigma_t^{-1})\gamma_{1:t}+(\partial_i\Sigma_t^{-1})\partial_l\gamma_{1:t}
  +(\partial_l\Sigma_t^{-1})\partial_i\gamma_{1:t}+\Sigma_t^{-1}\partial_i\partial_l\gamma_{1:t}.
\]
Since the Euclidean norm of a vector is at most its $\ell^1$-norm, the norms of $\gamma_{1:t}$, $\partial_i\gamma_{1:t}$
and $\partial_i\partial_l\gamma_{1:t}$ are at most $\sum_{h\ge1}\bar\gamma(h)\le G_2$, $G_2'$ and $G_2''$. Taking
norms, we have that
\[
  \|\partial_i\phi_{t,\cdot}\|
  \le\|\Sigma_t^{-1}\|\,\|\partial_i\gamma_{1:t}\|+\|\partial_i\Sigma_t^{-1}\|\,\|\gamma_{1:t}\|
  \le\frac{G_2'}{c}+\frac{2G_2'G_2}{c^{2}}=K_1,
\]
and in the same way, we obtain the bound $K_2$ from the four terms of $\partial_i\partial_l\phi_{t,\cdot}$.
\end{proof}

\subsection{A uniform Baxter inequality}\label{sec:uniform-baxter}

We now prove the uniform Baxter inequality behind \Cref{lem:baxter-main} of the main text. The bridge bounds of
\Cref{app:likelihood} need it with the supremum over $\theta$ inside the sum over $j$. \citet{Cheng1993} give a
multivariate version of the classical inequality. \citet[Lemma~2.2]{KPP2011} and, for vector processes,
\citet[Lemma~3.1]{MeyerKreiss2015} prove a version with the weights $(1+k)^r$, for a fixed process and with constants that depend on
it. \citet[Lemma~C.1]{SubbaRaoYang2021} prove Baxter-type bounds for the parameter derivatives of the finite-past
coefficients, in the $\ell^2$ norm and at each parameter value, to compare the Gaussian and Whittle likelihoods of
zero-mean series. Our proof rests on the representation of
$\phi_{n,j}(\theta)$ and $\phi_j(\theta)$ in \citet[Thm.~2.9 and eqns.~(3.1)--(3.2)]{InoueKasahara2006}, and on
\Cref{lem:budgets} below. In this representation, $\phi_{n,j}(\theta)-\phi_j(\theta)$ is a series, and we bound
each of its terms by a majorant free of $\theta$ and differentiate the series term by term.

\paragraph{Envelopes in the Inoue--Kasahara normalization.}
For the coefficients $c_k$ and $a_k$ of $h_\theta$ and $-1/h_\theta$ in \eqref{eq:h-def}, we use the envelopes and
sums
\begin{equation}\label{eq:ac-envelopes}
\begin{gathered}
  \bar c_k:=\sup_{\theta\in\Theta}|c_k(\theta)|,\quad
  \bar a_k:=\sup_{\theta\in\Theta}|a_k(\theta)|,\quad
  \underline c_0:=\inf_{\theta\in\Theta}c_0(\theta),\quad
  \|\bar c\|_1:=\sum_{k\ge0}\bar c_k,\quad
  \bar A_n:=\sum_{u\ge n}\bar a_u,\\
  \bar c'_k:=\max_i\sup_{\theta\in\operatorname{int}\Theta}|\partial_ic_k(\theta)|,\quad
  \bar a'_k:=\max_i\sup_{\theta\in\operatorname{int}\Theta}|\partial_ia_k(\theta)|,\quad
  \|\bar c'\|_1:=\sum_{k\ge0}\bar c'_k,\quad
  \bar A'_n:=\sum_{u\ge n}\bar a'_u .
\end{gathered}
\end{equation}

For the second-order results, we also need the envelopes and sums
\begin{equation}\label{eq:envelopes-2}
  \bar c''_k:=\max_{i,l}\sup_{\theta\in\operatorname{int}\Theta}|\partial_i\partial_lc_k(\theta)|,\enspace
  \bar a''_k:=\max_{i,l}\sup_{\theta\in\operatorname{int}\Theta}|\partial_i\partial_la_k(\theta)|,\enspace
  \|\bar c''\|_1:=\sum_{k\ge0}\bar c''_k,\enspace
  \bar A''_n:=\sum_{u\ge n}\bar a''_u,
\end{equation}
and, with $M_k$, $N'_k$ and $N''_k$ as in \eqref{eq:majorant}, we define the second-order majorant
\begin{equation}\label{eq:majorant-2}
  M''_k:=\bigl(\tfrac12\bar\chi''_0+\tfrac14(\bar\chi'_0)^2\bigr)M_k+\bar\chi'_0N'_k+N''_k .
\end{equation}

\begin{lemma}\label{lem:budgets}\label{lem:budgets-2}
Suppose that \Cref{ass:A1,ass:A2,ass:A3} hold.
\begin{enumerate}
\item[(i)] It holds that $\sqrt c\le\underline c_0\le c_0(\theta)\le\sqrt{\gamma_\theta(0)}$, so that
$\bar c_0\le\sqrt{\bar\gamma(0)}$. For every $k\ge0$, $c_k$ and $a_k$ are continuous on $\Theta$, with
\begin{equation}\label{eq:budget-bounds}
  \bar c_k\le\bar c_0M_k,\qquad \bar a_k\le M_k/\underline c_0 .
\end{equation}
In particular, $\|\bar c\|_1\le\bar c_0\mathcal M$ and $\bar A_0\le\mathcal M/\underline c_0$ are finite, and the
tails $\bar A_n$ tend to zero. Further, $\bar\phi_j\le\bar c_0\bar a_j$ and $\bar a_j\le\bar\phi_j/\underline c_0$.
\item[(ii)] If, in addition, \Cref{ass:A1p,ass:A2p} hold, then, for every $k\ge0$, $c_k$ and $a_k$ are $C^1$ on
$\operatorname{int}\Theta$, with
\begin{equation}\label{eq:budget-sums}
  \bar c'_k\le\bar c_0M'_k,\qquad \bar a'_k\le M'_k/\underline c_0 .
\end{equation}
In particular, $\|\bar c'\|_1,\bar A'_0<\infty$, and the tails $\bar A'_n$ tend to zero. Further,
$\bar\phi'_j\le\bar c'_0\bar a_j+\bar c_0\bar a'_j$ and $\bar a'_j\le(\bar\phi'_j+\bar c'_0\bar a_j)/\underline c_0$.
\item[(iii)] If, in addition, \Cref{ass:A1pp,ass:A2p,ass:A2pp} hold, then, for every $k\ge0$, $c_k$ and $a_k$ are
$C^2$ on $\operatorname{int}\Theta$, with
\begin{equation}\label{eq:budget-bounds-2}
  \bar c''_k\le\bar c_0M''_k,\qquad \bar a''_k\le M''_k/\underline c_0 .
\end{equation}
In particular, $\|\bar c''\|_1$ and $\bar A''_0$ are finite, and $\bar A''_n\to0$.
\item[(iv)] For every $s\in[0,1)$, we have that $\|M\|_s+\|M'\|_s+\|M''\|_s<\infty$ in the notation of
\eqref{eq:weighted-l1}, and, for every $n\ge0$,
\begin{equation}\label{eq:budget-poly}
  \bar A_n\le\frac{(1+n)^{-s}\|M\|_s}{\underline c_0},\qquad
  \bar A'_n\le\frac{(1+n)^{-s}\|M'\|_s}{\underline c_0},\qquad
  \bar A''_n\le\frac{(1+n)^{-s}\|M''\|_s}{\underline c_0},
\end{equation}
where the norms depend only on $s$ and the envelopes. Each derivative statement holds under the corresponding
smoothness assumption.
\end{enumerate}
\end{lemma}

\begin{proof}
\leavevmode
We first show (i). Following \eqref{eq:szego} and \eqref{eq:monotone}, we have that
$c_0(\theta)^2=\Omega^\infty(\theta)\in[c,\gamma_\theta(0)]$, where $c$ is the eigenvalue bound of \Cref{ass:A3}.
This gives the bounds on $c_0$. Next, we recall from \Cref{lem:MAsummable}(i) that $\psi_k$ and $\phi_k$ are
continuous on $\Theta$, with $|\psi_k(\theta)|,|\phi_k(\theta)|\le M_k$ for $\theta\in\Theta$, and that
$\sum_{k\ge0}M_k=\mathcal M$. As $c_k=c_0\psi_k$ and $a_k=\phi_k/c_0$ by \eqref{eq:h-def}, and $c_0=e^{\chi_0/2}$ is
continuous on $\Theta$ by \Cref{rem:logspec}, the coefficients $c_k$ and $a_k$ are continuous on $\Theta$ as well. Since $0<\underline c_0\le c_0\le\bar c_0$, we find that
$\bar c_k\le\bar c_0\sup_{\theta\in\Theta}|\psi_k(\theta)|\le\bar c_0M_k$ and
$\bar a_k\le\sup_{\theta\in\Theta}|\phi_k(\theta)|/\underline c_0\le M_k/\underline c_0$, which is
\eqref{eq:budget-bounds}. Summing over $k$, we obtain the bounds on $\|\bar c\|_1$ and $\bar A_0$, and thus
$\bar A_n\to0$. Lastly, we get the comparisons between $\bar\phi_j$ and $\bar a_j$ from $\phi_j=c_0a_j$.

As for (ii), we know from \Cref{lem:MAsummable}(ii) that $\psi_k$ and $\phi_k$ are $C^1$ on
$\operatorname{int}\Theta$, with first derivatives bounded by $N'_k$ there, and that
$\sum_{k\ge0}N'_k=\mathcal M\sum_{m\ge1}\bar\chi'_m$. By
\Cref{lem:cep-poly}(ii), $\chi_0$ is $C^1$ there, and $\bar\chi'_0$ and $\sum_{m\ge1}\bar\chi'_m$ are finite.
Hence, $c_0=e^{\chi_0/2}$ is $C^1$, with $\partial_ic_0=\tfrac12c_0\partial_i\chi_0$.
Using the product and quotient rules, we find, for $i\le p$ and $\theta\in\operatorname{int}\Theta$, that
\[
  |\partial_ic_k|=c_0\bigl|\tfrac12\psi_k\partial_i\chi_0+\partial_i\psi_k\bigr|\le c_0M'_k,
  \qquad
  |\partial_ia_k|=c_0^{-1}\bigl|\partial_i\phi_k-\tfrac12\phi_k\partial_i\chi_0\bigr|\le M'_k/c_0,
\]
where we used that $|\psi_k|,|\phi_k|\le M_k$ and that $M'_k=\tfrac12\bar\chi'_0M_k+N'_k$ by \eqref{eq:majorant}.
These are the bounds in \eqref{eq:budget-sums}, since $\underline c_0\le c_0\le\bar c_0$. Summing the identity for
$M'_k$ over $k$, we find that $\sum_kM'_k<\infty$, and this gives the claims on $\|\bar c'\|_1$, $\bar A'_0$ and
$\bar A'_n$. The comparisons between $\bar\phi'_j$ and $\bar a'_j$ follow as in (i), now from
$\partial_i\phi_j=(\partial_ic_0)a_j+c_0\partial_ia_j$ and the triangle inequality.

Next, we turn to (iii), where we argue as in (ii) with one more derivative. Following \Cref{lem:MAsummable}(iii),
we know that $\psi_k$ and $\phi_k$ are $C^2$ on $\operatorname{int}\Theta$, with second derivatives bounded by
$N''_k$ there, and that $\sum_{k\ge0}N''_k<\infty$. By \Cref{lem:cep-poly}(iii), $\chi_0$ is $C^2$ there as well,
with $\bar\chi''_0<\infty$. Differentiating $c_0=e^{\chi_0/2}$ and
$1/c_0=e^{-\chi_0/2}$ twice, we get that
\[
  \partial_i\partial_lc_0=c_0\bigl(\tfrac12\partial_i\partial_l\chi_0+\tfrac14\partial_i\chi_0\,\partial_l\chi_0\bigr),
  \qquad
  \partial_i\partial_l(1/c_0)=c_0^{-1}\bigl(-\tfrac12\partial_i\partial_l\chi_0+\tfrac14\partial_i\chi_0\,\partial_l\chi_0\bigr).
\]
By the product rule and the bounds above, we find, for $i,l\le p$ and $\theta\in\operatorname{int}\Theta$, that
\[
  |\partial_i\partial_lc_k|
  \le c_0\Bigl[\bigl(\tfrac12\bar\chi''_0+\tfrac14(\bar\chi'_0)^2\bigr)M_k
   +2\cdot\tfrac12\bar\chi'_0N'_k+N''_k\Bigr]=c_0M''_k\le\bar c_0M''_k .
\]
In the same way, we find that $|\partial_i\partial_la_k|\le M''_k/c_0\le M''_k/\underline c_0$, which shows
\eqref{eq:budget-bounds-2}. The sum $\sum_kM''_k$ is finite, since $M''_k$ is a linear combination,
with finite coefficients, of $M_k$, $N'_k$ and $N''_k$, whose sums are finite.

Finally, we show (iv). By \Cref{lem:MAsummable}(iv), $\|M\|_s$, $\|N'\|_s$ and $\|N''\|_s$ are finite, the last
two under the additional assumptions of (ii) and (iii). Following \eqref{eq:majorant}, we have that
$\|M'\|_s\le\tfrac12\bar\chi'_0\|M\|_s+\|N'\|_s<\infty$, and in the same way $\|M''\|_s<\infty$ by
\eqref{eq:majorant-2}, where the norms depend only on $s$ and the envelopes. As in \eqref{eq:weighted-tail}, we
have, for nonnegative $x\in\ell^1_s$ and $n\ge0$, that
$\sum_{u\ge n}x_u\le(1+n)^{-s}\sum_{u\ge n}(1+u)^sx_u\le(1+n)^{-s}\|x\|_s$. Applying this to $x=M$, $M'$ and
$M''$, with $\bar a_u\le M_u/\underline c_0$, $\bar a'_u\le M'_u/\underline c_0$ and $\bar a''_u\le M''_u/\underline c_0$ by (i) to (iii), we obtain
\eqref{eq:budget-poly}.
\end{proof}

We now set
\begin{equation}\label{eq:n0}
  n_0:=\min\bigl\{n\ge1:\ \|\bar c\|_1\,\bar A_{n+1}\le\tfrac12\bigr\},
\end{equation}
which is finite, since $\bar A_n\downarrow0$ by \Cref{lem:budgets}(i), and which depends on the model only through
the envelopes. It plays the role of the threshold $N$ in
\citet[Prop.~3.5]{InoueKasahara2006}, who require $(\sum_{j\ge0}|c_j|)\sum_{k>N}|a_k|<1$ at a fixed
parameter. We use the envelopes instead, and $\frac12$ in place of $1$ so that a geometric series in the proof of
\Cref{lem:uniform-baxter} is at most twice its first term. We need to control the coefficient
tails and deviations
\begin{equation}\label{eq:deltas}
\begin{gathered}
  \pi_t:=\sum_{j\ge t}\bar\phi_j,\qquad
  \pi'_t:=\sum_{j\ge t}\bar\phi'_j,\qquad
  \pi''_t:=\sum_{j\ge t}\bar\phi''_j,\\
  \delta_t:=\sum_{j=1}^{t-1}\sup_{\theta\in\Theta}\bigl|\phi_{t-1,j}(\theta)-\phi_j(\theta)\bigr|,\qquad
  \delta'_t:=\sum_{j=1}^{t-1}\max_i\sup_{\theta\in\operatorname{int}\Theta}\bigl|\partial_i\phi_{t-1,j}(\theta)-\partial_i\phi_j(\theta)\bigr|,\\
  \delta''_t:=\sum_{j=1}^{t-1}\max_{i,l}\sup_{\theta\in\operatorname{int}\Theta}\bigl|\partial_i\partial_l\phi_{t-1,j}(\theta)-\partial_i\partial_l\phi_j(\theta)\bigr|,
\end{gathered}
\end{equation}
where the tails are defined for $t\ge1$ and the deviations for $t\ge2$, with $\delta_1=\delta'_1=\delta''_1:=0$.
We index by $t$ as in \eqref{eq:Mt}, where $Z_t$ is predicted with the coefficients $\phi_{t-1,j}(\theta)$. With
$t=n+1$, $\delta_{n+1}$ is the left-hand side of \eqref{eq:baxter-classical} with the supremum over
$\theta\in\Theta$ inside the sum. The next lemma is the uniform Baxter inequality in this notation.
\begin{lemma}\label{lem:uniform-baxter}
Suppose that \Cref{ass:A1,ass:A2,ass:A3} hold, and let $n\ge n_0$.
\begin{enumerate}
\item[(i)] It holds that
\begin{equation}\label{eq:uniform-baxter}
  \delta_{n+1}=\sum_{j=1}^{n}\sup_{\theta\in\Theta}\bigl|\phi_{n,j}(\theta)-\phi_j(\theta)\bigr|
  \ \le\ C_B\,\pi_{n+1}.
\end{equation}
\item[(ii)] If, in addition, \Cref{ass:A1p,ass:A2p} hold, then
\begin{equation}\label{eq:gradient-baxter}
  \delta'_{n+1}\ \le\ C'_B\,(\pi_{n+1}+\pi'_{n+1}).
\end{equation}
\item[(iii)] If, in addition, \Cref{ass:A1pp,ass:A2p,ass:A2pp} hold, then
\begin{equation}\label{eq:hessian-baxter}
  \delta''_{n+1}\ \le\ C''_B\,(\pi_{n+1}+\pi'_{n+1}+\pi''_{n+1}).
\end{equation}
\end{enumerate}
The constants $C_B$, $C'_B$ and $C''_B$ are given explicitly in the proof, and they depend on the model only
through the envelopes in \eqref{eq:ac-envelopes} and \eqref{eq:envelopes-2}.
\end{lemma}

\begin{proof}
\leavevmode
We follow \citet{InoueKasahara2006}, who expand in the innovations scaled to unit variance. Their coefficients are
the $c_k$ and $a_k$ of \eqref{eq:h-def}, so that $\phi_j(\theta)=c_0(\theta)a_j(\theta)$ and
$\psi_j(\theta)=c_j(\theta)/c_0(\theta)$, where $c_0(\theta)=\Omega^\infty(\theta)^{1/2}$ by \eqref{eq:szego}. We
first check that their results apply. Their condition (A1) requires that the process is purely nondeterministic and
that both coefficient sequences are absolutely summable. The process $X$ is purely nondeterministic for every
$\theta\in\Theta$ by \eqref{eq:wold}. By \Cref{lem:budgets}(i), the envelopes
$\bar c_k=\sup_{\theta\in\Theta}\vert c_k(\theta)\vert$ and $\bar a_k=\sup_{\theta\in\Theta}\vert a_k(\theta)\vert$
of \eqref{eq:ac-envelopes} have finite sums $\Vert\bar c\Vert_1$ and $\bar A_0$. Hence, for every $\theta\in\Theta$, both
coefficient sequences are absolutely summable.
Their condition (A1) is thus satisfied, and their results apply.

Following their Section~2.3, we let, for $\theta\in\Theta$ and $n,k,v\in\mathbb{N}\cup\{0\}$,
\[
  \beta_n(\theta):=\sum_{v=0}^\infty c_v(\theta)\,a_{n+v}(\theta),
  \qquad
  d_{k+1}(n,v;\theta):=\sum_{w=0}^\infty\beta_{n+v+w}(\theta)\,d_k(n,w;\theta),
\]
with $d_0(n,v;\theta):=1_{v=0}$. Our $d_k(n,v;\theta)$ is their $d_k(n,v)$. We bound these sequences by the
same recursion with the envelopes in place of the coefficients. That is, we let
\[
  \bar B_n:=\sum_{v=0}^{\infty}\bar c_v\,\bar a_{n+v},
  \qquad
  \bar S_n:=\sum_{m\ge n}\bar B_m,
\]
and we define $\bar D_k(n,v)$ by the recursion for $d_k(n,v;\theta)$, with $\bar B$ in place of $\beta$. Since all
terms are nonnegative, we may change the order of summation, and it holds that
\[
  \bar S_n=\sum_{v=0}^\infty\bar c_v\sum_{m\ge n}\bar a_{m+v}
  =\sum_{v=0}^\infty\bar c_v\,\bar A_{n+v}
  \le\Vert\bar c\Vert_1\bar A_n ,
\]
where we used that $\bar A_n$ is nonincreasing in $n$. In particular, $\bar S_n$ is finite and tends to $0$ as
$n\to\infty$. Since $\bar S_n$ is nonincreasing as well, it holds that, for $k\ge0$,
\[
  \sum_{v\ge0}\bar D_{k+1}(n,v)=\sum_{w=0}^\infty\bar D_k(n,w)\sum_{v\ge0}\bar B_{n+v+w}
  =\sum_{w=0}^\infty\bar D_k(n,w)\,\bar S_{n+w}
  \le\bar S_n\sum_{w=0}^\infty\bar D_k(n,w).
\]
Iterating this bound, starting from $\sum_{w\ge0}\bar D_0(n,w)=1$, we obtain that, for all $k\ge0$,
\begin{equation}\label{eq:Dk-total}
  \sum_{v\ge0}\bar D_k(n,v)\le\bar S_n^{\,k}.
\end{equation}
This adapts the argument in the proof of Lemma~2.7 of \citet{InoueKasahara2006}. At a fixed $\theta$, their $B_m$
and $D_k(n,0,v)$ are our $\bar B_m$ and $\bar D_k(n,v)$ with $\vert c_v(\theta)\vert$ and $\vert a_v(\theta)\vert$ in
place of the envelopes. They bound the corresponding sums by $(\sum_{m\ge0}B_m)^k$. We use the tail $\bar S_n$
instead of the full sum, and this is what makes the bound small for large $n$. By \eqref{eq:Dk-total}, every $\bar D_k(n,v)$ is
finite. Since $\vert\beta_n(\theta)\vert\le\bar B_n$, we find by induction on $k$ that
$\vert d_k(n,v;\theta)\vert\le\bar D_k(n,v)$ for all $\theta\in\Theta$, and thus all series defining $\beta_n$ and
$d_k$ converge absolutely.

Now, we turn to the prediction coefficients. Let $b_1(n,j;\theta):=c_0(\theta)\,a_j(\theta)$ and, for $k\ge2$,
\[
  b_k(n,j;\theta):=c_0(\theta)\sum_{v\ge0}a_{j+v}(\theta)\,d_{k-1}(n+1,v;\theta),
  \qquad
  \bar b_k(n,j):=\bar c_0\sum_{v\ge0}\bar a_{j+v}\,\bar D_{k-1}(n+1,v).
\]
Since $\vert d_{k-1}(n+1,v;\theta)\vert\le\bar D_{k-1}(n+1,v)$, we have that
$\vert b_k(n,j;\theta)\vert\le\bar b_k(n,j)$ for all $\theta\in\Theta$ and $k\ge2$. We sum over $j\ge1$ and use
that $\sum_{j\ge1}\bar a_{j+v}=\bar A_{v+1}\le\bar A_1$. By \eqref{eq:Dk-total} at $n+1$, we then find that
\begin{equation}\label{eq:bk-total}
  \sum_{j\ge1}\bar b_k(n,j)
  \le\bar c_0\sum_{v\ge0}\bar A_{v+1}\,\bar D_{k-1}(n+1,v)
  \le\bar c_0\,\bar A_1\,\bar S_{n+1}^{\,k-1},
  \qquad k\ge2 .
\end{equation}
\citet[Thm.~2.9 and eqns.~(3.1)--(3.2)]{InoueKasahara2006} express the finite-past and the infinite-past
prediction coefficients, $\phi_{n,j}(\theta)$ and $\phi_j(\theta)$, through these sequences. With $g_k$ given by
\[
  g_k(n,j;\theta):=
  \begin{cases}
    b_k(n,j;\theta), & k=1,3,\ldots,\\
    b_k(n,n+1-j;\theta), & k=2,4,\ldots,
  \end{cases}
\]
they show that, for each $j\in\{1,2,\dots,n\}$,
\[
  \phi_{n,j}(\theta)=\lim_{K\to\infty}\sum_{k=1}^Kg_k(n,j;\theta)
  \qquad\text{and}\qquad
  \phi_j(\theta)=g_1(n,j;\theta).
\]
Hence, $\phi_{n,j}(\theta)-\phi_j(\theta)=\sum_{k\ge2}g_k(n,j;\theta)$ as a limit of partial sums. For even $k$, the map
$j\mapsto n+1-j$ is a bijection of $\{1,\dots,n\}$, and so a sum over $j\le n$ of $\vert g_k(n,j;\theta)\vert$, or
of its supremum over $\theta$, equals the same sum for $b_k$.

We now show (i), following the proof of Theorem~4.1 of \citet{InoueKasahara2006}, who prove Baxter's inequality for
long-memory processes. Their proof needs estimates of $d_k$ under long memory, and here the geometric bound
\eqref{eq:Dk-total} takes their place. Here, $\pi_{n+1}=\sum_{j>n}\bar\phi_j$ is the tail of the envelopes
$\bar\phi_j$ of \eqref{eq:phi-env}. By the definition \eqref{eq:n0} of $n_0$, and since $\bar A_n$ is nonincreasing,
we have that $\bar S_{n+1}\le\Vert\bar c\Vert_1\bar A_{n+1}\le\frac12$ for $n\ge n_0$. Using the representation
above, we have that
\begin{align*}
  \delta_{n+1}&=\sum_{j=1}^n\sup_{\theta\in\Theta}\Bigl\vert\sum_{k\ge2}g_k(n,j;\theta)\Bigr\vert
  \le\sum_{k\ge2}\sum_{j=1}^n\sup_{\theta\in\Theta}\vert g_k(n,j;\theta)\vert
  \le\sum_{k\ge2}\sum_{j=1}^n\bar b_k(n,j)\\
  &\le\bar c_0\,\bar A_1\sum_{k\ge2}\bar S_{n+1}^{\,k-1}
  \le2\,\bar c_0\,\bar A_1\,\bar S_{n+1}
  \le2\,\bar c_0\,\bar A_1\,\Vert\bar c\Vert_1\,\bar A_{n+1}
  \le C_B\,\pi_{n+1},
\end{align*}
where $C_B:=2\,\bar c_0\,\bar A_1\,\Vert\bar c\Vert_1/\underline c_0$ and $\underline c_0=\inf_{\theta\in\Theta}c_0(\theta)$. In the first inequality, we bounded the
series by the sum of the absolute values of its terms and moved the supremum inside the sum over $k$. We then
interchanged the sums by Tonelli's theorem, since all terms are nonnegative. In the second, we used the bijection for
even $k$ and that the majorants $\bar b_k(n,j)$ do not depend on $\theta$. In the third, we used \eqref{eq:bk-total},
in the fourth that $\sum_{k\ge2}x^{k-1}=x/(1-x)\le2x$ for $0\le x\le\frac12$, and in the fifth the bound on
$\bar S_{n+1}$ above. In the last step, we used that $\bar A_{n+1}\le\pi_{n+1}/\underline c_0$ by
\Cref{lem:budgets}(i). This proves \eqref{eq:uniform-baxter}.

At a fixed $\theta\in\Theta$, we can run the same argument with $\vert c_v(\theta)\vert$ and $\vert a_v(\theta)\vert$
in place of the envelopes. For $n\ge n_0$, the analogue of $\bar S_{n+1}$ at $\theta$ is at most
$\bar S_{n+1}\le\frac12$. Since $c_0(\theta)\sum_{j>n}\vert a_j(\theta)\vert=\sum_{j>n}\vert\phi_j(\theta)\vert$, and
since $\underline c_0\le\bar c_0$ gives $2\,\bar A_1\Vert\bar c\Vert_1\le C_B$, we obtain the pointwise bound
\[
  \sum_{j=1}^n\vert\phi_{n,j}(\theta)-\phi_j(\theta)\vert\le C_B\sum_{j>n}\vert\phi_j(\theta)\vert,
  \qquad n\ge n_0,\ \theta\in\Theta.
\]

Next, we turn to the first derivatives, and we fix $i\le p$. \citet[Remark~C.2]{SubbaRaoYang2021} note that
Baxter-type bounds for the derivatives can also be obtained by differentiating a series representation of this kind
term by term. We take this route. For $n\ge n_0$, we have that
\begin{align*}
  \sum_{j=1}^{n}\sup_{\theta \in \operatorname{int}\Theta}\bigl|\partial_i\phi_{n,j}(\theta)-\partial_i\phi_j(\theta)\bigr|
  &=\sum_{j=1}^{n}\sup_{\theta \in \operatorname{int}\Theta}\Bigl|\sum_{k=2}^\infty \partial_ig_k(n,j;\theta) \Bigr|
  \le \sum_{j=1}^{n}\sum_{k=2}^\infty\sup_{\theta \in \operatorname{int}\Theta}\bigl|\partial_ig_k(n,j;\theta)\bigr| \\
  &= \sum_{k=2}^\infty\sum_{j=1}^{n}\sup_{\theta \in \operatorname{int}\Theta}\bigl|\partial_ib_k(n,j;\theta)\bigr| ,
\end{align*}
where we used Tonelli's theorem and, for even $k$, the bijection $j\mapsto n+1-j$ in the last step. In the first step, and
in several steps below, we differentiate a series term by term. We justify this once. Let $f_0,f_1,\dots$ be
$C^1$ on $\operatorname{int}\Theta$, and suppose that $\sum_{v\ge0}\sup_{\theta\in\operatorname{int}\Theta}\vert
f_v(\theta)\vert$ and, for every $i\le p$, $\sum_{v\ge0}\sup_{\theta\in\operatorname{int}\Theta}\vert\partial_if_v(\theta)\vert$
are finite. By the Weierstrass M-test and \citet[Thm.~7.17]{Rudin1976} applied in each coordinate $\theta_i$, the
partial derivatives of $\sum_vf_v$ then exist and equal $\sum_v\partial_if_v$. These are continuous as uniform limits
of continuous functions, and so $\sum_vf_v$ is $C^1$ on $\operatorname{int}\Theta$ \citep[Thm.~9.21]{Rudin1976}.
The coefficients $c_v$ and $a_v$ are $C^1$ by
\Cref{lem:budgets}(ii). By induction on $k$, we show at the same time that $d_k$ is $C^1$, that $\partial_id_k$
is given by the formula below and that the bound \eqref{eq:dprime-dom} below holds. Then $b_k$ is $C^1$ as well.

To bound the right-hand side above, we note that, for $k\ge2$,
\begin{align*}
  \partial_ib_k(n,j;\theta)
  ={}& \partial_ic_0(\theta)\sum_{v\ge0} a_{j+v}(\theta)\,d_{k-1}(n+1,v;\theta)
  +c_0(\theta)\sum_{v\ge0} \partial_ia_{j+v}(\theta)\,d_{k-1}(n+1,v;\theta)\\
  &+c_0(\theta)\sum_{v\ge0} a_{j+v}(\theta)\,\partial_id_{k-1}(n+1,v;\theta).
\end{align*}
Since $d_0(n,v;\theta)=1_{v=0}$ does not depend on $\theta$, we have that $\partial_id_0(n,v;\theta)=0$. For
$k\ge0$, differentiating term by term, we get that
\begin{align*}
  \partial_id_{k+1}(n,v;\theta)&=\sum_{w\ge 0}\partial_i\beta_{n+v+w}(\theta)\,d_k(n,w;\theta)
  +\sum_{w\ge 0}\beta_{n+v+w}(\theta)\,\partial_id_k(n,w;\theta),\\
  \partial_i\beta_n(\theta)&=\sum_{v\ge 0}\partial_ic_v(\theta)\,a_{n+v}(\theta)
  +\sum_{v\ge 0}c_v(\theta)\,\partial_ia_{n+v}(\theta).
\end{align*}

We now define the majorants of the first derivatives. They use the envelopes $\bar a'_n$ and $\bar c'_v$ of the first
derivatives in \eqref{eq:ac-envelopes}, for which $\Vert\bar c'\Vert_1<\infty$, $\bar A'_0<\infty$ and
$\bar A'_n\downarrow0$ by \Cref{lem:budgets}(ii). For
$n,v\in\mathbb{N}\cup\{0\}$, we let
\[
  \bar{\beta}_n^\prime := \sum_{v\ge 0} \bar{c}_v^{\prime}\, \bar{a}_{n+v} + \sum_{v\ge 0} \bar{c}_v\, \bar{a}_{n+v}^\prime,
  \qquad
  \bar S'_n:=\sum_{m\ge n}\bar\beta'_m ,
\]
and we let $\bar{d}^\prime_0(n,v) := 0$ and
\[
  \bar{d}^\prime_{k+1}(n,v) := \sum_{w=0}^\infty \bigl[\bar{\beta}^\prime_{n+v+w}\, \bar{D}_k(n,w) +\bar{B}_{n+v+w}\, \bar{d}^\prime_k(n,w)\bigr].
\]
As for $\bar S_n$, we have that
\[
  \bar S'_n=\sum_{v\ge0}\bigl(\bar c'_v\,\bar A_{n+v}+\bar c_v\,\bar A'_{n+v}\bigr)\le\Vert\bar c'\Vert_1\bar A_n+\Vert\bar c\Vert_1\bar A'_n<\infty,
\]
and, as in the derivation of \eqref{eq:Dk-total}, it holds that
\[
  \sum_{v\ge0}\bar d'_{k+1}(n,v)\le\bar S'_n\sum_{w\ge0}\bar D_k(n,w)+\bar S_n\sum_{w\ge0}\bar d'_k(n,w).
\]
As $\sum_w\bar d'_0(n,w)=0$ and $\sum_w\bar D_k(n,w)\le\bar S_n^{\,k}$ by \eqref{eq:Dk-total}, we conclude by
induction on $k$ that
\begin{equation}\label{eq:dprime-total}
  \sum_{v\ge0}\bar d'_k(n,v)\le k\,\bar S'_n\,\bar S_n^{\,k-1},\qquad k\ge1 .
\end{equation}
Indeed, for $k=1$, it follows from the recursive bound above with $k=0$ that $\sum_v\bar d'_1(n,v)\le\bar S'_n$. If
\eqref{eq:dprime-total} holds for $k$, we insert it into the recursive bound and find that
$\sum_v\bar d'_{k+1}(n,v)\le\bar S'_n\bar S_n^{\,k}+\bar S_n\,k\,\bar S'_n\bar S_n^{\,k-1}=(k+1)\,\bar S'_n\bar S_n^{\,k}$.
In particular, every $\bar d'_k(n,v)$ is finite, and so is every $\bar\beta'_n$, since $\bar\beta'_n\le\bar S'_n$. We now show
that, for all $k,n,v$, all $i\le p$ and all $\theta\in\operatorname{int}\Theta$, these majorants bound the derivatives,
\begin{equation}\label{eq:dprime-dom}
  \vert\partial_i\beta_n(\theta)\vert\le\bar\beta'_n
  \qquad\text{and}\qquad
  \vert\partial_id_{k}(n,v;\theta)\vert\le \bar{d}_{k}^\prime(n,v).
\end{equation}
We obtain the first bound from the formula for $\partial_i\beta_n$ and the triangle inequality. We show the second
by induction on $k$. For $k=0$, both sides are zero. If $\vert\partial_id_k(n,w;\theta)\vert\le\bar d'_k(n,w)$ for all
$w$, then we find from the formula for $\partial_id_{k+1}$, together with $\vert\beta_m(\theta)\vert\le\bar B_m$ and
$\vert d_k(n,w;\theta)\vert\le\bar D_k(n,w)$, that
\[
  \vert\partial_id_{k+1}(n,v;\theta)\vert\le\sum_{w\ge0}\bigl[\bar\beta'_{n+v+w}\,\bar D_k(n,w)+\bar B_{n+v+w}\,\bar d'_k(n,w)\bigr]=\bar d'_{k+1}(n,v).
\]

Inserting \eqref{eq:dprime-dom}, the bound $\vert d_{k-1}(n+1,v;\theta)\vert\le\bar D_{k-1}(n+1,v)$ and the
envelopes into the formula for $\partial_ib_k$, we find that, for all $i\le p$ and $\theta\in\operatorname{int}\Theta$,
\begin{align*}
  \vert\partial_ib_k(n,j;\theta)\vert\le\bar b'_k(n,j)
  :={}&\bar c'_0\sum_{v\ge0}\bar a_{j+v}\,\bar D_{k-1}(n+1,v)
  +\bar c_0\sum_{v\ge0}\bar a'_{j+v}\,\bar D_{k-1}(n+1,v)\\
  &+\bar c_0\sum_{v\ge0}\bar a_{j+v}\,\bar d'_{k-1}(n+1,v).
\end{align*}
Summing over $j\ge1$ as for \eqref{eq:bk-total}, and using also \eqref{eq:dprime-total} at $n+1$ and that
$\sum_{j\ge1}\bar a'_{j+v}\le\bar A'_1$, we obtain that
\begin{equation}\label{eq:bprime-total}
  \sum_{j\ge1}\bar b'_k(n,j)\le Q\,\bar S_{n+1}^{\,k-1}+(k-1)\,\bar c_0\,\bar A_1\,\bar S'_{n+1}\,\bar S_{n+1}^{\,k-2},
  \qquad Q:=\bar c'_0\,\bar A_1+\bar c_0\,\bar A'_1 .
\end{equation}
We can now justify the term-by-term differentiation in this part. The argument above applies to the series over $v$ and $w$ that define $\beta_n$, $d_k$ and $b_k$. Indeed, the sums of
the suprema of their terms are at most $\bar B_n$, $\bar D_k(n,v)$ and $\bar b_k(n,j)/\bar c_0$, and the sums of the
suprema of the derivatives of their terms are at most $\bar\beta'_n$, $\bar d'_k(n,v)$ and $\bar b'_k(n,j)/\bar c_0$.
All of these are finite. The same argument applies, for the series over $k$ in the first display of this part, with $\bar b_k(n,j)$ and $\bar b'_k(n,j)$, which are summable in $k$ by \eqref{eq:bk-total} and
\eqref{eq:bprime-total}, since $\bar S_{n+1}\le\frac12$ for $n\ge n_0$. Hence, for $n\ge n_0$, it holds that
\begin{align*}
  \sum_{j=1}^{n}\sup_{\theta \in \operatorname{int}\Theta}\bigl|\partial_i\phi_{n,j}(\theta)-\partial_i\phi_j(\theta)\bigr|
  &\le\sum_{k\ge2}\Bigl[Q\,\bar S_{n+1}^{\,k-1}+(k-1)\,\bar c_0\,\bar A_1\,\bar S'_{n+1}\,\bar S_{n+1}^{\,k-2}\Bigr]\\
  &=\frac{Q\,\bar S_{n+1}}{1-\bar S_{n+1}}+\frac{\bar c_0\,\bar A_1\,\bar S'_{n+1}}{(1-\bar S_{n+1})^2}
  \le2\,Q\,\bar S_{n+1}+4\,\bar c_0\,\bar A_1\,\bar S'_{n+1},
\end{align*}
where, in the first step, we combined the first display of this part with the bound
$\vert\partial_ib_k(n,j;\theta)\vert\le\bar b'_k(n,j)$ and \eqref{eq:bprime-total}. In the equality, we used that
$\sum_{k\ge2}x^{k-1}=x/(1-x)$ and that $\sum_{k\ge2}{(k-1)}x^{k-2}=(1-x)^{-2}$ for $0\le x<1$. Since $\bar b'_k(n,j)$
does not depend on $i$, the same bound holds for $\delta'_{n+1}$ of \eqref{eq:deltas}, which has
$\max_{i\le p}\sup_{\theta\in\operatorname{int}\Theta}$ in each summand. Inserting the bounds on
$\bar S_{n+1}$ and $\bar S'_{n+1}$ above, we obtain that
\[
  \delta'_{n+1}\le\tilde C'_B\bigl(\bar A_{n+1}+\bar A'_{n+1}\bigr),
  \qquad
  \tilde C'_B:=2\,Q\,\Vert\bar c\Vert_1+4\,\bar c_0\,\bar A_1\bigl(\Vert\bar c'\Vert_1+\Vert\bar c\Vert_1\bigr).
\]
By \Cref{lem:budgets}(i)--(ii), we also have that $\bar A_{n+1}\le\pi_{n+1}/\underline c_0$ and
$\bar A'_{n+1}\le\pi'_{n+1}/\underline c_0+\bar c'_0\,\pi_{n+1}/\underline c_0^{\,2}$. This proves
\eqref{eq:gradient-baxter} with $C'_B:=\tilde C'_B\,(1+\bar c'_0/\underline c_0)/\underline c_0$.

Lastly, we turn to the second derivatives, and we fix $i,l\le p$. For $n\ge n_0$, as for the first
derivatives, we have that
\[
  \sum_{j=1}^{n}\sup_{\theta \in \operatorname{int}\Theta}\bigl|\partial_i\partial_l\phi_{n,j}(\theta)-\partial_i\partial_l\phi_j(\theta)\bigr|
  \le\sum_{k=2}^\infty\sum_{j=1}^{n}\sup_{\theta \in \operatorname{int}\Theta}\bigl|\partial_i\partial_lb_k(n,j;\theta)\bigr| .
\]
Here we differentiate the series of first derivatives term by term once more. We justify this as before. The first
derivatives of $c_v$ and $a_v$ are $C^1$ by \Cref{lem:budgets}(iii), and those of $d_k$ and $b_k$ are $C^1$ by
induction on $k$. To bound the right-hand side, we differentiate the formula
for $\partial_lb_k$ with respect to $\theta_i$. Fix $\theta\in\operatorname{int}\Theta$. Suppressing $\theta$ in the
notation, we find that, for $k\ge2$,
\begin{align*}
  \partial_i\partial_lb_k(n,j)
  ={}&\sum_{v\ge0}\bigl[\partial_i\partial_lc_0\,a_{j+v}+c_0\,\partial_i\partial_la_{j+v}\bigr]\,d_{k-1}(n+1,v)\\
  &+\sum_{v\ge0}\bigl[\partial_ic_0\,\partial_la_{j+v}+\partial_lc_0\,\partial_ia_{j+v}\bigr]\,d_{k-1}(n+1,v)\\
  &+\sum_{v\ge0}\bigl[\partial_ic_0\,a_{j+v}+c_0\,\partial_ia_{j+v}\bigr]\,\partial_ld_{k-1}(n+1,v)\\
  &+\sum_{v\ge0}\bigl[\partial_lc_0\,a_{j+v}+c_0\,\partial_la_{j+v}\bigr]\,\partial_id_{k-1}(n+1,v)\\
  &+c_0\sum_{v\ge0}a_{j+v}\,\partial_i\partial_ld_{k-1}(n+1,v).
\end{align*}
Likewise, $\partial_i\partial_ld_0(n,v)=0$, and, for $k\ge0$,
\begin{align*}
  \partial_i\partial_ld_{k+1}(n,v)
  ={}&\sum_{w\ge0}\partial_i\partial_l\beta_{n+v+w}\,d_k(n,w)
  +\sum_{w\ge0}\beta_{n+v+w}\,\partial_i\partial_ld_k(n,w)\\
  &+\sum_{w\ge0}\bigl[\partial_i\beta_{n+v+w}\,\partial_ld_k(n,w)+\partial_l\beta_{n+v+w}\,\partial_id_k(n,w)\bigr],\\
  \partial_i\partial_l\beta_n
  ={}&\sum_{v\ge0}\partial_i\partial_lc_v\,a_{n+v}
  +\sum_{v\ge0}c_v\,\partial_i\partial_la_{n+v}
  +\sum_{v\ge0}\bigl[\partial_ic_v\,\partial_la_{n+v}+\partial_lc_v\,\partial_ia_{n+v}\bigr].
\end{align*}

Now, we define the second-order analogues of $\bar\beta'_n$ and $\bar d'_k(n,v)$. They also use the envelopes
$\bar a''_n$ and $\bar c''_v$ of the second derivatives in \eqref{eq:envelopes-2}, for which
$\Vert\bar c''\Vert_1<\infty$, $\bar A''_0<\infty$ and $\bar A''_n\downarrow0$ by \Cref{lem:budgets}(iii). Compared
with the first-order formulas, the only new type of term
in the three formulas above is the mixed one, in which two different factors are each differentiated once. These
terms come in pairs, such as $\partial_ic_v\,\partial_la_{n+v}+\partial_lc_v\,\partial_ia_{n+v}$ or
$\partial_i\beta_{n+v+w}\,\partial_ld_k(n,w)+\partial_l\beta_{n+v+w}\,\partial_id_k(n,w)$. Since the first-order
bounds do not depend on the coordinate, we bound such a pair by $2\,\bar c'_v\,\bar a'_{n+v}$, respectively by
$2\,\bar\beta'_{n+v+w}\,\bar d'_k(n,w)$, where we used \eqref{eq:dprime-dom} for the latter. Bounding all remaining
factors by their envelopes, we are led to define, for $n,v\in\mathbb{N}\cup\{0\}$,
\[
  \bar\beta''_n:=\sum_{v\ge0}\bar c''_v\,\bar a_{n+v}+2\sum_{v\ge0}\bar c'_v\,\bar a'_{n+v}+\sum_{v\ge0}\bar c_v\,\bar a''_{n+v},
  \qquad
  \bar S''_n:=\sum_{m\ge n}\bar\beta''_m ,
\]
and to let $\bar d''_0(n,v):=0$ and
\[
  \bar d''_{k+1}(n,v):=\sum_{w=0}^\infty\bigl[\bar\beta''_{n+v+w}\,\bar D_k(n,w)+2\,\bar\beta'_{n+v+w}\,\bar d'_k(n,w)+\bar B_{n+v+w}\,\bar d''_k(n,w)\bigr].
\]
Similarly, we have that
\[
  \bar S''_n=\sum_{v\ge0}\bigl(\bar c''_v\,\bar A_{n+v}+2\,\bar c'_v\,\bar A'_{n+v}+\bar c_v\,\bar A''_{n+v}\bigr)\le\Vert\bar c''\Vert_1\bar A_n+2\Vert\bar c'\Vert_1\bar A'_n+\Vert\bar c\Vert_1\bar A''_n<\infty,
\]
and, by the same computation, it holds that
\[
  \sum_{v\ge0}\bar d''_{k+1}(n,v)\le\bar S''_n\sum_{w\ge0}\bar D_k(n,w)+2\,\bar S'_n\sum_{w\ge0}\bar d'_k(n,w)+\bar S_n\sum_{w\ge0}\bar d''_k(n,w).
\]
Since the first two sums are bounded by \eqref{eq:Dk-total} and \eqref{eq:dprime-total}, we again conclude by
induction on $k$ that
\begin{equation}\label{eq:dpp-total}
  \sum_{v\ge0}\bar d''_k(n,v)\le k\,\bar S''_n\,\bar S_n^{\,k-1}+k(k-1)\,(\bar S'_n)^2\,\bar S_n^{\,k-2},\qquad k\ge1,
\end{equation}
where the second term is absent for $k=1$. Indeed, for $k=1$, it follows from the recursive bound above with $k=0$
that $\sum_{v\ge0}\bar d''_1(n,v)\le\bar S''_n$. If \eqref{eq:dpp-total} holds for $k$, then
\begin{align*}
  \sum_{v\ge0}\bar d''_{k+1}(n,v)
  &\le\bar S''_n\,\bar S_n^{\,k}+2\,\bar S'_n\,k\,\bar S'_n\,\bar S_n^{\,k-1}+\bar S_n\bigl[k\,\bar S''_n\,\bar S_n^{\,k-1}+k(k-1)\,(\bar S'_n)^2\,\bar S_n^{\,k-2}\bigr]\\
  &=(k+1)\,\bar S''_n\,\bar S_n^{\,k}+(k+1)k\,(\bar S'_n)^2\,\bar S_n^{\,k-1},
\end{align*}
as desired. In particular, every $\bar d''_k(n,v)$ is finite, and so is every $\bar\beta''_n$, since
$\bar\beta''_n\le\bar S''_n$. As for
\eqref{eq:dprime-dom}, we conclude from the formulas above, the triangle inequality and induction on $k$ that, for all
$k,n,v$, all $i,l\le p$ and all $\theta\in\operatorname{int}\Theta$,
\begin{equation}\label{eq:dpp-dom}
  \vert\partial_i\partial_l\beta_n(\theta)\vert\le\bar\beta''_n
  \qquad\text{and}\qquad
  \vert\partial_i\partial_ld_{k}(n,v;\theta)\vert\le \bar d''_{k}(n,v),
\end{equation}
where we now also use \eqref{eq:dprime-dom} for the mixed terms in the induction step.

Inserting \eqref{eq:dpp-dom}, \eqref{eq:dprime-dom}, the bound on $\vert d_{k-1}(n+1,v;\theta)\vert$ and the
envelopes into the formula for $\partial_i\partial_lb_k$, we find that $\vert\partial_i\partial_lb_k(n,j;\theta)\vert\le\bar b''_k(n,j)$ for all
$i,l\le p$ and $\theta\in\operatorname{int}\Theta$, where
\begin{align*}
  \bar b''_k(n,j):={}&\sum_{v\ge0}\bigl(\bar c''_0\,\bar a_{j+v}+2\,\bar c'_0\,\bar a'_{j+v}+\bar c_0\,\bar a''_{j+v}\bigr)\,\bar D_{k-1}(n+1,v)\\
  &+2\sum_{v\ge0}\bigl(\bar c'_0\,\bar a_{j+v}+\bar c_0\,\bar a'_{j+v}\bigr)\,\bar d'_{k-1}(n+1,v)
  +\bar c_0\sum_{v\ge0}\bar a_{j+v}\,\bar d''_{k-1}(n+1,v).
\end{align*}
Summing over $j\ge1$ as for \eqref{eq:bprime-total}, and using also \eqref{eq:dpp-total} at $n+1$ and that
$\sum_{j\ge1}\bar a''_{j+v}\le\bar A''_1$, we obtain that
\begin{equation}\label{eq:bpp-total}
\begin{aligned}
  \sum_{j\ge1}\bar b''_k(n,j)\le{}&P\,\bar S_{n+1}^{\,k-1}+2(k-1)\,Q\,\bar S'_{n+1}\,\bar S_{n+1}^{\,k-2}\\
  &+\bar c_0\,\bar A_1\bigl[(k-1)\,\bar S''_{n+1}\,\bar S_{n+1}^{\,k-2}+(k-1)(k-2)\,(\bar S'_{n+1})^2\,\bar S_{n+1}^{\,k-3}\bigr],
\end{aligned}
\end{equation}
where $P:=\bar c''_0\,\bar A_1+2\,\bar c'_0\,\bar A'_1+\bar c_0\,\bar A''_1$ and $Q$ is the constant of
\eqref{eq:bprime-total}. The last term is absent for $k=2$. The argument for term-by-term differentiation in part (ii) applies to the series of first derivatives. The sums of the suprema of
their terms are at most $\bar\beta'_n$, $\bar d'_k(n,v)$ and $\bar b'_k(n,j)/\bar c_0$, as in part (ii), and the
sums of the suprema of the derivatives of their terms are at most $\bar\beta''_n$, $\bar d''_k(n,v)$ and
$\bar b''_k(n,j)/\bar c_0$, which are finite. The same argument applies, for the series over $k$, with
$\bar b'_k(n,j)$ and $\bar b''_k(n,j)$, which are summable in $k$ by \eqref{eq:bprime-total} and \eqref{eq:bpp-total}.
Hence, for $n\ge n_0$, where $\bar S_{n+1}\le\frac12$, it holds that
\begin{align*}
  &\sum_{j=1}^{n}\sup_{\theta \in \operatorname{int}\Theta}\bigl|\partial_i\partial_l\phi_{n,j}(\theta)-\partial_i\partial_l\phi_j(\theta)\bigr|
  \le\sum_{k\ge2}\sum_{j\ge1}\bar b''_k(n,j)\\
  &\qquad\le\frac{P\,\bar S_{n+1}}{1-\bar S_{n+1}}+\frac{2Q\,\bar S'_{n+1}+\bar c_0\,\bar A_1\,\bar S''_{n+1}}{(1-\bar S_{n+1})^2}+\frac{2\,\bar c_0\,\bar A_1\,(\bar S'_{n+1})^2}{(1-\bar S_{n+1})^3}\\
  &\qquad\le2P\,\bar S_{n+1}+8Q\,\bar S'_{n+1}+4\,\bar c_0\,\bar A_1\,\bar S''_{n+1}+16\,\bar c_0\,\bar A_1\,(\bar S'_{n+1})^2,
\end{align*}
where we summed \eqref{eq:bpp-total} over $k\ge2$. Besides the two series used for the first derivatives, we used
that $\sum_{k\ge3}{(k-1)(k-2)}x^{k-3}=2(1-x)^{-3}$ for $0\le x<1$. Since
$\bar b''_k(n,j)$ does not depend on $i$ or $l$, the same bound holds, as for $\delta'_{n+1}$, for $\delta''_{n+1}$,
which has $\max_{i,l\le p}\sup_{\theta\in\operatorname{int}\Theta}$ in each summand. We insert the bounds on
$\bar S_{n+1}$, $\bar S'_{n+1}$ and $\bar S''_{n+1}$ above and use that $(\bar S'_{n+1})^2\le\bar S'_1\,\bar S'_{n+1}$,
since $\bar S'_n$ is nonincreasing. We obtain that
\begin{align*}
  \delta''_{n+1}&\le\tilde C''_B\bigl(\bar A_{n+1}+\bar A'_{n+1}+\bar A''_{n+1}\bigr),\\
  \tilde C''_B&:=2P\Vert\bar c\Vert_1+\bigl(8Q+16\,\bar c_0\bar A_1\bar S'_1\bigr)\bigl(\Vert\bar c'\Vert_1+\Vert\bar c\Vert_1\bigr)\\
  &\qquad+4\,\bar c_0\bar A_1\bigl(\Vert\bar c''\Vert_1+2\Vert\bar c'\Vert_1+\Vert\bar c\Vert_1\bigr).
\end{align*}
It remains to pass to $\pi_{n+1}$, $\pi'_{n+1}$ and $\pi''_{n+1}$. Since $a_j(\theta)=\phi_j(\theta)/c_0(\theta)$,
it follows from the product rule that
\[
  \bar a''_j\le\frac{\bar\phi''_j}{\underline c_0}+\frac{2\,\bar c'_0\,\bar\phi'_j}{\underline c_0^{\,2}}+\Bigl(\frac{\bar c''_0}{\underline c_0^{\,2}}+\frac{2(\bar c'_0)^2}{\underline c_0^{\,3}}\Bigr)\bar\phi_j .
\]
Summing over $j\ge n+1$ and combining this with the bounds on $\bar A_{n+1}$ and $\bar A'_{n+1}$ used for
$\delta'_{n+1}$, we obtain that $\delta''_{n+1}\le C''_B(\pi_{n+1}+\pi'_{n+1}+\pi''_{n+1})$ with
$C''_B:=\tilde C''_B\bigl(1+2\bar c'_0/\underline c_0+2(\bar c'_0/\underline c_0)^2+\bar c''_0/\underline c_0\bigr)/\underline c_0$,
which is \eqref{eq:hessian-baxter}.
\end{proof}

We now derive from \Cref{lem:uniform-baxter} the bounds on the quantities that appear in \Cref{app:likelihood}. We define
\begin{equation}\label{eq:tails}
  \rho_t:=\delta_t+\delta'_t+\pi_t+\pi'_t,\qquad
  \bar\delta:=\sup_{t\ge1}\delta_t,\qquad \bar\delta':=\sup_{t\ge1}\delta'_t ,
\end{equation}
and, for the second-order results,
\begin{equation}\label{eq:tails-2}
  \rho^{(2)}_t:=\rho_t+\delta''_t+\pi''_t,\qquad
  \bar\delta'':=\sup_{t\ge1}\delta''_t .
\end{equation}
\begin{corollary}\label{cor:rho}\label{cor:rho-2}
\begin{enumerate}
\item[(i)] \leavevmode
Let \Cref{ass:A1,ass:A2,ass:A3} hold, with \Cref{ass:A1p,ass:A2p} for the statements that involve
$\delta'_t$ and $\pi'_t$. Then $\bar\delta,\bar\delta'<\infty$, and for $t\ge n_0+1$, we have that
$\delta_t\le C_B\pi_t$, $\delta'_t\le C'_B(\pi_t+\pi'_t)$ and hence $\delta_t+\pi_t\le(1+C_B)\pi_t\to0$, since $\pi_t$
is a tail of $\Pi\le\mathcal M$ (\Cref{lem:MAsummable}). Consequently,
\begin{equation}\label{eq:uniform-l1}
  \sup_{t\ge1}\sum_{j=1}^{t-1}\sup_\theta|\phi_{t-1,j}(\theta)|\le\Pi+\bar\delta<\infty,
  \qquad
  \sup_{t\ge1}\sum_{j=1}^{t-1}\max_i\sup_\theta|\partial_i\phi_{t-1,j}(\theta)|\le\Pi'+\bar\delta'<\infty .
\end{equation}
Moreover, for every $s\in[0,1)$, there is a constant $C^{(1)}_s<\infty$, depending only on $s$ and the envelopes,
such that
\begin{equation}\label{eq:rho-poly}
  \pi_t+\pi'_t\le C^{(1)}_s(1+t)^{-s}
  \qquad\text{and}\qquad
  \rho_t\le C^{(1)}_s(1+t)^{-s},\qquad t\ge1.
\end{equation}
In particular, $\rho_t\to0$ and $\sum_{t\le T}\rho_t=O(T^{1-s})$. Under \Cref{ass:A1,ass:A2,ass:A3} alone, it holds for every
$s\in[0,1)$ that $\delta_t+\pi_t\le C^{(0)}_s(1+t)^{-s}$ for all $t\ge1$, where
$C^{(0)}_s:=\max\{(1+C_B)\bar c_0\|M\|_s/\underline c_0,\ (1+n_0)^s[n_0G_2/c+2\Pi]\}$.
\item[(ii)] \leavevmode
Let, in addition, \Cref{ass:A1pp,ass:A2p,ass:A2pp} hold. Then $\bar\delta''<\infty$, and for $t\ge n_0+1$, we
have that $\delta''_t\le C''_B(\pi_t+\pi'_t+\pi''_t)$. Consequently,
\begin{equation}\label{eq:uniform-l1-2}
  \sup_{t\ge1}\sum_{j=1}^{t-1}\max_{i,l}\sup_\theta|\partial_i\partial_l\phi_{t-1,j}(\theta)|\le\Pi''+\bar\delta''<\infty .
\end{equation}
Moreover, for every $s\in[0,1)$, there is a constant $C^{(2)}_s<\infty$, depending only on $s$ and the envelopes,
such that $\rho^{(2)}_t\le C^{(2)}_s(1+t)^{-s}$ for $t\ge1$. In particular, $\rho^{(2)}_t\to0$.
\end{enumerate}
\end{corollary}

\begin{proof}
\leavevmode
We first show (i) for $t\ge n_0+1$, so that \Cref{lem:uniform-baxter} applies with $n=t-1\ge n_0$. For the
deviations $\delta_t$, $\delta'_t$ and the tails $\pi_t$, $\pi'_t$ of \eqref{eq:deltas}, we then have that
$\rho_t\le(1+C_B+C'_B)(\pi_t+\pi'_t)$ by \Cref{lem:uniform-baxter}(i)--(ii). Summing the bounds of
\Cref{lem:budgets}(i)--(ii) over $j\ge t$, we also get that $\pi_t\le\bar c_0\bar A_t$ and
$\pi'_t\le\bar c'_0\bar A_t+\bar c_0\bar A'_t$.

For the finitely many $t\le n_0$, we use bounds in terms of the envelopes alone. By \eqref{eq:YW-finite} and
\Cref{ass:A3}, the vector $\phi_{t-1,\cdot}(\theta)=\Sigma_{t-1}(\theta)^{-1}\gamma_{1:t-1}(\theta)$ has norm at most
$c^{-1}\|\gamma_{1:t-1}(\theta)\|\le G_2/c$, as in the proof of \Cref{lem:finite-regularity}(ii). As each
coordinate is bounded by this norm, we have that
$\sum_{j\le t-1}\sup_{\theta\in\Theta}|\phi_{t-1,j}(\theta)|\le(t-1)G_2/c$. Since
$\Pi=\sum_{j\ge1}\bar\phi_j$, we conclude by the triangle inequality that $\delta_t\le(t-1)G_2/c+\Pi$.
Similarly, we get from \Cref{lem:finite-regularity}(ii) that the same sum for the first derivatives is at most
$(t-1)K_1$, and so $\delta'_t\le(t-1)K_1+\Pi'$, where $\Pi'<\infty$ by \Cref{lem:MAsummable}(ii). As $\pi_t\le\Pi$ and
$\pi'_t\le\Pi'$, we have that
\[
  \rho_t\le R_0:=n_0\bigl[G_2/c+K_1\bigr]+2(\Pi+\Pi')
  \qquad(t\le n_0),
\]
where $n_0$ depends only on the envelopes by \eqref{eq:n0}. With the bounds for $t\ge n_0+1$, we conclude that
$\bar\delta,\bar\delta'<\infty$, and we obtain \eqref{eq:uniform-l1} by the triangle inequality.

Now, let $s\in[0,1)$. By the bounds on $\pi_t$ and $\pi'_t$ above and the polynomial tail bounds
\eqref{eq:budget-poly}, we find for all $t\ge1$ that
$\pi_t+\pi'_t\le(\bar c_0+\bar c'_0)\bar A_t+\bar c_0\bar A'_t\le K_s(1+t)^{-s}$, where
$K_s:=[(\bar c_0+\bar c'_0)\|M\|_s+\bar c_0\|M'\|_s]/\underline c_0$. Hence, $\rho_t\le(1+C_B+C'_B)K_s(1+t)^{-s}$
for $t\ge n_0+1$, and $\rho_t\le R_0\le(1+n_0)^sR_0(1+t)^{-s}$ for $t\le n_0$, since
$(1+t)^{-s}\ge(1+n_0)^{-s}$ there. We obtain both bounds of \eqref{eq:rho-poly} with
$C^{(1)}_s:=\max\{(1+C_B+C'_B)K_s,\,(1+n_0)^sR_0\}$, which is at least $K_s$ and depends only on $s$ and the
envelopes. The claim on $\sum_{t\le T}\rho_t$ follows from $\sum_{t\le T}(1+t)^{-s}\le(1+T)^{1-s}/(1-s)$.

It remains to show the last claim of (i), which uses \Cref{ass:A1,ass:A2,ass:A3} alone. For $t\ge n_0+1$, we have
that $\delta_t+\pi_t\le(1+C_B)\pi_t$ by \Cref{lem:uniform-baxter}(i). With $\pi_t\le\bar c_0\bar A_t$ and
\eqref{eq:budget-poly}, we get that $\delta_t+\pi_t\le(1+C_B)\bar c_0\|M\|_s(1+t)^{-s}/\underline c_0$. For
$t\le n_0$, we use the bound on $\delta_t$ above, which needs no derivatives in $\theta$. With $\pi_t\le\Pi$,
we find that $\delta_t+\pi_t\le n_0G_2/c+2\Pi$. Since again $(1+t)^{-s}\ge(1+n_0)^{-s}$ for these
$t$, we obtain the claim.

We now show (ii) along the same lines. Let $t\ge n_0+1$. We then have that
\[
  \rho^{(2)}_t\le(1+C_B+C'_B+C''_B)(\pi_t+\pi'_t+\pi''_t)
  \le(1+C_B+C'_B+C''_B)(\bar c_0+2\bar c'_0+\bar c''_0)(\bar A_t+\bar A'_t+\bar A''_t),
\]
where we used \Cref{lem:uniform-baxter}(iii) with $n=t-1$ and the bound on $\rho_t$ from the proof of (i) in the
first inequality. In the second, we used \Cref{lem:budgets}(i)--(iii) and the bound
$\pi''_t\le\bar c''_0\bar A_t+2\bar c'_0\bar A'_t+\bar c_0\bar A''_t$, which follows from
$\phi_j(\theta)=c_0(\theta)a_j(\theta)$ by the product rule. In the resulting bound on $\pi_t+\pi'_t+\pi''_t$, the
coefficient of each of $\bar A_t$, $\bar A'_t$ and $\bar A''_t$ is at most $\bar c_0+2\bar c'_0+\bar c''_0$.

For $t\le n_0$, we get from \Cref{lem:finite-regularity}(ii) that $\delta''_t\le(t-1)K_2+\Pi''$, as in (i). Since
$\pi''_t\le\Pi''$, it follows that $\rho^{(2)}_t\le R''_0:=R_0+n_0K_2+2\Pi''$. Further, we
have that $\bar\delta''\le\max\{n_0K_2+\Pi'',C''_B(\Pi+\Pi'+\Pi'')\}<\infty$, where $\Pi''<\infty$ by
\Cref{lem:MAsummable}(iii). We obtain \eqref{eq:uniform-l1-2} from
$\sum_j\max_{i,l}\sup_{\theta\in\operatorname{int}\Theta}|\partial_i\partial_l\phi_{t-1,j}(\theta)|\le\Pi''+\delta''_t$.
Lastly, let $s\in[0,1)$. As in (i), we get from the display for $t\ge n_0+1$, \eqref{eq:budget-poly} and the bound
$\rho^{(2)}_t\le R''_0$ for $t\le n_0$ that $\rho^{(2)}_t\le C^{(2)}_s(1+t)^{-s}$ for all $t\ge1$. Here,
$C^{(2)}_s:=\max\{(1+C_B+C'_B+C''_B)K^{(2)}_s,\,(1+n_0)^sR''_0\}$ and
$K^{(2)}_s:=(\bar c_0+2\bar c'_0+\bar c''_0)(\|M\|_s+\|M'\|_s+\|M''\|_s)/\underline c_0$. Both depend only on $s$
and the envelopes.
\end{proof}

\begin{proof}[Proof of \Cref{lem:baxter-main}]
\leavevmode
Fix $s\in[0,1)$ and $n\ge1$. In the notation of \eqref{eq:deltas}, the left-hand sides of
\eqref{eq:baxter-uniform}--\eqref{eq:baxter-uniform-hess} are $\delta_{n+1}$, $\delta'_{n+1}$ and $\delta''_{n+1}$.
Under \Cref{ass:A1,ass:A2,ass:A3}, it follows from the last claim of \Cref{cor:rho}(i) that
$\delta_{n+1}\le C^{(0)}_s(2+n)^{-s}\le C^{(0)}_sn^{-s}$. Under \Cref{ass:A1p,ass:A2p} in addition, we have that
$\delta'_{n+1}\le\rho_{n+1}\le C^{(1)}_sn^{-s}$ by \eqref{eq:rho-poly}. Under \Cref{ass:A2p,ass:A1pp,ass:A2pp} in
addition, we get from \Cref{cor:rho}(ii) that $\delta''_{n+1}\le\rho^{(2)}_{n+1}\le C^{(2)}_sn^{-s}$.
The proof of \Cref{cor:rho} shows that each of these constants depends only on $s$ and the envelopes. This also holds for the constants in the bounds for $n<n_0$, where \Cref{lem:uniform-baxter} does not apply. Hence, \Cref{lem:baxter-main} holds with $C_s$
the largest of $C^{(0)}_s$, $C^{(1)}_s$ and $C^{(2)}_s$ whose assumptions hold.
\end{proof}

\begin{remark}\label{rem:baxter-buys}
The classical inequality \eqref{eq:baxter-classical} follows from \citet[Thm.~2.2 with $\lambda=0$]{Baxter1962}.
Indeed, at a fixed $\theta$, it follows from his eqs.~(2), (4), (5) and (10) that the normalized coefficients are
$u_{nm}=-\phi_{n,m}/\Omega_{n+1}$ and $U_m=-\phi_m/\Omega^\infty$ for $m\ge1$, with $u_{n0}=1/\Omega_{n+1}$ and
$U_0=1/\Omega^\infty$. Hence, we have that
$|\phi_{n,m}-\phi_m|\le\Omega^\infty|u_{nm}-U_m|+\Omega_{n+1}\Omega^\infty|u_{n0}-U_0|\,|u_{nm}|$. Further,
$\sum_m|u_{nm}|$ is bounded in $n$ (his p.~139). Summing over $m$ and applying his theorem, we obtain
\eqref{eq:baxter-classical}, since $\sum_{m>n}|U_m|=\sum_{m>n}|\phi_m|/\Omega^\infty$. By the pointwise bound in the
proof of \Cref{lem:uniform-baxter}, we can take $C(\theta)=C_B$ and $n_0(\theta)=n_0$ of
\eqref{eq:n0}. Taking suprema, we only get that
$\sup_{\theta\in\Theta}\sum_j|\phi_{n,j}(\theta)-\phi_j(\theta)|\le C_B\sup_{\theta\in\Theta}\sum_{j>n}|\phi_j(\theta)|$.
The sum $\sum_j\sup_{\theta\in\Theta}$ always dominates $\sup_{\theta\in\Theta}\sum_j$, but not conversely. The
bridge bounds of \Cref{sec:bridges}, however, take the supremum over $\theta$ of a random sum, and the proof of
\Cref{lem:discrepancy}(i) moves the supremum inside the sum over $j$ before computing moments. This is why
\Cref{lem:baxter-main} bounds the sum of the suprema.
\end{remark}

\section{From prediction coefficients to likelihood contributions}\label{app:likelihood}

In this section, we compare the feasible contributions $\ell_t(\theta)$ of \eqref{eq:ell-t} with the stationary
infinite-past contributions $\ell_t^\infty(\theta)$ of \eqref{eq:ell-inf}, uniformly in $\theta$, and we do the same
for their scores and Hessians. We need the levels for consistency in \Cref{app:consistency}, and the scores and
Hessians for asymptotic normality in \Cref{app:normality}.

We evaluate all random quantities under $P_{\theta_0}$. We write $\E$ for $\E_{\theta_0}$ and $\|\cdot\|_{L^q}$ for
the $L^q(P_{\theta_0})$-norm. From here on, $\|\cdot\|_{L^2}$ is thus no longer the norm of $L^2(\mathbb Q_\theta)$,
where $\mathbb Q_\theta$ is the probability measure of the model process in \Cref{app:toolkit}. By \Cref{ass:E}, we
have that $\E_{\theta_0}Z_0^2<\infty$. We also recall the envelope $\bar\mu=\sup_{\theta\in\Theta}|\mu(\theta)|$
of the mean. It is finite, since $\mu$ is continuous on the compact set $\Theta$ by \Cref{ass:A1}. Further, we let
\[
  \mathcal J_s:=|Z_s|+\bar\mu,\qquad\text{so that}\qquad
  \sup_{\theta\in\Theta}|Z_s-\mu(\theta)|\le \mathcal J_s,\qquad
  \|\mathcal J_s\|_{L^2}=\|\mathcal J_0\|_{L^2}<\infty ,
\]
where the equality of the norms holds by stationarity. Throughout, $e_t(\theta)=Z_t-M_t(\theta)$ is the error of the
best linear predictor $M_t(\theta)$ of $Z_t$ from $Z_1,\dots,Z_{t-1}$ under the model $\theta$, with mean squared
error $\Omega_t(\theta)$. The infinite-past versions of $M_t(\theta)$ and $\Omega_t(\theta)$ in \eqref{eq:Minf} are
$M_t^\infty(\theta)$ and $\Omega^\infty(\theta)$, with prediction error $U_t^\infty(\theta)=Z_t-M_t^\infty(\theta)$. We define the four
\emph{discrepancies}
\begin{equation}\label{eq:discrepancies}
\begin{aligned}
  D_t(\theta)&:=M_t(\theta)-M_t^{\infty}(\theta), &
  G_{i,t}(\theta)&:=\partial_iM_t(\theta)-\partial_iM_t^{\infty}(\theta),\\
  E_t(\theta)&:=\Omega_t(\theta)-\Omega^{\infty}(\theta), &
  E_{i,t}(\theta)&:=\partial_i\Omega_t(\theta)-\partial_i\Omega^{\infty}(\theta),
\end{aligned}
\qquad i=1,\dots,p.
\end{equation}
Since both prediction errors subtract a predictor from $Z_t$, we have the error identity
\begin{equation}\label{eq:errorid}
  e_t=U_t^{\infty}-D_t,
  \qquad
  e_t^2-(U_t^{\infty})^2=D_t^2-2D_tU_t^{\infty},
\end{equation}
where the second identity follows from the first by expanding the square. From the bounds in \eqref{eq:monotone}, we
have that $\Omega_t\ge\Omega^\infty\ge c$ for all $t\ge1$, where $c>0$ is the eigenvalue floor of \Cref{ass:A3}. In
particular, both are positive, and we have the resolvent identity
\begin{equation}\label{eq:resolvent}
  \frac1{\Omega_t}-\frac1{\Omega^{\infty}}=\frac{\Omega^{\infty}-\Omega_t}{\Omega_t\Omega^{\infty}}
  =-\frac{E_t}{\Omega_t\Omega^{\infty}} .
\end{equation}

We first compare the levels. Subtracting \eqref{eq:ell-inf} from \eqref{eq:ell-t} and adding and subtracting
$(U_t^\infty)^2/\Omega_t$, we get
\begin{equation}\label{eq:level-gap}
\begin{aligned}
  -2\bigl(\ell_t-\ell_t^{\infty}\bigr)
  &=\bigl(\log\Omega_t-\log\Omega^{\infty}\bigr)+\frac{e_t^2}{\Omega_t}-\frac{(U_t^{\infty})^2}{\Omega^{\infty}}\\
  &=\bigl(\log\Omega_t-\log\Omega^{\infty}\bigr)
   +\Bigl(\frac1{\Omega_t}-\frac1{\Omega^{\infty}}\Bigr)(U_t^{\infty})^2
   +\frac{e_t^2-(U_t^{\infty})^2}{\Omega_t}\\
  &=\bigl(\log\Omega_t-\log\Omega^{\infty}\bigr)
   -\frac{E_t}{\Omega_t\Omega^{\infty}}(U_t^{\infty})^2
   +\frac{D_t^2-2D_tU_t^{\infty}}{\Omega_t},
\end{aligned}
\end{equation}
where we used the resolvent identity for the bracket and the error identity for the numerator in the last equality.
Hence, the contributions themselves differ only through $D_t$ and $E_t$, as
$\log\Omega_t-\log\Omega^\infty=\log(1+E_t/\Omega^\infty)$.

The scores and the Hessians have more terms, and we compare them one factor at a time. By the definition of $\ell_t$ and
the score and Hessian formulas below, each of $\ell_t$, $\partial_i\ell_t$ and $\partial_i\partial_l\ell_t$ is a finite sum
of products of factors from the list
\[
  \Omega_t^{-q}\ (q=1,2,3),\quad e_t,\quad e_t^2-\Omega_t,\quad \partial_iM_t,\quad \partial_i\partial_lM_t,\quad
  \partial_i\Omega_t,\quad \partial_i\partial_l\Omega_t,\qquad i,l=1,\dots,p,
\]
together with $\log\Omega_t$ for the level. The infinite-past counterpart of each of them is the same sum with every
factor replaced by its infinite-past version. For real numbers $a_1,\dots,a_m$ and $b_1,\dots,b_m$, we have the
telescoping identity
\begin{equation}\label{eq:telescope}
  \prod_{q=1}^{m}a_q-\prod_{q=1}^{m}b_q
  =\sum_{q=1}^{m}\Bigl(\prod_{q'<q}b_{q'}\Bigr)(a_q-b_q)\Bigl(\prod_{q'>q}a_{q'}\Bigr),
\end{equation}
where an empty product equals one. Taking the feasible factors as the $a_q$ and their infinite-past versions as the
$b_q$, we find that the differences of the levels, of the scores and of the Hessians are finite sums of products in
which exactly one factor is a difference. This difference is one of the discrepancies \eqref{eq:discrepancies},
one of their second-order analogues in \eqref{eq:discrepancies-2} below, or a simple function of them and of
$U_t^\infty$, $\Omega_t$ and $\Omega^\infty$. Indeed, we have that
\begin{gather*}
  e_t-U_t^\infty=-D_t,\qquad
  (e_t^2-\Omega_t)-\bigl((U_t^\infty)^2-\Omega^\infty\bigr)=D_t^2-2D_tU_t^\infty-E_t,\\
  \Omega_t^{-q}-(\Omega^\infty)^{-q}
  =-\frac{E_t}{\Omega_t\Omega^\infty}\sum_{k=0}^{q-1}\Omega_t^{-k}(\Omega^\infty)^{-(q-1-k)},
\end{gather*}
where we used the error identity in the first line. In the second line, we used \eqref{eq:telescope} with $m=q$,
$a_1=\dots=a_q=\Omega_t^{-1}$ and $b_1=\dots=b_q=(\Omega^\infty)^{-1}$, and then the resolvent identity.

We now consider the scores. Under \Cref{ass:A1p,ass:A2p}, we show in \Cref{lem:smooth} below that $\ell_t$ is $C^1$
on $\operatorname{int}\Theta$ for every value of the data. By \Cref{lem:surrogate}(iii) below, $\ell_t^\infty$ is $C^1$ on
$\operatorname{int}\Theta$ as well, outside a $P_{\theta_0}$-null set. Their scores have the same two-term form
\begin{equation}\label{eq:scores}
  \partial_i\ell_t=\frac{\partial_iM_t\;e_t}{\Omega_t}+\frac{C_{i,t}}{2}\bigl(e_t^2-\Omega_t\bigr),
  \qquad
  \partial_i\ell_t^{\infty}=\frac{\partial_iM_t^{\infty}\;U_t^{\infty}}{\Omega^{\infty}}
   +\frac{C_i^{\infty}}{2}\bigl((U_t^{\infty})^2-\Omega^{\infty}\bigr),
\end{equation}
where $C_{i,t}:=\partial_i\Omega_t/\Omega_t^2$ and $C_i^\infty:=\partial_i\Omega^\infty/(\Omega^\infty)^2$. Both
formulas follow by the chain rule, since $\partial_ie_t=-\partial_iM_t$ and $\partial_iU_t^\infty=-\partial_iM_t^\infty$.
We call the first summand the \emph{mean term} and the second the \emph{variance term}. To bound the difference of the
two scores in \Cref{lem:bridge-score}(ii) below, we first write it as a sum of eight terms, each with one kind of discrepancy.

\begin{lemma}\label{lem:score-comparison}
Suppose that \Cref{ass:A1,ass:A1p,ass:A2,ass:A2p,ass:A3,ass:E} hold, and write $\Xi_t:=e_t^2-\Omega_t$, suppressing the
arguments. Then, $P_{\theta_0}$-a.s., for every $t\ge1$, $\theta\in\operatorname{int}\Theta$ and $i\in\{1,\dots,p\}$,
it holds that
\begin{equation}\label{eq:score-comparison}
\begin{aligned}
  \partial_i\ell_t-\partial_i\ell_t^{\infty}
  &=\underbrace{\frac{G_{i,t}\,e_t}{\Omega_t}}_{(\mathrm{I})}
   -\underbrace{\frac{\partial_iM_t^{\infty}\,E_t\,e_t}{\Omega_t\Omega^{\infty}}}_{(\mathrm{II})}
   -\underbrace{\frac{\partial_iM_t^{\infty}\,D_t}{\Omega^{\infty}}}_{(\mathrm{III})}
   -\frac12\underbrace{\frac{E_t\,\partial_i\Omega_t}{\Omega_t^2\,\Omega^{\infty}}\,\Xi_t}_{(\mathrm{IV})}
   +\frac12\underbrace{\frac{E_{i,t}}{\Omega_t\Omega^{\infty}}\,\Xi_t}_{(\mathrm{V})}\\
  &\quad-\frac12\underbrace{\frac{\partial_i\Omega^{\infty}\,E_t}{\Omega_t(\Omega^{\infty})^2}\,\Xi_t}_{(\mathrm{VI})}
   +\frac12\underbrace{C_i^{\infty}\bigl(D_t^2-2D_tU_t^{\infty}\bigr)}_{(\mathrm{VII})}
   -\frac12\underbrace{C_i^{\infty}\,E_t}_{(\mathrm{VIII})} .
\end{aligned}
\end{equation}
The event of probability one on which the identity holds is that of \Cref{lem:surrogate}(iii), and it does not
depend on $\theta$.
\end{lemma}

\begin{proof}
\leavevmode
We work on this event, on which both scores are given by \eqref{eq:scores} for every $t\ge1$. We
add and subtract terms in which some factors are feasible and the others infinite-past, and change one factor
at a time.

We first consider the mean term. Adding and subtracting $\partial_iM_t^\infty e_t/\Omega_t$, we have that
\[
  \frac{\partial_iM_t\,e_t}{\Omega_t}-\frac{\partial_iM_t^{\infty}\,U_t^{\infty}}{\Omega^{\infty}}
  =\frac{G_{i,t}\,e_t}{\Omega_t}
   +\partial_iM_t^{\infty}\Bigl[\frac{e_t}{\Omega_t}-\frac{U_t^{\infty}}{\Omega^{\infty}}\Bigr],
\]
where the first summand is $(\mathrm{I})$. Inside the bracket, we add and subtract $e_t/\Omega^\infty$ and get
\[
  \frac{e_t}{\Omega_t}-\frac{U_t^{\infty}}{\Omega^{\infty}}
  =\Bigl[\frac1{\Omega_t}-\frac1{\Omega^{\infty}}\Bigr]e_t+\frac{e_t-U_t^{\infty}}{\Omega^{\infty}}
  =-\frac{E_t\,e_t}{\Omega_t\Omega^{\infty}}-\frac{D_t}{\Omega^{\infty}},
\]
where we used the resolvent identity \eqref{eq:resolvent} for the first summand and the error identity
\eqref{eq:errorid} for the second in the last equality. Multiplying by $\partial_iM_t^\infty$, we obtain
$-(\mathrm{II})-(\mathrm{III})$.

As for the variance term, we let $\Xi_t^\infty:=(U_t^\infty)^2-\Omega^\infty$ be the infinite-past version of
$\Xi_t$. Adding and subtracting $\tfrac12C_i^\infty\Xi_t$, we find that
\[
  \tfrac12C_{i,t}\Xi_t-\tfrac12C_i^{\infty}\Xi_t^{\infty}
  =\tfrac12\bigl(C_{i,t}-C_i^{\infty}\bigr)\Xi_t+\tfrac12C_i^{\infty}\bigl(\Xi_t-\Xi_t^{\infty}\bigr).
\]
For the first summand, we add and subtract $\partial_i\Omega_t/(\Omega^\infty\Omega_t)$ and then
$\partial_i\Omega^\infty/(\Omega^\infty\Omega_t)$ to get
\[
  C_{i,t}-C_i^{\infty}
  =\Bigl[\frac1{\Omega_t}-\frac1{\Omega^{\infty}}\Bigr]\frac{\partial_i\Omega_t}{\Omega_t}
   +\frac{E_{i,t}}{\Omega^{\infty}\Omega_t}
   +\frac{\partial_i\Omega^{\infty}}{\Omega^{\infty}}\Bigl[\frac1{\Omega_t}-\frac1{\Omega^{\infty}}\Bigr]
  =-\frac{E_t\,\partial_i\Omega_t}{\Omega_t^2\Omega^{\infty}}
   +\frac{E_{i,t}}{\Omega_t\Omega^{\infty}}
   -\frac{\partial_i\Omega^{\infty}\,E_t}{\Omega_t(\Omega^{\infty})^2},
\]
where we used the resolvent identity twice in the last equality. Multiplying by $\tfrac12\Xi_t$, we obtain
$-\tfrac12(\mathrm{IV})+\tfrac12(\mathrm{V})-\tfrac12(\mathrm{VI})$. For the second summand, we have that
\[
  \Xi_t-\Xi_t^{\infty}=\bigl(e_t^2-(U_t^{\infty})^2\bigr)-E_t=D_t^2-2D_tU_t^{\infty}-E_t,
\]
where we used the error identity in the last equality. Multiplying by $\tfrac12C_i^\infty$, we obtain
$\tfrac12(\mathrm{VII})-\tfrac12(\mathrm{VIII})$. We note that each of $(\mathrm{I})$--$(\mathrm{VIII})$ contains
exactly one kind of discrepancy, $G_{i,t}$, $D_t$, $E_t$ or $E_{i,t}$, and that it vanishes when the discrepancies
are zero. Collecting the terms, we obtain \eqref{eq:score-comparison}, as desired.
\end{proof}

Next, we consider the Hessians. We write $(\Omega,M)$ for either of the pairs $(\Omega_t,M_t)$ and
$(\Omega^\infty,M_t^\infty)$, and $e:=Z_t-M$ for its prediction error, so that $e=e_t$ or $e=U_t^\infty$.
Differentiating the two formulas in \eqref{eq:scores} once more, we get the Hessian formula
\begin{equation}\label{eq:hessian-formula}
\begin{aligned}
  \partial_i\partial_l\ell
  ={}&-\frac{\partial_iM\,\partial_lM}{\Omega}
   +\frac{e\,\partial_i\partial_lM}{\Omega}
   -\frac{e\,(\partial_iM\,\partial_l\Omega+\partial_lM\,\partial_i\Omega)}{\Omega^2}\\
  &+\frac{(e^2-\Omega)\,\partial_i\partial_l\Omega}{2\Omega^2}
   -\frac{(e^2-\Omega)\,\partial_i\Omega\,\partial_l\Omega}{\Omega^3}
   -\frac{\partial_i\Omega\,\partial_l\Omega}{2\Omega^2},
\end{aligned}
\end{equation}
where we used that $\partial_le=-\partial_lM$ and the product and chain rules. The formula holds wherever the two
contributions are $C^2$. If, in addition, \Cref{ass:A1pp,ass:A2pp,ass:E} hold, we show in \Cref{lem:smooth-2}(i) that this is
the case for $\ell_t$ on $\operatorname{int}\Theta$ for every value of the data. By part (ii) of this lemma, the same holds for
$\ell_t^\infty$, outside a $P_{\theta_0}$-null set. The formula is a sum of seven products, since its third summand
consists of two. Each of them has at most four factors from the list above. Applying \eqref{eq:telescope} to each product, we
find that $\partial_i\partial_l\ell_t-\partial_i\partial_l\ell_t^\infty$ is a sum of at most $7\times4$ terms, each with
exactly one differing factor. Besides $D_t$, $E_t$, $G_{i,t}$ and $E_{i,t}$, the differing factors include the
second-order discrepancies
\begin{equation}\label{eq:discrepancies-2}
  H_{il,t}(\theta):=\partial_i\partial_lM_t(\theta)-\partial_i\partial_lM_t^\infty(\theta),
  \qquad
  E_{il,t}(\theta):=\partial_i\partial_l\Omega_t(\theta)-\partial_i\partial_l\Omega^\infty(\theta),
  \qquad i,l=1,\dots,p .
\end{equation}

For the bounds of the next subsection, we write the discrepancies in terms of the finite-past coefficients
$\phi_{t-1,j}(\theta)$ of order $t-1$ in \eqref{eq:Mt} and \eqref{eq:Omegat}, and the infinite-past coefficients
$\phi_j(\theta)$ in \eqref{eq:Minf}. Taking differences and splitting the infinite sums at $j=t$, we have that
\begin{equation}\label{eq:DE-rep}
\begin{aligned}
  D_t(\theta)&=\sum_{j=1}^{t-1}\bigl(\phi_{t-1,j}(\theta)-\phi_j(\theta)\bigr)\bigl(Z_{t-j}-\mu(\theta)\bigr)
   -\sum_{j\ge t}\phi_j(\theta)\bigl(Z_{t-j}-\mu(\theta)\bigr),\\
  E_t(\theta)&=-\sum_{j=1}^{t-1}\bigl(\phi_{t-1,j}(\theta)-\phi_j(\theta)\bigr)\gamma_\theta(j)
   +\sum_{j\ge t}\phi_j(\theta)\gamma_\theta(j),
\end{aligned}
\end{equation}
where the first sums are empty for $t=1$, which agrees with $M_1=\mu$ and $\Omega_1=\gamma_\theta(0)$.
The discrepancies $G_{i,t}$, $E_{i,t}$, $H_{il,t}$ and $E_{il,t}$ are the $\theta$-derivatives of these sums, taken
term by term. We now check that this is allowed. Under \Cref{ass:A1p,ass:A2p}, the finite sums are $C^1$ on
$\operatorname{int}\Theta$. To see this, we note that $\mu$ and $\gamma_\theta(j)$ are then $C^1$ by assumption.
Following \Cref{lem:finite-regularity}(i), the finite-past coefficients $\phi_{t-1,j}$ are $C^1$ there. By
\Cref{lem:MAsummable}(ii), so are the infinite-past coefficients
$\phi_j$. Under \Cref{ass:A1pp,ass:A2p,ass:A2pp}, the finite sums are $C^2$. This follows in the same way, since then
$\phi_{t-1,j}$ is $C^2$ by \Cref{lem:finite-regularity}(i) and $\phi_j$ is $C^2$ by \Cref{lem:MAsummable}(iii).
Following \Cref{lem:surrogate}(iii) below for the first derivatives and \Cref{lem:smooth-2}(ii) for the second, we
may differentiate the random series in $M_t^\infty$ term by term once and twice, outside a $P_{\theta_0}$-null set.
In particular, it holds that
\begin{equation}\label{eq:dMinf}
  \partial_iM_t^\infty(\theta)=\partial_i\mu(\theta)\bigl(1-\sum_{j\ge1}\phi_j(\theta)\bigr)+\sum_{j\ge1}\partial_i\phi_j(\theta)\bigl(Z_{t-j}-\mu(\theta)\bigr).
\end{equation}

As for the deterministic series in $\Omega^\infty$, we find by the product rule that
\begin{align*}
  \sum_{j\ge1}\sup_{\theta\in\operatorname{int}\Theta}\bigl|\partial_i\bigl(\phi_j(\theta)\gamma_\theta(j)\bigr)\bigr|
  &\le\bar\gamma_\infty\Pi'+\bar\gamma'_\infty\Pi,\\
  \sum_{j\ge1}\sup_{\theta\in\operatorname{int}\Theta}\bigl|\partial_i\partial_l\bigl(\phi_j(\theta)\gamma_\theta(j)\bigr)\bigr|
  &\le\bar\gamma_\infty\Pi''+2\bar\gamma'_\infty\Pi'+\bar\gamma''_\infty\Pi,
\end{align*}
where we recall from \eqref{eq:phi-env} that $\Pi=\sum_{j\ge1}\bar\phi_j$, $\Pi'=\sum_{j\ge1}\bar\phi'_j$ and
$\Pi''=\sum_{j\ge1}\bar\phi''_j$ are the sums of the envelopes of $\phi_j$ and of its first and second derivatives.
Following \Cref{lem:MAsummable}, we know that these sums are finite. The suprema
$\bar\gamma_\infty=\sup_h\bar\gamma(h)$, $\bar\gamma'_\infty=\sup_h\bar\gamma'(h)$ and
$\bar\gamma''_\infty=\sup_h\bar\gamma''(h)$ are at most $G_2$, $G_2'$ and $G_2''$, which are finite by
\Cref{ass:A2,ass:A2p,ass:A2pp}.
Using the Weierstrass M-test, we conclude that the series of first and of second derivatives converge uniformly on $\operatorname{int}\Theta$.
A series of functions that are differentiable on a compact interval may be differentiated term by term if it
converges at one point and the series of the derivatives converges uniformly there. This is
\citet[Thm.~7.17]{Rudin1976}, applied to the partial sums. The series in $\Omega^\infty$ converges at every $\theta$, since
$\sum_{j\ge1}\bar\phi_j\bar\gamma(j)\le\bar\gamma_\infty\Pi$. Applying the theorem in each coordinate, first to this
series and then to that of its first derivatives, we find that it may also be differentiated term by term, once
and twice.

\citet{SchlemmStelzer2012} make the analogous comparison for state space models, where the feasible and the
stationary pseudo-innovations differ by a geometrically decaying term. Here, the rate $\rho_t$ of
\eqref{eq:tails} is the sum of the coefficient deviations $\delta_t$ and $\delta'_t$ and the tails $\pi_t$ and $\pi'_t$
of \eqref{eq:deltas}. This rate need not decay geometrically.

\subsection{Discrepancy and moment bounds}\label{sec:discrepancy-bounds}

We first check that the suprema over $\theta$ below are random variables. As in \eqref{eq:deltas}, we take suprema
of levels over $\Theta$ and of derivatives over $\operatorname{int}\Theta$. Following \Cref{lem:surrogate}(i), we
know that the random series of $M_t^\infty$ in \eqref{eq:Minf} converges absolutely and uniformly in $\theta$ outside
a $P_{\theta_0}$-null set that does not depend on $\theta$. As argued at the start of the proof of
\Cref{lem:surrogate}(iii), the same holds for its first $\theta$-derivatives, taken term by term. For its second
derivatives, this holds by \Cref{lem:smooth-2}(ii), which also gives their formula. Since $\Z$ is countable, we can take one
null set for all $t\in\Z$. We may use these facts here, as the arguments that give them do not use the bounds of
this section. By the Weierstrass M-test and the bounds after \eqref{eq:dMinf}, the deterministic series of
$\Omega^\infty$ and the series of its first and second derivatives also converge absolutely and uniformly in $\theta$.
The terms of the two
series in \eqref{eq:Minf} are continuous on $\Theta$ by \Cref{ass:A1} and \Cref{lem:MAsummable}, and so are their
first and second derivatives on $\operatorname{int}\Theta$ under the derivative versions of the assumptions.
Following \Cref{lem:finite-regularity}(i), the same is true of $\phi_{t-1,j}$, $M_t$ and $\Omega_t$. Outside the
null set, every function of $\theta$ that we consider below is thus continuous on the set over which we take its
supremum. Hence, each supremum over $\theta$ equals the supremum over a countable dense subset, which is a random
variable.

\begin{lemma}\label{lem:discrepancy}\label{lem:discrepancy-2}
Suppose that \Cref{ass:A1,ass:A2,ass:A3,ass:E} hold, with \Cref{ass:A1p,ass:A2p} for the statements that involve
derivatives and, in addition, \Cref{ass:A1pp,ass:A2pp} for (iv) and (v). Let
$\hat\varphi_{j,t}:=\sup_\theta|\phi_{t-1,j}(\theta)-\phi_j(\theta)|$,
$\hat\varphi'_{j,t}:=\max_i\sup_\theta|\partial_i\phi_{t-1,j}(\theta)-\partial_i\phi_j(\theta)|$ and
$\hat\varphi''_{j,t}:=\max_{i,l}\sup_\theta|\partial_i\partial_l\phi_{t-1,j}(\theta)-\partial_i\partial_l\phi_j(\theta)|$.
Then the following holds for all $t\ge1$ and $i=1,\dots,p$.
\begin{enumerate}
\item[(i)] $\displaystyle d_t:=\sup_\theta|D_t(\theta)|
\le\sum_{j=1}^{t-1}\hat\varphi_{j,t}\mathcal J_{t-j}+\sum_{j\ge t}\bar\phi_j\mathcal J_{t-j}$,
and hence $\|d_t\|_{L^2}\le(\delta_t+\pi_t)\|\mathcal J_0\|_{L^2}$.
\item[(ii)] $\displaystyle g_{i,t}:=\sup_\theta|G_{i,t}(\theta)|
\le\sum_{j=1}^{t-1}\hat\varphi'_{j,t}\mathcal J_{t-j}+\sum_{j\ge t}\bar\phi'_j\mathcal J_{t-j}+\bar\mu'(\delta_t+\pi_t)$,
and hence $\|g_{i,t}\|_{L^2}\le(\delta'_t+\pi'_t)\|\mathcal J_0\|_{L^2}+\bar\mu'(\delta_t+\pi_t)$.
\item[(iii)] $\displaystyle \epsilon_t:=\sup_\theta|E_t(\theta)|\le\bar\gamma_\infty(\delta_t+\pi_t)$
and
$\displaystyle \epsilon'_{i,t}:=\sup_\theta|E_{i,t}(\theta)|\le\bar\gamma_\infty(\delta'_t+\pi'_t)+\bar\gamma'_\infty(\delta_t+\pi_t)$.
Both $\epsilon_t$ and $\epsilon'_{i,t}$ are deterministic.
\item[(iv)] $\displaystyle h_t:=\max_{i,l}\sup_\theta|H_{il,t}(\theta)|
\le\sum_{j=1}^{t-1}\hat\varphi''_{j,t}\mathcal J_{t-j}+\sum_{j\ge t}\bar\phi''_j\mathcal J_{t-j}
 +2\bar\mu'(\delta'_t+\pi'_t)+\bar\mu''(\delta_t+\pi_t)$, and hence
$\|h_t\|_{L^2}\le(\delta''_t+\pi''_t)\|\mathcal J_0\|_{L^2}+2\bar\mu'(\delta'_t+\pi'_t)+\bar\mu''(\delta_t+\pi_t)$.
\item[(v)] $\displaystyle \epsilon''_t:=\max_{i,l}\sup_\theta|E_{il,t}(\theta)|
\le\bar\gamma_\infty(\delta''_t+\pi''_t)+2\bar\gamma'_\infty(\delta'_t+\pi'_t)+\bar\gamma''_\infty(\delta_t+\pi_t)$,
and $\epsilon''_t$ is deterministic.
\end{enumerate}
In particular, $\|d_t\|_{L^2}\vee\|g_{i,t}\|_{L^2}\vee\epsilon_t\vee\epsilon'_{i,t}\le C\rho_t\to0$ and
$\|h_t\|_{L^2}\vee\epsilon''_t\le C\rho^{(2)}_t\to0$.
\end{lemma}

\begin{proof}
\leavevmode
We first show (i). We recall that $\sup_{\theta\in\Theta}|Z_s-\mu(\theta)|\le\mathcal J_s=|Z_s|+\bar\mu$. Taking
absolute values term by term in the first line of \eqref{eq:DE-rep}, we find for every $\theta\in\Theta$ that
\[
  |D_t(\theta)|
  \le\sum_{j=1}^{t-1}\hat\varphi_{j,t}\,\bigl|Z_{t-j}-\mu(\theta)\bigr|+\sum_{j\ge t}\bar\phi_j\,\bigl|Z_{t-j}-\mu(\theta)\bigr|
  \le\sum_{j=1}^{t-1}\hat\varphi_{j,t}\mathcal J_{t-j}+\sum_{j\ge t}\bar\phi_j\mathcal J_{t-j},
\]
where $\bar\phi_j=\sup_{\theta\in\Theta}|\phi_j(\theta)|$. As the right-hand side does not depend on $\theta$, the
same bound holds for $d_t$. Using Minkowski's inequality and monotone convergence, we have that
\[
  \|d_t\|_{L^2}
  \le\sum_{j=1}^{t-1}\hat\varphi_{j,t}\|\mathcal J_{t-j}\|_{L^2}+\sum_{j\ge t}\bar\phi_j\|\mathcal J_{t-j}\|_{L^2}
  =(\delta_t+\pi_t)\|\mathcal J_0\|_{L^2},
\]
where the equality holds by stationarity and by the definitions of $\delta_t$ and $\pi_t$ in \eqref{eq:deltas}.

Next, we consider (ii). We fix $\theta\in\operatorname{int}\Theta$ and leave it out of the notation.
Differentiating \eqref{eq:Mt} in $\theta_i$, subtracting the term-by-term derivative \eqref{eq:dMinf} of
$M_t^\infty$ and splitting the sums over $j\ge1$ at $t$, we find that
\[
  G_{i,t}=\sum_{j=1}^{t-1}\bigl(\partial_i\phi_{t-1,j}-\partial_i\phi_j\bigr)(Z_{t-j}-\mu)
   -\sum_{j\ge t}\partial_i\phi_j(Z_{t-j}-\mu)
   -\Bigl[\sum_{j=1}^{t-1}\bigl(\phi_{t-1,j}-\phi_j\bigr)-\sum_{j\ge t}\phi_j\Bigr]\partial_i\mu .
\]
The bracket has absolute value at most $\sum_{j=1}^{t-1}\hat\varphi_{j,t}+\sum_{j\ge t}\bar\phi_j=\delta_t+\pi_t$,
uniformly in $\theta$, and $|\partial_i\mu|\le\bar\mu'$, the envelope of the derivatives of $\mu$. We bound the
first two sums as in (i), with $\hat\varphi'_{j,t}$ and the envelope $\bar\phi'_j$ of the derivatives of $\phi_j$ in
place of $\hat\varphi_{j,t}$ and $\bar\phi_j$, and we obtain the bound on $g_{i,t}$. Its $L^2$ bound follows in the
same way, since $\sum_{j=1}^{t-1}\hat\varphi'_{j,t}=\delta'_t$ and $\sum_{j\ge t}\bar\phi'_j=\pi'_t$.

We now consider (iii). Using the second line of \eqref{eq:DE-rep} and
$|\gamma_\theta(j)|\le\bar\gamma_\infty=\sup_h\bar\gamma(h)$, we have as in (i) that
$|E_t(\theta)|\le\bar\gamma_\infty(\delta_t+\pi_t)$ for all $\theta\in\Theta$. By the discussion after
\eqref{eq:DE-rep}, we may differentiate these sums term by term in $\theta_i$. Using the product rule, we get
\[
  E_{i,t}=-\sum_{j=1}^{t-1}\Bigl[\bigl(\partial_i\phi_{t-1,j}-\partial_i\phi_j\bigr)\gamma_\theta(j)
   +\bigl(\phi_{t-1,j}-\phi_j\bigr)\partial_i\gamma_\theta(j)\Bigr]
   +\sum_{j\ge t}\Bigl[\partial_i\phi_j\,\gamma_\theta(j)+\phi_j\,\partial_i\gamma_\theta(j)\Bigr].
\]
As $|\partial_i\gamma_\theta(j)|\le\bar\gamma'_\infty=\sup_h\bar\gamma'(h)$, the bound on
$\epsilon'_{i,t}$ follows by taking absolute values. Since $E_t$ and $E_{i,t}$ do not depend on the data, $\epsilon_t$ and
$\epsilon'_{i,t}$ are deterministic.

We consider (iv) and (v) together. As these are the second-order versions of (ii) and (iii), the steps are similar.
By the same discussion, we may differentiate the sums in \eqref{eq:DE-rep} twice term by term. Up to sign, each
of their terms is a product $a_jx_j$, with $a_j\in\{\phi_{t-1,j}-\phi_j,\phi_j\}$ and
$x_j\in\{Z_{t-j}-\mu,\gamma_\theta(j)\}$. Using the product rule again, we have that
\[
  \partial_i\partial_l(a_jx_j)=\partial_i\partial_la_j\,x_j+\partial_ia_j\,\partial_lx_j+\partial_la_j\,\partial_ix_j
   +a_j\,\partial_i\partial_lx_j,
\]
where $\partial_ix_j=-\partial_i\mu$ and $\partial_i\partial_lx_j=-\partial_i\partial_l\mu$ for $x_j=Z_{t-j}-\mu$. This
$x_j$ satisfies $|x_j|\le\mathcal J_{t-j}$, and its first and second derivatives are at most the envelopes $\bar\mu'$
and $\bar\mu''$ of \Cref{ass:A2p,ass:A2pp} in absolute value. For
$j<t$, the factor $a_j=\phi_{t-1,j}-\phi_j$ and its first and second derivatives are at most $\hat\varphi_{j,t}$,
$\hat\varphi'_{j,t}$ and $\hat\varphi''_{j,t}$ in absolute value. For $j\ge t$, where $a_j=\phi_j$, the same holds
with $\bar\phi_j$, $\bar\phi'_j$ and $\bar\phi''_j$. Hence, it holds for all
$\theta\in\operatorname{int}\Theta$ and all $i,l$ that
\[
  |H_{il,t}(\theta)|
  \le\sum_{j=1}^{t-1}\bigl(\hat\varphi''_{j,t}\mathcal J_{t-j}+2\bar\mu'\hat\varphi'_{j,t}+\bar\mu''\hat\varphi_{j,t}\bigr)
   +\sum_{j\ge t}\bigl(\bar\phi''_j\mathcal J_{t-j}+2\bar\mu'\bar\phi'_j+\bar\mu''\bar\phi_j\bigr),
\]
where the factor $2$ collects the two middle terms of the product rule. By \eqref{eq:deltas}, the
deterministic part of this bound equals $2\bar\mu'(\delta'_t+\pi'_t)+\bar\mu''(\delta_t+\pi_t)$, and (iv) follows
as in (i). If $x_j=\gamma_\theta(j)$, then $x_j$ and its first and second derivatives are at most
$\bar\gamma_\infty$, $\bar\gamma'_\infty$ and $\bar\gamma''_\infty$ in absolute value, where
$\bar\gamma''_\infty=\sup_h\bar\gamma''(h)$.
Repeating these steps, we obtain (v), and $\epsilon''_t$ is deterministic for the same reason as in (iii).

Lastly, we show the final claims. We recall that $\rho_t=\delta_t+\delta'_t+\pi_t+\pi'_t$ by \eqref{eq:tails} and
$\rho^{(2)}_t=\rho_t+\delta''_t+\pi''_t$ by \eqref{eq:tails-2}, where all terms are nonnegative. Using (i) to (v),
we thus obtain the two bounds with a constant $C$ that depends on $\|\mathcal J_0\|_{L^2}$ and the envelopes.
Following \Cref{cor:rho}(i) and (ii), we have that $\rho_t\to0$ and $\rho^{(2)}_t\to0$, as desired.
\end{proof}

\begin{lemma}\label{lem:factors}\label{lem:factors-2}
Suppose that \Cref{ass:A1,ass:A2,ass:A3,ass:E} hold, with \Cref{ass:A1p,ass:A2p} for the statements that involve
derivatives and, in addition, \Cref{ass:A1pp,ass:A2pp} for those that involve second derivatives. Then the following
bounds hold uniformly in $t\ge1$ and in $\theta$, in $\Theta$ for the levels and in $\operatorname{int}\Theta$ for the
derivatives. Those for the infinite-past quantities $S_t$, $D_t^\infty$ and $D_t^{\infty,2}$, which are defined and
stationary for $t\in\Z$, hold for every $t\in\Z$.
\begin{enumerate}
\item[(a)] (\emph{Deterministic factors.})
$c\le\Omega_t(\theta),\Omega^\infty(\theta)\le\bar\gamma(0)$, and
\[
  \max_i\sup_{t,\theta}|\partial_i\Omega_t(\theta)|\ \vee\ \max_i\sup_\theta|\partial_i\Omega^\infty(\theta)|
  \ \le\ A_1:=\bar\gamma'(0)+\bar\gamma_\infty(\Pi'+\bar\delta')+\bar\gamma'_\infty(\Pi+\bar\delta)<\infty ,
\]
and $\max_{i,l}\sup_{t,\theta}|\partial_i\partial_l\Omega_t(\theta)|\vee\max_{i,l}\sup_\theta|\partial_i\partial_l\Omega^\infty(\theta)|
\le A_2:=\bar\gamma''(0)+\bar\gamma_\infty(\Pi''+\bar\delta'')+2\bar\gamma'_\infty(\Pi'+\bar\delta')+\bar\gamma''_\infty(\Pi+\bar\delta)$.
\item[(b)] (\emph{Random factors with uniformly bounded second moments.}) The random variables
\[
\begin{gathered}
  S_t^{\mathrm f}:=\sup_\theta|e_t(\theta)|,\qquad
  S_t:=\sup_\theta|U_t^\infty(\theta)|,\\
  D_t^{\mathrm f}:=\max_i\sup_\theta|\partial_iM_t(\theta)|,\qquad
  D_t^\infty:=\max_i\sup_\theta|\partial_iM_t^\infty(\theta)|
\end{gathered}
\]
satisfy
$\|S_t^{\mathrm f}\|_{L^2}\le(1+\Pi+\bar\delta)\|\mathcal J_0\|_{L^2}$,
$\|S_t\|_{L^2}\le(1+\Pi)\|\mathcal J_0\|_{L^2}$,
$\|D_t^{\mathrm f}\|_{L^2}\le\bar\mu'(1+\Pi+\bar\delta)+(\Pi'+\bar\delta')\|\mathcal J_0\|_{L^2}$ and
$\|D_t^\infty\|_{L^2}\le\bar\mu'(1+\Pi)+\Pi'\|\mathcal J_0\|_{L^2}$. Further, the random variables
\[
  D_t^{\mathrm f,2}:=\max_{i,l}\sup_\theta|\partial_i\partial_lM_t(\theta)|,\qquad
  D_t^{\infty,2}:=\max_{i,l}\sup_\theta|\partial_i\partial_lM_t^\infty(\theta)|
\]
satisfy
$\|D_t^{\mathrm f,2}\|_{L^2}\le\bar\mu''(1+\Pi+\bar\delta)+2\bar\mu'(\Pi'+\bar\delta')+(\Pi''+\bar\delta'')\|\mathcal J_0\|_{L^2}$
and $\|D_t^{\infty,2}\|_{L^2}\le\bar\mu''(1+\Pi)+2\bar\mu'\Pi'+\Pi''\|\mathcal J_0\|_{L^2}$.
\item[(c)] If $\E_{\theta_0}Z_0^4<\infty$, the bounds in (b) hold in $L^4$, with $\|\mathcal J_0\|_{L^4}$ in place of
$\|\mathcal J_0\|_{L^2}$, by the same proof.
\end{enumerate}
\end{lemma}

\begin{proof}
\leavevmode
For (a), we know from \eqref{eq:monotone} that
$c\le\Omega^\infty(\theta)\le\Omega_t(\theta)\le\gamma_\theta(0)\le\bar\gamma(0)$ for all $t\ge1$ and
$\theta\in\Theta$, where $c$ is the eigenvalue floor of \Cref{ass:A3}. Differentiating \eqref{eq:Omegat}, and using
that $|\gamma_\theta(j)|\le\bar\gamma_\infty$ and $|\partial_i\gamma_\theta(j)|\le\bar\gamma'_\infty$,
we find for $\theta\in\operatorname{int}\Theta$ that
\[
  |\partial_i\Omega_t(\theta)|
  \le\bar\gamma'(0)+\bar\gamma_\infty\sum_{j=1}^{t-1}\max_k\sup_{\theta\in\operatorname{int}\Theta}|\partial_k\phi_{t-1,j}(\theta)|
   +\bar\gamma'_\infty\sum_{j=1}^{t-1}\sup_{\theta\in\Theta}|\phi_{t-1,j}(\theta)|
  \le A_1,
\]
where we used in the last inequality that the two sums are at most $\Pi'+\bar\delta'$ and $\Pi+\bar\delta$, uniformly
in $t\ge1$, by \eqref{eq:uniform-l1}. Here, $\bar\delta$, $\bar\delta'$ and $\bar\delta''$ are the suprema over
$t\ge1$ of $\delta_t$, $\delta'_t$ and $\delta''_t$. Since $\Pi+\bar\delta$, $\Pi'+\bar\delta'$ and the envelopes are
finite, so is $A_1$. By the discussion after \eqref{eq:dMinf}, we may differentiate the series of $\Omega^\infty$ in
\eqref{eq:Minf} term by term. Repeating the computation with $\Pi$ and $\Pi'$ in place of the two sums, we conclude that
$|\partial_i\Omega^\infty(\theta)|\le\bar\gamma'(0)+\bar\gamma_\infty\Pi'+\bar\gamma'_\infty\Pi\le A_1$. For the
second derivatives, we apply the product rule twice and repeat these computations, now also with the bound
$\Pi''+\bar\delta''$ of \eqref{eq:uniform-l1-2} on the sums of the second derivatives of $\phi_{t-1,j}$. Both
$|\partial_i\partial_l\Omega_t(\theta)|$ and $|\partial_i\partial_l\Omega^\infty(\theta)|$ are then at most $A_2$.

Next, we consider (b). We expand $e_t=Z_t-M_t$ with \eqref{eq:Mt} and $U_t^\infty=Z_t-M_t^\infty$ with
\eqref{eq:Minf}, and we differentiate \eqref{eq:Mt} once and twice. For the derivatives of $M_t^\infty$, we use
\eqref{eq:dMinf} and the formula for $\partial_i\partial_lM_t^\infty$ in \Cref{lem:smooth-2}(ii). Bounding term by
term, we get
\begin{align*}
  S_t^{\mathrm f}&\le\mathcal J_t+\sum_{j<t}\sup_{\theta\in\Theta}|\phi_{t-1,j}(\theta)|\,\mathcal J_{t-j},
  \qquad
  S_t\le\mathcal J_t+\sum_{j\ge1}\bar\phi_j\mathcal J_{t-j},\\
  D_t^\infty&\le\bar\mu'(1+\Pi)+\sum_{j\ge1}\bar\phi'_j\mathcal J_{t-j},
  \qquad
  D_t^{\infty,2}\le\bar\mu''(1+\Pi)+2\bar\mu'\Pi'+\sum_{j\ge1}\bar\phi''_j\mathcal J_{t-j},\\
  D_t^{\mathrm f}&\le\bar\mu'\Bigl(1+\sum_{j<t}\sup_{\theta\in\Theta}|\phi_{t-1,j}(\theta)|\Bigr)
   +\sum_{j<t}\max_k\sup_{\theta\in\operatorname{int}\Theta}|\partial_k\phi_{t-1,j}(\theta)|\,\mathcal J_{t-j},\\
  D_t^{\mathrm f,2}&\le\bar\mu''\Bigl(1+\sum_{j<t}\sup_{\theta\in\Theta}|\phi_{t-1,j}(\theta)|\Bigr)
   +2\bar\mu'\sum_{j<t}\max_k\sup_{\theta\in\operatorname{int}\Theta}|\partial_k\phi_{t-1,j}(\theta)|\\
  &\qquad{}+\sum_{j<t}\max_{i,l}\sup_{\theta\in\operatorname{int}\Theta}|\partial_i\partial_l\phi_{t-1,j}(\theta)|\,\mathcal J_{t-j}.
\end{align*}
Taking $L^2$-norms as in the proof of \Cref{lem:discrepancy}(i), and bounding the sums over the finite-past
coefficients by $\Pi+\bar\delta$, $\Pi'+\bar\delta'$ and $\Pi''+\bar\delta''$ as in (a), we obtain the six bounds,
uniformly in $t\ge1$. Since $\mathcal J_s$ is stationary, the bounds for $S_t$, $D_t^\infty$ and $D_t^{\infty,2}$ hold
for every $t\in\Z$. Lastly, (c) follows by the same steps in $L^4$, where
$\|\mathcal J_0\|_{L^4}\le\|Z_0\|_{L^4}+\bar\mu<\infty$.
\end{proof}
\subsection{\texorpdfstring{The feasible and infinite-past contributions}{The feasible and infinite-past contributions}}\label{sec:contributions}

\begin{lemma}\label{lem:surrogate}
Suppose that \Cref{ass:A1,ass:A2,ass:A3,ass:E} hold, and write $\bZ:=(Z_s)_{s\in\Z}$
and $\mathcal S$ for the shift on $\R^{\Z}$, $(\mathcal S z)_s=z_{s+1}$.
\begin{enumerate}
\item[(i)] For every $t$, the series in \eqref{eq:Minf} converges
absolutely $P_{\theta_0}$-a.s.\ and in $L^2(P_{\theta_0})$, uniformly in
$\theta$, and $P_{\theta_0}$-a.s.\ the map $\theta\mapsto\ell_t^\infty(\theta)$
is continuous on $\Theta$.
\item[(ii)] There is a $\mathcal B(\R^{\Z})\otimes\mathcal B(\Theta)$-measurable
function $q:\R^{\Z}\times\Theta\to\R$, continuous in $\theta$ for every $z$, such that $P_{\theta_0}$-a.s.
$\ell_t^\infty(\theta)=q(\mathcal S^t\bZ,\theta)$ for all $t$ and $\theta$.
Consequently, for each $\theta$, $\{\ell_t^\infty(\theta)\}_{t\in\Z}$ is
strictly stationary and ergodic under $P_{\theta_0}$,
$\E_{\theta_0}\sup_{\theta\in\Theta}|\ell_0^\infty(\theta)|<\infty$, and
$T^{-1}\sum_{t=1}^{T}\ell_t^\infty(\theta)\to L(\theta)$ $P_{\theta_0}$-a.s.
\item[(iii)] If, in addition, \Cref{ass:A1p,ass:A2p} hold, then,
$P_{\theta_0}$-a.s., $\theta\mapsto\ell_t^\infty(\theta)$ is $C^1$ on
$\operatorname{int}\Theta$ with score given by the second formula in \eqref{eq:scores},
where $\partial_iM_t^\infty$ is given by \eqref{eq:dMinf},
and $\theta\mapsto\Omega^\infty(\theta)$ is $C^1$ with
$\nabla\Omega^\infty=\Omega^\infty\nabla\chi_0$. For each $\theta\in\operatorname{int}\Theta$,
$\{\nabla_\theta\ell_t^\infty(\theta)\}_{t\in\Z}$ and
$\{c_t^\infty\}_{t\in\Z}$, $c_t^\infty:=\sup_{\theta\in\operatorname{int}\Theta}\|\nabla_\theta\ell_t^\infty(\theta)\|$,
are strictly stationary and ergodic, $\E_{\theta_0}c_0^\infty<\infty$, and
$T^{-1}\sum_{t=1}^{T}c_t^\infty\to\E_{\theta_0}c_0^\infty$ $P_{\theta_0}$-a.s.
\end{enumerate}
\end{lemma}

\begin{proof}
\leavevmode
We first show (i). By \Cref{lem:MAsummable}(i), each $\phi_j$ is continuous on $\Theta$, and the envelopes
$\bar\phi_j$ sum to $\Pi<\infty$. With $\mathcal J_s=|Z_s|+\bar\mu$ from the opening of \Cref{app:likelihood}, we
thus have that
\[
  \sup_{\theta\in\Theta}\bigl|\phi_j(\theta)\bigl(Z_{t-j}-\mu(\theta)\bigr)\bigr|\le\bar\phi_j\mathcal J_{t-j}
  \qquad\text{and}\qquad
  \E\sum_{j\ge1}\bar\phi_j\mathcal J_{t-j}=\Pi\,\E\mathcal J_0<\infty,
\]
where we used monotone convergence and stationarity in the equality. Hence, $\sum_{j\ge1}\bar\phi_j\mathcal J_{t-j}$ is
finite almost surely. Following the Weierstrass M-test, we conclude that on this event the series of $M_t^\infty$ in
\eqref{eq:Minf} converges absolutely and uniformly in $\theta\in\Theta$. For the convergence in $L^2(P_{\theta_0})$,
uniformly in $\theta$, we have that
\[
  \Bigl\|\sup_{\theta\in\Theta}\Bigl|\sum_{j>n}\phi_j(\theta)\bigl(Z_{t-j}-\mu(\theta)\bigr)\Bigr|\Bigr\|_{L^2}
  \le\Bigl(\sum_{j>n}\bar\phi_j\Bigr)\|\mathcal J_0\|_{L^2}\longrightarrow0,
  \qquad n\to\infty,
\]
where we used the same bound, Minkowski's inequality and stationarity. As $\mu$ is continuous by \Cref{ass:A1}, we see that
each partial sum is continuous in $\theta$, and so is the uniform limit $M_t^\infty$. We know from Kolmogorov's
formula \eqref{eq:szego} that the innovation variance is $\Omega^\infty=e^{\chi_0}$, where
$\chi_0(\theta)$ is the average of $\log(2\pi f_\theta(\lambda))$ over $\lambda\in[-\pi,\pi]$. By \Cref{rem:logspec}, $\chi_0$ is
continuous on $\Theta$. Since also $\Omega^\infty(\theta)\ge c$ by \eqref{eq:monotone}, we
conclude that $\ell_t^\infty$ is continuous on $\Theta$, almost surely.

Next, we show (ii). To use the ergodicity of $\bZ$, we write $\ell_t^\infty(\theta)$ as a function of the shifted
path $\mathcal S^t\bZ$. We let
$\mathcal E:=\{z\in\R^{\Z}:\sum_{j\ge1}\bar\phi_j(|z_{-j}|+\bar\mu)<\infty\}$, and we define
\[
  q(z,\theta):=-\frac12\Bigl[\log\Omega^\infty(\theta)
   +\Bigl(z_0-\mu(\theta)-\sum\nolimits_{j\ge1}\phi_j(\theta)\bigl(z_{-j}-\mu(\theta)\bigr)\Bigr)^2\big/\Omega^\infty(\theta)\Bigr],
  \qquad z\in\mathcal E,
\]
and $q:=0$ off $\mathcal E$. The set $\mathcal E$ is measurable, and $q$ is the pointwise limit of the functions
$q_n\mathbf 1_{\mathcal E}$, where $q_n$ is $q$ with the series truncated after $n$ terms and is continuous in $(z,\theta)$. As such,
$q$ is jointly measurable. It is also continuous in $\theta$ for every $z$. On $\mathcal E$, this follows from the
Weierstrass M-test as in (i), and off $\mathcal E$, the function $q$ vanishes. Since $(\mathcal S^t\bZ)_{-j}=Z_{t-j}$, we know from the proof of
(i) that $P_{\theta_0}(\mathcal S^t\bZ\in\mathcal E)=1$ for every $t$. The event that $\mathcal S^t\bZ\in\mathcal E$
for all $t$ then has probability one, as $\Z$ is countable. On this event, we have that
$\ell_t^\infty(\theta)=q(\mathcal S^t\bZ,\theta)$ for all $t$ and $\theta$ by \eqref{eq:ell-inf}.
Under \Cref{ass:E}, $\bZ$ is strictly stationary and ergodic. For fixed $\theta$, the function $q(\cdot,\theta)$ is
measurable, and so $\{q(\mathcal S^t\bZ,\theta)\}_{t\in\Z}$ is strictly stationary and ergodic by Theorem~36.4 of
\citet{Billingsley1995}. So is $\{\ell_t^\infty(\theta)\}_{t\in\Z}$, which equals it almost surely. This uses only the
measurability of $q(\cdot,\theta)$, and we use the theorem in the same way to prove \Cref{lem:ULLN-erg}.

For the moment bound, we recall that $S_t=\sup_{\theta\in\Theta}|U_t^\infty(\theta)|$ has a finite second
moment by \Cref{lem:factors}(b). We then have that
\[
  \sup_{\theta\in\Theta}|\ell_0^\infty(\theta)|
  \le\frac12\Bigl(\max\bigl\{|\log c|,|\log\bar\gamma(0)|\bigr\}+\frac{S_0^2}{c}\Bigr),
\]
where we used the definition of $\ell_0^\infty$, that $c\le\Omega^\infty(\theta)\le\bar\gamma(0)$ by
\Cref{lem:factors}(a), with $\bar\gamma(0)=\sup_{\theta\in\Theta}|\gamma_\theta(0)|$, and that
$|U_0^\infty(\theta)|\le S_0$. The right-hand side is integrable, which gives
$\E_{\theta_0}\sup_{\theta\in\Theta}|\ell_0^\infty(\theta)|<\infty$. As $\E_{\theta_0}\ell_0^\infty(\theta)=L(\theta)$
by \eqref{eq:Ldef}, we get from the ergodic theorem
\citep[eqn.~(36.28)]{Billingsley1995} that $T^{-1}\sum_{t=1}^{T}\ell_t^\infty(\theta)\to L(\theta)$
almost surely.

Finally, we consider (iii). We first show that the series of $M_t^\infty$, differentiated term by term, converges
absolutely and uniformly in $\theta\in\operatorname{int}\Theta$, almost surely. We know from
\Cref{lem:MAsummable}(ii) that each $\phi_j$ is $C^1$ on $\operatorname{int}\Theta$ and that the envelopes
$\bar\phi'_j$ of their first derivatives sum to $\Pi'<\infty$. For $\theta\in\operatorname{int}\Theta$, we
have that
\[
  \bigl|\partial_i\bigl[\phi_j(\theta)\bigl(Z_{t-j}-\mu(\theta)\bigr)\bigr]\bigr|
  =\bigl|\partial_i\phi_j(\theta)\bigl(Z_{t-j}-\mu(\theta)\bigr)-\phi_j(\theta)\,\partial_i\mu(\theta)\bigr|
  \le\bar\phi'_j\mathcal J_{t-j}+\bar\mu'\bar\phi_j ,
\]
where $\bar\mu'<\infty$ is the envelope of the first derivatives of $\mu$ in \Cref{ass:A2p}. Following the arguments of (i)
with this bound in place of $\bar\phi_j\mathcal J_{t-j}$, we obtain this convergence. Using that the series itself converges
by (i), we may differentiate it term by term in each coordinate of $\theta$ on $\operatorname{int}\Theta$
\citep[Thm.~7.17]{Rudin1976}. Since $\Pi<\infty$, we may split off the terms with $\partial_i\mu$, which gives
\eqref{eq:dMinf}. The convergence is uniform, and the partial derivatives of $M_t^\infty$ are continuous on
$\operatorname{int}\Theta$, since the terms of the differentiated series are continuous by \Cref{ass:A1p} and
\Cref{lem:MAsummable}(ii). Hence, $M_t^\infty$ is $C^1$ there. By \Cref{lem:cep-poly}(ii),
$\chi_0$ is $C^1$ there, and so is $\Omega^\infty=e^{\chi_0}$, with $\nabla\Omega^\infty=\Omega^\infty\nabla\chi_0$.
Using that $\Omega^\infty(\theta)\ge c$, we conclude that $\ell_t^\infty$ is $C^1$ on $\operatorname{int}\Theta$, almost
surely, with the second formula in \eqref{eq:scores} as its score.

To show that the scores and $c_t^\infty$ are stationary and ergodic, we let $\mathcal E'$ be the set of
$z\in\mathcal E$ with $\sum_{j\ge1}\bar\phi'_j|z_{-j}|<\infty$. On $\mathcal E'$, we define $q^{(1)}(z,\theta)$ by the
second formula in \eqref{eq:scores} and by \eqref{eq:dMinf}, with $z_0$ and $z_{-j}$ in place of $Z_t$ and $Z_{t-j}$.
Off $\mathcal E'$, we set $q^{(1)}:=0$. By the same argument as for $q$, it is jointly measurable and continuous in
$\theta$.
Using the first part of the proof of (iii), we find as in (ii) that, almost surely,
$\nabla_\theta\ell_t^\infty(\theta)=q^{(1)}(\mathcal S^t\bZ,\theta)$ for all $t$ and $\theta\in\operatorname{int}\Theta$.
For each $\theta$, the score is then the same measurable function of $\mathcal S^t\bZ$ for every $t$.
The same holds for $c_t^\infty$, which by continuity is almost surely a supremum over a
countable dense subset of $\operatorname{int}\Theta$. Stationarity and ergodicity of both then follow as in (ii).

To show that $\E_{\theta_0}c_0^\infty<\infty$, we recall the random factor
$D_0^\infty=\max_i\sup_{\theta\in\operatorname{int}\Theta}|\partial_iM_0^\infty(\theta)|$ of \Cref{lem:factors}(b) and the
factor $C_i^\infty=\partial_i\Omega^\infty/(\Omega^\infty)^2$ of the variance term in \eqref{eq:scores}. Using the
bounds $c\le\Omega^\infty(\theta)\le\bar\gamma(0)$ and $|\partial_i\Omega^\infty(\theta)|\le A_1$ of
\Cref{lem:factors}(a), we have that
\[
  c_0^\infty=\sup_{\theta\in\operatorname{int}\Theta}\bigl\|\nabla_\theta\ell_0^\infty(\theta)\bigr\|
  \le\sqrt p\,\Bigl(c^{-1}D_0^\infty S_0+\tfrac12A_1c^{-2}\bigl(S_0^2+\bar\gamma(0)\bigr)\Bigr),
\]
where we used that $|U_0^\infty(\theta)|\le S_0$, $|C_i^\infty(\theta)|\le A_1/c^2$ and
$|U_0^\infty(\theta)^2-\Omega^\infty(\theta)|\le S_0^2+\bar\gamma(0)$ for $\theta\in\operatorname{int}\Theta$, and that
$\|v\|\le\sqrt p\max_i|v_i|$ for $v\in\R^p$. The right-hand side is integrable by the
Cauchy--Schwarz inequality, as $S_0$ and $D_0^\infty$ have finite second moments by \Cref{lem:factors}(b). Following the ergodic theorem, we have the desired almost sure convergence of the averages.
\end{proof}

\begin{lemma}\label{lem:smooth}\label{lem:smooth-2}
Suppose that \Cref{ass:A1,ass:A2,ass:A3} hold. Then, for each $t\ge1$, $\ell_t(\theta)$ is
a measurable function of $\bZ_t$ for every $\theta$ and a continuous
function of $\theta$ on $\Theta$ for every value of $\bZ_t$. Hence, a
measurable maximizer $\hat\theta_T$ of $\Lik_T$ over $\Theta$ exists for
every $T$. If in addition \Cref{ass:A1p,ass:A2p} hold, then
$\theta\mapsto\ell_t(\theta)$ is $C^1$ on $\operatorname{int}\Theta$ for every value of
$\bZ_t$, with score given by the first formula in \eqref{eq:scores}. If, further, \Cref{ass:A1pp,ass:A2pp,ass:E}
hold, then the following holds.
\begin{enumerate}
\item[(i)] For each $t\ge1$ and every value of $\bZ_t$, $\theta\mapsto\ell_t(\theta)$
is $C^2$ on $\operatorname{int}\Theta$, with Hessian given by \eqref{eq:hessian-formula}
for $(\Omega,M)=(\Omega_t,M_t)$.
\item[(ii)] $P_{\theta_0}$-a.s., $\theta\mapsto\ell_t^\infty(\theta)$ is $C^2$
on $\operatorname{int}\Theta$, with Hessian given by \eqref{eq:hessian-formula} for
$(\Omega,M)=(\Omega^\infty,M_t^\infty)$, where
$\partial_i\partial_l\Omega^\infty=\Omega^\infty(\partial_i\partial_l\chi_0+\partial_i\chi_0\partial_l\chi_0)$
and
\[
  \partial_i\partial_lM_t^\infty
  =\partial_i\partial_l\mu\Bigl(1-\sum_{j\ge1}\phi_j\Bigr)
   -\partial_i\mu\sum_{j\ge1}\partial_l\phi_j-\partial_l\mu\sum_{j\ge1}\partial_i\phi_j
   +\sum_{j\ge1}\partial_i\partial_l\phi_j\,(Z_{t-j}-\mu),
\]
the series converging absolutely and uniformly in $\theta$, a.s.
\item[(iii)] For each $\theta\in\operatorname{int}\Theta$, $\{\nabla^2_\theta\ell_t^\infty(\theta)\}_{t\in\Z}$
is strictly stationary and ergodic. Further, there is a jointly measurable
$q^{(2)}:\R^{\Z}\times\operatorname{int}\Theta\to\R^{p\times p}$, continuous in $\theta$ for every $z$ and set to
$0$ off a set of $z$ of full measure, such that $P_{\theta_0}$-a.s.\ $\nabla^2_\theta\ell_t^\infty(\theta)=q^{(2)}(\mathcal S^t\bZ,\theta)$
for all $t$ and $\theta\in\operatorname{int}\Theta$.
Lastly, $\E_{\theta_0}\sup_{\theta\in\operatorname{int}\Theta}\|\nabla^2_\theta\ell_0^\infty(\theta)\|<\infty$.
\end{enumerate}
\end{lemma}

\begin{proof}
\leavevmode
From \eqref{eq:ell-t}, we see that $\ell_t(\theta)$ depends on
$\bZ_t=(Z_1,\dots,Z_t)^\top$ through $Z_t-M_t(\theta)$, where $M_t(\theta)$ is affine in $\bZ_{t-1}$. For $t\ge2$,
$\Omega_t(\theta)$ and the coefficients of $M_t(\theta)$ in \eqref{eq:Mt} are continuous in $\theta$, since
$\Sigma_{t-1}(\theta)$ is continuous by \Cref{ass:A1} and its eigenvalues are at least $c$ by \Cref{ass:A3}. For $t=1$, $M_1=\mu$ and $\Omega_1=\gamma_\theta(0)$ are continuous by \Cref{ass:A1}. With
$\Omega_t(\theta)\ge c$ for every $t\ge1$ by \Cref{lem:unifbounds}, we find that $\ell_t$ is measurable in
$\bZ_t$ and continuous in $\theta$. Since $\Theta$ is compact by \Cref{ass:A1}, Assumption~2.3 of \citet{White1996} is
satisfied for $f_t=\exp(\ell_t)$. His Assumption~2.1 holds once we equip $\R^\infty$ with the law of $(Z_t)_{t\ge1}$ and complete it.
Following his Theorem~2.12, we obtain the measurable maximizer.

We now suppose that \Cref{ass:A1p,ass:A2p} hold. By \Cref{lem:finite-regularity}(i), the maps
$\theta\mapsto M_t(\theta)$ and $\theta\mapsto\Omega_t(\theta)$ are $C^1$ on $\operatorname{int}\Theta$. In turn,
$\ell_t$ is $C^1$ on $\operatorname{int}\Theta$ as a composition of these maps with maps that are smooth on
$\{\Omega>0\}$. We get the first formula in \eqref{eq:scores} by differentiating \eqref{eq:ell-t}. Under
\Cref{ass:A1pp}, the two maps are $C^2$ by the same lemma. Hence, (i) follows as before, and we get the Hessian by
differentiating \eqref{eq:scores} once more.

Next, we show (ii). By \Cref{lem:MAsummable}(iii), each $\phi_j$ is $C^2$ on
$\operatorname{int}\Theta$, and the envelopes $\bar\phi''_j$ of their second derivatives sum to $\Pi''<\infty$.
The random series $\sum_{j\ge1}\partial_i\partial_l\phi_j(\theta)(Z_{t-j}-\mu(\theta))$ is dominated by
$\sum_{j\ge1}\bar\phi''_j\mathcal J_{t-j}$, whose mean is $\Pi''\,\E\mathcal J_0<\infty$. Hence, as in the
proof of \Cref{lem:surrogate}(i), it converges absolutely and uniformly in $\theta$, almost surely.
Since $\Pi,\Pi'<\infty$, we get the same for the deterministic series
$\sum_{j\ge1}\phi_j(\theta)$ and $\sum_{j\ge1}\partial_i\phi_j(\theta)$ from the Weierstrass M-test. By \Cref{lem:surrogate}(iii), the series in \eqref{eq:dMinf} converge, and we may differentiate
them term by term in $\theta_l$ \citep[Thm.~7.17]{Rudin1976}. By the product rule, we get the stated
$\partial_i\partial_lM_t^\infty$. The terms of the twice differentiated series are continuous by \Cref{ass:A1pp}
and \Cref{lem:MAsummable}(iii), and the convergence is again uniform. We conclude as in the proof of
\Cref{lem:surrogate}(iii) that $M_t^\infty$ is $C^2$ on $\operatorname{int}\Theta$. Further, $\chi_0$ is $C^2$ there by
\Cref{lem:cep-poly}(iii), and so is $\Omega^\infty=e^{\chi_0}$. Using again that $\Omega^\infty(\theta)\ge c$, we obtain
the claim by composition.

Lastly, we show (iii). Stationarity, ergodicity and the representation follow exactly as in
\Cref{lem:surrogate}(ii)--(iii), with the Hessian in place of the score. As for the moment bound, we apply
\eqref{eq:hessian-formula} with $(\Omega,M)=(\Omega^\infty,M_0^\infty)$, so that $e=Z_0-M_0^\infty=U_0^\infty$. We
bound the factors as for the score in the proof of \Cref{lem:surrogate}(iii), now also with
$|\partial_i\partial_l\Omega^\infty(\theta)|\le A_2$ from \Cref{lem:factors}(a) and
$|\partial_i\partial_lM_0^\infty(\theta)|\le D_0^{\infty,2}$ from its part (b). It then holds that
\[
  \sup_{\theta\in\operatorname{int}\Theta}\bigl\|\nabla^2_\theta\ell_0^\infty(\theta)\bigr\|
  \le p\Bigl[\frac{(D_0^\infty)^2+S_0D_0^{\infty,2}}{c}+\frac{2A_1S_0D_0^\infty}{c^2}
   +\bigl(S_0^2+\bar\gamma(0)\bigr)\Bigl(\frac{A_2}{2c^2}+\frac{A_1^2}{c^3}\Bigr)+\frac{A_1^2}{2c^2}\Bigr],
\]
where we bounded the six terms of the Hessian formula in turn and used that the spectral norm of a $p\times p$ matrix
is at most $p$ times its largest absolute entry. Since $D_0^{\infty,2}$ also has a finite second moment by
\Cref{lem:factors}(b), the right-hand side is again integrable by the Cauchy--Schwarz inequality, as desired.
\end{proof}

\subsection{Bridge bounds}\label{sec:bridges}

\begin{lemma}\label{lem:bridge-level}\label{lem:bridge-score}\label{lem:bridge-hessian}
Suppose that \Cref{ass:A1,ass:A2,ass:A3,ass:E} hold, with \Cref{ass:A1p,ass:A2p} for (ii) and, in addition,
\Cref{ass:A1pp,ass:A2pp} for (iii). Then, there are constants $K,K^{(2)}<\infty$, not depending on $t$, such that the
following holds.
\begin{enumerate}
\item[(i)] For the levels,
\[
  \E_{\theta_0}\Bigl[\sup_{\theta\in\Theta}\bigl|\ell_t(\theta)-\ell_t^{\infty}(\theta)\bigr|\Bigr]
  \le K(\delta_t+\pi_t)\longrightarrow0,\qquad t\to\infty .
\]
\item[(ii)] For the scores,
\begin{equation}\label{eq:bridge-score}
  \E_{\theta_0}\Bigl[\sup_{\theta\in\operatorname{int}\Theta}\bigl\|\nabla_\theta\ell_t(\theta)-\nabla_\theta\ell_t^{\infty}(\theta)\bigr\|\Bigr]
  \le K\rho_t\longrightarrow0,\qquad t\to\infty .
\end{equation}
Consequently, with $c_t:=\sup_{\theta\in\operatorname{int}\Theta}\|\nabla_\theta\ell_t(\theta)\|$ and
$c_t^\infty$ as in \Cref{lem:surrogate}(iii),
\begin{equation}\label{eq:ct-bridge}
  \E_{\theta_0}|c_t-c_t^{\infty}|\le K\rho_t,\qquad
  \frac1T\sum_{t=1}^{T}\bigl(c_t-c_t^{\infty}\bigr)\xrightarrow{\ L^1\ }0,\qquad
  \E_{\theta_0}[c_t]\longrightarrow\E_{\theta_0}[c_0^{\infty}] .
\end{equation}
\item[(iii)] For the Hessians, $\ell_t$ and, $P_{\theta_0}$-a.s., $\ell_t^\infty$ are $C^2$ on $\operatorname{int}\Theta$ (\Cref{lem:smooth-2}), and
\begin{equation}\label{eq:bridge-hessian}
  \E_{\theta_0}\Bigl[\sup_{\theta\in\operatorname{int}\Theta}\bigl\|\nabla^2_\theta\ell_t(\theta)-\nabla^2_\theta\ell_t^{\infty}(\theta)\bigr\|\Bigr]
  \le K^{(2)}\rho^{(2)}_t\longrightarrow0,\qquad t\to\infty .
\end{equation}
\end{enumerate}
\end{lemma}

\begin{proof}
\leavevmode
For (i), we recall from \eqref{eq:level-gap} that $-2(\ell_t-\ell_t^\infty)$ is the sum of
$\log\Omega_t-\log\Omega^\infty$, $-E_t(U_t^\infty)^2/(\Omega_t\Omega^\infty)$ and
$(D_t^2-2D_tU_t^\infty)/\Omega_t$, where $D_t=M_t-M_t^\infty$ and $E_t=\Omega_t-\Omega^\infty$. Since
$\Omega_t,\Omega^\infty\ge c$ by \Cref{lem:factors}(a), we have by the mean value theorem on $[c,\infty)$ that
$|\log\Omega_t-\log\Omega^\infty|\le|E_t|/c$. Taking suprema over $\theta\in\Theta$ and expectations, we find that
\[
  2\,\E\sup_{\theta\in\Theta}\bigl|\ell_t(\theta)-\ell_t^{\infty}(\theta)\bigr|
  \le\frac{\epsilon_t}{c}+\frac{\epsilon_t\,\E S_t^2}{c^2}
   +\frac{\E d_t^2+2\|d_t\|_{L^2}\|S_t\|_{L^2}}{c}\le K(\delta_t+\pi_t),
\]
where $d_t$ and $\epsilon_t$ are the suprema of $|D_t(\theta)|$ and $|E_t(\theta)|$ over $\theta\in\Theta$, as in
\Cref{lem:discrepancy}, and $S_t$ is that of $|U_t^\infty(\theta)|$, as in \Cref{lem:factors}(b). In the first
inequality, we used these lower bounds and the Cauchy--Schwarz inequality. For the second, we used
that $\|d_t\|_{L^2}\le(\delta_t+\pi_t)\|\mathcal J_0\|_{L^2}$ and $\epsilon_t\le\bar\gamma_\infty(\delta_t+\pi_t)$ by
parts (i) and (iii) of \Cref{lem:discrepancy}, where $\delta_t$ and $\pi_t$ are the coefficient deviation and tail of
\eqref{eq:deltas}. By \Cref{lem:factors}(b), we also have that $\|S_t\|_{L^2}\le(1+\Pi)\|\mathcal J_0\|_{L^2}$ for
every $t$. For the quadratic term, we get that
$\E d_t^2=\|d_t\|_{L^2}^2\le(\bar\delta+\Pi)(\delta_t+\pi_t)\|\mathcal J_0\|_{L^2}^2$, since
$\delta_t\le\bar\delta=\sup_{s\ge1}\delta_s$ and $\pi_t\le\Pi$. Lastly, we have that
$\bar\delta<\infty$ and $\delta_t+\pi_t\to0$ by \Cref{cor:rho}(i).

Next, we show (ii). Following \Cref{lem:score-comparison}, we have that, $P_{\theta_0}$-a.s.\ and for all
$\theta\in\operatorname{int}\Theta$, the difference $\partial_i\ell_t-\partial_i\ell_t^\infty$ is the sum of the eight
terms (I)--(VIII) of \eqref{eq:score-comparison}, up to signs and factors $\tfrac12$. We take suprema over
$\theta\in\operatorname{int}\Theta$ term by term, and we bound the supremum of a product by the product of the
suprema. We also know from \Cref{lem:factors}(a) that $\Omega_t\le\bar\gamma(0)$ and
$|\partial_i\Omega_t|,|\partial_i\Omega^\infty|\le A_1$. Hence,
$|C_i^\infty|=|\partial_i\Omega^\infty|/(\Omega^\infty)^2\le A_1/c^2$. We recall that $\Xi_t=e_t^2-\Omega_t$. Since
$|e_t|\le S_t^{\mathrm f}=\sup_{\theta\in\Theta}|e_t(\theta)|$, we have that
$\sup_{\theta\in\operatorname{int}\Theta}|\Xi_t(\theta)|\le\Xi_t^{+}:=(S_t^{\mathrm f})^2+\bar\gamma(0)$. Inserting
these bounds into (I)--(VIII), we obtain for all $\theta\in\operatorname{int}\Theta$ that
\begin{align*}
  |(\mathrm{I})|&\le c^{-1}g_{i,t}S_t^{\mathrm f}, &
  |(\mathrm{II})|&\le c^{-2}\epsilon_t\,D_t^{\infty}S_t^{\mathrm f}, &
  |(\mathrm{III})|&\le c^{-1}D_t^{\infty}d_t,\\
  |(\mathrm{IV})|&\le c^{-3}A_1\epsilon_t\,\Xi_t^{+}, &
  |(\mathrm{V})|&\le c^{-2}\epsilon'_{i,t}\,\Xi_t^{+}, &
  |(\mathrm{VI})|&\le c^{-3}A_1\epsilon_t\,\Xi_t^{+},\\
  |(\mathrm{VII})|&\le c^{-2}A_1\bigl(d_t^{2}+2d_tS_t\bigr), &
  |(\mathrm{VIII})|&\le c^{-2}A_1\epsilon_t ,
\end{align*}
where $g_{i,t}$ and $\epsilon'_{i,t}$ are the suprema of $|G_{i,t}(\theta)|$ and $|E_{i,t}(\theta)|$ over
$\theta\in\operatorname{int}\Theta$, as in \Cref{lem:discrepancy}, and $D_t^\infty$ is that of
$\max_i|\partial_iM_t^\infty(\theta)|$.

We first take expectations of (II), (IV)--(VI) and (VIII), whose discrepancy factors $\epsilon_t$ and
$\epsilon'_{i,t}$ are deterministic by \Cref{lem:discrepancy}(iii). For (II) and (IV), we have that
\begin{align*}
  \E\sup_{\theta\in\operatorname{int}\Theta}|(\mathrm{II})|
  &\le c^{-2}\epsilon_t\|D_t^\infty\|_{L^2}\|S_t^{\mathrm f}\|_{L^2}\le C\rho_t,\\
  \E\sup_{\theta\in\operatorname{int}\Theta}|(\mathrm{IV})|
  &\le c^{-3}A_1\epsilon_t\bigl(\E(S_t^{\mathrm f})^2+\bar\gamma(0)\bigr)\le C\rho_t,
\end{align*}
where $C$ is a constant that does not depend on $t$ and can change from line to line, and we used the
Cauchy--Schwarz inequality for (II). The second inequalities follow from the uniform $L^2$ bounds of
\Cref{lem:factors}(b) and from the bound $\epsilon_t\le C\rho_t$ in the last statement of \Cref{lem:discrepancy}.
The terms (V), (VI) and (VIII) can be bounded in a similar manner, since $\epsilon'_{i,t}\le C\rho_t$ as well.

We now consider (I), (III) and (VII), each with one random discrepancy, $g_{i,t}$ or $d_t$, and at most one
further random factor. Using the Cauchy--Schwarz inequality, we have that
\begin{align*}
  \E\sup_{\theta\in\operatorname{int}\Theta}|(\mathrm{I})|
  &\le c^{-1}\|g_{i,t}\|_{L^2}\|S_t^{\mathrm f}\|_{L^2}\le C\rho_t,\\
  \E\sup_{\theta\in\operatorname{int}\Theta}|(\mathrm{VII})|
  &\le c^{-2}A_1\bigl(\|d_t\|_{L^2}^2+2\|d_t\|_{L^2}\|S_t\|_{L^2}\bigr)\le C\rho_t,
\end{align*}
where we used the $L^2$ bounds on $g_{i,t}$ and $d_t$ in parts (ii) and (i) of \Cref{lem:discrepancy} and the bound
on $\E d_t^2$ from the proof of (i). We treat (III) as (I), with $D_t^\infty$ and $d_t$ in place of
$S_t^{\mathrm f}$ and $g_{i,t}$. We bound the norm of the score difference by the sum of the absolute values of its
coordinates. Summing over the eight terms and over $i=1,\dots,p$, we then obtain \eqref{eq:bridge-score} with a $K$
that does not depend on $t$. We also have that $\rho_t\to0$ by \Cref{cor:rho}(i).

As for $c_t$, both $c_t$ and $c_t^\infty$ are suprema over $\theta\in\operatorname{int}\Theta$ of the norms of the
scores. Using the reverse triangle inequality for suprema, we see that $|c_t-c_t^\infty|$
is at most the supremum in \eqref{eq:bridge-score}, and hence that $\E|c_t-c_t^\infty|\le K\rho_t$. By the triangle
inequality, we then find that
\[
  \E\Bigl|\frac1T\sum_{t=1}^{T}\bigl(c_t-c_t^{\infty}\bigr)\Bigr|\le\frac KT\sum_{t=1}^{T}\rho_t\longrightarrow0,
\]
since the Ces\`aro averages of $\rho_t$ vanish as $\rho_t\to0$. This is the $L^1$ convergence in
\eqref{eq:ct-bridge}. Since $(c_t^\infty)$ is stationary by \Cref{lem:surrogate}(iii), we get that
$|\E c_t-\E c_0^\infty|=|\E c_t-\E c_t^\infty|\le K\rho_t\to0$.

Finally, we show (iii). For the Hessians, we have no identity like \eqref{eq:score-comparison}, and we therefore
compare the products of the Hessian formula \eqref{eq:hessian-formula} one by one, with $e=Z_t-M$. We saw after this
formula that each of its seven products has at most four factors from the list in the opening of this section. The
difference of the two Hessians is the sum of the differences of these products. Applying the triangle inequality to
the telescoping identity \eqref{eq:telescope}, we have that
\[
  \Bigl|\prod_qa_q-\prod_qb_q\Bigr|\le\sum_q|a_q-b_q|\prod_{q'\ne q}\bigl(|a_{q'}|\vee|b_{q'}|\bigr)
\]
for the feasible factors $a_q$ and their infinite-past counterparts $b_q$. Here, $h_t$ and $\epsilon''_t$ are the
suprema of $|H_{il,t}(\theta)|$ and $|E_{il,t}(\theta)|$ in \Cref{lem:discrepancy}, and $D_t^{\mathrm f}$,
$D_t^{\mathrm f,2}$ and $D_t^{\infty,2}$ are those of $|\partial_iM_t(\theta)|$, $|\partial_i\partial_lM_t(\theta)|$ and
$|\partial_i\partial_lM_t^\infty(\theta)|$ in \Cref{lem:factors}(b), each over $\theta\in\operatorname{int}\Theta$ and
over the indices. After
taking suprema over $\theta\in\operatorname{int}\Theta$, we bound the differences of the factors and their absolute values as follows, with
the bounds $c^{-q}$, $A_1$ and $A_2$ from \Cref{lem:factors}(a).
\begin{center}
\begin{tabular}{@{}lll@{}}
\toprule
factor & difference (feasible minus infinite-past) & absolute value\\
\midrule
$\Omega^{-q}$ & $\le q\,c^{-q-1}\epsilon_t$ & $\le c^{-q}$\\
$e$ & $\le d_t$ & $\le S_t^{\mathrm f}\vee S_t$\\
$e^2-\Omega$ & $\le d_t(S_t^{\mathrm f}+S_t)+\epsilon_t$ & $\le\Xi_t^{+}\vee(S_t^2+\bar\gamma(0))$\\
$\partial_iM$ & $\le g_{i,t}$ & $\le D_t^{\mathrm f}\vee D_t^{\infty}$\\
$\partial_i\partial_lM$ & $\le h_t$ & $\le D_t^{\mathrm f,2}\vee D_t^{\infty,2}$\\
$\partial_i\Omega$ & $\le\epsilon'_{i,t}$ & $\le A_1$\\
$\partial_i\partial_l\Omega$ & $\le\epsilon''_t$ & $\le A_2$\\
\bottomrule
\end{tabular}
\end{center}
For the first three rows, we used the differences of these factors displayed after \eqref{eq:telescope}, the
bounds $\Omega_t,\Omega^\infty\ge c$ and the identity $D_t^2-2D_tU_t^\infty=-D_t(e_t+U_t^\infty)$, which follows
from the error identity \eqref{eq:errorid}.

Since we only have $L^2$ bounds on the random factors, we need to argue that each product has at most two of them. In every product of the Hessian
formula, the total degree in the data is at most two. That is, at most two of the factors are random, the random
factors being $e$, $e^2-\Omega$ (which counts as two), $\partial_iM$, $\partial_lM$ and $\partial_i\partial_lM$. The
remaining factors are deterministic and bounded. Each summand of the telescoped difference has one differing factor,
and we thus have three cases. We first consider the case where this factor is random and not $e^2-\Omega$. Here,
we bound the summand by a deterministic constant times one random discrepancy from the middle column and at most one
further random factor from the right column. If the differing factor is $e$, we see from the Hessian formula that
this further factor is $\partial_iM$, $\partial_lM$ or $\partial_i\partial_lM$. For the second case, where the
differing factor is deterministic, we bound the summand by a constant times one deterministic discrepancy and at
most two further random factors. Lastly, if the differing factor is $e^2-\Omega$, we see from the Hessian formula
that all other factors of its product are deterministic. We then bound the summand by a constant times
$d_t(S_t^{\mathrm f}+S_t)+\epsilon_t$, and for its random part alone, we have that
$\E[d_t(S_t^{\mathrm f}+S_t)]\le\|d_t\|_{L^2}\|S_t^{\mathrm f}+S_t\|_{L^2}$. Using the Cauchy--Schwarz inequality and
the uniform $L^2$ bounds of \Cref{lem:factors}(b), we find that the expectation of the supremum of each summand over
$\theta\in\operatorname{int}\Theta$ is at most a constant times
\[
  \|d_t\|_{L^2}+\max_i\|g_{i,t}\|_{L^2}+\|h_t\|_{L^2}+\epsilon_t+\max_i\epsilon'_{i,t}+\epsilon''_t\le C\rho^{(2)}_t,
\]
where each term on the left is at most $C\rho_t$ or $C\rho^{(2)}_t$ by the last statement of \Cref{lem:discrepancy},
and $\rho_t\le\rho^{(2)}_t=\rho_t+\delta''_t+\pi''_t$ by \eqref{eq:tails-2}. Summing the finitely many summands over
$i$ and $l$, we obtain \eqref{eq:bridge-hessian}. We also have that $\rho^{(2)}_t\to0$ by \Cref{cor:rho}(ii), as
desired.
\end{proof}

\begin{corollary}\label{cor:bridge-L2}
If $\E_{\theta_0}Z_0^4<\infty$ in addition to the assumptions of \Cref{lem:bridge-score}(ii), respectively
(iii), then
\[
  \Bigl\|\sup_{\theta\in\operatorname{int}\Theta}\bigl\|\nabla_\theta\ell_t(\theta)-\nabla_\theta\ell_t^{\infty}(\theta)\bigr\|\Bigr\|_{L^2}\le K_4\rho_t,
  \qquad
  \Bigl\|\sup_{\theta\in\operatorname{int}\Theta}\bigl\|\nabla^2_\theta\ell_t(\theta)-\nabla^2_\theta\ell_t^{\infty}(\theta)\bigr\|\Bigr\|_{L^2}\le K^{(2)}_4\rho^{(2)}_t ,
\]
with constants not depending on $t$.
\end{corollary}

\begin{proof}
\leavevmode
We repeat the proofs of \Cref{lem:bridge-score}(ii) and~(iii) with $L^4$ norms in place of $L^2$ norms for the
random factors. By Minkowski's inequality and stationarity, we have that
\[
  \|d_t\|_{L^4}\le(\delta_t+\pi_t)\|\mathcal J_0\|_{L^4},
  \qquad
  \|S_t\|_{L^4}\le(1+\Pi)\|\mathcal J_0\|_{L^4},
\]
where we used the pathwise bound in part (i) of \Cref{lem:discrepancy} for $d_t$ and \Cref{lem:factors}(c) for $S_t$.
Using parts (ii) and (iv) of \Cref{lem:discrepancy} in the same way, we get bounds of the same kind for $g_{i,t}$ and
$h_t$. Following \Cref{lem:factors}(c), the $L^4$ norms of $S_t^{\mathrm f}$, $D_t^{\mathrm f}$, $D_t^\infty$,
$D_t^{\mathrm f,2}$ and $D_t^{\infty,2}$ are also bounded uniformly in $t$.

In each of the two proofs, we bound the supremum over $\theta\in\operatorname{int}\Theta$ of the sum by the sum of
the suprema, and we use Minkowski's inequality to bound its $L^2$ norm by the sum of the $L^2$ norms of these
finitely many suprema. Every term is either a random discrepancy $X$ times at most one random factor $Y$, or a
deterministic discrepancy times at most two random factors $X$ and $Y$. In both cases, we use
that $\|XY\|_{L^2}\le\|X\|_{L^4}\|Y\|_{L^4}$ by the Cauchy--Schwarz inequality. By the bounds above, the random
discrepancy has an $L^4$ norm of order $\rho_t$ in the proof of (ii) and of order $\rho^{(2)}_t$ in the proof of (iii).
The deterministic discrepancy is of the same order by the last statement of \Cref{lem:discrepancy}. The $L^4$ norms
of the further random factors are bounded uniformly in $t$, with the bound $(\bar\delta+\Pi)\|\mathcal J_0\|_{L^4}$
for the factor $d_t$ in (VII). We thus obtain the two bounds, as desired.
\end{proof}

\section{Consistency: uniform convergence and identification}\label{app:consistency}

In this section, we prove the two facts behind \Cref{thm:consistency}, which we combine in
\Cref{app:proof-consistency} through \citet[Thm.~3.4]{White1996}. The first is the uniform convergence of
$T^{-1}\Lik_T$ to the limit criterion $L$ (\Cref{lem:ULLN}), and the second is the identification of $\theta_0$ as
the unique maximizer of $L$ (\Cref{lem:limit}). No derivative with respect to $\theta$ enters the consistency proof.

\subsection{The uniform law of large numbers}\label{sec:white-31c}

We show that $\sup_{\theta\in\Theta}|T^{-1}\Lik_T(\theta)-L(\theta)|\to0$ in $P_{\theta_0}$-probability. We obtain it by
comparing $\ell_t$ with the stationary and ergodic infinite-past contribution $\ell_t^\infty$ of \Cref{lem:surrogate}. The bridge bounds
of \Cref{app:likelihood} control the difference uniformly in $\theta$, without any derivative in $\theta$. As noted
there, this is also the route of \citet{SchlemmStelzer2012}. Since \Cref{lem:bridge-level}(i) controls
the difference in mean only, and not almost surely as in their setting, we obtain convergence in probability.

We first record the uniform ergodic theorem of \citet{RangaRao1962}, which the infinite-past contributions obey. It applies to any stationary and ergodic sequence of random functions
of the form $q(\mathcal S^t\bZ,\theta)$, in particular to $\ell_t^\infty$
(\Cref{lem:surrogate}(ii)) and, in \Cref{app:normality}, to its Hessian (\Cref{lem:smooth-2}(iii)).

\begin{lemma}\label{lem:ULLN-erg}
Suppose that \Cref{ass:E} holds, and let $q:\R^{\Z}\times\Theta\to\R$ be
$\mathcal B(\R^{\Z})\otimes\mathcal B(\Theta)$-measurable, continuous in
$\theta$ for every $z$, with $\sup_{\theta\in\Theta}|q(z,\theta)|\le D(z)$
and $\E_{\theta_0}D(\bZ)<\infty$. Then, $\theta\mapsto\E_{\theta_0}q(\bZ,\theta)$
is continuous on $\Theta$, and
\[
  \sup_{\theta\in\Theta}\Bigl|\frac1T\sum_{t=1}^{T}q(\mathcal S^t\bZ,\theta)-\E_{\theta_0}q(\bZ,\theta)\Bigr|
  \longrightarrow0\qquad P_{\theta_0}\text{-a.s.}
\]
The same statement holds with any compact set $K\subset\R^p$, in
particular the ball $\Theta_0$ of \eqref{eq:Theta0}, in place of
$\Theta$, since only the compactness of the parameter set is used.
\end{lemma}

\begin{proof}
\leavevmode
This is \citet[Thm.~A.2.2]{White1996}, which is due to \citet{RangaRao1962}. We apply it on the space
$(\R^{\Z},\mathcal B(\R^{\Z}),P_{\theta_0}\circ\bZ^{-1})$, with the shift $\mathcal S$ as the transformation, and we
verify its conditions in turn. First, $\mathcal S$ is one-to-one, and it is measure preserving because $\{Z_t\}$ is
stationary. Next, $q(\cdot,\theta)$ is measurable for each $\theta$, and $q(z,\cdot)$ is continuous on the compact
parameter set for each $z$. Further, $q$ is dominated by the integrable $D$. Lastly, for each $\theta$, the sequence
$\{q(\mathcal S^t\bZ,\theta)\}_t$ is ergodic. Indeed, $\bZ$ is strictly stationary and ergodic under \Cref{ass:E}, and $q(\cdot,\theta)$ is measurable,
so that Theorem~36.4 of \citet{Billingsley1995} applies. From Theorem~A.2.2 of \citet{White1996}, we then get both the continuity of $\theta\mapsto\E_{\theta_0}q(\bZ,\theta)$ and the almost sure uniform
convergence. Since it is stated for an arbitrary compact subset of $\R^p$, we may put $K$ in place of $\Theta$, as
desired.
\end{proof}

With this in place, we can show the uniform law of large numbers for the feasible criterion.

\begin{lemma}\label{lem:ULLN}
Suppose that \Cref{ass:A1,ass:A2,ass:A3,ass:E} hold. Then,
$\sup_{\theta\in\Theta}|T^{-1}\Lik_T(\theta)-L(\theta)|\to0$ in $P_{\theta_0}$-probability.
\end{lemma}

\begin{proof}
\leavevmode
By the triangle inequality, we have that
\[
  \sup_{\theta}\Bigl|\frac1T\Lik_T(\theta)-L(\theta)\Bigr|
  \le\sup_{\theta}\Bigl|\frac1T\sum_{t=1}^{T}\ell_t^\infty(\theta)-L(\theta)\Bigr|
   +\frac1T\sum_{t=1}^{T}\sup_{\theta}\bigl|\ell_t(\theta)-\ell_t^\infty(\theta)\bigr| .
\]
The first term tends to zero $P_{\theta_0}$-a.s.\ by \Cref{lem:ULLN-erg}, which we apply with the $q$ of
\Cref{lem:surrogate}(ii) and $D=\sup_\theta|q(\cdot,\theta)|$. The centering in that lemma is
$\E_{\theta_0}q(\bZ,\theta)=\E_{\theta_0}\ell_0^\infty(\theta)$, which is $L(\theta)$ by \eqref{eq:Ldef}. As for
the second term, it is nonnegative, and following \Cref{lem:bridge-level}(i), its expectation is at most
$KT^{-1}\sum_{t\le T}(\delta_t+\pi_t)$, where $K$ is the constant of that lemma. This bound tends to zero by
\Cref{cor:rho}. Hence, the second term tends to zero in $L^1(P_{\theta_0})$, and even almost surely whenever
$\sum_t(\delta_t+\pi_t)<\infty$, since then $\sum_t\sup_\theta|\ell_t(\theta)-\ell_t^\infty(\theta)|$ is
integrable. In turn, we find that $\sup_\theta|T^{-1}\Lik_T(\theta)-L(\theta)|\to0$ in $P_{\theta_0}$-probability, as desired.
\end{proof}

\subsection{The limit criterion and identification}\label{sec:white-32}

We prove the statements of \Cref{sec:limit} on the limit criterion.
\begin{lemma}\label{lem:limit}
Under \eqref{eq:model} and \Cref{ass:A1,ass:A2,ass:A3,ass:E}, $L(\theta)$ of \eqref{eq:Ldef} is finite for every
$\theta\in\Theta$ and is given by \eqref{eq:L-explicit}.
Further, the map $\theta\mapsto L(\theta)$ is continuous on $\Theta$, and
$L(\theta)\le L(\theta_0)$ with equality if and only if
$f_\theta=f_{\theta_0}$ Lebesgue-a.e.\ and $\mu(\theta)=\mu(\theta_0)$.
If, in addition, \Cref{ass:I} holds, then $\theta_0$ is the unique maximizer of
$L$ on $\Theta$, and since $\Theta$ is compact, \eqref{eq:ident-unique} holds for every $\epsilon>0$.
\end{lemma}

\begin{proof}
\leavevmode
We first show that $L(\theta)$ is finite. Following \Cref{lem:surrogate}(i), the series in $M_0^\infty(\theta)$ converges in
$L^2(P_{\theta_0})$, and hence $U_0^\infty(\theta)\in L^2(P_{\theta_0})$. Since $\Omega^\infty(\theta)\ge c$ by
\eqref{eq:monotone}, we find that $L(\theta)$ is finite.

Next, we derive \eqref{eq:L-explicit}. We write $Z_t=\mu(\theta_0)+Y_t$, where $\{Y_t\}$ is zero-mean
stationary with spectral density $f_{\theta_0}$, and we let $\Phi_\theta(z):=\sum_{j\ge1}\phi_j(\theta)z^j$.
By \Cref{lem:MAsummable}(i), this series converges absolutely on $|z|\le1$. With this notation, we have that
\[
  U_0^\infty(\theta)=\Bigl(Y_0-\sum_{j\ge1}\phi_j(\theta)Y_{-j}\Bigr)
  +\bigl(\mu(\theta_0)-\mu(\theta)\bigr)\bigl(1-\Phi_\theta(1)\bigr).
\]
The first summand has mean zero, and so we get
\[
  \E_{\theta_0}\bigl[U_0^\infty(\theta)^2\bigr]
  =\int_{-\pi}^{\pi}\bigl|1-\Phi_\theta(e^{-i\lambda})\bigr|^2f_{\theta_0}(\lambda)\,d\lambda
   +\bigl(\mu(\theta)-\mu(\theta_0)\bigr)^2\bigl(1-\Phi_\theta(1)\bigr)^2 ,
\]
where, for the first term, we used that the autocovariances of $\{Y_t\}$ are
$\gamma_{\theta_0}(h)=\int_{-\pi}^{\pi}e^{ih\lambda}f_{\theta_0}(\lambda)\,d\lambda$ by \eqref{eq:model}, and that the
filter $(1,-\phi_1(\theta),-\phi_2(\theta),\dots)$ is absolutely summable by \Cref{lem:MAsummable}(i).

Now, by \Cref{lem:MAsummable}(i) and \eqref{eq:h-def}, it holds that $1-\Phi_\theta(z)=c_0(\theta)/h_\theta(z)$,
where $h_\theta$ is the outer spectral factor with $|h_\theta(e^{-i\lambda})|^2=2\pi f_\theta(\lambda)$ by \eqref{eq:boundary}, and
$c_0(\theta)^2=\Omega^\infty(\theta)$. In turn, we find that
\[
  \bigl|1-\Phi_\theta(e^{-i\lambda})\bigr|^2=\frac{\Omega^\infty(\theta)}{2\pi f_\theta(\lambda)}
  \qquad\text{and}\qquad
  \bigl(1-\Phi_\theta(1)\bigr)^2=\frac{\Omega^\infty(\theta)}{2\pi f_\theta(0)} .
\]
We insert this into the second moment above and divide by $\Omega^\infty(\theta)$. Using Kolmogorov's formula \eqref{eq:szego}, we then obtain
\eqref{eq:L-explicit}.

We now turn to the continuity of $L$. By \Cref{ass:A1,ass:A2}, the maps $\theta\mapsto f_\theta(\lambda)$ and
$\theta\mapsto\mu(\theta)$ are continuous, uniformly in $\lambda$. Further, we have that $c\le2\pi f_\theta\le 2G_2$, where the
upper bound is \Cref{lem:logspec}(i), and the lower bound is \eqref{eq:floor}, which uses \Cref{ass:A3}. Hence, by
dominated convergence in \eqref{eq:L-explicit}, we conclude that $L$ is continuous.

Next, we establish the inequality. As for the first term of \eqref{eq:L-explicit}, we fix $y>0$. The function
$x\mapsto\log x+y/x$ on $(0,\infty)$ is minimized at $x=y$, so that $\log x+y/x\ge\log y+1$, with equality if and
only if $x=y$. We apply this pointwise with $x=2\pi f_\theta(\lambda)$ and $y=2\pi f_{\theta_0}(\lambda)$, and we
integrate. This gives
\[
  \frac{1}{2\pi}\int_{-\pi}^{\pi}\Bigl[\log(2\pi f_\theta)+\frac{f_{\theta_0}}{f_\theta}\Bigr]d\lambda
  \;\ge\;\frac{1}{2\pi}\int_{-\pi}^{\pi}\bigl[\log(2\pi f_{\theta_0})+1\bigr]d\lambda
  \;=\;-2L(\theta_0),
\]
with equality if and only if $f_\theta=f_{\theta_0}$ a.e. Since $f_\theta$ and $f_{\theta_0}$ are continuous in
$\lambda$, equality a.e.\ is equality everywhere. This inequality is the counterpart of the identification step in the
consistency proofs of \citet[Lemma~2]{Hannan1973} and \citet{DunsmuirHannan1976}. \citet{Hannan1973}
concentrates out the innovation variance, and his Lemma~2 compares a variance with the one-step prediction variance.
\citet{DunsmuirHannan1976} reach an equivalent inequality through the one-step prediction-error decomposition,
with the leading coefficient normalized to the identity, and through the arithmetic--geometric-mean inequality.

As for the second term of \eqref{eq:L-explicit}, it is nonnegative and vanishes if and only if
$\mu(\theta)=\mu(\theta_0)$. Hence, $L(\theta)\le L(\theta_0)$, with equality if and only if
$f_\theta=f_{\theta_0}$ a.e.\ and $\mu(\theta)=\mu(\theta_0)$, as desired.

Lastly, if $f_\theta=f_{\theta_0}$, then $\gamma_\theta=\gamma_{\theta_0}$. Hence, under \Cref{ass:I},
$L(\theta)=L(\theta_0)$ forces $\theta=\theta_0$. The strict inequality \eqref{eq:ident-unique} then follows
from the continuity of $L$ and the compactness of $\{\theta\in\Theta:\|\theta-\theta_0\|\ge\epsilon\}$. This in
turn concludes the proof.
\end{proof}

We combine these lemmas in the proof of \Cref{thm:consistency}, which is in \Cref{app:proof-consistency} of the main
text.

\section{Asymptotic normality}\label{app:normality}

Since $\theta_0\in\operatorname{int}\Theta$ by \Cref{ass:N}, we can fix once and for all an $r_0>0$ such that
\begin{equation}\label{eq:Theta0}
  \Theta_0:=\{\theta\in\R^p:\|\theta-\theta_0\|\le r_0\}\subset\operatorname{int}\Theta.
\end{equation}

In \Cref{app:proof-normality}, we prove \Cref{thm:normality} by a mean value argument on the event that
$\hat\theta_T\in\Theta_0$. We collect its ingredients in this section. The lemmas that supply them hold under the
assumptions of \Cref{thm:normality}, where we recall that \Cref{ass:A1pp} implies \Cref{ass:A1p}. In the proof, we
use the smoothness of $\ell_t$ in \Cref{lem:smooth-2} and the uniform law for the Hessian in
\Cref{lem:hessian-ULLN}. We also use the limiting Hessian of \Cref{lem:info}, the score approximation of
\Cref{lem:lrv}(iii) and the central limit theorem of \Cref{lem:score-clt}.

\subsection{Integrable and unbiased scores}\label{sec:white-37}

We show in the next lemma that the score is integrable and has mean zero at $\theta_0$ for every $T$.

\begin{lemma}\label{lem:unbiased}
Suppose that \Cref{ass:A1,ass:A1p,ass:A2,ass:A2p,ass:A3,ass:E} hold and that
$\theta_0\in\operatorname{int}\Theta$. Then,
\begin{enumerate}
\item[(i)] $\E_{\theta_0}\sup_{\theta\in\operatorname{int}\Theta}\|\nabla_\theta\ell_t(\theta)\|<\infty$
for every $t$. In particular, $\E_{\theta_0}\nabla_\theta\Lik_T(\theta)$ is
finite for all $\theta\in\operatorname{int}\Theta$ and $T$.
\item[(ii)] $\E_{\theta_0}\nabla_\theta\ell_t(\theta_0)=0$ for every $t$. Hence,
$\E_{\theta_0}\nabla_\theta\Lik_T(\theta_0)=0$ for every $T$.
\item[(iii)] $\E_{\theta_0}s_t=0$.
\end{enumerate}
\end{lemma}

\begin{proof}
\leavevmode
To show (i), we bound the score by random variables that do not depend on $\theta$. We recall from
\eqref{eq:scores} that $\partial_i\ell_t(\theta)=\partial_iM_t(\theta)\,e_t(\theta)/\Omega_t(\theta)
+\tfrac12\,\partial_i\Omega_t(\theta)\,\Omega_t(\theta)^{-2}\bigl(e_t(\theta)^2-\Omega_t(\theta)\bigr)$ for
$\theta\in\operatorname{int}\Theta$, where
$M_t(\theta)$ and $\Omega_t(\theta)$ are the best linear predictor of $Z_t$ from $Z_1,\dots,Z_{t-1}$ and its mean
squared error under the model $\theta$, and $e_t(\theta)=Z_t-M_t(\theta)$. Following \Cref{lem:factors}(a), we know
that
$c\le\Omega_t(\theta)\le\bar\gamma(0)$ and $|\partial_i\Omega_t(\theta)|\le A_1$ for all $t$, $i$ and
$\theta\in\operatorname{int}\Theta$, where $A_1$ is the constant of that lemma, $c$ is the eigenvalue floor of
\Cref{ass:A3} and $\bar\gamma(0)=\sup_{\theta\in\Theta}|\gamma_\theta(0)|$. Inserting these bounds into the score, we find
that
\[
  \sup_{\theta\in\operatorname{int}\Theta}\|\nabla_\theta\ell_t(\theta)\|
  \le\sqrt p\,\Bigl[c^{-1}D_t^{\mathrm f}S_t^{\mathrm f}+\tfrac12A_1c^{-2}\bigl((S_t^{\mathrm f})^2+\bar\gamma(0)\bigr)\Bigr],
\]
where $S_t^{\mathrm f}=\sup_{\theta\in\Theta}|e_t(\theta)|$ and
$D_t^{\mathrm f}=\max_{1\le i\le p}\sup_{\theta\in\operatorname{int}\Theta}|\partial_iM_t(\theta)|$, and where we used that
$\|v\|\le\sqrt p\max_{1\le i\le p}|v_i|$. Since $S_t^{\mathrm f}$ and $D_t^{\mathrm f}$ have finite second moments
by \Cref{lem:factors}(b), we conclude by the Cauchy--Schwarz inequality that the right-hand side is integrable. This
shows the first claim, and the second follows by summing over $t\le T$.

Next, we show (ii). We fix $t$ and evaluate the score formula above at $\theta_0$. By \eqref{eq:model}, the data
have the mean $\mu(\theta_0)$ and the autocovariances $\gamma_{\theta_0}$. Hence, $M_t(\theta_0)$ is the best linear
predictor of $Z_t$ from $Z_1,\dots,Z_{t-1}$, and $\Omega_t(\theta_0)$ is its mean squared error. The prediction error
$e_t(\theta_0)$ thus has mean zero and variance $\Omega_t(\theta_0)$, and it is uncorrelated with $Z_1,\dots,Z_{t-1}$.
Following \eqref{eq:Mt}, $\partial_iM_t(\theta_0)$ is an affine function of $Z_1,\dots,Z_{t-1}$ with deterministic
coefficients, and so $\E_{\theta_0}[\partial_iM_t(\theta_0)e_t(\theta_0)]=0$. As $\Omega_t(\theta_0)$ and
$\partial_i\Omega_t(\theta_0)$ are constants and $\E_{\theta_0}e_t(\theta_0)^2=\Omega_t(\theta_0)$, both terms of the
score have mean zero. This shows the first claim of (ii), and the second follows by summing over $t\le T$.

Lastly, we show (iii). Following \Cref{lem:surrogate}(iii), the score $s_t=\nabla_\theta\ell_t^\infty(\theta_0)$ of
the infinite-past contribution is strictly stationary, and hence $\E_{\theta_0}s_t$ does not depend on $t$. Since the mean
of the score $\nabla_\theta\ell_t(\theta_0)$ is zero by (ii), we have that
\[
  \|\E_{\theta_0}s_t\|
  =\bigl\|\E_{\theta_0}s_t-\E_{\theta_0}\nabla_\theta\ell_t(\theta_0)\bigr\|
  \le\E_{\theta_0}\bigl\|s_t-\nabla_\theta\ell_t(\theta_0)\bigr\|
  \le K\rho_t\longrightarrow0,
\]
where we used \Cref{lem:bridge-score}(ii) in the last two steps. Here, $K$ is the constant of that
lemma, and $\rho_t$ of \eqref{eq:tails} is the sum of the tails of the infinite-past
prediction coefficients and of their deviations from the finite-past ones, for the levels and the first derivatives.
The left-hand side does not depend on $t$, and we conclude that $\E_{\theta_0}s_t=0$.
\end{proof}

\subsection{The Hessian}\label{sec:white-38}

The second limit in the next lemma, in probability, is the uniform law for the Hessian that we use in the proof of
\Cref{thm:normality}.

\begin{lemma}\label{lem:hessian-ULLN}
Suppose that \Cref{ass:A1,ass:A1pp,ass:A2,ass:A2p,ass:A2pp,ass:A3,ass:E} hold and that
$\theta_0\in\operatorname{int}\Theta$, and let $A(\theta):=\E_{\theta_0}\nabla^2_\theta\ell_0^\infty(\theta)$ for
$\theta\in\operatorname{int}\Theta$. Then, $A$ is continuous on
$\operatorname{int}\Theta$. Further, on the compact ball $\Theta_0$ of
\eqref{eq:Theta0}, it holds that
\[
  \sup_{\theta\in\Theta_0}\Bigl\|\frac1T\sum_{t=1}^{T}\nabla^2_\theta\ell_t^\infty(\theta)-A(\theta)\Bigr\|\longrightarrow0\quad P_{\theta_0}\text{-a.s.},
  \qquad
  \sup_{\theta\in\Theta_0}\Bigl\|\frac1T\nabla^2_\theta\Lik_T(\theta)-A(\theta)\Bigr\|\xrightarrow{\ P_{\theta_0}\ }0 .
\]
Both limits also hold with any compact subset of $\operatorname{int}\Theta$ in place of $\Theta_0$.
\end{lemma}

\begin{proof}
\leavevmode
We follow the proof of the uniform law in \Cref{lem:ULLN}, with the Hessians in place of the levels. We first show the almost sure limit
and the continuity of $A$. Following \Cref{lem:smooth-2}(iii), we have that
$\nabla^2_\theta\ell_t^\infty(\theta)=q^{(2)}(\mathcal S^t\bZ,\theta)$ for $\theta\in\operatorname{int}\Theta$, where
$\mathcal S$ is the shift on $\R^{\Z}$, $\bZ=(Z_s)_{s\in\Z}$ and $q^{(2)}$ is jointly measurable. We apply the uniform
ergodic theorem of \Cref{lem:ULLN-erg} to each entry of $q^{(2)}$ on the compact set $\Theta_0$, and we check its
conditions in turn. First of all, the data are stationary and ergodic by \Cref{ass:E}. Further, $q^{(2)}$ is
continuous in $\theta$ for every $z$, since it is continuous in $\theta$ for every $z$ in a set of full measure and equal to $0$ off this set. Lastly,
$q^{(2)}$ is dominated by $D(z):=\sup_{\theta\in\operatorname{int}\Theta}\|q^{(2)}(z,\theta)\|$, and $D(\bZ)$ is
integrable by \Cref{lem:smooth-2}(iii). From the theorem, we then get that $A(\theta)=\E_{\theta_0}q^{(2)}(\bZ,\theta)$ is
continuous on $\Theta_0$ and that the almost sure limit holds entrywise, and hence in norm, since $p$ is finite. Since $\Theta_0$ can be replaced by any closed ball inside
$\operatorname{int}\Theta$, we find that $A$ is continuous on $\operatorname{int}\Theta$.

Next, we show the limit in probability. Given the almost sure limit, it suffices to compare the feasible Hessians with
the infinite-past ones. Using that $\Lik_T=\sum_{t\le T}\ell_t$, the triangle
inequality and the bridge bound of \Cref{lem:bridge-hessian}(iii), we find that
\[
  \E_{\theta_0}\sup_{\theta\in\operatorname{int}\Theta}\Bigl\|\frac1T\nabla^2_\theta\Lik_T(\theta)
   -\frac1T\sum_{t=1}^{T}\nabla^2_\theta\ell_t^\infty(\theta)\Bigr\|
  \le\frac{K^{(2)}}{T}\sum_{t=1}^{T}\rho^{(2)}_t ,
\]
where $K^{(2)}$ is the constant of that lemma and $\rho^{(2)}_t$ of \eqref{eq:tails-2} is $\rho_t$ plus
the same quantities for the second derivatives. By \Cref{cor:rho}(ii), $\rho^{(2)}_t\to0$, and the right-hand side
tends to zero by the Ces\`aro lemma. The supremum inside the expectation thus tends to zero in $L^1(P_{\theta_0})$, and hence in
probability. With the almost sure limit and the triangle inequality, we obtain the limit in probability. Both limits
hold with any compact subset of $\operatorname{int}\Theta$ in place of $\Theta_0$, since \Cref{lem:ULLN-erg} holds on
every compact set and the bound above is uniform over $\operatorname{int}\Theta$.
\end{proof}

\subsection{The limiting Hessian}\label{sec:white-39}

We identify the limiting Hessian in \Cref{lem:info} below. For its proof, we need the following two identities at
$\theta_0$.

\begin{lemma}\label{lem:identities}
Suppose that \Cref{ass:A1,ass:A1pp,ass:A2,ass:A2p,ass:A2pp,ass:A3,ass:E} hold and that
$\theta_0\in\operatorname{int}\Theta$, and let $\kappa$, $\Omega$, $U_t$, $V_t$ and $\nabla\chi_m$ be as in
\eqref{eq:score-objects}. Then,
\textup{(i)}~$\kappa^2/\Omega=1/(2\pi f_{\theta_0}(0))$, and
\textup{(ii)}~$\E[V_0V_0^{\top}]=\Omega\sum_{m\ge1}\nabla\chi_m\nabla\chi_m^{\top}$ and
$V_t=\sum_{m\ge1}\nabla\chi_mU_{t-m}$, almost surely and in $L^2$.
\end{lemma}

\begin{proof}
\leavevmode
We first show (i). Following \eqref{eq:h-def}, the outer function $h_\theta$ and the series
$\Phi_\theta(z)=\sum_{j\ge1}\phi_j(\theta)z^j$ of the prediction coefficients satisfy
\[
  1-\Phi_\theta(z)=h_\theta(0)/h_\theta(z),\qquad|z|\le1,\ \theta\in\Theta,
\]
where we used \Cref{lem:MAsummable}(i), and that $h_\theta$ is continuous and has no zeros on the closed disc,
to pass from $|z|<1$ to $|z|\le1$. Using \eqref{eq:boundary} and that $h_{\theta_0}(0)^2=\Omega$ by
\eqref{eq:proj}, we get
\[
  \bigl|h_{\theta_0}(0)/h_{\theta_0}(e^{-i\lambda})\bigr|^2=\Omega/\bigl|h_{\theta_0}(e^{-i\lambda})\bigr|^2
  =\Omega/\bigl(2\pi f_{\theta_0}(\lambda)\bigr),
  \qquad\lambda\in[-\pi,\pi].
\]
Setting $z=1$ and $\lambda=0$ and dividing by $\Omega$, we obtain (i), since $\kappa=1-\Phi_{\theta_0}(1)$ is real. This is the autoregressive form of the
spectral density at frequency zero. We derive it from Kolmogorov's formula and the boundary values of the outer
function in \citet[Sect.~4]{Bingham2012}.

Next, we show the first identity in (ii). We recall that $\log h_\theta(z)=\frac12\chi_0(\theta)+\mathcal K_\theta(z)$,
with $\mathcal K_\theta(z)=\sum_{m\ge1}\chi_m(\theta)z^m$ as in \Cref{sec:MAAR}. Differentiating the identity for
$\Phi_\theta$ in $\theta$ yields
\[
  \nabla\Phi_\theta(z)=-\nabla\frac{h_\theta(0)}{h_\theta(z)}
  =\frac{h_\theta(0)}{h_\theta(z)}\Bigl(\nabla\log h_\theta(z)-\frac12\nabla\chi_0(\theta)\Bigr)
  =\frac{h_\theta(0)}{h_\theta(z)}\nabla\mathcal K_\theta(z)
\]
for $\theta\in\operatorname{int}\Theta$ and $|z|\le1$, where
$\nabla\mathcal K_\theta(z)=\sum_{m\ge1}\nabla\chi_m(\theta)z^m$ by \Cref{lem:MAsummable}(ii). By \eqref{eq:model},
$Y$ has the spectral density $f_{\theta_0}$, and so the isometry $Y_{-j}\mapsto e^{-ij\lambda}$
maps $V_0=\sum_{j\ge1}\nabla\phi_jY_{-j}$ to $\nabla\Phi_{\theta_0}(e^{-i\lambda})$. Using this, Parseval's identity,
the formula for $\nabla\Phi_\theta$ and the identity for the modulus, we find that
\[
  \E[V_0V_0^{\top}]
  =\int_{-\pi}^{\pi}\frac{\Omega}{2\pi f_{\theta_0}(\lambda)}\nabla\mathcal K_{\theta_0}(e^{-i\lambda})\overline{\nabla\mathcal K_{\theta_0}(e^{-i\lambda})}^{\top}f_{\theta_0}(\lambda)\,d\lambda
  =\Omega\sum_{m\ge1}\nabla\chi_m\nabla\chi_m^{\top}.
\]

We now derive the representation of $V_t$ in (ii), which we need in \Cref{sec:clt}. Following
\eqref{eq:InductionPhi} at $\theta_0$, with $\phi_0=-1$, we have that $\nabla\phi_k=-\sum_{m=1}^{k}\phi_{k-m}\nabla\chi_m$
for $k\ge1$. Inserting this into $V_t=\sum_{k\ge1}\nabla\phi_kY_{t-k}$ and recalling that
$U_t=-\sum_{j\ge0}\phi_jY_{t-j}$, we obtain that
\[
  V_t=-\sum_{k\ge1}\sum_{m=1}^{k}\phi_{k-m}\nabla\chi_mY_{t-k}
  =-\sum_{m\ge1}\nabla\chi_m\sum_{j\ge0}\phi_jY_{t-m-j}=\sum_{m\ge1}\nabla\chi_mU_{t-m},
\]
where we changed the order of summation, with $j=k-m$. We may do so, as the double series converges absolutely,
almost surely. Using Tonelli's theorem and stationarity, we get
\[
  \E\sum_{m\ge1}\sum_{j\ge0}\|\nabla\chi_m\|\,|\phi_j|\,|Y_{t-m-j}|
  =\Bigl(\sum_{m\ge1}\|\nabla\chi_m\|\Bigr)\Bigl(\sum_{j\ge0}|\phi_j|\Bigr)\E|Y_0|<\infty ,
\]
since $\sum_{m\ge1}\|\nabla\chi_m\|<\infty$ by \Cref{lem:cep-poly}(ii), $\sum_{j\ge0}|\phi_j|\le1+\Pi<\infty$ by
\Cref{lem:MAsummable}(i), with $\Pi=\sum_{j\ge1}\sup_{\theta\in\Theta}|\phi_j(\theta)|$, and $\E|Y_0|<\infty$ by \Cref{ass:E}.

To show that the representation also holds in $L^2$, we note that $\sum_{k\ge1}\|\nabla\phi_k\|<\infty$ by
\Cref{lem:MAsummable}(ii). Further, $\E Y_0^2<\infty$ by \Cref{ass:E}. As $Y$ has the autocovariances $\gamma_{\theta_0}$ by
\eqref{eq:model}, its linear innovation $U_0$ has the variance $\E U_0^2=\Omega$ by \eqref{eq:proj}. The series
$\sum_{k\ge1}\nabla\phi_kY_{t-k}$ and $\sum_{m\ge1}\nabla\chi_mU_{t-m}$ thus converge absolutely in $L^2$ by
Minkowski's inequality. Their $L^2$ and almost sure limits agree almost surely, and hence the representation also
holds in $L^2$. Lastly, by \eqref{eq:proj} and stationarity, $U_t$ is orthogonal to the closed linear span of
$Y_{t-1},Y_{t-2},\dots$, and hence to $U_s$ for $s<t$. From the representation in $L^2$ and
$\E U_sU_t=\Omega\mathbf 1\{s=t\}$, we get
\[
  \E[V_0V_0^{\top}]=\sum_{m,m'\ge1}\nabla\chi_m\nabla\chi_{m'}^{\top}\,\E U_{-m}U_{-m'}
  =\Omega\sum_{m\ge1}\nabla\chi_m\nabla\chi_m^{\top}
\]
again, as desired.
\end{proof}

Using these identities, we now identify the limiting Hessian.

\begin{lemma}\label{lem:info}
Suppose that \Cref{ass:A1,ass:A1pp,ass:A2,ass:A2p,ass:A2pp,ass:A3,ass:E} hold and that
$\theta_0\in\operatorname{int}\Theta$. Then, $A(\theta_0)=-\mathcal A$ with
$\mathcal A$ as in \eqref{eq:Adef}. Further, $L$ is $C^2$ near
$\theta_0$ with $\nabla^2L(\theta_0)=-\mathcal A$.
\end{lemma}

\begin{proof}
\leavevmode
We first compute the expected Hessian $A(\theta_0)=\E_{\theta_0}\nabla^2_\theta\ell_0^\infty(\theta_0)$ of
\Cref{lem:hessian-ULLN}. We take expectations at $\theta_0$ in the Hessian formula
\eqref{eq:hessian-formula}, which holds for $(\Omega,M)=(\Omega^\infty,M_0^\infty)$ by \Cref{lem:smooth-2}(ii). In
this formula, $e=Z_0-M_0^\infty$, which equals $U_0$ at $\theta_0$. Four of its six terms contain a factor $e$ or
$e^2-\Omega$, multiplied by derivatives of $M_0^\infty$ or $\Omega^\infty$. Under $P_{\theta_0}$, the linear innovation $U_0$ has mean
zero, as $Y$ is centered, and it is orthogonal to $Y_{-1},Y_{-2},\dots$ by \eqref{eq:proj}, and hence to the closed
linear span $\overline{\operatorname{sp}}\{1,Z_{-1},Z_{-2},\dots\}$. By
\eqref{eq:dMinf}, $\partial_iM_0^\infty$ is a constant plus a series in $Y_{-1},Y_{-2},\dots$, and by the formula in
\Cref{lem:smooth-2}(ii), so is $\partial_i\partial_lM_0^\infty$. Their coefficients are summable by
\Cref{lem:MAsummable}(ii) and (iii), and thus these series converge in $L^2$ and both derivatives lie in the closed
linear span. Since $\E(U_0^2-\Omega)=0$ and the derivatives of $\Omega^\infty$ are constants, these four terms
have mean zero. Hence, we have that
\[
  \E_{\theta_0}\partial_i\partial_l\ell_0^\infty(\theta_0)
  =-\frac{\E[\partial_iM_0^\infty\,\partial_lM_0^\infty]}{\Omega}-\frac{\partial_i\Omega^\infty\,\partial_l\Omega^\infty}{2\Omega^2}
  =-\frac{\kappa^2\partial_i\mu\,\partial_l\mu+\E[V_{0,i}V_{0,l}]}{\Omega}-\frac12\partial_i\chi_0\,\partial_l\chi_0 .
\]
For the second equality, we used that $\nabla M_0^\infty=\kappa\nabla\mu+V_0$ at $\theta_0$ by \eqref{eq:dMinf} and
that $\E V_0=0$, since $Y$ is centered. We also used that $\nabla\Omega^\infty=\Omega\nabla\chi_0$ at $\theta_0$ by
\Cref{lem:surrogate}(iii). Inserting (i) and (ii) of \Cref{lem:identities} and recalling the definition
\eqref{eq:Adef} of $\mathcal A$, we conclude that
\[
  A(\theta_0)=-\nabla\mu\nabla\mu^{\top}/\bigl(2\pi f_{\theta_0}(0)\bigr)-\sum_{m\ge1}\nabla\chi_m\nabla\chi_m^{\top}
  -\tfrac12\nabla\chi_0\nabla\chi_0^{\top}=-\mathcal A.
\]

Next, we show that the limit criterion $L(\theta)=\E_{\theta_0}\ell_0^\infty(\theta)$ is $C^2$ near
$\theta_0$. Following \Cref{lem:smooth-2}(ii), $\ell_0^\infty$ is $C^2$ on $\operatorname{int}\Theta$, almost
surely. By \Cref{lem:surrogate}(iii), the norm of its gradient has an integrable supremum over $\operatorname{int}\Theta$, and
by \Cref{lem:smooth-2}(iii), so does the norm of its Hessian. Applying Theorem~16.8(ii) of \citet{Billingsley1995} in each coordinate of $\theta$,
first to $\ell_0^\infty$ and then to its first partial derivatives, we may thus differentiate $L$ twice under the expectation, and we obtain that $\nabla^2L=A$ on $\operatorname{int}\Theta$.
Since $A$ is continuous on $\operatorname{int}\Theta$ by \Cref{lem:hessian-ULLN}, $L$ is $C^2$ there, with
$\nabla^2L(\theta_0)=-\mathcal A$.
\end{proof}
\subsection{The central limit theorem for the score}\label{sec:white-61}

We derive the central limit theorem for the score
$s_t=\nabla_\theta\ell_t^\infty(\theta_0)$ of \eqref{eq:s-def}, where $\ell_t^\infty$ is the infinite-past
contribution. In \Cref{lem:lrv}(iii) below, we show that
$T^{-1/2}\sum_{t=1}^{T}(\nabla_\theta\ell_t(\theta_0)-s_t)\to0$ in $L^2(P_{\theta_0})$. Hence, by Slutsky's lemma, it
suffices to show a central limit theorem for $T^{-1/2}\sum_{t=1}^{T}s_t$, since the scaled score
$T^{-1/2}\nabla_\theta\Lik_T(\theta_0)=T^{-1/2}\sum_{t=1}^{T}\nabla_\theta\ell_t(\theta_0)$ then has the same limit.
Throughout, we write $\mathcal F_{a}^{b}:=\sigma(Z_a,\dots,Z_b)$ and $\|\cdot\|_{L^r}$ for the $L^r(P_{\theta_0})$ norm. We also
let $y_q:=\|Y_0\|_{L^q}$, where $Y_t=Z_t-\mu(\theta_0)$ is the centered observation. We recall that a sequence of
mixing or near-epoch dependence coefficients is \emph{of size $-a$} if it is $O(m^{-\varrho})$ for some
$\varrho>a$. Since $s_t$ depends on the whole past, we cannot conclude directly from the
mixing of $\{Z_t\}$ that $\{s_t\}$ is mixing. It is, however, near-epoch dependent on $\{Z_t\}$, as we show in the
next lemma.

\begin{lemma}\label{lem:NED}
Suppose that \Cref{ass:A1,ass:A1p,ass:A2,ass:A2p,ass:A3,ass:E} hold, that
$\theta_0\in\operatorname{int}\Theta$ and that $\E_{\theta_0}Z_0^4<\infty$. Let
$Y_t:=Z_t-\mu(\theta_0)$. For $m\ge1$, let $s_t^{(m)}$ be the
\emph{truncated score}, obtained from $s_t$ in \eqref{eq:s-def} by
replacing $U_t$ and $V_t$ with $U_t^{(m)}:=Y_t-\sum_{j=1}^{m}\phi_jY_{t-j}$
and $V_t^{(m)}:=\sum_{j=1}^{m}\nabla\phi_jY_{t-j}$, with all coefficients at
$\theta_0$. Hence, $s_t^{(m)}$ is $\mathcal F_{t-m}^{t}$-measurable.
Then, for every $t$ and $m\ge1$,
\begin{equation}\label{eq:NED}
\begin{gathered}
  \bigl\|s_t-s_t^{(m)}\bigr\|_{L^2}\le\bar\nu_m:=C_N\bigl(\pi_{m+1}(\theta_0)+\pi'_{m+1}(\theta_0)\bigr),\\
  \nu_m:=\bigl\|s_t-\E_{\theta_0}\bigl[s_t\,\big|\,\mathcal F_{t-m}^{t+m}\bigr]\bigr\|_{L^2}\le\bar\nu_m,\\
  \pi_{m+1}(\theta_0):=\sum_{j>m}|\phi_j(\theta_0)|,\qquad
  \pi'_{m+1}(\theta_0):=\sum_{j>m}\|\nabla\phi_j(\theta_0)\|,
\end{gathered}
\end{equation}
where $C_N$ depends only on $c$, $\|\nabla\mu(\theta_0)\|$, the envelopes
and $\|Y_0\|_{L^4}$. By \Cref{lem:pointwise}, the tails at $\theta_0$ are
$o(m^{-2})$. Hence, $\bar\nu_m=o(m^{-2})$ and $\sum_m\bar\nu_m<\infty$,
and $\{s_t\}$ is $L^2$-near-epoch dependent on $\{Z_t\}$ of size $-1$,
indeed of every size $-a$ with $a<2$. The tails at $\theta_0$ are also at most the uniform tails $\pi_{m+1}$
and $\sqrt p\,\pi'_{m+1}$, for which \Cref{cor:rho} gives only $O(m^{-s})$, $s<1$.
Further, for any $r\ge2$ with
$\E_{\theta_0}|Z_0|^{2r}<\infty$, it holds that
$\sup_t\|s_t\|_{L^r}\vee\sup_{t,m}\|s_t^{(m)}\|_{L^r}\le C_r<\infty$.
\end{lemma}

\begin{proof}
\leavevmode
We note that $\E_{\theta_0}[s_t\,|\,\mathcal F_{t-m}^{t+m}]$ is the best $L^2$ approximation of $s_t$
by $\mathcal F_{t-m}^{t+m}$-measurable random vectors. Since $s_t^{(m)}$ is $\mathcal F_{t-m}^{t}$-measurable, and
hence also $\mathcal F_{t-m}^{t+m}$-measurable, we have that $\nu_m\le\|s_t-s_t^{(m)}\|_{L^2}$. We thus only need
to show the first bound in \eqref{eq:NED}.

To show this, we recall from \eqref{eq:score-objects} that $U_t=Y_t-\sum_{j\ge1}\phi_jY_{t-j}$ is the linear
innovation and that $V_t=\sum_{j\ge1}\nabla\phi_jY_{t-j}$, with all coefficients and derivatives at $\theta_0$. We write
the remainders as $R_t:=\sum_{j>m}\phi_jY_{t-j}$ and
$R'_t:=\sum_{j>m}\nabla\phi_jY_{t-j}$, so that $U_t^{(m)}=U_t+R_t$ and $V_t^{(m)}=V_t-R'_t$. Subtracting
$s_t^{(m)}$ from $s_t=\Omega^{-1}U_t(\kappa\nabla\mu+V_t)+(2\Omega)^{-1}\nabla\chi_0(U_t^2-\Omega)$ of
\eqref{eq:s-def}, we get that
\[
  s_t-s_t^{(m)}
  =\frac{-R_t(\kappa\nabla\mu+V_t)+U_t^{(m)}R'_t}{\Omega}
   -\frac{\nabla\chi_0}{2\Omega}R_t\bigl(U_t+U_t^{(m)}\bigr),
\]
where the constants $-\Omega$ cancel and we used that $U_t^2-(U_t^{(m)})^2=-R_t(U_t+U_t^{(m)})$ in the last term.
Each of the three terms is a product of two factors in $L^4$, one of which is $R_t$ or $R'_t$. Hence, by the
triangle and Cauchy--Schwarz inequalities, it holds that
\[
  \bigl\|s_t-s_t^{(m)}\bigr\|_{L^2}
  \le\frac{\|R_t\|_{L^4}\|\kappa\nabla\mu+V_t\|_{L^4}+\|U_t^{(m)}\|_{L^4}\|R'_t\|_{L^4}}{c}
   +\frac{\|\nabla\chi_0\|}{2c}\|R_t\|_{L^4}\bigl\|U_t+U_t^{(m)}\bigr\|_{L^4},
\]
where we used that $\Omega=\Omega^\infty(\theta_0)\ge c$ by \Cref{rem:assumptions}(i), with $c$ from \Cref{ass:A3}.

We now bound each factor in $L^4$. The envelopes in \eqref{eq:phi-env} are
$\bar\phi_j=\sup_{\theta\in\Theta}|\phi_j(\theta)|$ and
$\bar\phi'_j=\max_{1\le i\le p}\sup_{\theta\in\operatorname{int}\Theta}|\partial_i\phi_j(\theta)|$, where $p$ is the
dimension of $\theta$. Hence, we have that $|\phi_j(\theta_0)|\le\bar\phi_j$ and, since
$\theta_0\in\operatorname{int}\Theta$, $\|\nabla\phi_j(\theta_0)\|\le\sqrt p\,\bar\phi'_j$. Following
\Cref{lem:MAsummable}, we know that the sums $\Pi$ and $\Pi'$ of the envelopes are finite. As
$\kappa=1-\sum_{j\ge1}\phi_j(\theta_0)$, we have that $|\kappa|\le1+\Pi$. Similarly,
$\|\nabla\chi_0\|\le\sqrt p\,\bar\chi'_0$ for the finite envelope $\bar\chi'_0$ of the first derivatives of
$\chi_0=\log\Omega^\infty$ in \Cref{lem:cep-poly}(ii). By Minkowski's inequality and
stationarity, we find that
\begin{gather*}
  \|R_t\|_{L^4}\le\pi_{m+1}(\theta_0)\,y_4,\qquad
  \|R'_t\|_{L^4}\le\pi'_{m+1}(\theta_0)\,y_4,\\
  \|U_t\|_{L^4}\vee\|U_t^{(m)}\|_{L^4}\le(1+\Pi)\,y_4,\qquad
  \|V_t\|_{L^4}\le\sqrt p\,\Pi'y_4,\\
  \|\kappa\nabla\mu+V_t\|_{L^4}\le(1+\Pi)\|\nabla\mu\|+\sqrt p\,\Pi'y_4,\qquad
  \bigl\|U_t+U_t^{(m)}\bigr\|_{L^4}\le2(1+\Pi)\,y_4,
\end{gather*}
where $y_4<\infty$ since $\E_{\theta_0}Z_0^4<\infty$. Inserting these bounds, we obtain \eqref{eq:NED} with
\[
  C_N:=\frac{y_4}{c}\Bigl[(1+\Pi)\|\nabla\mu\|+\sqrt p\,\Pi'y_4+(1+\Pi)y_4\Bigr]
   +\frac{\sqrt p\,\bar\chi'_0}{c}(1+\Pi)y_4^2 .
\]

Lastly, we show the moment bound in the same way, with H\"older's inequality in place of the Cauchy--Schwarz
inequality and $y_{2r}<\infty$ in place of $y_4$. Indeed, $s_t$ and $s_t^{(m)}$ are sums of a constant, of linear
combinations of the $Y$'s and of products of two such linear combinations. Since the absolute sums of their
coefficients are bounded by $1+\Pi$ and $\sqrt p\,\Pi'$, uniformly in $m$, we obtain the bound $C_r$ of the lemma.
\end{proof}

Next, we show that the third- and fourth-order cumulants are summable. We need this in
\Cref{sec:blocks-proof} to show that all series in the blocks $\mathcal B^{(3)}$ and $\mathcal B^{(4)}$ of
$\mathcal B$ converge absolutely.

\begin{lemma}\label{lem:cumulants}
Under \Cref{ass:E,ass:M}, with $Y_t=Z_t-\mu(\theta_0)$,
\[
  C_3:=\sum_{u,v\in\Z}\bigl|\operatorname{cum}(Y_0,Y_u,Y_v)\bigr|<\infty,
  \qquad
  C_4:=\sum_{u,v,w\in\Z}\bigl|\operatorname{cum}(Y_0,Y_u,Y_v,Y_w)\bigr|<\infty .
\]
\end{lemma}

\begin{proof}
\leavevmode
The finiteness of $C_4$ follows from Lemma~1 of \citet{Andrews1991}. \Cref{ass:M} requires
that $\E_{\theta_0}|Z_0|^{4+\delta}<\infty$ and that the strong mixing coefficients $\alpha_Z$ of $\{Z_t\}$ satisfy
$\sum_{h\ge0}(1+h)^2\alpha_Z(h)^{\delta/(4+\delta)}<\infty$, for some $\delta>0$. With $\nu=1+\delta/4$ in his
notation, so that $4\nu=4+\delta$ and $(\nu-1)/\nu=\delta/(4+\delta)$, these are the conditions of his lemma for the
centered sequence $\{Y_t\}$, whose strong mixing coefficients are those of $\{Z_t\}$. Since $\{Y_t\}$ is strictly
stationary with finite fourth moments, it is also fourth-order stationary. His lemma then gives the absolute
summability of the fourth-order cumulants in his Assumption~A, which is $C_4<\infty$ \citep[pp.~823--824]{Andrews1991}.
We extend his argument to the third order. To bound the cumulants, we use Davydov's covariance inequality
\citep[Cor.~A.2]{HallHeyde1980}. It states that if $\xi$
is $\mathcal G$-measurable, $\eta$ is $\mathcal H$-measurable, $r_1,r_2>1$ and $1/r_1+1/r_2<1$, then
\[
  \lvert\Cov(\xi,\eta)\rvert\le8\,\alpha(\mathcal G,\mathcal H)^{1-1/r_1-1/r_2}\|\xi\|_{L^{r_1}}\|\eta\|_{L^{r_2}},
\]
where
$\alpha(\mathcal G,\mathcal H):=\sup\{|P_{\theta_0}(A\cap B)-P_{\theta_0}(A)P_{\theta_0}(B)|:A\in\mathcal G,\ B\in\mathcal H\}$.

We start by reducing to ordered indices. By stationarity and the symmetry of cumulants, we may sort the indices of
a cumulant and shift the smallest one to zero. Since each ordered index set arises from at most $3!$ pairs
$(u,v)$, we have that
\[
  C_3\le3!\sum_{0\le u\le v}\bigl|\operatorname{cum}(Y_0,Y_u,Y_v)\bigr| .
\]
For ordered indices, we let $g$ denote the largest gap between consecutive indices and $i$ the index just before
a gap of this length. We apply Davydov's inequality with $\mathcal G=\sigma(Z_s:s\le i)$ and $\mathcal H=\sigma(Z_s:s\ge i+g)$.
By stationarity, $\alpha(\mathcal G,\mathcal H)=\alpha_Z(g)$.

We now consider the third-order cumulants. As the $Y$'s are centered, we have that
\[
  \operatorname{cum}(Y_0,Y_u,Y_v)=\E[Y_0Y_uY_v]
  =\begin{cases}\Cov(Y_0,Y_uY_v)&\text{if }g=u,\\ \Cov(Y_0Y_u,Y_v)&\text{if }g=v-u.\end{cases}
\]
Using Davydov's inequality with $(r_1,r_2)=(3+\delta,(3+\delta)/2)$, or
$((3+\delta)/2,3+\delta)$ in the second case, and the Cauchy--Schwarz inequality for the product, we find that
$\lvert\operatorname{cum}(Y_0,Y_u,Y_v)\rvert\le8\alpha_Z(g)^{\delta/(3+\delta)}y_{3+\delta}^3$. There are at most $2(g+1)$ pairs $0\le u\le v$ with largest gap $g$, since either $u=g$ and
$v-u\le g$, or $v-u=g$ and $u\le g$. Using \Cref{ass:M}, we conclude that
\[
  C_3\le3!\sum_{g\ge0}16(g+1)y_{3+\delta}^3\alpha_Z(g)^{\delta/(3+\delta)}
  \le96\,y_{3+\delta}^3\sum_{g\ge0}(g+1)^2\alpha_Z(g)^{\delta/(4+\delta)}<\infty,
\]
where we used that $\alpha_Z\le\frac14$, $\delta/(3+\delta)>\delta/(4+\delta)$ and $g+1\le(g+1)^2$ for the second bound. Together with $C_4<\infty$, this proves the lemma.
\end{proof}

We now consider the long-run variance $\mathcal B$ of \eqref{eq:Bdef} and the difference
$\nabla_\theta\ell_t(\theta_0)-s_t$.

\begin{lemma}\label{lem:lrv}
Suppose that \Cref{ass:A1,ass:A1p,ass:A2,ass:A2p,ass:A3,ass:E,ass:M} hold and that $\theta_0\in\operatorname{int}\Theta$, and
let $\Gamma_s(k):=\Cov_{\theta_0}(s_0,s_k)$. Then,
\begin{enumerate}
\item[(i)] $\sum_{k\in\Z}\|\Gamma_s(k)\|<\infty$, so $\mathcal B=\sum_k\Gamma_s(k)$
is well defined, symmetric and positive semidefinite.
\item[(ii)] $\Var_{\theta_0}\bigl(T^{-1/2}\sum_{t=1}^{T}s_t\bigr)\to\mathcal B$.
\item[(iii)] $T^{-1/2}\sum_{t=1}^{T}\bigl(\nabla_\theta\ell_t(\theta_0)-s_t\bigr)\to0$
in $L^2(P_{\theta_0})$.
\end{enumerate}
\end{lemma}

\begin{proof}
\leavevmode
We fix the moment exponent $r:=2+\delta/2$, so that $\E|Z_0|^{2r}=\E|Z_0|^{4+\delta}<\infty$ by \Cref{ass:M}, and in
particular $\E Z_0^4<\infty$. Following \Cref{lem:NED} with this $r$, we know that
$\sup_t\|s_t\|_{L^r}\vee\sup_{t,\,m\ge1}\|s_t^{(m)}\|_{L^r}\le C_r$, where $s_t^{(m)}$ is
the truncated score of that lemma. From \eqref{eq:NED}, we also have that
$\|s_t-s_t^{(m)}\|_{L^2}\le\bar\nu_m$, where $\bar\nu_m=o(m^{-2})$, and hence $\sum_{m\ge1}\bar\nu_m<\infty$.

We first show (i). We follow the argument of \citet{SchlemmStelzer2012} for the convergence of the normalized variance
of their score, and we adapt it to our setting. Their pseudo-innovations are linear filters of the data with
geometrically decaying coefficients, while here the truncation bound of \Cref{lem:NED} takes the place of that
decay. For $k\ge3$, we let $m:=\lfloor k/3\rfloor\ge1$ and replace $s_0$ and $s_k$ by $s_0^{(m)}$ and $s_k^{(m)}$. By
bilinearity, we have that
\[
  \Gamma_s(k)=\Cov(s_0-s_0^{(m)},s_k)+\Cov(s_0^{(m)},s_k-s_k^{(m)})+\Cov(s_0^{(m)},s_k^{(m)}).
\]
We consider the three terms in turn, and we bound the first two in norm by
\[
  \|s_0-s_0^{(m)}\|_{L^2}\|s_k\|_{L^2}+\|s_0^{(m)}\|_{L^2}\|s_k-s_k^{(m)}\|_{L^2}\le2C_r\bar\nu_m,
\]
where we used the Cauchy--Schwarz inequality, \eqref{eq:NED}, the moment bound above and $r\ge2$.

As for the third term, we use that the data are mixing. By \Cref{lem:NED}, $s_0^{(m)}$ is
$\mathcal F_{-m}^{0}$-measurable and $s_k^{(m)}$ is $\mathcal F_{k-m}^{k}$-measurable. Following the definition of
$\alpha_Z$ after \Cref{ass:M}, we have that
$\alpha(\mathcal F_{-m}^{0},\mathcal F_{k-m}^{k})\le\alpha_Z(k-m)\le\alpha_Z(\lceil2k/3\rceil)$, where
$\alpha(\cdot,\cdot)$ is the strong mixing coefficient between two $\sigma$-fields, as in the proof of
\Cref{lem:cumulants}. The first inequality holds since $\mathcal F_{-m}^{0}\subset\sigma(Z_s,s\le0)$ and
$\mathcal F_{k-m}^{k}\subset\sigma(Z_s,s\ge k-m)$, and the last since $k-m$ is an integer with $k-m\ge2k/3$ and
$\alpha_Z$ is nonincreasing. We apply Davydov's inequality from the same proof with both moment exponents equal to
$r$, which is allowed since $2/r<1$. Since every coordinate of the truncated scores has $L^r$ norm at most
$C_r$, we get that every entry of $\Cov(s_0^{(m)},s_k^{(m)})$ has absolute value at most
$8\alpha_Z(\lceil2k/3\rceil)^{1-2/r}C_r^2$. As $\theta$ has
dimension $p$ and the spectral norm of a $p\times p$ matrix is at most $p$ times its largest absolute entry, we
conclude that
\[
  \bigl\|\Cov(s_0^{(m)},s_k^{(m)})\bigr\|\le8p\,\alpha_Z(\lceil2k/3\rceil)^{1-2/r}C_r^2 .
\]

Summing the two bounds over $k\ge3$, we find that
\[
  \sum_{k\ge3}\|\Gamma_s(k)\|\le6C_r\sum_{m\ge1}\bar\nu_m+16p\,C_r^2\sum_{g\ge2}\alpha_Z(g)^{\delta/(4+\delta)}<\infty,
\]
where we used that $1-2/r=\delta/(4+\delta)$, that each $m\ge1$ equals $\lfloor k/3\rfloor$ for at most three values
of $k$ and that each $g\ge2$ equals $\lceil2k/3\rceil$ for at most two. The last series is at most
$\sum_{h\ge0}(1+h)^2\alpha_Z(h)^{\delta/(4+\delta)}$, which is finite by \Cref{ass:M}. Following
\Cref{lem:surrogate}(iii), we know that $\{s_t\}$ is stationary. Hence,
$\Gamma_s(-k)=\Cov(s_k,s_0)=\Gamma_s(k)^{\top}$, and the sum over $k\le-3$ has the same bound. For the five lags with
$|k|\le2$, we have that $\|\Gamma_s(k)\|\le C_r^2$ by the Cauchy--Schwarz inequality. We conclude that
$\sum_{k\in\Z}\|\Gamma_s(k)\|<\infty$, and so $\mathcal B$ is well defined. Since
$\Gamma_s(-k)=\Gamma_s(k)^{\top}$, $\mathcal B$ is also symmetric. By (ii), whose proof uses only stationarity and
this summability, $\mathcal B$ is a limit of variance matrices, and hence positive semidefinite.

Next, we show (ii). Using that $\Cov(s_t,s_u)=\Gamma_s(u-t)$ by stationarity, it holds that
\[
  \Var\Bigl(\frac{1}{\sqrt T}\sum_{t=1}^{T}s_t\Bigr)
  =\frac1T\sum_{t,u=1}^{T}\Gamma_s(u-t)
  =\sum_{|k|<T}\Bigl(1-\frac{|k|}{T}\Bigr)\Gamma_s(k)
  \longrightarrow\sum_{k\in\Z}\Gamma_s(k)=\mathcal B,
\]
where we used dominated convergence with the summable bound $\|\Gamma_s(k)\|$ of (i).

Finally, we show (iii). Here, we compare the score of the feasible contribution $\ell_t$ with that of $\ell_t^\infty$,
both at $\theta_0$. We write $D_T:=T^{-1/2}\sum_{t=1}^{T}\bigl(\nabla_\theta\ell_t(\theta_0)-s_t\bigr)$. Using
Minkowski's inequality and the bridge bound of \Cref{cor:bridge-L2} at $\theta_0\in\operatorname{int}\Theta$, which
applies since $\E Z_0^4<\infty$, we find that
\[
  \|D_T\|_{L^2}\le\frac{1}{\sqrt T}\sum_{t=1}^{T}\bigl\|\nabla_\theta\ell_t(\theta_0)-s_t\bigr\|_{L^2}
  \le\frac{K_4}{\sqrt T}\sum_{t=1}^{T}\rho_t=O(T^{-1/4})\to0,
\]
where $K_4$ does not depend on $t$, and we recall that $\rho_t=\delta_t+\delta'_t+\pi_t+\pi'_t$ is the sum of tails
and deviations in \eqref{eq:tails}. For the rate, we used that
$\rho_t\le C^{(1)}_{3/4}(1+t)^{-3/4}$ by \eqref{eq:rho-poly}, so that $\sum_{t=1}^{T}\rho_t=O(T^{1/4})$, as
desired.
\end{proof}

We now show the central limit theorem for the score.

\begin{lemma}\label{lem:score-clt}
Suppose that \Cref{ass:A1,ass:A1p,ass:A2,ass:A2p,ass:A3,ass:E,ass:M} hold and that
$\theta_0\in\operatorname{int}\Theta$. Then,
\[
  \frac{1}{\sqrt T}\sum_{t=1}^{T}s_t\xrightarrow{\ d\ }N(0,\mathcal B)
  \qquad\text{and}\qquad
  \frac{1}{\sqrt T}\nabla_\theta\Lik_T(\theta_0)\xrightarrow{\ d\ }N(0,\mathcal B),
\]
where $\mathcal B$ may be singular.
\end{lemma}

\begin{proof}
\leavevmode
We fix $\lambda\in\R^p$ with $\|\lambda\|=1$, and we have two cases to consider. We first consider the case
$\lambda^{\top}\mathcal B\lambda>0$, where we apply \citet[Thm.~A.3.7]{White1996} to $X_{Tt}:=\lambda^{\top}s_t$
with the moment exponent $r=2+\delta/2$. This theorem is Wooldridge's central limit theorem for near-epoch dependent
functions of mixing processes. With $\sigma_T^2:=\Var(\sum_{t=1}^{T}X_{Tt})$, it states that
$\sigma_T^{-1}\sum_{t=1}^{T}X_{Tt}\to_dN(0,1)$ under four conditions, which we label (a) to (d).

First, (a) requires a uniform bound on $\|X_{Tt}\|_{L^r}$, for some $r>2$, and mean zero. Since $\|\lambda\|=1$, we
know from \Cref{lem:NED} that $\|X_{Tt}\|_{L^r}\le\|s_t\|_{L^r}\le C_r<\infty$ for all $T$ and $t$. By
\Cref{lem:unbiased}(iii), we also have that $\E X_{Tt}=0$, and hence (a) is satisfied. Secondly, (b) requires that
$\{X_{Tt}\}$ is $L^2$-near-epoch dependent on $\{Z_t\}$ of size $-1$. As conditional expectation is linear and
$\|\lambda\|=1$, we have for every $t$ and $m\ge1$ that
$\|X_{Tt}-\E\bigl[X_{Tt}\,\big|\,\mathcal F_{t-m}^{t+m}\bigr]\|_{L^2}\le\nu_m$, where $\nu_m$ is the near-epoch
dependence coefficient of $\{s_t\}$ in \eqref{eq:NED}. By \Cref{lem:NED},
$\nu_m\le\bar\nu_m=o(m^{-2})$, and so (b) is satisfied, and indeed $\{X_{Tt}\}$ is of every size $-a$ with $a<2$.

Thirdly, (c) requires that $\{Z_t\}$ is strong mixing of size $-2r/(r-2)=-2(4+\delta)/\delta$. We need a rate, while
\Cref{ass:M} is a summability condition. For every $h\ge1$, we have that
\[
  (h/2)^3\alpha_Z(h)^{\delta/(4+\delta)}\le\sum_{h/2<g\le h}(1+g)^2\alpha_Z(g)^{\delta/(4+\delta)}\to0,
\]
where we used in the inequality that $\alpha_Z$ is nonincreasing and that the sum has at least $h/2$ terms, each with
$(1+g)^2\ge(h/2)^2$. The sum is part of the tail of the series in \Cref{ass:M}, which tends to zero as $h\to\infty$.
That is, $\alpha_Z(h)=o(h^{-3(4+\delta)/\delta})$, and since $3(4+\delta)/\delta>2(4+\delta)/\delta$, (c) is
satisfied. Lastly, (d) requires that $\sigma_T^{-2}=O(T^{-1})$. From \Cref{lem:lrv}(ii), we have that
$\sigma_T^2/T=\lambda^{\top}\Var(T^{-1/2}\sum_{t=1}^{T}s_t)\lambda\to\lambda^{\top}\mathcal B\lambda>0$. Hence,
$\sigma_T>0$ for large $T$ and $T/\sigma_T^2\to(\lambda^{\top}\mathcal B\lambda)^{-1}$, and thus (d) is satisfied.

From Wooldridge's theorem, we now obtain that $\sigma_T^{-1}\sum_{t=1}^{T}X_{Tt}\to_dN(0,1)$. Since $\sigma_T/\sqrt
T\to(\lambda^{\top}\mathcal B\lambda)^{1/2}$, we conclude by Slutsky's lemma that
\[
  \frac{1}{\sqrt T}\sum_{t=1}^{T}\lambda^{\top}s_t
  =\frac{\sigma_T}{\sqrt T}\,\frac{1}{\sigma_T}\sum_{t=1}^{T}X_{Tt}\xrightarrow{\ d\ }N(0,\lambda^{\top}\mathcal B\lambda).
\]

We now consider the second case, where $\lambda^{\top}\mathcal B\lambda=0$. By \Cref{lem:unbiased}(iii), the scaled
sum $T^{-1/2}\sum_{t=1}^{T}\lambda^{\top}s_t$ has mean zero. Its variance tends to $\lambda^{\top}\mathcal B\lambda=0$
by \Cref{lem:lrv}(ii). Hence, the scaled sum tends to zero in $L^2$, and thus in distribution to the degenerate law
$N(0,0)$. In both cases, the limit is the law of $\lambda^{\top}G$ for $G\sim
N(0,\mathcal B)$. By the Cram\'er--Wold device \citep[Thm.~A.3.8]{White1996}, we obtain the first convergence, for a possibly singular $\mathcal B$.
Following \Cref{lem:lrv}(iii), the scaled score $T^{-1/2}\nabla_\theta\Lik_T(\theta_0)$ differs from
$T^{-1/2}\sum_{t=1}^{T}s_t$ by a term that tends to zero in $L^2$, and hence in probability. By Slutsky's lemma, we
then obtain the second convergence.
\end{proof}
We combine the lemmas of this section in the proofs of \Cref{thm:normality} and of the decomposition
\eqref{eq:three-blocks}, which are in \Cref{app:proof-normality} of the main text. We end the section with a remark on
linear models and a remark on the mixing of integer-valued trawls.

\begin{remark}\label{rem:linear-mds}
Following \Cref{lem:identities}(ii), we have that $V_t=\sum_{m\ge1}\nabla\chi_mU_{t-m}$, and so the cumulants in
$\mathcal B^{(3)}$ and $\mathcal B^{(4)}$ of \Cref{thm:normality} are sums of joint cumulants of the linear
innovations $U_t$. Suppose now that $U_t$ is a martingale difference sequence with respect to
$\mathcal F_t:=\sigma(Z_s:s\le t)$, with constant conditional moments up to order four. The shocks in
Assumption~7 of \citet{QuTkachenko2012} are of this kind. We write $k_3$ and $k_4$ for the third and fourth
cumulants of $U_t$.

We first show that a joint cumulant of order three or four of the innovations vanishes unless all its arguments are
at the same date. We let $t$ be the latest date among the arguments and condition on $\mathcal F_{t-1}$. If only one
argument is at date $t$, every product of moments in the cumulant has a factor $\E[U_tX]=0$ with an
$\mathcal F_{t-1}$-measurable $X$, since $U_t$ is a martingale difference. Otherwise, the constant
conditional moments $\Omega$ and $k_3$ of $U_t$ factor out. For $s,r\le t-1$, we have that
$\operatorname{cum}(U_t,U_t,U_s)=\Omega\,\E[U_s]=0$ and $\operatorname{cum}(U_t,U_t,U_t,U_s)=k_3\,\E[U_s]=0$.
Similarly, it holds that
$\operatorname{cum}(U_t,U_t,U_s,U_r)=\Omega\,\E[U_sU_r]-\Omega\,\E[U_sU_r]=0$. Here, we left out the products
that contain $\E[U_tU_s]$ or $\E[U_tU_r]$, which are zero.

Next, we insert the series for $V_t$ into \eqref{eq:B3} and \eqref{eq:B4}. Each cumulant that contains $V_0$ or
$V_k$ becomes a series over $m\ge1$ of cumulants with $U_0$ and $U_{-m}$, or with $U_k$ and $U_{k-m}$, which
vanish as shown above. The remaining cumulants $\operatorname{cum}(U_0,U_k,U_k)$ and
$\operatorname{cum}(U_0,U_0,U_k,U_k)$ vanish unless $k=0$, where they equal $k_3$ and $k_4$. Hence, with $c_k$ as
in \eqref{eq:B3}, we have that
\[
  \sum_{k\in\Z}c_k=\tfrac12k_3\nabla\chi_0,
  \qquad
  \mathcal B^{(3)}=\frac{\kappa k_3}{2\Omega^2}\bigl(\nabla\mu\nabla\chi_0^{\top}+\nabla\chi_0\nabla\mu^{\top}\bigr),
  \qquad
  \mathcal B^{(4)}=\frac{k_4}{4\Omega^2}\nabla\chi_0\nabla\chi_0^{\top},
\]
where $\kappa=1-\sum_{j\ge1}\phi_j(\theta_0)$. We call the last two formulas the lag-zero form of
$\mathcal B^{(3)}$ and $\mathcal B^{(4)}$. Since
$\nabla\chi_0=(2\pi)^{-1}\int_{-\pi}^{\pi}\nabla_\theta\log f_{\theta_0}(\lambda)\,d\lambda$ by \eqref{eq:gradchi}
with $m=0$ and $g_\theta=2\pi f_\theta$, the lag-zero form has the structure of Theorem~3(ii) of
\citet{QuTkachenko2012} for univariate models. Qu and Tkachenko refer to \citet[Thm.~3.1]{HosoyaTaniguchi1982}.
There, the conditional moments of $U_t$ may depend on the recent past, and fourth cumulants at all lags enter the
limit, as they enter $\mathcal B^{(4)}$. The processes of Hosoya and Taniguchi have mean zero, however, and so their
result does not cover $\mathcal B^{(3)}$. The tied mean brings third cumulants at nonzero lags into $\mathcal B^{(3)}$.
\end{remark}

\begin{remark}\label{rem:mixing-role}
Integer-valued trawl processes are strong mixing with an explicit rate. For a nonincreasing trawl function $d$ with $d(0)=1$,
sampling interval $\Delta$ and jump arrival rate $\nu_{\mathrm J}$, we get from their finite-activity structure that
$\alpha_Z(h)\le2\nu_{\mathrm J}\int_{h\Delta}^{\infty}d(v)\,dv$. To see this, we let $A\in\sigma(Z_s,s\le0)$ and
$B\in\sigma(Z_s,s\ge h)$ be as in the definition of $\alpha_Z(h)$ after \Cref{ass:M}. Further, we let $G$ be the
event that some jump that arrived by time $0$ is still alive at time $h\Delta$. Since $d$ is nonincreasing, a jump
that is dead at time $h\Delta$ stays dead. Off $G$, the process $\{Z_s\}_{s\ge h}$ is therefore a function of the
jumps that arrive after time $0$, and these are independent of $\sigma(Z_s,s\le0)$. We can thus find an event $B'$ of
the later jumps, independent of $A$, such that $B\setminus G=B'\setminus G$. Using that
$P(A\cap B')=P(A)P(B')$ and that $B$ and $B'$ differ only on $G$, we find that $|P(A\cap B)-P(A)P(B)|\le2P(G)$. By
Markov's inequality, we have that $P(G)\le\nu_{\mathrm J}\int_{h\Delta}^\infty d(v)\,dv$, the expected number of
such jumps.

For the exponential trawls without a clock, the rate is geometric, since
$\int_{h\Delta}^\infty e^{-\eta v}\,dv=e^{-\eta h\Delta}/\eta$. This covers the case without a clock of
\Cref{ex:tc-trawl}. Its marginal law is negative binomial and has all moments, and \Cref{ass:M} therefore holds
for every $\delta>0$. Since trawl processes are strictly stationary and a
strictly stationary strong mixing process is ergodic \citep[Thm.~14.15]{Davidson1994}, \Cref{ass:E} holds as well. For exponential trawls on an
integrated Gamma-OU clock, we know from \citet{BennedsenChristensenNorlyk2026} that
\Cref{ass:M} holds, with mixing coefficients that decay geometrically.
\end{remark}
\section{Verification of the assumptions for the examples}\label{sec:supp-examples}\label{sec:examples}

In this section, we verify the assumptions for the examples. \Cref{rem:verification} states what is verified for the
two models of the main text.

\paragraph{Time-changed trawls.} For the time-changed trawl of \Cref{ex:tc-trawl}, with an exponential trawl
and an integrated Gamma-OU clock whose rate has mean one, we use the results of
\citet{BennedsenChristensenNorlyk2026}. In the appendix in which they verify our assumptions for the trawls they study,
they give geometric envelopes for the autocovariances and their first two parameter derivatives and an explicit
eigenvalue floor. These are the autocovariance conditions of \Cref{ass:A}. They also give geometric strong mixing
of the observations and of the clock, with the moments of \Cref{ass:E,ass:M}. Their identification proposition
gives the injectivity of $\theta\mapsto(\mu(\theta),\gamma_\theta)$, which implies \Cref{ass:I}. Their negative-binomial seed has L\'evy measure $m_{\mathrm s}|\log(1-p_{\mathrm s})|$ times the logarithmic law
with parameter $p_{\mathrm s}$, and their parameters $(m_{\mathrm s},p_{\mathrm s},\eta,\nu_{\mathcal T},\eta_{\mathcal T})$
map to those of \Cref{ex:tc-trawl} by the smooth bijection
$m=m_{\mathrm s}p_{\mathrm s}/\{\eta(1-p_{\mathrm s})\}$, $q=m_{\mathrm s}/\eta$, and so these conditions carry over. Since $\mu(\theta)=m$, the mean conditions of \Cref{ass:A} hold with
$\bar\mu'=1$ and $\bar\mu''=0$. They assume the nondegeneracy condition of \Cref{ass:N}, and they check numerically that the Gaussian
information $\mathcal A$ is nonsingular at the three designs of their simulation study. Hence, \Cref{thm:consistency}
applies to the trawl, and \Cref{thm:normality} and \Cref{prop:hac} apply whenever \Cref{ass:N} holds. \citet{BennedsenChristensenNorlyk2026} is not yet published, and we refer to its current draft.

\paragraph{Rectangular pulses of rainfall.} In the next proposition, we verify all assumptions for the rainfall
model of \Cref{ex:rain} on a compact parameter set. With $a$ and $A$ as in \Cref{ex:rain}, the rain intensity in
continuous time has the autocovariance function $Ae^{-a|u|}$ and the spectral density
$s_\theta(\omega)=Aa/\{\pi(a^2+\omega^2)\}$. The hourly totals integrate the intensity over unit intervals, and so their
spectral density is
\begin{equation}\label{eq:rain-spectrum}
 f_\theta(\omega)=\sum_{k\in\Z}s_\theta(\omega+2\pi k)\Bigl\{\frac{\sin\{(\omega+2\pi k)/2\}}{(\omega+2\pi k)/2}\Bigr\}^2,
 \qquad|\omega|\le\pi,
\end{equation}
as in \citet[eqns.~(19) and~(20)]{JesusChandler2017}.

\begin{proposition}\label{prop:rain-verification}
In the model of \Cref{ex:rain}, let $\theta=(\lambda,\mu_X,\mu_L)$ range over a compact set
$\Theta\subset(0,\infty)^3$. Then,
\begin{enumerate}
\item[(i)] \Cref{ass:A1,ass:A2,ass:A3} and their derivative versions hold.
\item[(ii)] \Cref{ass:I} holds at every $\theta_0\in\Theta$, and the mean is essential at every $\theta_0\in\operatorname{int}\Theta$.
\item[(iii)] \Cref{ass:N} holds at every $\theta_0\in\operatorname{int}\Theta$.
\item[(iv)] \Cref{ass:E} holds, and \Cref{ass:M} holds for every $\delta>0$. More precisely, we have that
$\alpha_Z(h)\le2\lambda\mu_Le^{-(h-1)/\mu_L}$ for $h\ge1$.
\end{enumerate}
\end{proposition}

\begin{proof}
We write $a_-:=\min_\Theta a>0$. We first show (i). By \eqref{eq:rain-acf}, $\mu$ and every $\gamma_\theta(h)$ are
twice continuously differentiable on a neighborhood of $\Theta$. For $h\ge1$, $\gamma_\theta(h)$ is $e^{-a(h-1)}$
times a factor that does not depend on $h$. Differentiating this exponential once or twice in $\mu_L$ multiplies it by a polynomial in $h$ of degree at most two, whose coefficients are bounded on $\Theta$, and so $\gamma_\theta(h)$ and its first two derivatives are at most
$C(1+h^2)e^{-a_-(h-1)}$ in absolute value, uniformly on $\Theta$. Hence, the envelopes of \Cref{ass:A2} and of its
derivative versions are summable with the weight $1+h^2$, and $\mu$ has bounded first and second derivatives. All
terms of \eqref{eq:rain-spectrum} are nonnegative. Keeping only the term with $k=0$ and using that
$\sin(x)/x\ge2/\pi$ for $|x|\le\pi/2$, we find that
$f_\theta(\omega)\ge(4/\pi^2)\,Aa/\{\pi(a^2+\pi^2)\}$ for $|\omega|\le\pi$. The right-hand side is continuous and
positive on the compact set $\Theta$, and so it is bounded away from zero. This gives \Cref{ass:A3} by the converse
stated after \eqref{eq:floor}.

Next, we turn to (ii). Let $\theta,\theta'\in\Theta$ have the same mean and the same autocovariances. By
\eqref{eq:rain-acf}, $\gamma_\theta(2)/\gamma_\theta(1)=e^{-a}$, and so $a$ and $\mu_L$ are determined. Then,
$\gamma_\theta(1)$ determines $A$ and hence $\lambda\mu_X^2=A/(2\mu_L)$, and the mean determines
$\lambda\mu_X=\mu/\mu_L$. Hence, $\mu_X$ and $\lambda$ are determined. For every $c>0$, the parameters
$(c\lambda,\mu_X/\sqrt c,\mu_L)$ have the same autocovariances as $(\lambda,\mu_X,\mu_L)$ and the mean
$\sqrt c\,\mu$. So the fiber of an interior point contains a curve along which the mean varies, and the mean is
essential.

Now, we prove (iii). We let $\tau(\theta):=(\log a,\log A,\log\mu)$. Its Jacobian matrix with respect to
$(\log\lambda,\log\mu_X,\log\mu_L)$ has the rows $(0,0,-1)$, $(1,2,1)$ and $(1,1,1)$, and its determinant is
one. Hence, $D\tau(\theta_0)$ is nonsingular. Let $x\in\R^3$ with $x^{\top}\mathcal Ax=0$. Since both
terms of \eqref{eq:Adef} are positive semidefinite, we have that $x^{\top}\nabla\mu=0$ and
$x^{\top}\nabla_\theta\log f_{\theta_0}(\omega)=0$ for almost every $\omega$. Hence,
$x^{\top}\nabla_\theta f_{\theta_0}(\omega)=0$ for almost every $\omega$, and so $d\gamma(h):=x^{\top}\nabla_\theta
\gamma_{\theta_0}(h)=0$ for every $h$. We write $da$ and $dA$ for the corresponding derivatives of $a$ and $A$.
Since $\gamma_\theta(2)=e^{-a}\gamma_\theta(1)$, it holds that
$0=d\gamma(2)=e^{-a}d\gamma(1)-e^{-a}\gamma_{\theta_0}(1)\,da=-e^{-a}\gamma_{\theta_0}(1)\,da$, and so $da=0$, as
$\gamma_{\theta_0}(1)>0$. In turn, $0=d\gamma(1)=a^{-2}(1-e^{-a})^2\,dA$ gives $dA=0$. Together with
$x^{\top}\nabla\mu=0$, this means that $D\tau(\theta_0)x=0$, and so $x=0$.

Lastly, we consider (iv). The intensity process is strictly stationary, since the cells arrive at the times of a stationary
Poisson process and carry independent marks. The hourly total $Z_s$ depends only on the cells that are alive in
$(s-1,s]$. We let $G$ be the event that some cell that arrived by time $0$ is still alive at time $h-1$. Off $G$,
the totals $\{Z_s\}_{s\ge h}$ are a function of the cells that arrive after time $0$, and these are independent of
$\sigma(Z_s,s\le0)$. As in \Cref{rem:mixing-role}, we find that $\alpha_Z(h)\le2P(G)$. By Markov's inequality,
$P(G)$ is at most the expected number of such cells, which is $\lambda\int_0^\infty P(L>h-1+u)\,du
=\lambda\mu_Le^{-(h-1)/\mu_L}$. Further, $Z_0$ is at most the sum of the intensities of the cells alive in $(-1,0]$.
Their number is Poisson with mean $\lambda(1+\mu_L)$, and their intensities are independent and exponential. So
$Z_0$ has moments of all orders. Since the mixing rate is geometric, \Cref{ass:M} holds for every $\delta>0$. A
strictly stationary strong mixing process is ergodic \citep[Thm.~14.15]{Davidson1994}, and so \Cref{ass:E} holds
as well.
\end{proof}

\begin{remark}\label{rem:nsrp}
In \Cref{sec:application}, cells come in storms. Storms arrive at rate $\lambda$, and each storm has a Poisson
number of cells with mean $\nu$. The cells start after independent exponential delays with rate $\beta$, measured
from the start of the storm. Each cell lasts an exponential time with rate $\eta$ and rains at an exponential
intensity with mean $\mu_X$. Then, $\theta=(\lambda,\nu,\beta,\eta,\mu_X)$, the mean is
$\lambda\nu\mu_X/\eta$, and the rain intensity has the autocovariance function $A_1e^{-\eta|u|}+A_2e^{-\beta|u|}$
with
\[
 A_1=\frac{2\lambda\nu\mu_X^2}{\eta}+\frac{\lambda\nu^2\mu_X^2\beta^2}{2\eta(\eta+\beta)(\beta-\eta)},\qquad
 A_2=\frac{\lambda\nu^2\mu_X^2\beta}{2(\beta+\eta)(\eta-\beta)} .
\]
These formulas need $\beta\ne\eta$, and we let $\theta$ range over a compact set $\Theta\subset(0,\infty)^5$ on which $\eta>\beta$, so that cells are shorter than the spread of their starts. The hourly autocovariances follow by applying \eqref{eq:rain-acf} to each of the two terms, with $(A,a)$ equal to
$(A_1,\eta)$ and $(A_2,\beta)$. The proofs of parts (i) and (iv) of \Cref{prop:rain-verification} carry over. For part (i), the
autocovariances are sums of two geometric terms. Further, the storms with exactly one cell form a Poisson process
with rate $\lambda\nu e^{-\nu}$, independent of the other storms. The spectral density is therefore at least that of
\eqref{eq:rain-spectrum} with $\lambda\nu e^{-\nu}$ in place of the cell rate and $1/\eta$ in place of $\mu_L$,
and so it is bounded away from zero. For the mixing bound, $G$ becomes the event that a storm that started by time
$0$ has a cell that ends after time $h-1$, whose probability decays geometrically in $h$. If, in addition, $A_1\ne0$ on $\Theta$, the hourly
autocovariances determine
$\eta$, $\beta$, $A_1$ and $A_2$. These give $\lambda\nu\mu_X^2$ and $\lambda\nu^2\mu_X^2$, and hence $\nu$ and
$\lambda\mu_X^2$. The mean then separates $\lambda$ from $\mu_X$, so \Cref{ass:I} holds and the mean is
essential. We check \Cref{ass:N} numerically at our fits. At the fit to July in Copenhagen, the smallest eigenvalue
of $\mathcal A$ in the logarithms of the parameters is $1.2\cdot10^{-3}$, and the covariance part
$\mathcal A^{\mathrm{cov}}$ has exactly one zero eigenvalue, in the direction that the mean supplies. At the other fits of
\Cref{app:empirical}, the smallest eigenvalue of $\mathcal A$ is positive as well. It is below $10^{-4}$ only for May,
where it is $8\cdot10^{-6}$ and the fitted cells last two minutes.
\end{remark}

In the rainfall model of \Cref{ex:rain}, with $\theta_0\in\operatorname{int}\Theta$, we thus have that \Cref{ass:A,ass:E,ass:M,ass:I,ass:N}
hold, with \Cref{ass:E,ass:M} from \Cref{prop:rain-verification}(iv). Hence, \Cref{thm:consistency,thm:normality} and
\Cref{prop:hac} apply.

\section{Additional empirical and simulation results}\label{app:empirical}\label{sec:app-bavaria-supp}
In this section, we give further results for the application of \Cref{sec:application} and for the simulations of
\Cref{sec:simulations}.

\paragraph{Data.} We use the hourly precipitation (\texttt{precip\_past1h}) of the Danish Meteorological Institute
at Copenhagen Airport (station 06180) and \O dum (station 06072), downloaded from
\url{https://opendataapi.dmi.dk/v2/metObs} on 17 December 2026. We keep a month if at least 90\% of its hours are
observed, which leaves 24 Julys in Copenhagen and 22 at \O dum. We split each month at its missing hours and drop
the stretches shorter than 24 hours, 3\% of the hours in Copenhagen. The criterion, its score and the HAC estimator
are sums over the stretches, and the Bartlett kernel applies within each stretch.

\paragraph{All calendar months.} \Cref{tab:app-rain-months} fits the model with storms to each calendar month in
Copenhagen. In every month, HAC standard errors for the number of cells per storm, the spread of their starts and
the duration of a cell are 1.9 to 4.7 times the Gaussian ones. From October to May, the fits have up to 72 cells per
storm and mimic long frontal rain. We use them only to show that the pattern of the standard errors does not depend
on the season.

\begin{table}[!htbp]
\centering
\caption{Rainfall model with storms fitted to each calendar month at Copenhagen Airport.}
\label{tab:app-rain-months}
\begin{threeparttable}
\footnotesize
\setlength{\tabcolsep}{4pt}
\begin{tabular}{lrrrrrrrrr}
\toprule
 & & & & & & & \multicolumn{3}{c}{HAC/Gaussian}\\
\cmidrule(l){8-10}
Month & mm/day & storms & cells & spread & minutes & mm/h & $\nu$ & $\beta$ & $\eta$\\
\midrule
Jan & 1.56 & 10.7 & 18.8 & 3.4 & 34 & 0.43 & 2.7 & 1.9 & 2.5\\
Feb & 1.22 & 6.1 & 72.3 & 3.2 & 12 & 0.39 & 3.4 & 4.0 & 3.6\\
Mar & 1.09 & 6.5 & 30.3 & 3.1 & 18 & 0.57 & 4.7 & 3.6 & 4.7\\
Apr & 0.81 & 5.1 & 37.4 & 1.8 & 15 & 0.51 & 3.3 & 2.0 & 3.1\\
May & 1.21 & 7.1 & 22.3 & 2.0 & 2 & 6.92 & 3.8 & 3.0 & 4.0\\
Jun & 1.60 & 6.4 & 8.1 & 3.7 & 28 & 2.05 & 3.6 & 3.2 & 4.2\\
Jul & 1.99 & 8.1 & 7.6 & 3.6 & 27 & 2.27 & 4.0 & 3.5 & 4.0\\
Aug & 2.24 & 7.2 & 13.5 & 3.2 & 15 & 2.91 & 4.5 & 2.4 & 4.3\\
Sep & 1.68 & 6.0 & 12.8 & 4.6 & 22 & 1.77 & 2.8 & 2.1 & 3.8\\
Oct & 2.20 & 7.9 & 31.7 & 2.8 & 19 & 0.86 & 3.6 & 2.6 & 3.0\\
Nov & 1.69 & 7.1 & 59.9 & 3.3 & 14 & 0.50 & 3.3 & 4.1 & 2.8\\
Dec & 1.75 & 10.0 & 30.9 & 3.4 & 28 & 0.37 & 2.7 & 2.0 & 2.6\\
\bottomrule
\end{tabular}
\begin{tablenotes}[flushleft]
\footnotesize
\item \textit{Notes:} The table reports, for each calendar month of 2003--2026 at Copenhagen Airport, the mean rain in
mm per day, the tied QMLE of the storms per month, the cells per storm, the spread of the cell starts in hours, the cell
duration in minutes and the intensity in mm per hour. The last three columns give the ratio of HAC to Gaussian
standard errors of the logarithms of the number $\nu$ of cells per storm, the rate $\beta$ of the delays of the cell
starts and the rate $\eta$ of the cell durations.
\end{tablenotes}
\end{threeparttable}
\end{table}

\paragraph{The two periods and the second station.} \Cref{tab:app-rain-split} gives the July fits for the two
periods in Copenhagen and for \O dum. At \O dum, HAC standard errors of the three parameters that the autocovariances
identify are 2.1 to 2.6 times the Gaussian ones.

\begin{table}[!htbp]
\centering
\caption{July rainfall at Copenhagen in two periods and at \O dum.}
\label{tab:app-rain-split}
\begin{threeparttable}
\footnotesize
\setlength{\tabcolsep}{3pt}
\begin{tabular}{lllrrl}
\toprule
 & Copenhagen 2003--2014 & Copenhagen 2015--2026 & $t_G$ & $t_H$ & \O dum\\
\midrule
Storms per month & 6.6 [3.6, 12.1] & 11.9 [7.9, 17.8] & $+1.50$ & $+1.59$ & 9.1 [6.7, 12.5]\\
Cells per storm & 10.9 [2.2, 53.7] & 4.8 [2.6, 8.6] & $-3.39$ & $-0.95$ & 9.4 [6.0, 14.7]\\
Spread of cell starts (h) & 2.9 [0.6, 14.3] & 4.6 [2.6, 8.3] & $+1.49$ & $+0.53$ & 3.6 [2.2, 6.0]\\
Cell duration (min) & 24 [7, 78] & 28 [19, 43] & $+1.30$ & $+0.27$ & 14 [9, 22]\\
Intensity (mm/h) & 2.34 [1.83, 2.98] & 2.20 [1.68, 2.87] & $-0.34$ & $-0.33$ & 4.22 [2.97, 5.98]\\
\bottomrule
\end{tabular}
\begin{tablenotes}[flushleft]
\footnotesize
\item \textit{Notes:} The table reports the tied QMLE of the rainfall model with storms for July at Copenhagen in
2003--2014 and in 2015--2026, and at \O dum in 2001--2026, with HAC 95\% intervals from the delta method on the log
scale. The columns $t_G$ and $t_H$ give the $t$ statistics of the change in the logarithm between the two Copenhagen
periods, with Gaussian and with HAC standard errors.
\end{tablenotes}
\end{threeparttable}
\end{table}

\paragraph{Clustered standard errors.} Clustering the score by July, as \citet[Sect.~5.5]{JesusChandler2017}
propose for independent replicates, gives standard errors 0.97 to 1.22 times the HAC ones in Copenhagen. The $t$
statistic of the change in the number of cells per storm is then $-0.82$, against $-0.95$ with HAC standard errors.
In the data, with $b_T=48$ or $b_T=168$ in place of $b_T=19$, the HAC standard errors change by at most 6\%.

\paragraph{Innovations.} In a simulated path of 400{,}000 hours at our July fit in Copenhagen, with $U_t$ scaled to unit variance, the estimate of
$\E[U_tU_{t-1}^2]$ is $-0.68$ with standard error 0.13. The innovations are therefore not martingale differences, and
the conditional mean of $Z_t$ given its past is not linear. The estimate of $\E[(U_t^2-1)(U_{t-1}^2-1)]$ is 28.9 with standard error 1.8, so the conditional mean of $U_t^2$ moves with the past. In the data, the estimate of $\E[U_tU_{t-1}^2]$ is 0.32 with standard error
0.70, too imprecise to tell its sign.

\paragraph{Bandwidth and drifting fits.} With $b_T=9$, the HAC coverages in \Cref{tab:sim-rain} change by at most
one point. The fit drifts toward cells of vanishing duration, with some log estimate more than 1.5 from the truth, in 28 of the 1{,}000 replications with 12 Julys, in 3 with 24 Julys, in none with 48 Julys
and in 8 at \O dum. These replications count in the coverages and lower them by at most two points.

\paragraph{Outer-product standard errors.} In 1{,}000 new replications of the design with 24 Julys in Copenhagen,
leaving out the 4 drifting fits, the outer-product standard errors are 1.36, 1.12, 0.99, 0.79 and 1.02 times the
Monte Carlo standard deviation, in the order of \Cref{tab:sim-rain}. For HAC standard errors, the ratios are 0.98,
0.91, 0.90, 0.83 and 0.92. Since the score is not a martingale difference, the outer product misses its
autocorrelation, and for the rate of storms it is as far off as the Gaussian standard errors.

\end{document}